\documentclass[11pt,oneside,letterpaper]{article}
\pdfoutput=1
\usepackage[lmargin=70pt,rmargin=70pt,footskip=50pt]{geometry}
\usepackage{setspace}
\usepackage{graphicx}
\usepackage{subcaption}
\usepackage{amsmath}
\usepackage{amssymb}
\usepackage{mathrsfs}
\usepackage{physics}
\usepackage{comment}
\usepackage{cite}
\usepackage{float}
\usepackage{units}
\usepackage{tikz}
\usepackage{cancel}
\usepackage{mathtools}
\usepackage{orcidlink}
\usepackage{empheq}
\usepackage{tcolorbox}
\usepackage{framed}
\usepackage{bbm}
\usepackage{tikz,amsfonts,adjustbox}
\usetikzlibrary{arrows.meta}
\usepackage{booktabs}
\usepackage{longtable,tabularx,array,multirow,needspace,placeins,flafter,enumitem}
\usepackage[T1]{fontenc}
\usepackage{lmodern,microtype}
\usepackage{hyperref}
\usepackage{bookmark}
\usetikzlibrary{arrows.meta}
\definecolor{figblue}{RGB}{35,76,155}
\definecolor{figred}{RGB}{190,43,53}
\tikzset{
  fig boundary/.style={black, line width=0.5pt},
  fig hidden/.style={line width=0.4pt, dash pattern=on 2.3pt off 2pt},
  fig horizon/.style={line width=0.6pt, dash pattern=on 3pt off 2.4pt},
  fig worldline/.style={line width=0.95pt},
  fig time arrow/.style={black, line width=0.5pt, -{Latex[length=3.8pt]}},
  fig label/.style={inner sep=2pt, outer sep=1.5pt},
}

\numberwithin{equation}{section}
\newcommand{\om}{\omega}
\newcommand{\omA}{\omega_{\mathrm{AdS}}}

\renewcommand{\order}[1]{\mathcal O\!\left(#1\right)}

\newcommand{\compi}{\mathbbm{i}}

\allowdisplaybreaks[3]
\usepackage{amsthm}

\newcommand{\C}[2]{\mathscr C_{#1 1 #2}}
\newcommand{\DeltaZero}{\Delta_{0}}

\newcommand{\Dex}{\Delta_{\mathrm{ex}}}
\newcommand{\fex}{f_{\mathrm{ex}}}

\newcolumntype{P}[1]{>{\raggedright\arraybackslash}p{#1}}
\makeatletter
\newcommand{\parttocstart}{%
  \begingroup
  \let\parttocl@section\l@section
  \renewcommand*\l@section[2]{\parttocl@section{\hspace*{1em}##1}{##2}}%
  \renewcommand*\l@subsection{\@dottedtocline{2}{2.5em}{2.3em}}%
}
\newcommand{\parttocend}{\endgroup}
\makeatother

\begin{document}
\begin{center}
\vspace*{0.75in}
{\Large\bfseries A bulk Hamiltonian approach to the analytic conformal bootstrap}\par
\vspace{0.75cm}
R. Loganayagam$^{\dagger}$\orcidlink{0000-0002-5240-3077}, Avi Wadhwa$^{\ddagger}$\orcidlink{0000-0002-6724-0872}\par
\vspace{0.7cm}
{\small\itshape $^{\dagger,\ddagger}$ International Centre for Theoretical Sciences (ICTS--TIFR),\\
Tata Institute of Fundamental Research, Shivakote, Hesaraghatta Hobli,\\
Bengaluru--560089, Karnataka, India}\par
\vspace{0.35cm}
{\small $^{\dagger}$\texttt{nayagam@icts.res.in}\qquad $^{\ddagger}$\texttt{avi.wadhwa@icts.res.in}}
\end{center}
\vspace{0.35cm}
\begin{abstract}
We develop a bulk Hamiltonian approach to the analytic conformal bootstrap by organizing the anomalous dimensions of double-twist primary operators in a bulk non-relativistic expansion. After decoupling the centroid motion, the underlying two-body dynamics in AdS is described by an effective Hamiltonian with a small number of Wilson coefficients. Classical orbital dynamics and quantum perturbation theory then determine the spectrum across radial families in terms of these coefficients. Using existing results from Lorentzian inversion, we determine the single-exchange Wilson coefficients for general spin exchange and show that these few coefficients account for all the available spectral data through second post-Newtonian order, including quantum corrections. The Hamiltonian thus efficiently encodes the spectral information across Regge trajectories in a systematic expansion. Our approach provides a systematic framework for organizing holographic CFT data even beyond single exchange.
\end{abstract}
\clearpage
\tableofcontents
\clearpage
\section{Introduction}\label{sec:intro}\label{sec:intro:crossing}\label{sec:intro:organization}\label{sec:intro:reading}\label{sec:intro:heavy}

One of the aims of the analytic conformal bootstrap is to classify the spectrum and operator product expansion (OPE) coefficients of a conformal field theory (CFT) using crossing symmetry. Of particular interest to us are CFTs with a weakly coupled gravitational dual in AdS. In these theories, the spectrum and particle dynamics in the bulk provide another way of describing the data that enter the crossing equations. This raises the question of whether we can use the bulk description to organize the solutions to these equations in a more economical way. In this paper we explore this question in the context of the spectrum of double-twist operators. We will see that in a suitable regime of quantum numbers, the local contribution to a large set of anomalous dimensions can be described by a few coefficients of a bulk post-Newtonian Hamiltonian. It is useful to begin by recalling the relation between the spectrum of a CFT and the dynamics of particles in AdS. The state--operator correspondence relates a local operator of the CFT to a state on the cylinder, whose energy relative to the vacuum is determined by the scaling dimension of the operator. In the bulk description, the time on the cylinder is the global AdS time. If $L$ is the AdS radius and $\omA=c/L$, the dimension $\Delta$ of an operator and the global energy of the corresponding state are related by~\cite{Kaplan:AdSCFT,Penedones:2016voo}
\begin{equation}
 E_{\rm AdS}=\hbar\omA\Delta.
\end{equation}
There is a rather interesting interplay between the dynamics of the particles and the symmetries of the spacetime in determining this energy. For instance, even a free particle in AdS has a discrete spectrum. In the CFT, a primary and its descendants give rise to a tower of energy levels on the cylinder. The energies of the descendants lie at integer multiples of $\hbar\omA$ above that of the primary. This is also true in an interacting theory, so that a change in the dimension of the primary shifts the energies of the whole tower. In a two-particle problem in AdS we would thus expect to be able to relate the structure of the towers to the symmetries of AdS, and the energies of the primaries to the motion of the particles relative to one another. We would like to use this distinction to organize the spectrum of double twist operators, dual to the two particle state.

A natural setting in which to study the spectrum of two particles is a theory with a large number of degrees of freedom. In a matrix large-$N$ theory, for instance, the connected correlators of suitably normalized single-trace operators are suppressed by powers of $1/N$. In the leading approximation, the four-point function of such operators is obtained by taking products of their two-point functions. The operators in this limit are referred to as generalized free fields: their correlation functions have the factorized form familiar from a free field theory, but their scaling dimensions are arbitrary (subject to unitarity). This is the mean-field limit of the correlator. For operators dual to single-particle states in AdS, the two-point function describes the propagation of a particle. The product of two such functions in the mean-field correlator thus describes two particles propagating independently of one another. Corrections to this limit contain information about the interactions of the bulk particles.

The spectrum of the mean-field theory is particularly simple. Associated with two distinguishable scalar primaries $\Phi_1$ and $\Phi_2$ of dimensions $\Delta_1$ and $\Delta_2$ in a $D$-dimensional CFT, there are towers of \emph{double twist primaries} built out of the products of these operators and their derivatives. Their schematic form is
\begin{equation}
 [\Phi_1\Phi_2]_{n,j}\sim\Phi_1\,\partial_j(\partial^2)^n\Phi_2+\cdots.
\end{equation}
Here $\partial_j$ denotes $j$ derivatives carrying the spin indices, while $n$ counts pairs of contracted derivatives. The ellipsis includes the redistribution of derivatives and the projection onto a symmetric traceless conformal primary. Since every derivative adds one unit to the dimension, the dimensions in the mean-field theory are given by $\Delta_1+\Delta_2+2n+j$. When we turn on the mutual interaction, the energy of each two-particle state changes. Keeping the dimensions of the two constituent primaries fixed, we can parametrize these changes by writing
\begin{equation}\label{eq:intro:twist}
 \Delta_{n,j}=\Delta_1+\Delta_2+2n+j+\gamma_{n,j},\qquad n=0,1,2,\ldots.
\end{equation}
The twist of an operator is its dimension minus its spin. In the mean-field limit the twist of these primaries is the sum of the twists of the two constituents plus an even integer. We thus obtain families of double-twist primaries, labeled by $n$. There is a useful way of thinking of the two labels from the bulk point of view. The spin $j$ is associated with the angular momentum of the relative motion of the particles, while $n$ is the quantum number associated with the radial motion. The leading family, with $n=0$, describes the states with the lowest energy for a given angular momentum. As we will see later, in classical non-relativistic limit, small $n$ corresponds to circular orbits. The successive radial excitations have an energy spacing of $2\hbar\omA$ in the free theory. The anomalous dimensions $\gamma_{n,j}$ encode the changes in all of these energies due to the interaction between the two particles.

One of the striking results of the analytic conformal bootstrap is the emergence of this mean-field spectrum in a much wider class of CFTs. The operator product expansion (OPE) of a pair of operators allows us to express a four-point function in terms of the operators in the spectrum of the theory. There are different ways of pairing the four operators, and crossing symmetry is the statement that the resulting expansions describe the same four-point function. In a channel in which each constituent is paired with its conjugate, the exchange of the identity operator gives a contribution of the mean-field form. Near the crossed-channel lightcone this contribution is singular, and reproducing the singularity in the direct channel requires operators of arbitrarily large spin. It was shown in Refs.~\cite{FitzpatrickKaplan,KomargodskiZhiboedov} that in CFTs in $D>2$ there are families of operators in this limit whose twists tend to the twists of the mean-field families. The contributions of the other operators exchanged in the crossed channel determine how the twists approach these limiting values. In particular, the exchange of an operator of dimension $\Delta_{\rm ex}$ and spin $s_{\rm ex}$ typically gives a contribution to the anomalous dimensions which falls off as $j^{-\tau_{\rm ex}}$, where $\tau_{\rm ex}=\Delta_{\rm ex}-s_{\rm ex}$ is its twist. Here the large-spin limit is taken at fixed external dimensions and radial level.

The bulk picture gives a physical interpretation of this result. The centrifugal energy of the relative motion tends to move the particles away from one another, while the AdS geometry confines their motion. The balance between these two effects determines the radius of the free circular orbit. At fixed particle masses, increasing the angular momentum increases this radius, and at sufficiently large angular momentum the particles are separated by large distances in AdS units. The anomalous dimensions become small as the interaction between them becomes weak. The dependence on the twist of the exchanged operator is a reflection of the long-distance normalisable fall-off behavior of the field mediating the interaction in AdS~\cite{FitzpatrickKaplanWalters2014,LiMeltzerPoland2015}. Thus the expansion used in the large-spin bootstrap has a particularly simple interpretation as an expansion about a pair of widely separated particles. The hierarchy between the AdS radius and the much larger distance between the particles also underlies the effective Hamiltonian for leading-twist states developed by Fardelli, Fitzpatrick and Li~\cite{Fardelli:2025eun,Fardelli:2025fkn}.

The bulk interpretation suggests another useful limit of the crossing equations. We can also study the spectrum of a binary whose size is small compared to the AdS radius. Fitzpatrick and Shih used bulk Hamiltonian perturbation theory to calculate double-trace anomalous dimensions from binding energies~\cite{Fitzpatrick:2011hh}; see also Ref.~\cite{Andriolo:2022hax} for the problem of self-binding in AdS. The advantage of the small-orbit limit is that the interaction between the particles admits a simple Hamiltonian description. The dependence of the energies on the quantum numbers of the states can then be studied independently of the nature of the interaction. Even though the particles move slowly in this regime, the curvature of AdS plays an important role in their dynamics. In taking the Newtonian limit we keep the frequency $\omA=c/L$ fixed. The potential due to the AdS background is then a harmonic potential. The two-body problem separates into the harmonic motion of the center of mass and the motion of the particles relative to one another, in the presence of the same harmonic confinement and their mutual interaction. The collective oscillator gives rise to the equally spaced levels of a conformal multiplet. It is the relative oscillator whose spectrum we would like to determine. This connection between the Newtonian two-body problem in AdS and the CFT spectrum was explored by Maxfield and Zahraee~\cite{Maxfield:2022hkd}, who also related the spectrum to scattering in flat spacetime and discussed extensions beyond the Newtonian limit.

In the Newtonian problem the interaction is a function of the separation of the particles, with the leading fall-off being flat Newtonian rather than AdS normalisable. As we include relativistic corrections, the interaction also depends on the momenta of the particles and on the curvature of the background. We would like to understand how these different terms in the Hamiltonian are reflected in the CFT spectrum. As we shall see, the higher radial families of double-twist operators play a particularly important role in this problem.

In an interacting CFT, the equally spaced levels within a conformal multiplet persist beyond the non-relativistic limit. The dimensions of the primaries, on the other hand, depend on the interaction. It would be useful to have a description of the relativistic binary which makes this distinction manifest. For this one needs to decouple the collective motion of the binary (that describes descendants) from its internal motion (that determines primary spectrum) by a canonical transformation. 

In our earlier work~\cite{LW} we showed how the conformal algebra is realized by the conserved charges of an interacting binary in AdS. We would now like to realize this same algebra in variables adapted to the two kinds of motion. The separation should be such that the dilatation generator, the generators which raise and lower the energy within a conformal multiplet, and the angular momentum still realize the conformal algebra. In particular, we would like the raising and lowering generators to describe excitations of the collective motion, leaving the primary energies to be determined by the relative motion. We construct such a canonical oscillator gauge for the scalar Hamiltonian of Ref.~\cite{LW} through 2PN order. 

A particularly useful feature of the gauge is that all the charges can be expressed in terms of the collective oscillator, the invariant mass of the binary and its internal angular momentum. We will see in \S~\ref{sec:oscillator} how these charges realize the conformal algebra with the interaction contained in the invariant mass. This construction suggests a more general description of conservative binary dynamics in AdS, whose spectral consequences we will study independently of the nature of the interaction. In this gauge the relative Hamiltonian describing the internal dynamics of the binary takes the form:
\begin{equation}\label{eq:intro:ansatz}
\begin{split}
H_{\mathrm{rel}}={}&\frac{p^2}{2\mu_m}+\frac12\mu_m\omA^2r^2\\
&+\mu_mc^2\sum_{\alpha_1=0}^{K}\sum_{\alpha_2=1}^{\alpha_1+1}\sum_{\alpha_3=0}^{\alpha_1+1-\alpha_2}\mathscr C_{\alpha_1\alpha_2\alpha_3}
\left(\frac{p^2}{\mu_m^2c^2}\right)^{\alpha_1+1-\alpha_2-\alpha_3}\\
&\hspace{17mm}\times\left(\frac{g}{\mu_mc^2r^{D-2}}\right)^{\alpha_2}
\left(\frac{\omA^2r^2}{c^2}\right)^{\alpha_3}.
\end{split}
\end{equation}
Here $\vec r$ and $\vec p$ are the relative canonical variables, $\mu_m=m_1m_2/(m_1+m_2)$ is the reduced mass and $g$ sets the strength of the interaction. $K$ denotes the post-Newtonian order to which the Hamiltonian is evaluated. We fix the Newtonian normalization by $\mathscr C_{010}=-1$. Through 2PN ($K=2$) there are nine further coefficients: three at 1PN and six at 2PN. The Hamiltonian describes the internal motion of the binary and determines the invariant mass of its collective motion. The coefficients $\mathscr C_{\alpha_1\alpha_2\alpha_3}$ depend on the interaction, or equivalently on the operators exchanged in the CFT. Within this description the conformal algebra is satisfied through 2PN without fixing the coefficients of the rotationally invariant internal Hamiltonian. Their values must be determined by the dynamics, or from the CFT data. Once these coefficients are known, the primary energies throughout the regime of validity of the effective Hamiltonian follow from the same calculation. We develop the bulk construction in Part~\ref{part:bulk}, beginning in \S~\ref{sec:oscillator}.

This is the main idea of our approach to the analytic bootstrap. In a holographic CFT we can first ask what the general form of the bulk Hamiltonian is, without knowing the details of the four-point function. We can then solve the spectral problem with the interaction coefficients left arbitrary. To determine these coefficients we use existing results from crossing symmetry. Once the coefficients are fixed to some accuracy by a sufficient set of anomalous dimensions, the Hamiltonian predicts the remaining anomalous dimensions to the same accuracy. Agreement with additional CFT data then tests the proposed bulk description. In this way the bulk dynamics supplies relations among the CFT data before we begin the calculation of the crossed-channel contributions. It is these relations that simplify the problem. In particular, the reconstructed Hamiltonian predicts higher radial families from a finite set of projected CFT data.

The oscillator gives us a way of making the distinction between small and large orbital distances discussed above more precise. Its excitation energy is set by the curvature of AdS, and the size of this energy relative to the rest energies controls the relativistic corrections. To express the hierarchy in CFT variables, we recall that the dimension $\Delta_i$ of a scalar primary and the mass $m_i$ of its bulk dual are related by~\cite{Kaplan:AdSCFT,Penedones:2016voo}
\begin{equation}\label{eq:intro:mass}
 \Delta_i(\Delta_i-D)=\frac{m_i^2c^4}{\hbar^2\omA^2},\qquad i=1,2.
\end{equation}
Thus, for a heavy particle, its dimension is approximately $m_ic^2/(\hbar\omA)$. On the other hand, the energy associated with the radial and angular excitation of the free binary is of order $\hbar\omA(2n+j)$. We can therefore keep the binary non-relativistic by taking $n,j$ small compared to the dimensions of the constituents. We will also be interested in the semiclassical limit, for which we take the angular momentum large compared to $\hbar$. For the semiclassical part of our calculation, combining these two requirements leads to the hierarchy
\begin{equation}\label{eq:intro:PNhierarchy}
 \Delta_1,\Delta_2\gg1,\qquad 1\ll j\ll\Delta_1,\Delta_2,\qquad n\ll\Delta_1,\Delta_2.
\end{equation}
For a free circular orbit of angular momentum $J\simeq\hbar j$, the radius $r_c$ is determined by $r_c^2=J/(\mu_m\omA)$. Its size in AdS units is thus
\begin{equation}\label{eq:intro:radiusratio}
 \frac{r_c^2}{L^2}\sim\frac{\omA J}{\mu_m c^2}
 \sim j\left(\frac1{\Delta_1}+\frac1{\Delta_2}\right).
\end{equation}
Notice that the radius of the orbit can remain small compared to the AdS radius even though the spin is large. This is a consequence of taking the masses of the particles large along with the angular momentum. At fixed $n$ the orbit becomes nearly circular at large spin, whereas taking $n$ comparable to $j$ allows us to study orbits of finite eccentricity. More generally, if $I_r$ denotes the radial action, the free classical excitation energy is $\omA(2I_r+J)$. It is this energy that must be small compared to $\mu_mc^2$ for the PN expansion.

It is useful to distinguish the non-relativistic limit from the semiclassical limit in this problem. For comparable constituent dimensions, the ratio of the spin to the external dimensions determines the orbital scale of the leading radial trajectory. When \(j\gg\Delta_1,\Delta_2\), the two particles are far apart in AdS units, and we recover the usual large-spin regime. When \(j\) is of the order of the external dimensions, the curvature scale and the orbital scale are comparable, and one cannot in general expand the dynamics in powers of the velocities. When \(\Delta_1,\Delta_2\gg 1\) and \(j\ll\Delta_1,\Delta_2\), the orbital scale is small compared to the AdS radius, and the dynamics admits a non-relativistic expansion. It is this last regime that we study in this paper.

Within the non-relativistic regime, we can study the spectrum both quantum mechanically and semiclassically. We can take the external dimensions to be large while keeping the spin and radial quantum number finite. The spectrum in this limit can be studied using quantum mechanical perturbation theory. Alternatively, we can take a semiclassical limit in which the orbital actions are large compared to \(\hbar\). For example, we can take \(\hbar\rightarrow 0\) keeping the masses and the angular momentum fixed. Both the external dimensions, 
$\Delta_a\sim\frac{m_ac^2}{\hbar\omega_{\rm AdS}}$
and the spin \(j\sim J/\hbar\) then become large, while the ratios \(j/\Delta_a\) remain fixed. When these ratios are small, we are in the semiclassical non-relativistic regime \(1\ll j\ll\Delta_1,\Delta_2\), where the spectrum can be related to the energies of classical orbits.

The two constituent masses may be very different, provided that the orbital energy remains small compared to the rest energy of the lighter particle. We study states which are continuously connected to the free oscillator spectrum as the interaction is turned off. For a nearly circular orbit the mutual interaction is a small perturbation of the harmonic confinement when $|g|/(\mu_m\omA^2r_c^D)\ll1$. This condition is independent of the smallness of $\omA J/(\mu_mc^2)$ and $\hbar/J$. For eccentric motion both the interaction and velocity estimates must remain small throughout the orbit.

The large-$N$ expansion provides a natural way of realizing weak interactions in the bulk. For gravity the stress-tensor two-point normalization $C_T$ measures the inverse strength of gravity in AdS units, while the coupling of a scalar primary to the stress tensor grows with its dimension by the Ward identity. Increasing the constituent dimensions also decreases the orbital separation at fixed spin. Both effects can enhance the interaction as the dimensions grow with $N$. In \S~\ref{sec:cft:NRinversion} we derive the resulting conditions for weak binding and for small individual anomalous dimensions. For other exchanges the product of the corresponding OPE coefficients sets the interaction strength.

An effective description of the binary in terms of a few bulk fields is particularly useful when the spectrum of single-particle modes is sparse in the relevant range~\cite{Heemskerk:2009pn,Fitzpatrick:2010zm}. We denote the gap to the omitted modes in AdS energy units by $\Delta_{\rm gap}$. The size of the orbit determines the resolution required of the effective theory, as discussed in \S~\ref{sec:cft:NRinversion}. We also assume that the two-particle primary family is isolated, so its energy shifts can be extracted from the four-point function.

The small size of the binary allows us to organize the near-zone dynamics in the PN expansion. The global AdS boundary condition can also affect the spectrum, through propagation over distances comparable to the AdS radius. We distinguish this contribution from the local potential; its power counting and the prescription in even dimensions are discussed in \S~\ref{sec:match:boundary}.

For the local potential, the result of solving the spectral problem of Eq.~\eqref{eq:intro:ansatz} has a simple grading in PN order, exchange order and radial excitation. To state it, we use the shifted angular action $J=\hbar(j+(D-2)/2)$ in the inverse-spin expansion, and write $x=\omA J/(\mu_m c^2)$ and $r_c^2=J/(\mu_m\omA)$. The contribution $\gamma_{n,j}^{(b)}$ at exchange order $b$, including its power of $g$, has the form
\begin{equation}\label{eq:intro:spectralgrading}
\begin{split}
\left.\hbar\omA\gamma_{n,j}^{(b)}\right|_{\rm pot}
\sim{}&\frac{g^b}{r_c^{b(D-2)}(\omA J)^{b-1}}
\sum_{a=0}^{2}x^a\sum_{k=0}^{3}
\frac{f_k^{(a,b)}(n)}{(j+(D-2)/2)^k},\\[-1pt]
& b=1,2,3.
\end{split}
\end{equation}
Here the expression is truncated at 2PN and at third inverse-spin order at fixed $n$. The coefficients $f_k^{(a,b)}(n)$ are polynomials of degree at most $k$ in $n$; their dependence on the interaction is entirely through the Wilson coefficients in the adopted quantum ordering. The highest radial powers measure successive derivatives of the classical energy about a circular orbit, while the lower powers resolve the quantum radial structure. An interesting result of our comparison with the CFT spectrum is that, with the anticommutator prescription used in this paper, the Wilson coefficients reconstructed from the classical spectrum also determine the quantum corrections to the spectrum at single exchange through 2PN. \S~\ref{app:cft} gives the single-exchange polynomials, and Supplementary Note~3 gives the bulk polynomials at all three exchange orders. These local expressions at generic dimension must be combined with the boundary response wherever it contributes.

The oscillator Hamiltonian can thus be used in both directions: to predict the spectrum from the interaction, or to infer the interaction from a few spectral measurements. We would like to understand which features of the four-point function supply these measurements.

Let us consider the four-point function of two constituent primaries and their conjugates, in the order
\begin{equation}
 \langle\Phi_1(x_1)\Phi_2(x_2)\Phi_2^\dagger(x_3)\Phi_1^\dagger(x_4)\rangle.
\end{equation}
The OPE of $\Phi_1$ and $\Phi_2$ contains the two-particle primaries whose dimensions we wish to determine. This is the main or direct channel, the $12$ channel in our conventions. In the crossed or $23$ channel, on the other hand, each constituent is paired with its conjugate. An operator that occurs in both the $\Phi_1\Phi_1^\dagger$ and the $\Phi_2\Phi_2^\dagger$ OPEs couples to both particles. For the two scalar external primaries considered here, the exchanged spinning primaries are in integer-spin symmetric traceless representations. The exchange of such an operator describes a contribution to the interaction between the two constituents in the bulk. A scalar operator, a conserved current and the stress tensor in this channel have the natural interpretation of scalar, gauge-field and gravitational exchange, respectively. The identity in the crossed channel is special. Its contribution is just the product of two two-point functions. It gives rise to the mean-field double-twist spectrum in the main channel and corresponds to the propagation of two noninteracting particles in the bulk.

Crossing relates the two descriptions of the same correlator. The dimension and spin of a crossed-channel primary characterize the mediating field, and its OPE coefficients with the constituents set the strength of the interaction. In the direct channel we measure the resulting changes in the two-particle energies. This is the distinction between the coefficients of the oscillator Hamiltonian and the spectrum they generate.

Analytic bootstrap methods~\cite{Alday:2015ewa,Alday2016} exploit the dominance of the identity and low-twist operators near the crossed lightcone. To study the dynamics of the small binary we will need a method that can probe the correlator in a different kinematic regime.

The Lorentzian inversion formula of Caron-Huot~\cite{Caron-Huot:2017vep} is particularly useful for this purpose. It gives an integral transform of a certain combination of Lorentzian continuations of the four-point function, called its double discontinuity. The transform is a function of the dimension and spin of a trial main-channel operator. The positions of its poles determine the dimensions of the primary operators. The contribution of a given crossed-channel exchange is obtained as a function of spin. This is especially useful here, because the spin labels the angular excitation of a single bulk dynamical system. A spacetime derivation of the inversion formula was given in Ref.~\cite{Simmons-Duffin:2017nub}, while methods for evaluating these inversion integrals at finite spin have been developed in Refs.~\cite{CardonaSen2018,Albayrak:2019gnz,Cardona:2018qrt}.

The cross ratios $z,\bar z$ play different roles in this calculation. The small-$z$ expansion organizes the direct-channel radial families by twist, and its $\log z$ terms encode their dimension shifts after descendants are removed. The remaining inversion integral over $\bar z$ probes the angular motion.

For the leading radial family this distinction has a simple semiclassical interpretation. When the external dimensions and spin are large, the inversion integral is governed by a saddle, as studied by Maxfield and Zahraee~\cite{Maxfield:2022nat}. The position of the saddle depends on the ratios of the spin and the constituent dimensions. If the orbital scale is large, the saddle approaches the crossed-channel lightcone $\bar z=1$, giving the familiar double-lightcone regime. When the spin and the dimensions are of comparable size, the saddle lies in the interior of the integration region. In the non-relativistic hierarchy the saddle instead approaches $\bar z=0$. More explicitly, its leading behavior is
\begin{equation}
 \bar z_*\simeq j\left(\frac{1}{\Delta_1}+\frac{1}{\Delta_2}\right)\ll1.
\end{equation}
Notice that this is precisely the combination of the spin and dimensions that controls the circular radius in Eq.~\eqref{eq:intro:radiusratio}. The semiclassical evaluation of the inversion formula thus probes the interaction at the orbital scale selected by the quantum numbers of the state. The non-relativistic hierarchy in cross-ratio space is $z\ll\bar z_*\ll1$. We discuss the saddle and its relativistic expansion in \S~\ref{sec:cft:NRinversion}.

The physical difference between these regimes can be seen in the example of stress-tensor exchange. At large distances the twist of the stress tensor determines the leading falloff of the anomalous dimensions with spin, which is $j^{-(D-2)}$ in the fixed-dimension large-spin limit. This corresponds to the AdS normalisable fall-off of the metric. In the non-relativistic regime, on the other hand, the interaction is governed at leading order by the flat Newtonian potential proportional to $r^{-(D-2)}$. The radius of a circular oscillator orbit grows as $\sqrt{j}$ at fixed masses (this is essentially Kepler's third law). The leading anomalous dimensions therefore scale as $j^{-(D-2)/2}$, at generic $D>2$. The difference in the spin dependence is a consequence of probing different regions of the same interaction. In a correlated limit of large spin and large external dimensions, one must also keep track of the dependence of binary anomalous dimension on the external dimensions to get the right Newtonian scaling.

The semiclassical inversion saddle of Ref.~\cite{Maxfield:2022nat} determines the circular spectrum. Expanding about the Newtonian limit gives the sums of the two 1PN and three 2PN single-exchange coefficients. The dependence on radial excitation then supplies the remaining information needed to determine these coefficients.

Consider, for instance, a correction to the Newtonian interaction which depends on the momentum of the particles. On a free circular orbit, the momentum and the radius are related by $p^2=\mu_m^2\omA^2r^2$. Consequently, a momentum-dependent term in the Hamiltonian can have the same effect on the circular energy as a curvature-dependent term. Even knowing the circular spectrum for a range of spins does not necessarily allow us to distinguish the two. Eccentric orbits, on the other hand, sample different radii and momenta at the same angular momentum. The change in their energy gives us an independent measurement of the interaction. In particular, the change in the radial orbital frequency can be read off from the spacing of the radial energy levels~\cite{Dodelson:2022eiz}. The higher double-twist trajectories therefore supply independent measurements of the interaction.

On the CFT side the difficulty of studying higher trajectories is that descendants of lower radial primaries also contribute at the order in small $z$ where a new primary appears. Just as in the separation of the centroid motion, we must distinguish new internal energy levels from excitations in a conformal multiplet whose primary energy has already been determined.

The extraction of higher-twist data has been studied in several ways~\cite{KavirajSenSinha:2015ep,KavirajSenSinha:2015pk,Sleight:2018ryu,Sleight:2018smb}, including higher radial families in the Newtonian limit~\cite{Maxfield:2022nat}. We use Zhou's crossed-channel Casimir recursion~\cite{Zhou:2018rec} to relate the projected single-exchange anomalous dimensions before expanding in the small orbital scales. At generic dimension the circular energy and its first two radial variations distinguish the five relativistic single-exchange coefficients through 2PN. The Casimir recursion supplies the required radial data (\S~\ref{sec:cft:casimir}), while the Hamiltonian predicts the further radial dependence.

There is a second motivation for describing the spectrum in terms of a common Hamiltonian. So far we have discussed the contribution of one exchanged operator to the anomalous dimensions. In the bulk this is the first-order shift due to the interaction. Once the particles interact, however, their motion also changes. Evaluating the energy on the changed orbit produces corrections at higher orders in the interaction, even if the original interaction is simply the Newtonian potential. In quantum mechanics the same effect is described by higher orders of perturbation theory with the interaction operator. Some of the non-linear shifts in the CFT spectrum can therefore be predicted from the Hamiltonian at lower orders in the interaction. These shifts are to be distinguished from those due to new terms in the interaction Hamiltonian itself.

In the CFT these questions are related to the calculation of multiple-exchange contributions to the four-point function and of loop corrections in AdS. Tree-level bulk interactions have been studied using crossing symmetry~\cite{Heemskerk:2009pn,AldayBissiPerlmutter}. Gravitational exchanges have been resummed in the eikonal regime~\cite{Cornalba:2007zb}, and crossing and dispersion methods have been used to reconstruct bulk loop corrections~\cite{AharonyAldayBissiPerlmutter:2017,AldayCaronHuot2017,Ghosh2019}. The oscillator description suggests a complementary organization of this problem. We can first calculate the higher-exchange shifts predicted by the lower-order Hamiltonian. The remaining spectral data determine new interaction coefficients. The same coefficients must account for the remaining shifts of all the radial families within the domain of the effective description. We can thus identify, before undertaking the multi-exchange CFT calculation, how many new coefficients can occur and which radial data distinguish them. This observation is particularly useful in the relativistic expansion, where new interactions may depend both on the momenta of the particles and on the curvature of the background. It motivates studying the classical and quantum spectra with arbitrary Hamiltonian coefficients, even before we have determined their values for a particular exchange.

The purpose of this paper is to develop this way of solving the spectral part of crossing symmetry in holographic CFTs. We first solve a general bulk spectral problem and then use crossing results to determine the parameters of that problem. At single exchange we reconstruct the classical interaction from the projected crossed-block data and compare the scalar coefficients with the independent bulk calculation. In the scalar example, where the higher-order interaction coefficients are also known, we demonstrate how the same construction yields the non-linear spectrum. More generally, the Hamiltonian tells us which pieces of spectral data follow from the lower-order interaction and which require new input from crossing. The determination of new interaction coefficients at higher exchange orders requires multi-exchange CFT data, beyond those of the single crossed block. We discuss this further problem in \S~\ref{sec:conclusion}. The advantage of holography in this approach is that it allows us to organize a large part of the crossing problem as the spectral problem of a single dynamical system.

\needspace{6\baselineskip}
\subsection*{Organization of the paper}

Following the introduction, the paper is divided into two parts. Part~\ref{part:bulk} (\S\S~\ref{sec:oscillator}--\ref{sec:quantum}) develops the bulk description. We begin in \S~\ref{sec:oscillator} by studying how the motion of the centroid of an AdS binary can be separated from its internal motion. This leads us to the oscillator Hamiltonian, whose construction we illustrate for the scalar interaction of Ref.~\cite{LW}. We also discuss the role of the AdS boundary condition and the continuation of the local interaction to even spatial dimensions. Having obtained the Hamiltonian, we study its spectrum without specifying the interaction coefficients: first by using the radial action of the classical orbit in \S~\ref{sec:classical}, and then by perturbing the quantum oscillator in \S~\ref{sec:quantum}. In both calculations we follow the energy shifts through triple exchange.

Part~\ref{part:cft} (\S\S~\ref{sec:inversion}--\ref{sec:generalspin}) turns to the calculation of the spectrum directly from the CFT data. We review the Lorentzian inversion formula and use its non-relativistic limit to study the leading radial family. The crossed-channel Casimir equation allows us to follow the spectrum to the higher radial families. In \S~\ref{sec:generalspin} we bring the bulk and CFT calculations together. We evaluate the recurrence coefficients and the representation-dependent input, organize the CFT spectral data in a PN and inverse-spin expansion, and use the radial dependence of the anomalous dimensions to determine the five classical single-exchange coefficients through 2PN. We study the scalar, conserved-current and stress-tensor interactions as examples and compare the results with the bulk calculation where available. After the two parts, in \S~\ref{sec:conclusion} we discuss what the oscillator description teaches us about the spectrum at higher exchange orders and its relation to scattering. Readers interested in the two-body spectral calculation can study Part~\ref{part:bulk} independently of the conformal inversion, while the reconstruction in Part~\ref{part:cft} uses both the bulk spectrum and the CFT data of \S~\ref{sec:inversion} and \S~\ref{app:cft}.

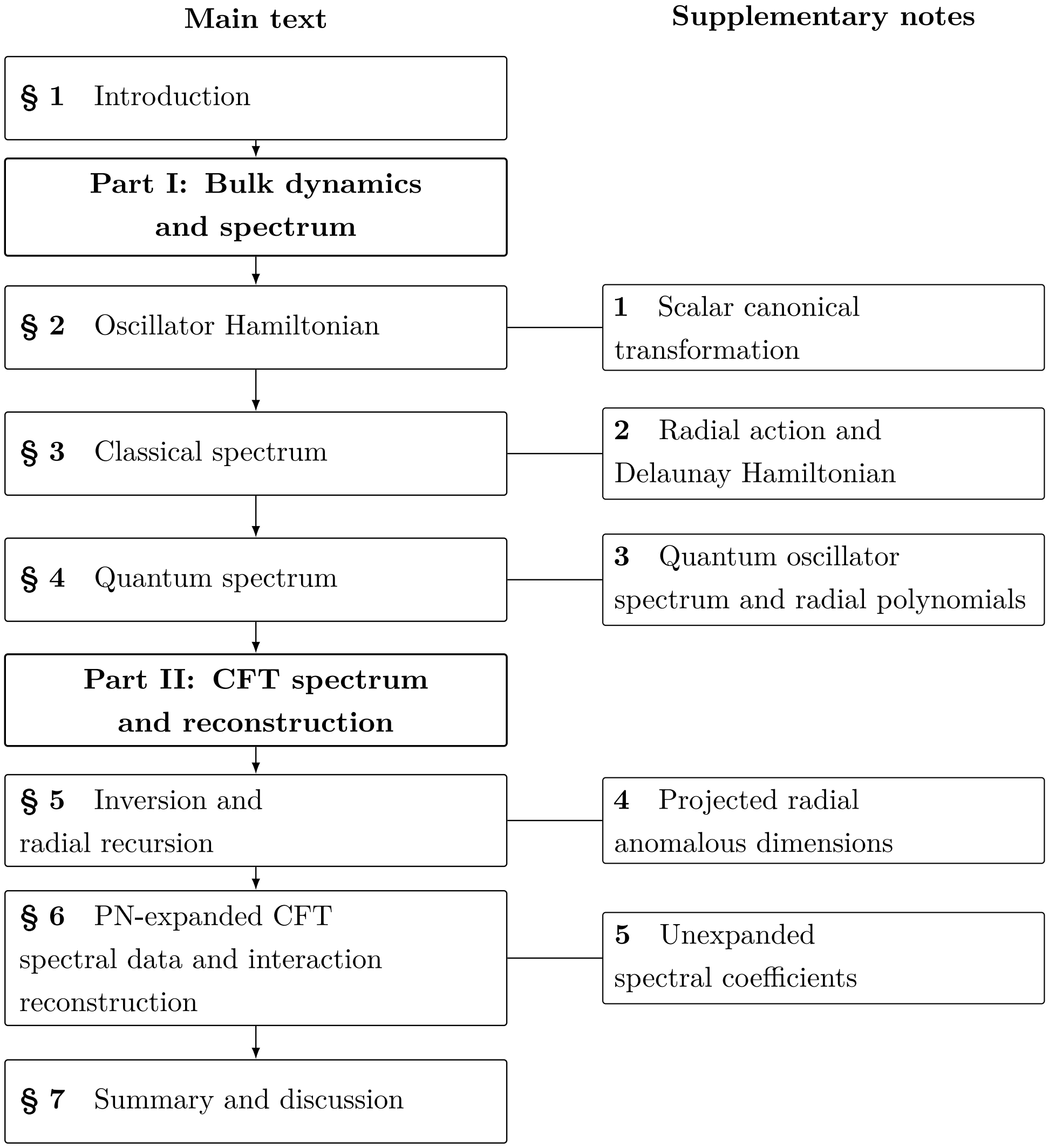
\begin{figure}[H]
\centering
\begin{tikzpicture}[
  main/.style={draw,rounded corners=1pt,line width=0.45pt,align=left,text width=165pt,inner sep=5pt,font=\small,minimum height=29pt},
  supporting/.style={draw,rounded corners=1pt,line width=0.4pt,align=left,text width=146pt,inner sep=4pt,font=\small,minimum height=25pt},
  heading/.style={draw,rounded corners=1pt,line width=0.65pt,align=center,text width=165pt,inner sep=5pt,font=\small\bfseries,minimum height=24pt},
  route/.style={line width=0.45pt},
  sequence/.style={route,-{Latex[length=4pt]}}
]
\node[font=\small\bfseries] at (-90pt,28pt) {Main text};
\node[font=\small\bfseries] at (108pt,28pt) {Supplementary notes};
\node[main] (s1) at (-90pt,0) {\textbf{\S~\ref*{sec:intro}}\quad Introduction};
\node[heading] (p1) at (-90pt,-38pt) {Part~\ref*{part:bulk}: Bulk dynamics\\and spectrum};
\node[main] (s2) at (-90pt,-80pt) {\textbf{\S~\ref*{sec:oscillator}}\quad Oscillator Hamiltonian};
\node[main] (s3) at (-90pt,-124pt) {\textbf{\S~\ref*{sec:classical}}\quad Classical spectrum};
\node[main] (s4) at (-90pt,-168pt) {\textbf{\S~\ref*{sec:quantum}}\quad Quantum spectrum};
\node[heading] (p2) at (-90pt,-210pt) {Part~\ref*{part:cft}: CFT spectrum and reconstruction};
\node[main] (s5) at (-90pt,-252pt) {\textbf{\S~\ref*{sec:inversion}}\quad Inversion and\\radial recursion};
\node[main] (s6) at (-90pt,-300pt) {\textbf{\S~\ref*{sec:generalspin}}\quad PN-expanded CFT\\spectral data and interaction\\reconstruction};
\node[main] (s7) at (-90pt,-350pt) {\textbf{\S~\ref*{sec:conclusion}}\quad Summary and discussion};
\node[supporting] (n1) at (108pt,-80pt) {\textbf{1}\quad Scalar canonical\\transformation};
\node[supporting] (n2) at (108pt,-124pt) {\textbf{2}\quad Radial action and\\Delaunay Hamiltonian};
\node[supporting] (n3) at (108pt,-168pt) {\textbf{3}\quad Quantum oscillator\\spectrum and radial polynomials};
\node[supporting] (n4) at (108pt,-252pt) {\textbf{4}\quad Projected radial\\anomalous dimensions};
\node[supporting] (n5) at (108pt,-300pt) {\textbf{5}\quad Unexpanded\\spectral coefficients};
\foreach \u/\v in {s1/p1,p1/s2,s2/s3,s3/s4,s4/p2,p2/s5,s5/s6,s6/s7}{\draw[sequence] (\u.south) -- (\v.north);}
\foreach \u/\v in {s2/n1,s3/n2,s4/n3,s5/n4,s6/n5}{\draw[route] (\u.east) -- (\v.west);}
\end{tikzpicture}
\caption{Organization of the two parts of the paper and their supporting supplementary notes. The arrows indicate the order of the main exposition. Part~\ref{part:bulk} gives the bulk spectrum, while Part~\ref{part:cft} uses the CFT spectral data to reconstruct the interaction in \S~\ref{sec:generalspin}. The introduction and summary frame both parts.}
\label{tab:roadmap}
\end{figure}

The longer bulk calculations and the unexpanded CFT spectral expressions are collected in five supplementary notes. Notes~1--3 accompany Part~\ref{part:bulk}, while Notes~4 and~5 accompany Part~\ref{part:cft}. Note~1 gives the canonical transformation for the scalar Hamiltonian that decouples the collective and the internal motion. Note~2 develops the radial-shell inversion, radial action and Delaunay Hamiltonian, and gives the energies at finite eccentricity through triple exchange. Note~3 gives the oscillator matrix elements, the finite-spin Mellin--Barnes spectrum and the full quantum radial polynomials through third inverse-spin order. Note~4 gives the unexpanded projected single-exchange anomalous dimensions for the leading and first three excited radial families, and Note~5 gives their inverse-spin coefficient functions before the PN expansion. A roadmap of the main sections and their related supplementary notes is given in Figure~\ref{tab:roadmap}.

\clearpage
\part{AdS bulk dynamics and binding energy spectrum}\label{part:bulk}
\addtocontents{toc}{\protect\parttocstart}
In part I, we begin by focusing on the particle dynamics in AdS. The curvature of AdS confines the motion of the two particles even in the Newtonian limit. In the absence of their mutual interaction the relative motion is harmonic, and the circular orbit gives the lowest internal energy at fixed angular momentum. Eccentric orbits explore a larger range of separations and momenta, and their energies carry further information about the interaction. In the quantum theory these energies are associated with the different radial families of double-twist primaries. To make use of this relation beyond the Newtonian limit, we need a description of the internal dynamics in which the motion of the binary as a whole has been separated out.

In \S~\ref{sec:oscillator} we use the AdS isometries to develop such a description in terms of a canonical oscillator gauge. The local interaction through 2PN is parametrized by nine coefficients beyond the fixed Newtonian term. We illustrate the construction for scalar exchange, with the canonical transformation given in Supplementary Note~1. Keeping these coefficients arbitrary, we determine the classical spectrum from the radial action in \S~\ref{sec:classical} and the quantum spectrum by oscillator perturbation theory in \S~\ref{sec:quantum}, through triple exchange. Supplementary Notes~2 and~3 give the full radial action and Delaunay Hamiltonian, and the finite-spin spectrum and inverse-spin polynomials, respectively. These bulk spectral relations form the basis of the reconstruction in Part~\ref{part:cft}.

\section{The oscillator Hamiltonian in AdS}\label{sec:oscillator}

The relative Hamiltonian rests on the separation of collective and internal motion. We develop this separation in AdS, distinguish the local potential from the boundary response, and then illustrate the construction with the scalar two-body problem of Ref.~\cite{LW}.

\subsection{Canonical separation and the oscillator Hamiltonian}\label{sec:scalar:invariant}\label{sec:intro:hamiltonian}\label{sec:scalar:basis}

To describe the dimensions of the double-twist primaries, we need to separate the internal energy of the binary from the energy associated with the motion of the system as a whole. To understand the issue, it is useful to first recall how this is done for an interacting system in flat spacetime. In the Newtonian problem the center of mass moves with a constant velocity and the relative motion can be studied independently of this velocity. In a relativistic problem, the total energy of the system also depends on the frame in which it is measured. The invariant mass of the system characterizes the energy of its internal motion. The incorporation of interactions into the invariant mass in a realization of the Poincar\'e algebra goes back to Bakamjian and Thomas~\cite{BakamjianThomas1953}. One can use canonical transformations to find a suitable set of centre-of-mass and relative variables for the PN problem~\cite{RotheSchaefer,Georg:2015afa}; see also Ref.~\cite{SchaeferJaranowskiReview}.

The corresponding problem in AdS has an additional feature. An oscillator realization of the AdS isometry algebra is known for a single massive particle~\cite{DornJorjadze2005}; here we seek a separation of collective and internal motion for an interacting binary. At Newtonian order the center of mass oscillates with frequency $\omA$. One can nevertheless separate the two motions at this order. With the total rest mass $M\equiv m_1+m_2$, the reduced mass $\mu_m\equiv m_1m_2/M$, and the symmetric mass ratio $\nu_m\equiv\mu_m/M$, the sum of the two free-particle kinetic energies and their harmonic potentials separates into a centre-of-mass oscillator of mass $M$ and a relative oscillator of mass $\mu_m$. We use the mostly-plus metric signature $(-,+,\ldots,+)$ and Euclidean spatial scalar products; an arrow denotes a spatial vector, with $p^2=\vec p\cdot\vec p$. In particular, consider the Newtonian canonical pairs
\begin{equation}
\begin{aligned}
\vec r_0&=\frac{m_1\vec r_1+m_2\vec r_2}{M},&
\vec p_0&=\vec p_1+\vec p_2,\\
\vec r_{\rm rel}&=\vec r_1-\vec r_2,&
\vec p_{\rm rel}&=\frac{m_2\vec p_1-m_1\vec p_2}{M}.
\end{aligned}
\end{equation}
For the power-law interactions of interest, we normalize the Newtonian potential to $-g/r^{D-2}$ at generic $D$. The Newtonian interaction is a function only of the separation of the particles. In terms of these pairs the Newtonian Hamiltonian, with the rest energies subtracted, becomes
\begin{equation}
\begin{split}
H_{\rm N}&=\sum_{i=1}^{2}\left(\frac{p_i^2}{2m_i}+\frac12m_i\omA^2r_i^2\right)
-\frac{g}{|\vec r_1-\vec r_2|^{D-2}}\\
&=\frac{p_0^2}{2M}+\frac12 M\omA^2r_0^2
+\frac{p_{\rm rel}^2}{2\mu_m}+\frac12\mu_m\omA^2r_{\rm rel}^2
-\frac{g}{r_{\rm rel}^{D-2}}.
\end{split}
\end{equation}
The separation of the harmonic potentials is just as important here as that of the kinetic energies. It is what enables us to include the interaction entirely in the relative Hamiltonian at Newtonian order. At subsequent PN orders it is no longer sufficient to use the Newtonian centre-of-mass and relative variables. For example, even the free relativistic kinetic energy contains $-(p_1^4+p_2^4)/(8m^3c^2)$ for equal masses $m$. Substituting $\vec p_{1,2}=\vec p_0/2\pm\vec p_{\rm rel}$ gives the mixed terms
\begin{equation}
 -\frac{1}{8m^3c^2}\left[p_0^2p_{\rm rel}^2+2(\vec p_0\cdot\vec p_{\rm rel})^2\right].
\end{equation}
Thus even free relativistic dynamics is not separated by the Newtonian change of variables. We use the invariant mass and a canonical transformation to separate the internal Hamiltonian.

To generalize this separation beyond the Newtonian order, we will make use of the invariant mass $\mathbb M$ constructed in Ref.~\cite{LW} from the conserved charges of the binary in AdS. The algebra of these charges gives us a way of understanding how to separate the two kinds of motion. To make contact with the conformal multiplets of the CFT, it is useful to work with the complex vector charge introduced in Ref.~\cite{LW},
\begin{equation}\label{eq:osc:complex-definition}
\vec{\mathbb A}=\vec{\mathbb G}+\frac{\compi}{\omA}\vec{\mathbb P}.
\end{equation}
Here $\vec{\mathbb P}$ and $\vec{\mathbb G}$ are the AdS momentum and node of inertia of Ref.~\cite{LW}, and $\compi$ is the imaginary unit. We write $\vec{\widetilde{\mathbb A}}$ for the complex conjugate of $\vec{\mathbb A}$. In writing the algebra it is convenient to use $\mathbb D=\mathbb H/\omA$. The conformal algebra takes the form~\cite[Eq.~(2.25)]{LW}
\begin{equation}\label{eq:osc:algebra}
\begin{split}
[\mathbb J_{ij},\mathbb J_{kl}]_{\rm PB}&=\delta_{ik}\mathbb J_{jl}+\delta_{jl}\mathbb J_{ik}
-\delta_{il}\mathbb J_{jk}-\delta_{jk}\mathbb J_{il},\\
[\mathbb J_{ij},\mathbb D]_{\rm PB}&=0,\\
[\mathbb J_{ij},\mathbb A_k]_{\rm PB}&=\delta_{ik}\mathbb A_j-\delta_{jk}\mathbb A_i,\\
[\mathbb J_{ij},\widetilde{\mathbb A}_k]_{\rm PB}&=\delta_{ik}\widetilde{\mathbb A}_j-\delta_{jk}\widetilde{\mathbb A}_i,\\
[\compi\mathbb D,\mathbb A_i]_{\rm PB}&=-\mathbb A_i,\\
[\compi\mathbb D,\widetilde{\mathbb A}_i]_{\rm PB}&=\widetilde{\mathbb A}_i,\\
[\mathbb A_i,\mathbb A_j]_{\rm PB}&=[\widetilde{\mathbb A}_i,\widetilde{\mathbb A}_j]_{\rm PB}=0,\\
[\mathbb A_i,\widetilde{\mathbb A}_j]_{\rm PB}&=-\frac{2}{c^2}(\compi\mathbb D\delta_{ij}+\mathbb J_{ij}).
\end{split}
\end{equation}
where $[\,\cdot\,,\,\cdot\,]_{\rm PB}$ denotes the canonical Poisson bracket. At Newtonian order the last bracket reduces to $-2\compi M\delta_{ij}/\omA$, the bracket of an isotropic oscillator. It is the above full relativistic form of this algebra that the charges must realize in the oscillator gauge.

The significance of these relations becomes clear upon quantization. With hats denoting quantum operators, $\widehat{\mathbb H}/(\hbar\omA)$ measures the scaling dimension of a state. The two vector operators lower and raise the dimension by one unit, respectively. The lowering operators annihilate the primary, while the raising operators generate its descendants. At Newtonian order $\vec{\mathbb A}=M\vec r_0+\compi\vec p_0/\omA$, and $\vec{\widetilde{\mathbb A}}$ is its complex conjugate; these are proportional to the annihilation and creation variables of the centre-of-mass oscillator. This is the algebraic origin of the collective oscillator interpretation. We would like to extend this interpretation to relativistic motion by finding canonical variables in which the interaction affects the primary energies but the collective oscillator still generates the conformal multiplet.

The oscillator gauge implements this separation canonically. Using the invariant mass and the AdS centroid construction of Ref.~\cite{LW}, we choose canonical centroid variables $(\vec x_{\rm cen},\vec p_{\rm cen})$ such that the invariant mass depends only on the internal variables. The canonical transformation described in Supplementary Note 1 is chosen such that the global Hamiltonian after the transformation takes the exact form
\begin{equation}\label{eq:scalar:centroid}
\mathbb H=\mathbb M c^2
+\frac{p_{\rm cen}^2}{2\mathbb M}
+\frac12\mathbb M\omA^2 x_{\rm cen}^2,
\qquad\mathbb M=M+\frac{H_{\rm rel}}{c^2}.
\end{equation}
Here $H_{\rm rel}$ is the internal Hamiltonian introduced in Eq.~\eqref{eq:intro:ansatz}. The first term gives the energy of the binary with its centroid at rest at the centre of AdS, while the remaining terms account for the excitation of the collective oscillator. The oscillator form of $\mathbb H$ requires no PN expansion of the centroid oscillator itself. The PN expansion enters only through the invariant mass $\mathbb M$. Note the difference between $M$, which is a sum of the individual rest masses, and $\mathbb M$, which includes the energy of the relative motion of the interacting particles. The construction of this normal form for the scalar interaction will be described in \S~\ref{sec:scalar}. The equally spaced descendants follow from the centroid oscillator algebra, but finding canonical variables in which the collective energy separates from the invariant mass is a dynamical construction.

The simplicity of the Hamiltonian in this gauge raises an interesting question about the form of the other generators. Although $\vec{\mathbb A}$ and $\vec{\widetilde{\mathbb A}}$ reduce to oscillator variables in the Newtonian limit, their mixed bracket in the conformal algebra involves both the dilatation and rotation generators. The relativistic corrections must therefore know about the internal angular momentum of the binary, which can be nonzero even when its centroid is at rest. We take the canonical transformation to oscillator gauge is rotationally invariant, the rotation generator in the new variables is
\begin{equation}\label{eq:osc:rotation}
\begin{split}
\mathbb J^{ij}&=x_{\rm cen}^i p_{\rm cen}^j-x_{\rm cen}^j p_{\rm cen}^i+\mathbb S^{ij},\\
\mathbb S^{ij}&=r^i p^j-r^j p^i.
\end{split}
\end{equation}
The tensor $\mathbb S^{ij}$ is the angular momentum of the relative motion;\footnote{This is the operator whose representations were labeled  by the quantum number $j$ in the introduction.} the total angular momentum is the sum of this tensor and the orbital angular momentum of the centroid. The internal Hamiltonian is rotationally invariant and hence $[\mathbb M,\mathbb S^{ij}]_{\rm PB}=0$. The internal angular momentum has the usual rotation algebra 
\begin{equation}\label{eq:osc:Salgebra}
\begin{split}
[\mathbb S_{ij},\mathbb S_{kl}]_{\rm PB}&=\delta_{ik}\mathbb S_{jl}+\delta_{jl}\mathbb S_{ik}
-\delta_{il}\mathbb S_{jk}-\delta_{jk}\mathbb S_{il},\\
\end{split}
\end{equation}
and Poisson-commutes with the centroid variables.

It is useful to express the complex vector charge in terms of the excitation energy of the centroid oscillator,
\begin{equation}\label{eq:osc:centroid-excitation}
\mathbb H_{\rm cen}=\mathbb H-\mathbb M c^2
=\frac{p_{\rm cen}^2}{2\mathbb M}+\frac12\mathbb M\omA^2x_{\rm cen}^2.
\end{equation}
The Newtonian form of the complex charge suggests introducing the raising/lowering  centroid oscillator variable
\begin{equation}\label{eq:osc:centroid-a}
\vec a_{\rm cen}=\mathbb M\vec x_{\rm cen}+\frac{\compi}{\omA}\vec p_{\rm cen},\qquad
\vec a_{\rm cen}^{\,*}=\mathbb M\vec x_{\rm cen}-\frac{\compi}{\omA}\vec p_{\rm cen}.
\end{equation}
Its squared norm is related to the collective excitation energy by $\omA^2\vec a_{\rm cen}\cdot\vec a_{\rm cen}^{\,*}=2\mathbb M\mathbb H_{\rm cen}$. 
\Needspace{9\baselineskip}
Applying the canonical transformation of Supplementary Note~1 to the complex charge of Ref.~\cite{LW}, we obtain through 2PN
\begin{equation}\label{eq:osc:complex-charge}
\begin{split}
\vec{\mathbb A}={}&\vec a_{\rm cen}
+\frac{1}{4c^2}\bigg[\frac{2\mathbb H_{\rm cen}}{\mathbb M}\vec a_{\rm cen}
-\frac{\omA^2}{2\mathbb M^2}(\vec a_{\rm cen}\cdot\vec a_{\rm cen})\vec a_{\rm cen}^{\,*}
-\frac{2\compi\omA}{\mathbb M}\mathbb S\vec a_{\rm cen}\bigg]\\
&+\frac{1}{32\mathbb M^2c^4}\bigg\{\bigg[
-4\mathbb H_{\rm cen}^2+\frac{\omA^4}{4\mathbb M^2}|\vec a_{\rm cen}\cdot\vec a_{\rm cen}|^2\\
&\hspace{32mm}-\frac{2\compi\omA^3}{\mathbb M}\vec a_{\rm cen}\cdot\mathbb S\vec a_{\rm cen}^{\,*}\bigg]\vec a_{\rm cen}\\
&\hspace{14mm}+\frac{\omA^2\mathbb H_{\rm cen}}{\mathbb M}(\vec a_{\rm cen}\cdot\vec a_{\rm cen})\vec a_{\rm cen}^{\,*}\\
&\hspace{14mm}+4\compi\omA\mathbb H_{\rm cen}\mathbb S\vec a_{\rm cen}
+4\omA^2\mathbb S^2\vec a_{\rm cen}\bigg\}+O(c^{-6}).
\end{split}
\end{equation}
The raising charge $\vec{\widetilde{\mathbb A}}$ follows by complex conjugation. We use matrix notation for contractions of the internal angular momentum, so that $(\mathbb S\vec a)^i=\mathbb S^{ij}a_j$ and so on. The invariant mass in the expression above is to be expanded consistently with the PN order. Notice that all the interaction-dependent terms again appear only within the invariant mass. The internal angular momentum is needed in addition to this mass because the centroid describes a spinning system, and both AdS translations and boosts should result in appropriate rotations of this spin.

Since the invariant mass commutes with the centroid variables and the internal angular momentum, we can hold it fixed in evaluating the brackets. Using Eqs.~\eqref{eq:scalar:centroid}, \eqref{eq:osc:rotation}, \eqref{eq:osc:complex-charge} and the canonical brackets of the two independent pairs, we recover the conformal algebra in Eq.~\eqref{eq:osc:algebra} through 2PN. Both sides are expanded to the same order in $1/c$; in the last bracket $\mathbb D/c^2$ is needed only through $c^{-4}$. The relativistic corrections complete the realization of the conformal algebra. For example, at 1PN the terms involving the internal angular momentum in the complex charges give the contribution $-2\mathbb S_{ij}/c^2$ to the mixed bracket of $\mathbb A_i$ and $\widetilde{\mathbb A}_j$. At 2PN the brackets between the 1PN corrections and those between the Newtonian and 2PN terms combine to give Eq.~\eqref{eq:osc:algebra}.

The relative Hamiltonian enters through $\mathbb M$, and its rotational invariance is sufficient for the bracket calculation. Thus the conformal multiplet can be described in the oscillator gauge even before we determine the interaction coefficients which fix the primary energies. We have checked the algebra of the displayed charges directly through 2PN and derived their vector-charge expressions from the scalar Lie generator. The general realisation of the canonical gauge for other interactions, and a separate componentwise transformation check of the scalar energy through 2PN, are distinct questions.

 Although the oscillator associated with the centroid involves the mass $\mathbb M$, this mass is constant during the motion. In fact, the canonical equations following from Eq.~\eqref{eq:scalar:centroid} give $\dot{\vec x}_{\rm cen}=\vec p_{\rm cen}/\mathbb M$ and $\dot{\vec p}_{\rm cen}=-\mathbb M\omA^2\vec x_{\rm cen}$ through the order considered here. Thus, even in the presence of the interaction between the two particles, the centroid oscillates with the same frequency $\omA$. Equivalently, the conformal algebra implies that $\vec{\mathbb A}$ and $\vec{\widetilde{\mathbb A}}$ evolve with phases $e^{-\compi\omA t}$ and $e^{\compi\omA t}$, respectively. In the classical primary configuration the centroid is at rest at the origin, and both vector charges vanish. In particular, the independence of $\mathbb M$ from the centroid variables implies
\begin{equation}
[\mathbb M,\mathbb H]_{\rm PB}=0,\qquad
\ddot{\vec x}_{\rm cen}+\omA^2\vec x_{\rm cen}=0
\end{equation}
through 2PN order. The internal energy is independent of the amplitude of this oscillation. In fact, at fixed invariant mass the collective oscillator energy is $\omA$ times the sum of its classical actions, independently of the value of the mass. Thus at fixed collective actions the dependence of the total energy on the internal actions is entirely through $H_{\rm rel}$. It is this canonical separation that permits the use of ordinary relative phase-space brackets in the calculation of the internal spectrum. What we have just described is the classical AdS version of the CFT statement that the structure of a conformal family only depends on the spin and dimension of its primary and is blind to any dynamical details. The  centroid oscillator is designed to precisely reproduce this physics.

Let us now look into how the decoupled description above can be achieved by a suitable choice of canonical variables. We seek such canonical variables perturbatively, starting with the Newtonian canonical pairs. We construct the transformation on the entire two-body phase space. A convenient way to preserve the canonical brackets order by order is to use a Lie generator. Writing $\mathcal G=\mathcal G_1/c^2+\mathcal G_2/c^4+O(c^{-6})$, the transformation of any of the original canonical variables $Z$ is given by
\begin{equation}
\begin{split}
Z'&=\exp([\,\cdot\,,\mathcal G]_{\rm PB})Z\\
&=Z+\frac{[Z,\mathcal G_1]_{\rm PB}}{c^2}
+\frac{[Z,\mathcal G_2]_{\rm PB}
+\frac12[[Z,\mathcal G_1]_{\rm PB},\mathcal G_1]_{\rm PB}}{c^4}
+O(c^{-6}).
\end{split}
\end{equation}
To see how the PN expansion of the invariant mass enters this calculation, let us write the charge expansions as
\begin{equation}
\begin{split}
\mathbb H&=Mc^2+\mathbb H_0+\frac{\mathbb H_1}{c^2}+\frac{\mathbb H_2}{c^4}+O(c^{-6}),\\
\vec{\mathbb A}&=\vec A_0+\frac{\vec A_1}{c^2}+\frac{\vec A_2}{c^4}+O(c^{-6}),\\
\mathbb M c^2&=Mc^2+\mathfrak m_1+\frac{\mathfrak m_2}{c^2}+\frac{\mathfrak m_3}{c^4}+O(c^{-6}).
\end{split}
\end{equation}
Here the subscript on $\mathbb H_a$ labels the PN coefficient of the total energy. To obtain the expressions for the vector charges given above, we express the original constituent charges in terms of the new canonical variables using the inverse Lie transformation. For the complex charge, the coefficients of the transformed expression are obtained from
\begin{equation}\label{eq:osc:charge-lie}
\begin{split}
\vec A_{1,\rm osc}&=\vec A_1-[\vec A_0,\mathcal G_1]_{\rm PB},\\
\vec A_{2,\rm osc}&=\vec A_2-[\vec A_1,\mathcal G_1]_{\rm PB}
-[\vec A_0,\mathcal G_2]_{\rm PB}\\
&\quad+\frac12[[\vec A_0,\mathcal G_1]_{\rm PB},\mathcal G_1]_{\rm PB},
\end{split}
\end{equation}
where the coefficients $\vec A_a$ on the right are those of the charge in the original constituent variables, and $\vec{\widetilde A}_a=\vec A_a^{\,*}$. The brackets are evaluated on the full two-body phase space before identifying the transformed variables with the oscillator variables. For the scalar example, the constituent charge of Ref.~\cite{LW} and the generators $\mathcal G_1$ and $\mathcal G_2$ in Supplementary Note~1 suffice to evaluate these brackets. Regrouping the result using $\mathbb M=M+H_{\rm rel}/c^2$ gives Eq.~\eqref{eq:osc:complex-charge}. The rotation generator is unchanged by both rotationally invariant Lie generators, giving Eq.~\eqref{eq:osc:rotation}. At Newtonian order the invariant mass subtracts the energy of the centre-of-mass oscillator, so that
\begin{equation}
\mathfrak m_1=\mathbb H_0-\frac{\omA^2}{2M}\vec A_0\cdot\vec{\widetilde A}_0.
\end{equation}
At the next PN order the invariant mass of Ref.~\cite{LW}, written in the complex basis, gives
\begin{equation}
\begin{split}
2M\mathfrak m_2={}&2M\mathbb H_1+\mathbb H_0^2-\mathfrak m_1^2
-\omA^2(\vec A_0\cdot\vec{\widetilde A}_1+\vec A_1\cdot\vec{\widetilde A}_0)\\
&+\frac{\compi\omA^3}{M} A_{0i}\mathbb J^{ij}\widetilde A_{0j}\\
&-\frac{\omA^4}{4M^2}\big[(\vec A_0\cdot\vec{\widetilde A}_0)^2
-(\vec A_0\cdot\vec A_0)(\vec{\widetilde A}_0\cdot\vec{\widetilde A}_0)\big].
\end{split}
\end{equation}
In contrast with $\mathfrak m_1$, the expression for $\mathfrak m_2$ in the Newtonian canonical variables involves the centre-of-mass and relative variables together. We must express the invariant mass in terms of the new canonical variables, i.e., use the inverse of the above Lie transformation on its phase-space expression. Denoting the resulting 1PN coefficient by $\mathfrak m_{2,\rm osc}$, we have
\begin{equation}
\mathfrak m_{2,\rm osc}=\mathfrak m_2-[\mathfrak m_1,\mathcal G_1]_{\rm PB}.
\end{equation}
At 2PN the same inverse transformation gives
\begin{equation}
\begin{split}
\mathfrak m_{3,\rm osc}={}&\mathfrak m_3-[\mathfrak m_2,\mathcal G_1]_{\rm PB}
-[\mathfrak m_1,\mathcal G_2]_{\rm PB}\\
&+\frac12[[\mathfrak m_1,\mathcal G_1]_{\rm PB},\mathcal G_1]_{\rm PB}.
\end{split}
\end{equation}
We require the transformed combinations to be independent of the collective coordinates. In the transformed chart we require
\begin{equation}
 [\mathbb M,x_{{\rm cen},i}]_{\rm PB}=[\mathbb M,p_{{\rm cen},i}]_{\rm PB}=0,
 \qquad [x_{{\rm cen},i},p_{{\rm cen},j}]_{\rm PB}=\delta_{ij}.
\end{equation}
The mixed brackets between the two pairs vanish because they are obtained by the same canonical transformation. In addition to the invariant-mass condition, we impose Eq.~\eqref{eq:scalar:centroid} on the transformed total energy. This gives equations for the mixed and collective parts of the generator. The interaction enters these equations through the conserved charges; the construction itself does not require the field to have a particular spin. The scalar example below demonstrates that these equations admit a solution for a concrete two-body Hamiltonian.

The energy shift of an internal eigenstate changes the dimension of the corresponding primary. Denoting the shift by $\delta E_{n,j}$, with $n$ the radial level and $j$ the spin, we have
\begin{equation}\label{eq:intro:spectralform}
 \boxed{\displaystyle \gamma_{n,j}=\frac{\delta E_{n,j}}{\hbar\omA}.}
\end{equation}
In the oscillator gauge these shifts are obtained entirely from the internal Hamiltonian.

There is still freedom in the choice of the relative canonical variables. We use this freedom to simplify the free part of the internal Hamiltonian. In the absence of the mutual interaction, we choose the relative Hamiltonian to be that of an isotropic harmonic oscillator. Let $\vec r$ and $\vec p$ denote the canonical relative position and momentum in this gauge. The free relative Hamiltonian is then~\cite{Maxfield:2022hkd}

\begin{equation}\label{eq:scalar:free}
H_0=\frac{p^2}{2\mu_m}+\frac12\mu_m\omA^2r^2.
\end{equation}

This choice has the advantage that we do not have to include the relativistic corrections to the free motion as perturbations when computing the interaction-dependent shift of the energy levels. The free oscillator already has the radial and angular quantum numbers appropriate for the non-interacting double-twist primaries. In the regime we are interested in, the two particles would remain bound in AdS even if we turned off the interaction between them. It is thus possible to use the free oscillator as the starting point for an expansion of their energies in the interaction strength.

It remains to specify the gauge for the interacting relative motion. Rotational invariance allows a local spinless two-body Hamiltonian to depend on $r^2$, $p^2$ and $\vec r\cdot\vec p$. Time reversal requires an even number of momenta. The PN expansion organizes the terms according to the number of factors of $p^2/(\mu_m^2c^2)$, $\omA^2r^2/c^2$ and $g/(\mu_mc^2r^{D-2})$. Before fixing the relative canonical variables, there can also be terms with explicit powers of the radial momentum $\vec r\cdot\vec p/r$.

The freedom to change the relative canonical variables without spoiling the separation of the centroid can be used to simplify these terms. Consider a relative generator $(\vec r\cdot\vec p)f(r)$, where $f(r)$ is a radial function. Its Poisson bracket with the Newtonian internal Hamiltonian is
\begin{equation}
\begin{split}
\left[(\vec r\cdot\vec p)f(r),H_0-\frac{g}{r^{D-2}}\right]_{\rm PB}
={}&f(r)\left(\frac{p^2}{\mu_m}-\mu_m\omA^2r^2
-\frac{(D-2)g}{r^{D-2}}\right)\\
&+\frac{f'(r)}{\mu_m r}(\vec r\cdot\vec p)^2.
\end{split}
\end{equation}
Thus a change in a radial-momentum interaction is accompanied by changes in the isotropic momentum, curvature and higher-exchange terms. At the next PN order the same construction is applied to terms quartic in momenta. For example, the relative generator $(\vec r\cdot\vec p)^3 f(r)$ gives
\begin{equation}
\begin{split}
\left[(\vec r\cdot\vec p)^3 f(r),H_0-\frac{g}{r^{D-2}}\right]_{\rm PB}
={}&3(\vec r\cdot\vec p)^2 f(r)\left(\frac{p^2}{\mu_m}-\mu_m\omA^2r^2
-\frac{(D-2)g}{r^{D-2}}\right)\\
&+\frac{f'(r)}{\mu_m r}(\vec r\cdot\vec p)^4.
\end{split}
\end{equation}
For a power-law radial coefficient, $f'(r)/r$ is again a power law. The highest radial-momentum power can therefore be traded for terms containing fewer radial contractions, except when the required power of $f$ is zero. Generators containing $p^2(\vec r\cdot\vec p)f(r)$ then act on the mixed quartic terms. In doing this at 2PN one must also retain the terms induced by the 1PN transformation, as in the inverse Lie series above. One seeks a relative canonical transformation which eliminates explicit radial-momentum dependence in favor of the isotropic structures. This motivates the basis built from $p^2$ in the oscillator gauge. When radial powers coincide the canonical relations can become degenerate. This will matter both for defining the Hamiltonian in even dimensions and for reconstructing it from the spectrum: different local interactions can then give the same first-order energy. We discuss the dimensional prescription in the next subsection and the spectral rank in \S~\ref{sec:match:reconstruction}.

For the power-law interactions considered here, the local oscillator Hamiltonian through 2PN takes the form
\begin{equation}
\begin{split}
H_{\mathrm{rel}}={}&\frac{p^2}{2\mu_m}+\frac12\mu_m\omA^2r^2\\
&+\mu_mc^2\sum_{\alpha_1=0}^{2}\sum_{\alpha_2=1}^{\alpha_1+1}\sum_{\alpha_3=0}^{\alpha_1+1-\alpha_2}\mathscr C_{\alpha_1\alpha_2\alpha_3}
\left(\frac{p^2}{\mu_m^2c^2}\right)^{\alpha_1+1-\alpha_2-\alpha_3}\\
&\hspace{17mm}\times\left(\frac{g}{\mu_mc^2r^{D-2}}\right)^{\alpha_2}
\left(\frac{\omA^2r^2}{c^2}\right)^{\alpha_3}.
\end{split}
\end{equation}
The three indices of $\mathscr C_{\alpha_1\alpha_2\alpha_3}$ specify the PN order, the exchange order and the number of curvature factors. The normalization of $g$ fixes $\mathscr C_{010}=-1$. Including the fixed Newtonian term, the coefficients through 2PN can be organized as follows:
\begin{center}
\begin{tabular}{c|ccc}
 & Single exchange & Double exchange & Triple exchange \\ \hline
N & $\mathscr C_{010}=-1$ & -- & -- \\
1PN & $\mathscr C_{110},\mathscr C_{111}$ & $\mathscr C_{120}$ & -- \\
2PN & $\mathscr C_{210},\mathscr C_{211},\mathscr C_{212}$ & $\mathscr C_{220},\mathscr C_{221}$ & $\mathscr C_{230}$
\end{tabular}
\end{center}
The five relativistic single-exchange coefficients can be measured by the classical spectrum linear in $g$. Four additional coefficients enter at higher exchange orders.

The coefficients describe the interaction in a particular canonical gauge. Since the energy at fixed actions is invariant under canonical transformations, the inverse spectral problem determines the interaction modulo this freedom. Once the invariant mass and centroid have been separated, symmetry does not prescribe the coefficients of the relative interaction. The explicit canonical construction below realizes this form for scalar exchange, and the later matching tests its applicability to the classical single-exchange spectrum for general spin. The spectral rank at exceptional dimensions requires separate consideration. The Hermitian ordering used in the quantum calculation is specified in Eq.~\eqref{eq:quant:order}.

\subsection{The near-zone potential, radiative corrections and even dimensions}\label{sec:match:boundary}\label{sec:match:dimensions}\label{sec:match:continuation}

The Hamiltonian in Eq.~\eqref{eq:intro:ansatz} describes the near-zone dynamics of the binary. To understand what is left out of this description, consider the field mediating the interaction between the two particles. Integrating out this field gives an effective action which is in general nonlocal in time. In the PN expansion one can separate the near-zone field of the sources from the response fixed by the boundary condition. The first part gives the local potential (at least for the first few PN orders). The second part depends on propagation in the global AdS geometry. We briefly review here the relevant physics that we have described before in Ref.~\cite{LW}.

The distinction is particularly transparent in a multipole expansion of the Green's function. Schematically, for each radial mode we have the normalisabe solution
\begin{equation}
 \mathfrak G\;\sim\;\underbrace{\Xi_{\rm Reg}\Xi_{\rm Sing}}_{\text{potential kernel}}
       -\underbrace{K_{\rm Sub}\,\Xi_{\rm Reg}\Xi_{\rm Reg}}_{\text{radiative}}.
\end{equation}
Here $\Xi_{\rm Reg}$ and $\Xi_{\rm Sing}$ denote the solutions characterized by regular and singular behavior near the origin. The first term, the potential kernel $G$, admits a local expansion in the velocities and the size of the binary in AdS units. The second is regular at the origin, with connection coefficient $K_{\rm Sub}$ fixed by the normalisable boundary condition which chooses the sub-dominant fall-off (hence the subscript in $K_{\rm Sub}$) . The latter is the radiative contribution; in AdS this does not imply irreversible loss of energy. Rather the poles of connection coefficient $K_{\rm Sub}$ are the normal modes in AdS and  we will consider the time-symmetric response away from normal-mode resonances. 
Ref.~\cite{LW} elaborated on this for AdS scalar fields, but the same distinction between the potential response of the source and the radiative response fixed by the boundary is also useful for fields of other spins.

The relative importance of the two terms depends on dimension, as in Ref.~\cite{LW}. This power counting applies to the classical field response in the PN expansion. Consider a radial multipole of angular momentum $l$. For the usual small-radius powers $\Xi_{\rm Reg}\sim r^l$ and $\Xi_{\rm Sing}\sim r^{-(l+D-2)}$, the two radial solutions differ in their scaling by $2l+D-2$ powers of length. The connection coefficient $K_{\rm Sub}$ in the radiative term must therefore carry dimension $L^{-(2l+D-2)}$. The AdS radius is $L=c/\omA$, so at fixed orbital and curvature scales the radiative contribution starts at
\begin{equation}\label{eq:scalar:radiativepower}
 \left(\frac{\omA}{c}\right)^{2l+D-2}.
\end{equation}
In other words, the monopole first contributes at $\frac{D-2}{2}$PN, the dipole one PN order later, and each successive multipole is suppressed by another power of $1/c^2$. Corrections to a given multipole can occur at subsequent integer PN orders. This is a useful feature of AdS: the boundary response and the local potential can be distinguished by their dependence on the speed of light and on the spatial dimension.

For instance, in a calculation through 2PN, the multipoles that can contribute to the radiative term are
\begin{center}
\begin{tabular}{c|ccc}
$D$ & Monopole ($l=0$) & Dipole ($l=1$) & Quadrupole ($l=2$)\\ \hline
$2$ & N & 1PN & 2PN\\
$3$ & 0.5PN & 1.5PN & --\\
$4$ & 1PN & 2PN & --\\
$5$ & 1.5PN & -- & --\\
$6$ & 2PN & -- & --\\
$\geq7$ & -- & -- & --
\end{tabular}
\end{center}
The entries indicate the first possible order; once they appear they correct PN orders that come after  directly, or once non-linearities are taken into account, via cross terms with other potential or radiative contributions. In $D=2$ the monopole must be interpreted in its logarithmic limit. Thus in $D=3$ the monopole and dipole can contribute through 2PN, whereas in $D=5$ only the leading monopole can contribute. Since the radiative terms are at half-integer PN orders in odd dimensions, as long as we are in the regime of linearised perturbation theory, they can be calculated separately in PN expansion and added to the potential spectrum. More generally, for the radial behaviour above, the condition $D>2a+2$ puts even the monopole beyond $a$PN. This is particularly useful in reconstructing the potential Hamiltonian from CFT data, where the potential and radiative contributions come mixed up and have to be disentangled before attempting a bulk interpretation. Note that at sufficiently high PN orders, non-linear effects will eventually destroy this clean distinction; for example, two radiative vertices each with an odd PN counting can produce an even PN cross term that corrects the potential response. A famous example of this type is Lamb shift in hydrogen atom, where radiative corrections do not just affect line-widths but eventually come back and correct the potential terms causing shifts in energy levels. But such Lamb shift affects are quite suppressed in the PN expansion and can be safely ignored until we reach high enough PN orders.

The situation is different in even spatial dimensions in AdS. The radiative terms now occur at same  integer PN orders as the potential terms even in the linear theory, and Lamb shift like effects show up quite early in PN expansion. In fact the leading radiative effects are renormalization of potential terms (See Ref.\cite{Loganayagam:2023pfb}). For this reason, we will refer to even $D$ case as `exceptional dimensions' where the familiar potential vs radiative division breaks down. For example, in $D=4$ the single-exchange curvature term $r^{2}/r^{D-2}$ becomes a logarithm at 1PN, precisely when the radiative monopole first contributes. At 2PN the radiative response can modify the coefficients of the terms proportional to $p^2$ and $r^2$. In $D=6$ the first overlap occurs at 2PN, where $r^4/r^{D-2}$ results in a logarithm. The $D=2$ logarithmic interaction is obtained by continuing the Newtonian term as well. Thus, at the single-exchange order considered here, the analytic radiative terms in even dimensions correct the existing Wilson coefficients in the local expansion of the time-symmetric response. 

This brings us to a subtle point we have ignored till now. The coefficients in Eq.~\eqref{eq:intro:ansatz} computed at general $D$ in the spirit of dimensional regularisation can and do have poles as functions of $D$ at even spatial dimensions. The Hamiltonian in these dimensions is defined by dimensional regularization, with the limit taken on the complete expression eventually. We take $D=D_0+\epsilon$, with $D_0$ even, and expand the \emph{entire interaction}, including its radial powers, about $\epsilon=0$. For example, for a coupling that is finite at $D_0$, write $g_D=g_{D_0}r_*^\epsilon$, where $r_*$ is a reference length. A term proportional to $1/\epsilon$ in a single-exchange coefficient gives a finite term proportional to $\log(r_*/r)$ when multiplied by $(r_*/r)^\epsilon$. We must retain these logarithmic interactions when taking the finite limit even as we counter-term the singular terms in MS-bar scheme. In the examples below, for scalar exchange we hold the dimension $\Delta_\phi=\Delta_{\rm ex}$ of the exchanged scalar fixed, and for conserved exchange we impose $\Delta_{\rm ex}=s_{\rm ex}+D-2$ during the continuation. The physical logarithmic scalar coupling in $D=2$ requires a separate normalization, discussed with the scalar spectrum later in \S~\ref{sec:classical:eccentricEven}.

In the examples considered here, we will see that the poles which remain in the single-exchange Hamiltonian after including the radiative field can be subtracted by counterterms of the form $\compi[\widehat H_0,\widehat F]/\hbar$, with $\widehat F$ a Hermitian generator containing the requisite pole. Here $H_0=p^2/(2\mu_m)+\mu_m\omA^2r^2/2$ is the free relative oscillator. Such counterterms do not contribute to first-order perturbation theory, since their matrix elements within any eigenspace of $\widehat H_0$ vanish. Classically they are total time derivatives and have vanishing average on the free orbit. They correspond to a choice of canonical variables that preserves the single-exchange spectrum.

With the anticommutator $\{A,B\}=AB+BA$ and the Hermitian dilation operator $\widehat{\mathcal D}=(\widehat{\vec r}\cdot\widehat{\vec p}+\widehat{\vec p}\cdot\widehat{\vec r})/2$, we have
\begin{equation}
\begin{split}
 \frac{\compi}{\hbar}[\widehat H_0,\widehat{\mathcal D}]&=\frac{\widehat p^2}{\mu_m}-\mu_m\omA^2r^2,\\
 \frac{\compi}{\hbar}[\widehat H_0,\{\widehat H_0,\widehat{\mathcal D}\}]&=\frac{\widehat p^4}{\mu_m^2}-\mu_m^2\omA^4r^4.
\end{split}
\end{equation}
These identities exhibit the counterterm structures used in the single-exchange examples below. The first identity is the oscillator virial relation: the kinetic and harmonic potential terms have equal expectation values. It also explains why the spectrum alone cannot distinguish certain Wilson coefficients at exceptional dimensions. The pole subtraction must be performed on the complete interaction. The finite logarithms left by the subtraction are not commutators and in general do contribute to the energy. In particular, a pole residue that has zero diagonal matrix elements cannot simply be dropped before expanding the radial powers.

In the explicit scalar examples, the poles with non-zero spectral matrix elements (such as a constant term in the potential) cancel between the potential and radiative field contributions. The remaining canonical poles in the single-exchange Hamiltonian can be removed by the commutator counter-terms. For a specified boundary condition and coupling normalization, the regulated sum fixes the finite spectral shifts, represented by shifts of the Wilson coefficients and logarithmic interactions. The coefficients themselves remain subject to the residual canonical freedom. We give the scalar energy corrections and their CFT comparison in \S~\ref{sec:classical:eccentric} and \S~\ref{sec:match:representations}, with the explicit coefficient shifts in \S~\ref{sec:classical:eccentric}. The stress-tensor commutator subtraction is illustrated in \S~\ref{sec:match:stress-even}. 

A canonical counterterm at single exchange also induces terms at subsequent exchange orders; see \S~\ref{sec:classical:non-linear}. Our explicit radiative comparisons are at single exchange; we will postpone for later work  a complete non-linear or quantum radiative Hamiltonian in the exceptional dimensions.

\subsection{Example: scalar exchange}\label{sec:scalar}\label{sec:scalar:coefficients}

We now demonstrate that the canonical gauge described above can be realized starting from a concrete relativistic two-body Hamiltonian. We take the local 2PN Hamiltonian for two heavy particles interacting by exchanging a free light scalar field in AdS as derived in Ref.~\cite{LW}. We will also use the other conserved charges derived in that work. There we integrated out the light scalar field and the resulting two-body action was reduced to its local PN form. Here our task is different: we transform that Hamiltonian to oscillator gauge, separating the collective motion and fixing the relative canonical variables. We use the mass-proportional scalar worldline coupling; in the angular normalization of \S~\ref{sec:classical:eccentric}, the scalar charges obey $Q_1Q_2=g$ and $Q_1/Q_2=m_1/m_2$. This gives us an independent way of testing the inverse spectral calculation: the coefficients obtained below from the scalar field and its canonical transformation can be compared individually with those extracted from the CFT spectrum obtained by bootstrap.

In the scalar calculation and the spectral calculations that follow, we use the abbreviation $\DeltaZero=\frac{D-2}{2}$ for the recurring dimension factor. Following Ref.~\cite{LW}, we parametrize the mass of the scalar field in terms of $\mu_\phi$ defined by

\begin{equation}\label{eq:scalar:phimass}
 m_\phi^2=\frac{\omA^2}{c^4}\left(\mu_\phi^2-(\DeltaZero+1)^2\right).
\end{equation}
Here $m_\phi c$ is the inverse-correlation length  of the field (the physical mass of its quantum is $\hbar m_\phi$). The two characteristic powers of the scalar field near the AdS boundary correspond to dimensions $(\DeltaZero+1)\pm\mu_\phi$. We use the subdominant boundary condition with $\Delta_\phi=(\DeltaZero+1)+\mu_\phi$. Thus, even for the scalar example, we can study exchange of operators of different dimensions in the CFT by varying the scalar mass. In the bulk calculation, the dependence on $\mu_\phi$ comes from the Green's function used to solve the scalar field equation. We use the normalization of $g$ fixed by the Newtonian potential throughout the calculation; in particular, we do not absorb curvature-dependent corrections into this normalization at higher PN orders.

We use the potential part of the Green's function in Ref.~\cite{LW} to define the local scalar Hamiltonian. The scalar radiative-field contribution is treated separately in the spectral calculation of \S~\ref{sec:classical:circular} and \S~\ref{sec:classical:eccentric}.

We apply the canonical construction of \S~\ref{sec:scalar:invariant} to the scalar Hamiltonian and conserved charges of Ref.~\cite{LW}. Supplementary Note~1 gives the full generators through 2PN. Their mixed terms separate the collective and relative variables on the full phase space, while their purely relative terms fix the oscillator gauge.

Substituting the complete generator into the invariant-mass transformation removes the centroid dependence at 1PN. The corresponding 2PN generator $\mathcal G_2$ and the invariant-mass coefficients are given in Supplementary Note~1, using the constituent charges of Ref.~\cite{LW}. The invariant mass in the new variables yields $H_{\rm rel}=c^2(\mathbb M-M)$ in the form of the general oscillator Hamiltonian above.

The result is expressed in terms of the scalar mass parameter $\mu_\phi$ and the symmetric mass ratio $\nu_m$, which approaches zero in the probe limit and equals $1/4$ for equal masses. The Newtonian coefficient is $\mathscr C_{010}=-1$. At 1PN order, the three coefficients obtained after transforming to oscillator gauge are

\begin{equation}\begin{split}
\mathscr C_{110}&=\frac{1-\DeltaZero+(3\DeltaZero-1)\nu_m}{4},\\
\mathscr C_{111}&=\frac{\mu_\phi^2}{4(\DeltaZero-1)}+\frac{\DeltaZero+1}{4}\nu_m,\\
\mathscr C_{120}&=\frac{\DeltaZero}{2}(1-\nu_m).
\end{split}\label{eq:scalar:C1}\end{equation}
We see here a fact familiar from effective one body(EOB) literature \cite{Buonanno:1998gg}: at 1PN, the effective Hamiltonian coefficients are linear functions of the symmetric mass ratio $\nu_m$.

The corresponding coefficients at 2PN order can be grouped according to the number of powers of the interaction strength. The three coefficients entering the part of the Hamiltonian linear in $g$ are

\begin{equation}\begin{split}
\mathscr C_{210}={}&-\frac{(\DeltaZero-2)(\DeltaZero-1)}{32}
 +\frac{(\DeltaZero-1)(3\DeltaZero-2)}{16}\nu_m
 -\frac{9\DeltaZero^2+\DeltaZero-2}{32}\nu_m^2,\\
\mathscr C_{211}={}&\frac{(\DeltaZero-2)(\DeltaZero-1+\mu_\phi^2)}{16(\DeltaZero-1)}\\
&+\frac{\nu_m}{16(\DeltaZero-1)}\bigl[(\DeltaZero-1)(\DeltaZero^2-3\DeltaZero+4)
 -(3\DeltaZero-4)\mu_\phi^2\bigr]
 -\frac{3\DeltaZero(\DeltaZero+2)}{16}\nu_m^2,\\
\mathscr C_{212}={}&\frac{(\DeltaZero-1-\mu_\phi^2)(\DeltaZero-3+\mu_\phi^2)}{32(\DeltaZero-2)(\DeltaZero-1)}\\
&-\frac{\DeltaZero\mu_\phi^2+2(\DeltaZero-1)}{16(\DeltaZero-1)}\nu_m
 -\frac{(\DeltaZero+1)(\DeltaZero+2)}{32}\nu_m^2.
\end{split}\label{eq:scalar:C2a}\end{equation}

The two remaining coefficients quadratic in $g$ and the coefficient cubic in $g$ are

\begin{equation}\begin{split}
\mathscr C_{220}={}&\frac{2\DeltaZero^2-3\DeltaZero+2}{8}
 -\frac{8\DeltaZero^2-6\DeltaZero+3}{8}\nu_m
 +\frac{(2\DeltaZero+1)(3\DeltaZero-1)}{8}\nu_m^2,\\
\mathscr C_{221}={}&-\frac{(2\DeltaZero-1)\mu_\phi^2}{8(\DeltaZero-1)}\\
&-\frac{\nu_m}{8(\DeltaZero-1)}\bigl[\DeltaZero(\DeltaZero-1)(2\DeltaZero+3)
 -(2\DeltaZero-1)\mu_\phi^2\bigr]
 +\frac{2\DeltaZero^2+3\DeltaZero+2}{8}\nu_m^2,\\
\mathscr C_{230}={}&-\frac{\DeltaZero(3\DeltaZero-1)}{8}
 +\frac{\DeltaZero(\DeltaZero^2-\DeltaZero+1)}{4(\DeltaZero-1)}\nu_m
 -\frac{\DeltaZero(3\DeltaZero+1)}{8}\nu_m^2.
\end{split}\label{eq:scalar:C2b}\end{equation}
As in EOB, at 2PN, the effective Hamiltonian coefficients are quadratic functions of the symmetric mass ratio $\nu_m$.

At 1PN, the coefficients of the terms involving only the relative momentum correction or an extra power of the Newtonian interaction do not depend on the scalar mass parameter. The first dependence on this parameter occurs in $\mathscr C_{111}$, i.e., in the term with an explicit curvature factor. At 2PN order, the dependence on the scalar mass parameter again occurs in the coefficients of terms with explicit curvature factors. In particular, $\mathscr C_{210}$, $\mathscr C_{220}$ and $\mathscr C_{230}$ do not depend on $\mu_\phi$. The dependence on the symmetric mass ratio is polynomial through this order. We will use the dependence on $\nu_m$ in comparing our results with the CFT calculation, where the two external operator dimensions will likewise be allowed to differ. The factors of $\DeltaZero-1$ and $\DeltaZero-2$ appearing in these expressions are related to the coincident powers of the two field solutions and to the canonical degeneracies discussed in \S~\ref{sec:match:continuation}. In particular, the nonzero coefficients quadratic and cubic in $g$ demonstrate that non-linear terms in the oscillator Hamiltonian need not originate from self-interactions of the exchanged field. Even without self-interactions of the exchanged field, non-linear contributions arise from ladder diagrams with multiple exchanges.

The expressions above define the local scalar Hamiltonian at generic dimension. In even dimensions they are interpreted according to the prescription of \S~\ref{sec:match:continuation}. We give the explicit finite scalar limits together with the single-exchange energy calculation in \S~\ref{sec:classical:eccentric}. Having obtained the scalar interaction in this gauge, we can now leave its coefficients arbitrary and study the spectrum once for a whole class of interactions.

\section{Semiclassical spectrum of bound orbits}\label{sec:classical}

Having obtained the relative Hamiltonian in the oscillator gauge, we will now use it to study the energy spectrum of the two-particle system. We will first consider the classical bound orbits of the two particles. Recall from \S~\ref{sec:intro} that we are interested in a regime of the CFT in which both the dimensions of the constituent operators and the spin of the double-twist operator are large. In the bulk, the latter condition implies that the angular momentum of the binary is large compared to $\hbar$. One can therefore obtain a part of the information about the double-twist spectrum by studying the classical dynamics of the binary. In particular, a calculation of the energy of a circular orbit as a function of its angular momentum gives, to leading semiclassical order, the anomalous dimensions of the leading-twist family. To understand the higher-twist families we retain the radial action as well as the angular momentum~\cite{Fitzpatrick:2010zm,Maxfield:2022hkd}. We will obtain the energy at finite eccentricity and use its expansion about the circular orbit to compare with the first few radial CFT families. We will also use the radial action to calculate the energy shifts at quadratic and cubic order in the interaction.

A convenient way of obtaining this relation is to use the action variables of the classical system. This has the advantage that we can study the energies of both circular and eccentric orbits without explicitly solving for the trajectories of the two particles as functions of time. The use of the radial action for this purpose is familiar from classical Hamiltonian perturbation theory~\cite{GoldsteinClassical,ArnoldMechanics,Hori1966,Deprit1969}, and has also been useful in relating the dynamics of relativistic bound and scattering systems~\cite{KalinPorto1,KalinPorto2}. The energy as a function of the actions is invariant under canonical changes of the orbital variables. It is therefore particularly well suited to comparison with the CFT, where the radial and angular quantum numbers label the states.

Consider the relative motion in the orbital plane. Since the Hamiltonian of \S~\ref{sec:oscillator} is invariant under rotations, the magnitude $J$ of the angular momentum of the binary is conserved. For a  bound orbit on the branch connected to the free oscillator, the radial coordinate oscillates between two turning points. Although the orbit in the plane need not be closed, the motion in the radial phase plane is periodic. Thus, in addition to the angular action $J$, one can define a radial action associated with one period of the radial motion. We denote it by $I_r$ and define it as follows (here, in the calculation of the radial action, $E$ denotes the internal energy with the rest energy $Mc^2$ subtracted):

\begin{equation}\label{eq:classical:action}
I_r(E,J)=\frac{1}{2\pi}\oint p_r(E,J;r)\,dr,
\qquad p_r^2=p^2-\frac{J^2}{r^2}.
\end{equation}

Here $p_r=\vec p\cdot\vec r/r$ is the radial momentum in the oscillator gauge. The integral in Eq.~\eqref{eq:classical:action} is over the entire radial cycle, i.e., from the inner turning point to the outer turning point and back. One can determine $p_r$ in this integral by solving the relation $H_{\rm rel}=E$ for the momentum at a given radius. The calculation of the integral then gives $I_r$ as a function of $E$ and $J$. Inverting this relation for $E$ gives us a Hamiltonian expressed in terms of the two actions, i.e., the \emph{Delaunay Hamiltonian}. Since the action integrals are invariant under canonical transformations preserving the cycles, the relation so obtained does not depend on the particular canonical coordinates used in the calculation. We will make use of the oscillator gauge to simplify the calculation of this relation.

It is useful to first consider the radial action in the absence of interactions. In this case the relative Hamiltonian is just the Hamiltonian of an isotropic harmonic oscillator and the turning points are the two positive roots (for nonzero $J$ and non-circular motion) of $2\mu_mE-\mu_m^2\omA^2r^2-J^2/r^2=0$ as an equation for $r$. Denoting the free turning points by $r_-$ and $r_+$, we have
\begin{equation}
\begin{split}
r_\pm^2&=\frac{E\pm\sqrt{E^2-\omA^2J^2}}{\mu_m\omA^2},\\
I_r^{(0)}(E,J)&=\frac1\pi\int_{r_-}^{r_+}dr\,
\sqrt{2\mu_mE-\mu_m^2\omA^2r^2-\frac{J^2}{r^2}}
=\frac{E}{2\omA}-\frac J2.
\end{split}
\end{equation} Thus, the classical energy of a non-interacting binary, with its centroid at rest, is $Mc^2+\omA(2I_r+J)$. 

At a fixed value of $J$, the smallest energy is attained when the two turning points coincide. In this limit the relative distance between the two particles is constant and the radial action vanishes. If we increase the energy of the binary while keeping $J$ fixed, the two turning points move apart and the radial action increases. Note that the energy depends linearly on the two actions for the free oscillator. Upon quantizing the actions, this is precisely the dependence on the spin and the radial excitation number that we saw in the generalized-free double-twist spectrum (up to the zero-point contributions).

We will treat the interaction as a perturbation of this oscillator. The calculation can be done for finite eccentricities as long as the motion remains non-relativistic and the interaction is perturbative along the orbit. In particular, the Taylor series in the interaction is taken about a stable free orbit at fixed actions. There need not be a uniform perturbative expansion as the inner turning point approaches zero. For example, for an attractive singular potential, the perturbative treatment need not be valid for orbits whose inner turning point is very close to the origin, even when the interaction is small at the outer turning point. If the single-trace gap sets the spatial resolution scale of the bulk effective theory, the inner turning point must also be large compared with $L/\Delta_{\rm gap}$, and with any finite size of the constituents retained as worldline degrees of freedom. We will be particularly interested in the expansion about the circular orbit, since it is this expansion which is relevant for studying the CFT spectrum at fixed radial level and large spin. For a finite-eccentricity orbit, we will assume that the PN and weak-interaction estimates remain valid throughout the motion, in particular near the inner turning point.

\subsection{The circular orbit and an exact single-exchange argument}\label{sec:classical:circular}

Let us first consider the simplest of these orbits, namely the circular orbit. There is an interesting feature of the first-order correction to the energy of this orbit which can be understood directly from the geometry of AdS, without performing a PN expansion. This will also provide a way of comparing the scalar-exchange Hamiltonian obtained in \S~\ref{sec:scalar} with the CFT calculation of the leading-twist anomalous dimensions~\cite{Maxfield:2022hkd,Maxfield:2022nat}.

To see this, consider the two particles before we turn on the interaction between them. Both particles follow geodesics in AdS. We can choose an AdS isometry such that the geodesic of one of the particles is mapped to the geodesic at the origin. In general, the other particle will then be moving on an eccentric geodesic about the origin. For the family of free two-particle states corresponding to circular relative motion, the second geodesic in this frame is also circular. Thus one can describe the first-order interaction using the static field sourced by a particle at the origin which remains constant throughout the circular orbit. The isometry allows us to describe the interaction in the rest frame of the source at arbitrary mass ratio. The angular action and internal energy remain invariants of the two-body problem. The free internal energy including the rest energy is $Mc^2+\omA J$. If we denote by $R_J$ the radius of the second particle in this frame (which we will call the \textbf{source-frame }), the relation between the radius and the angular action of the binary is

\begin{equation}
R_J^2=\frac{J}{\mu_m\omA}
\left(1+\frac{\omA J}{Mc^2}\right).
\label{eq:classical:RJ}
\end{equation}

The relation can be seen using the two free timelike geodesic planes in the AdS embedding space. Writing $E_0$ for the free internal excitation energy (excluding $Mc^2$), the principal relative boost factors in terms of the free internal energy $Mc^2+E_0$ and angular momentum $J$ are
\begin{equation}
 \gamma_\pm=\frac{(Mc^2+E_0\pm\omA J)^2-(m_1^2+m_2^2)c^4}{2m_1m_2c^4}.
\end{equation}
In the source-frame  the outer and inner radial extrema, $R_+$ and $R_-$, are determined by these two invariants:
\begin{equation}\label{eq:classical:sourceextrema}
\begin{split}
\frac{R_+^2+R_-^2}{2L^2}&=\frac{\gamma_+\gamma_--1}{2},\\
\frac{(R_+^2-R_-^2)^2}{4L^4}&=\frac{(\gamma_+^2-1)(\gamma_-^2-1)}4.
\end{split}
\end{equation}
For $E_0=\omA J$, the second factor $\gamma_-$ is unity, so the extrema coincide and $R_J^2/L^2=(\gamma_+-1)/2$. Inserting $E_0=\omA J$ in the first factor gives Eq.~\eqref{eq:classical:RJ}. The same relation will follow from the leading-family inversion saddle $\bar z_*$ in \S~\ref{sec:cft:NRinversion}, where $R_J^2/L^2=\bar z_*/(1-\bar z_*)$.

In the non-relativistic limit the second bracket factor in  Eq.~\eqref{eq:classical:RJ} tends to unity and $R_J$ approaches the usual relative radius of the circular oscillator, $\sqrt{J/(\mu_m\omA)}$. Away from this limit, the relation between $J$ and the separation of the particles involves a relativistic correction even though the two particles are non-interacting. Hence, in comparing a static bulk interaction with a PN calculation of the circular energy, we expand both the static interaction and the radius at which it is evaluated. This correction is determined entirely by the free two-body kinematics in AdS.

Now let us turn on the scalar coupling to first order in $g$. In the above frame the field sourced by the first particle is independent of time and of the angular coordinates. Also, a free circular geodesic in global AdS has $d\tau/dt=1$, with $\tau$ the particle proper time and $t$ global AdS time. Thus the proper-time coupling to the scalar field on this orbit can be evaluated using the static radial solution. For the scalar interaction the relevant solution is $\widehat\Xi_{\mathrm{Sub}}(R)$, which satisfies the boundary condition at the AdS boundary; the hat here denotes normalization fixed by the point source at the origin. With the definition of the coupling $g$ used in \S~\ref{sec:scalar}, the potential entering the circular energy is

\begin{equation}
U(R)=-g\,\widehat\Xi_{\mathrm{Sub}}(R).
\label{eq:classical:static}
\end{equation}

The normalization here is such that the leading singularity of $\widehat\Xi_{\mathrm{Sub}}(R)$ at the origin is $R^{- 2 \DeltaZero}$. This ensures that in the Newtonian limit the potential agrees with the potential $-g/R^{2 \DeltaZero}$ that appeared in our relative Hamiltonian. The static solution is a particularly simple example of the distinction between the two contributions to the Green's function that we discussed in \S~\ref{sec:match:boundary}. Indeed, setting both the frequency and the bulk multipole index to zero, one can write the static solution satisfying the AdS boundary condition as a linear combination of the solutions that are singular and regular at the origin:

\begin{equation}\label{eq:classical:branches}
 \widehat\Xi_{\mathrm{Sub}}(R)=\Xi_{\mathrm{Sing}}(R)
   -K_{\mathrm{Sub}}(0,0)\,\Xi_{\mathrm{Reg}}(R).
\end{equation}
The connection coefficient $K_{\rm Sub}(0,0)$ in Eq.~\eqref{eq:classical:branches} is fixed by the AdS boundary condition. In the Hamiltonian calculation of \S~\ref{sec:scalar:coefficients} we retained the potential kernel constructed with the singular solution. Here we can use the full static field and distinguish the two contributions to the circular energy afterwards.

For the subdominant scalar boundary condition, the connection coefficient relating the origin and boundary solutions is~\cite{LW}
\begin{equation}
\begin{split}
 K_{\rm Sub}(\omega,l)={}&2\left(\frac{\omA}{c}\right)^{2l+2\DeltaZero}
 \frac{\Gamma(1-l-\DeltaZero)}{\Gamma(l+\DeltaZero)}\\
 &\times\frac{\Gamma\!\left(\frac{1+l+\DeltaZero+\mu_\phi+\omega/\omA}{2}\right)
 \Gamma\!\left(\frac{1+l+\DeltaZero+\mu_\phi-\omega/\omA}{2}\right)}
 {\Gamma\!\left(\frac{1-l-\DeltaZero+\mu_\phi+\omega/\omA}{2}\right)
 \Gamma\!\left(\frac{1-l-\DeltaZero+\mu_\phi-\omega/\omA}{2}\right)}.
\end{split}
\end{equation}
Here $\Delta_\phi=(\DeltaZero+1)+\mu_\phi$ is the dimension associated with the subdominant scalar solution, and $\omega$ is the frequency of the scalar mode. The Gamma-function ratio is independent of $c$ at fixed $\omega/\omA$, $\mu_\phi$ and $\DeltaZero$, making the power counting in Eq.~\eqref{eq:scalar:radiativepower} explicit.

For a static source at the origin, writing $R$ for the radial coordinate in that frame, the radiative part of the energy is given by a hypergeometric function (we use ${}_pF_q$ for generalized hypergeometric functions and $(a)_k=\Gamma(a+k)/\Gamma(a)$ for the rising factorial):
\begin{equation}
 U_{\rm reg}(R)=\frac{gK_{\rm Sub}(0,0)}{2 \DeltaZero}\,{}_2F_1\!\left(\frac{\Delta_\phi}{2},\DeltaZero+1-\frac{\Delta_\phi}{2};(\DeltaZero + 1);-\frac{R^2}{L^2}\right).
\end{equation}
The expression uses the regular radial-mode normalization of Ref.~\cite{LW}. The factor $1/(2 \DeltaZero)$ is the origin normalization of the radiative monopole. The connection coefficient above gives its contribution at zero separation directly:
\begin{equation}\label{eq:classical:regularorigin}
 U_{\rm reg}(0)=-\frac{g}{L^{2 \DeltaZero}}\frac{\Gamma(- \DeltaZero)\Gamma(\Delta_\phi/2)^2}{\Gamma(\DeltaZero)\Gamma(\Delta_\phi/2-\DeltaZero)^2}.
\end{equation}
The radiative part must be combined with the local potential in even dimensions, as explained in \S~\ref{sec:match:continuation}.

The change in the radius is itself of order $g$; since the first derivative of the free particle energy with respect to the radius vanishes at the free circular orbit, the corresponding change in the free particle energy starts at order $g^2$. The change in the interaction energy due to the displacement of the orbit is also of order $g^2$. For example, denote the energy at fixed $J$ as a function of a radial coordinate by $F(r,J)=F_0(r,J)+gF_1(r,J)+O(g^2)$ and let $r=r_c+\delta r$, where $\delta r=O(g)$ and $\partial_rF_0(r_c,J)=0$. Expanding the energy gives
\begin{equation}
\begin{split}
F(r_c+\delta r,J)&=F_0(r_c,J)+gF_1(r_c,J)\\
&\quad+\underbrace{\delta r\,\partial_rF_0(r_c,J)}_{=0}
+O(g^2).
\end{split}
\end{equation}
Thus, to obtain the first-order shift at fixed angular momentum, it suffices to evaluate the interaction on the free circular orbit. Combining this observation with the static solution above gives the circular internal energy, including the rest energy,

\begin{equation}
E_{\mathrm{circ}}(J)=Mc^2+\omA J+U(R_J)+\order{g^2}.
\label{eq:classical:exactcirc}
\end{equation}

Note that Eq.~\eqref{eq:classical:exactcirc} has not been expanded in $1/c$. In particular, the $J$ dependence of the energy shift contains both the full dependence of the static scalar profile on its argument and the kinematical dependence of that argument on $J$ and the two masses. This provides a useful check of the PN calculation: we can expand the singular part of the static profile evaluated at $R_J$ in powers of $1/c^2$ and compare with the energy of a free circular oscillator evaluated using the terms in the PN Hamiltonian that are linear in $g$. Since the circular energy is an invariant relation between energy and angular momentum, it is not necessary to explicitly relate the orbital coordinates in the two calculations.

Let us demonstrate this comparison explicitly at 1PN. In the static frame used above, the singular radial solution satisfies the homogeneous scalar equation away from the source,
\begin{equation}
\frac{1}{R^{2 \DeltaZero + 1}}\partial_R\!\left[R^{2 \DeltaZero + 1}\left(1+\frac{R^2}{L^2}\right)
\partial_R\Xi_{\rm Sing}\right]-m_\phi^2\Xi_{\rm Sing}=0.
\end{equation}
Using the mass parametrization in Eq.~\eqref{eq:scalar:phimass}, expanding the singular solution about the origin in generic dimension gives
\begin{equation}
\Xi_{\rm Sing}(R)=\frac{1}{R^{2 \DeltaZero}}\left[1+\left(\frac{\DeltaZero - 1}{4}
-\frac{\mu_\phi^2}{4 \left(\DeltaZero - 1\right)}\right)\frac{\omA^2R^2}{c^2}
+O(c^{-4})\right].
\end{equation}
One must now also expand the radius in Eq.~\eqref{eq:classical:RJ}. Writing $r_c^2=J/(\mu_m\omA)$ for the free circular radius squared and $x=\omA J/(\mu_m c^2)$ for the circular PN parameter, we have $R_J^2=r_c^2(1+\nu_m x)$. In terms of these quantities the potential part of the single-exchange circular energy is
\begin{equation}
\begin{split}
\delta E_{\rm circ,sing}^{(1)}
={}&\frac{g}{r_c^{2 \DeltaZero}}\left[-1+x\left(
- \frac{\DeltaZero - 1}{4}+\frac{\mu_\phi^2}{4 \left(\DeltaZero - 1\right)}+\DeltaZero\nu_m
\right)+O(x^2)\right].
\end{split}
\end{equation}
Alternatively, in the oscillator gauge, the free circular orbit has $p^2=\mu_m\omA J$ and $r=r_c$, so the two linear 1PN terms in the Hamiltonian have the same radial and angular-momentum dependence. Evaluating them on this orbit gives
\begin{equation}
\delta E_{\rm circ,sing}^{(1)}
=\frac{g}{r_c^{2 \DeltaZero}}\left[-1+x(\mathscr C_{110}+\mathscr C_{111})+O(x^2)\right].
\end{equation}
Using Eq.~\eqref{eq:scalar:C1}, we find that the two expressions agree. In particular, the term proportional to $\nu_m$ in the static calculation comes from the PN correction to the relation between the radius and the angular momentum. This illustrates how the exact static result provides a nontrivial check on a PN calculation for arbitrary mass ratio, but determines only the sum of the two linear 1PN coefficients. To determine the two coefficients separately we will also need the the energy beyond the circular limit.

There is a corresponding simplification on the CFT side of the calculation. As discussed in the introduction, in the classical limit of the leading-twist inversion integral the integral localizes on a saddle which depends on the spin and the external dimensions. In this limit the bulk state is described by a classical circular orbit~\cite{Maxfield:2022hkd,Maxfield:2022nat,LW}. In the collinear expansion of the crossed-channel conformal block the coefficient $H^{0,\log z}$ gives the first-order shift of the dimension of the leading-twist primary (after the appropriate normalization by the mean-field data). The saddle relates its cross-ratio argument to the invariant radius $R_J$. For scalar exchange, the resummed classical result for the anomalous dimension and the static solution appearing in Eq.~\eqref{eq:classical:exactcirc} describe the same interaction, once the normalization of the exchanged operator is matched to the bulk coupling. In this way the displacement of the inversion saddle measures the relativistic difference between the oscillator radius and the radius in the static source-frame .

The circular calculation, however, only tells us about the value of the energy at $I_r=0$. It does not by itself tell us how the energy changes if we keep the angular momentum fixed and excite the radial motion of the binary. Moreover, the argument which allowed us to neglect the change in the orbit was specific to the first-order energy shift. We will now see how both of these issues can be addressed by calculating the radial action of the interacting binary in the PN expansion. 

\subsection{Eccentric motion at single exchange}\label{sec:classical:eccentric}

The circular orbit gives us a useful starting point for studying how the energy changes as we excite the radial motion. Consider a bound orbit with angular momentum $J$ whose energy is slightly larger than the circular energy at the same angular momentum. The radial coordinate now oscillates about its circular value, $r(t)=r_{\rm circ}+\delta r(t)$. The amplitude of this oscillation is related to the radial action; in particular, for a small radial oscillation the action is quadratic in the amplitude, $I_r\propto (\max|\delta r|)^2$. If the circular orbit is stable, its vicinity in the radial phase plane can be treated as that of a harmonic oscillator, with the higher powers of the amplitude accounting for departures from harmonic motion. It is therefore natural to expand the energy in powers of $I_r$ about the circular orbit. 

Denoting the internal energy of the binary as a function of the two actions by $E(I_r,J)$, and using the subscript $0$ on an action derivative to mean evaluation at $I_r=0$ with $J$ fixed, we can write

\begin{equation}\label{eq:classical:derivs}
E(I_r,J)=E(0,J)+I_r\left.\partial_{I_r}E\right|_0
+\frac{I_r^2}{2}\left.\partial_{I_r}^2E\right|_0
+\frac{I_r^3}{6}\left.\partial_{I_r}^3E\right|_0+\cdots.
\end{equation}

The coefficient of the linear term in this expansion is the frequency of small radial oscillations about the interacting circular orbit. The higher derivatives tell us how this frequency changes as we increase the radial action. More generally, the Hamilton equations for the angle variables conjugate to $I_r$ and $J$ give the two frequencies and the azimuthal angle $\Delta\phi$ traversed in one radial period:
\begin{equation}
\om_r=\left.\frac{\partial E}{\partial I_r}\right|_J,\qquad
\om_\phi=\left.\frac{\partial E}{\partial J}\right|_{I_r},\qquad
\Delta\phi=2\pi\frac{\om_\phi}{\om_r}.
\end{equation} For the free oscillator these are $2\omA$ and $\omA$, respectively, and the orbit closes after two radial periods. For the interacting binary their ratio is in general different from two. The departure of $\Delta\phi$ from $\pi$ measures the change in the apsidal angle relative to that of the free oscillator. These data characterise the bulk orbit. For the purposes of this paper, we are interested in the same derivatives for a different reason: the quantization of the two actions relates them to the dependence of the energy on the radial and angular quantum numbers.

We will obtain these derivatives by calculating the energy for arbitrary eccentricity before taking the limit $I_r\to0$. To this end we start with the energy shell $H_{\rm rel}(r,p^2)=E$. A useful feature of the oscillator gauge is that the momentum dependence of the Hamiltonian is entirely through $p^2$. In particular, the free particle energy shell gives $p^2=2\mu_m E-\mu_m^2\omA^2r^2$, where $E$ is again the energy with the rest energy subtracted. One can solve the interacting energy shell for $p^2$ by iteratively substituting the lower-order solution in the interaction terms. Subtracting $J^2/r^2$ then gives $p_r^2$ as a function of $r,E,J$ and of the coefficients of the PN Hamiltonian. The explicit result for this radial shell through 2PN and triple exchange is given in Supplementary Note~2.

The next step is to take the square root of the radial shell and integrate it over a radial cycle. There is a subtlety in expanding the square root in the coupling: in the interacting problem the zeros of $p_r^2$, i.e., the turning points, are themselves displaced. A term-by-term expansion of a real integral with the free turning points as its endpoints can lead to apparently divergent integrals starting at second order in the coupling. A convenient prescription is instead to regard the action as a contour integral around the cut joining the turning points, and to expand on a contour enclosing the free cut. For a sufficiently small perturbation the turning points move within the contour, so that the expansion of the integrand does not require a separate expansion of its endpoints. The resulting periods can also be evaluated using derivatives of the first-order periods with respect to the free particle energy. The details of this procedure are given in Supplementary Note~2.

In the remaining part of this subsection, we will describe how the above ideas work out if we restrict ourselves to linear order in $g$. As we shall see below, there are a variety of interesting physical effects that show up already at this order. As we described in the last subsection, there are potential as well as radiative effects, and some care is needed in even D to see how they mix together. The computation of radial action and energy itself is quite straightforward application of Hamilton-Jacobi theory, and a reader primarily interested in  the results is encouraged to skim over the rest of this section.

\subsubsection*{Orbit averages}
At the first order in $g$ there is a simpler interpretation of the energy calculation. The first-order shift at fixed actions is the time average of the perturbing Hamiltonian over the free orbit. In fact the variation of the action at fixed energy is proportional to minus the integral of the perturbation over one period, while the derivative of the free action with respect to energy is the period divided by $2\pi$. Their ratio, with a minus sign, gives the energy shift at fixed actions. More explicitly, denoting the part of the classical Hamiltonian linear in $g$ by $gV_1$, the first-order variation of the energy shell is $\delta p_r^{(1)}=-gV_1/\dot r_0$, where $\dot r_0=\partial H_0/\partial p_r$. Hence, with $T_r$ the free radial period,
\begin{equation}
\begin{aligned}
\delta I_r^{(1)}&=-\frac{g}{2\pi}\int_0^{T_r}V_1\,dt,
&\partial_E I_r^{(0)}&=\frac{T_r}{2\pi},\\
\delta E^{(1)}&=-\frac{\delta I_r^{(1)}}{\partial_E I_r^{(0)}}
=\frac{g}{T_r}\int_0^{T_r}V_1\,dt
=g\langle V_1\rangle_0.
\end{aligned}
\end{equation}
Thus the only integrals that we need at single exchange are time averages of the monomials in the interaction Hamiltonian.

For a free oscillator orbit with actions $I_r,J$, let $E_0=\omA(2I_r+J)$ and define its eccentricity $e$ via $e^2=1-J^2/(2I_r+J)^2$. This definition of the eccentricity is particularly convenient in the radial integral: the squared radius of the oscillator ellipse varies sinusoidally between $E_0(1-e)/(\mu_m\omA^2)$ and $E_0(1+e)/(\mu_m\omA^2)$. The radial period is $\pi/\omA$ irrespective of the eccentricity. Consequently the average of a power $r^s$ reduces to the average of $(1+e\cos\theta)^{s/2}$ over one period of the radial angle $\theta$, times the appropriate power of $E_0/(\mu_m\omA^2)$. More explicitly, the average is $(E_0/(\mu_m\omA^2))^{s/2}$ times
\begin{equation}
 \frac{1}{2\pi}\int_0^{2\pi}(1+e\cos\theta)^{s/2}d\theta
 =\sum_{k\geq0}\binom{s/2}{2k}e^{2k}\frac{(2k)!}{2^{2k}(k!)^2}.
\end{equation}
Only the even powers of $\cos\theta$ contribute. Recognizing the Gauss hypergeometric series (with the rising-factorial convention given in the Introduction) gives

\begin{equation}\label{eq:classical:average}
\left\langle r^s\right\rangle_0=
\left(\frac{2I_r+J}{\mu_m\omA}\right)^{s/2}
{}_2F_1\!\left(-\frac{s}{4},\frac{2-s}{4};1;e^2\right).
\end{equation}

This result is useful because the momentum dependence of the PN interactions can be eliminated using the free particle energy shell. For example, an interaction proportional to $p^2r^{- 2 \DeltaZero}$ requires only the averages of $r^{- 2 \DeltaZero}$ and $r^{- 2 \left(\DeltaZero - 1\right)}$, since $p^2=2\mu_m E_0-\mu_m^2\omA^2r^2$ on the free orbit. Similarly, the terms quadratic in $p^2$ at 2PN can be expressed in terms of these two averages and that of $r^{- 2 \left(\DeltaZero - 2\right)}$. In particular, using the energy shell in the 1PN and 2PN terms gives the two identities
\begin{equation}
\begin{split}
\langle p^2r^s\rangle_0&=2\mu_mE_0\langle r^s\rangle_0
-\mu_m^2\omA^2\langle r^{s+2}\rangle_0,\\
\langle p^4r^s\rangle_0&=4\mu_m^2E_0^2\langle r^s\rangle_0
-4\mu_m^3 E_0\omA^2\langle r^{s+2}\rangle_0
+\mu_m^4\omA^4\langle r^{s+4}\rangle_0.
\end{split}
\end{equation}
Consequently, although the oscillator Hamiltonian contains several different monomials at single exchange, the eccentricity dependence through 2PN can be written in terms of just three hypergeometric functions. The complete single-exchange Delaunay Hamiltonian is given in Supplementary Note~2. For nonzero $J$ and $0\leq e<1$ the free orbit does not intersect the origin; Eq.~\eqref{eq:classical:average} can be used directly in this regime. The resulting single-exchange energy describes the full eccentricity dependence at fixed actions. Its use as a PN approximation still requires small velocity and small curvature scale ratio along the entire orbit; an expansion about the free trajectory further requires a weak interaction at the inner turning radius. It is this finite-eccentricity function which the reconstructed coefficients predict within their domain, even though only its first few Taylor coefficients are needed in the matching. The orbit averages themselves are independent of the exchanged representation: the latter enters through the coefficients of the allowed radial and momentum structures.

As a check, if we take $I_r=0$, the argument of the hypergeometric function is zero and the average reduces to the corresponding power of the free circular radius. Thus, the same formula reproduces the circular result obtained by evaluating the interaction on the free orbit. To calculate the derivatives appearing in Eq.~\eqref{eq:classical:derivs}, we must expand both the hypergeometric function and its prefactor at fixed $J$. In particular, $e^2=4I_r/J+\order{I_r^2/J^2}$ in the vicinity of the circular orbit. A term of order $e^2$ in a radial average will therefore contribute to the term linear in the radial action, but there is also a contribution from the change in the mean squared radius of the ellipse. Keeping both contributions is important when relating the result to the higher-twist CFT spectrum. For example, using Eq.~\eqref{eq:classical:average} and expanding at fixed $J$, we obtain
\begin{equation}
\langle r^s\rangle_0=\left(\frac{J}{\mu_m\omA}\right)^{s/2}
\left[1+\frac{s(s+2)}4\frac{I_r}{J}
+O\!\left(\frac{I_r^2}{J^2}\right)\right].
\end{equation}
For the Newtonian potential ($s=-2\DeltaZero$) this gives the single-exchange energy at Newtonian order,
\begin{equation}
\left.\delta E^{(1)}\right|_{\rm N}=-g\left(\frac{\mu_m\omA}{J}\right)^{\DeltaZero}
\left[1+(\DeltaZero \left(\DeltaZero - 1\right))\frac{I_r}{J}
+O\!\left(\frac{I_r^2}{J^2}\right)\right].
\end{equation}
The term linear in $I_r$ thus determines the Newtonian single-exchange shift of the radial frequency of the circular orbit~\cite{Dodelson:2022eiz}. Let us now include the first PN correction. Unlike the Newtonian potential, the 1PN Hamiltonian depends on the momentum of the particles. Using the free particle energy shell as above, its single-exchange contribution to the energy at arbitrary eccentricity is
\begin{equation}
\begin{split}
\left.\delta E^{(1)}\right|_{\rm 1PN}
={}&\frac{g}{c^2}\left[\frac{2 E_0}{\mu_m}\mathscr C_{110}\langle r^{- 2 \DeltaZero}\rangle_0
+\omA^2(\mathscr C_{111}-\mathscr C_{110})\langle r^{- 2 \left(\DeltaZero - 1\right)}\rangle_0\right].
\end{split}
\end{equation}
Both averages in this expression are given by Eq.~\eqref{eq:classical:average}, with different powers of $r$. Expanding them near the circular orbit, and recalling that $E_0=\omA(J+2I_r)$, we obtain
\begin{equation}
\begin{split}
\left.\delta E^{(1)}\right|_{\rm 1PN}
={}&\frac{g}{r_c^{2 \DeltaZero}}\frac{\omA J}{\mu_m c^2}\left[\mathscr C_{110}+\mathscr C_{111}\right.\\
&\left.\quad+\frac{I_r}{J}\left( \left(\DeltaZero^{2} + \DeltaZero + 2\right)\mathscr C_{110}
+ \left(\DeltaZero - 1\right) \left(\DeltaZero - 2\right)\mathscr C_{111}\right)
+O\!\left(\frac{I_r^2}{J^2}\right)\right].
\end{split}
\end{equation}
This is the 1PN counterpart of the Newtonian result given above. The zeroth order in $I_r$ reproduces the circular energy, while the coefficient of $I_r$ gives the 1PN shift in the radial frequency. The difference between the weights of $\mathscr C_{110}$ and $\mathscr C_{111}$ in the latter coefficient is $4\DeltaZero$ after including the factor of $1/4$. Thus for $D>2$, at generic dimension, the circular energy and the radial frequency are sufficient to determine the two independent single-exchange coefficients at 1PN. In the CFT these two pieces of information are accessible through the leading-twist anomalous dimension and the classical part of the dependence on the radial level. The complete 2PN calculation proceeds in the same manner, using the next radial moment in addition to the two moments appearing here.

\subsubsection*{Potential contributions : PN expansion of orbit averages}
There is a further independent field-theory check for scalar exchange at arbitrary eccentricity. The source-frame radial extrema of Eq.~\eqref{eq:classical:sourceextrema}, now evaluated with $E_0=\omA(2I_r+J)$, determine the free orbit of the second particle. The origin-singular scalar solution in Eq.~\eqref{eq:classical:branches} can be averaged directly over this geodesic. The resulting single-exchange energy is
\begin{equation}\label{eq:classical:sourceaverage}
\delta E_{\rm sing}^{(1)}=-\frac{g}{2\pi}\int_0^{2\pi}d\phi\;
\Xi_{\rm Sing}\!\left(\sqrt{\frac{R_+^2+R_-^2+(R_+^2-R_-^2)\cos\phi}{2}}\right).
\end{equation}
Here the normalization is $\Xi_{\rm Sing}(R)\sim R^{- 2 \DeltaZero}$. Expanding this profile and the two invariant extrema through 2PN gives the same local single-exchange energy as Eq.~(1.15) of Supplementary Note~2 for arbitrary eccentricity. The explicit expansion follows by expressing the two invariant turning radii in terms of the free actions. This tests the relative oscillator Hamiltonian beyond the circular comparison without identifying the physical source-frame radius with the canonical oscillator radius.

To evaluate the source-frame integral, we first expand the two invariant extrema. The minimum and maximum source-frame radii $R_-$ and $R_+$ follow from the free two-body invariants (Eq.~\eqref{eq:classical:sourceextrema}). Here $\nu_m=\mu_m/(m_1+m_2)$ and $\mu_\phi=\Delta_\phi-(\DeltaZero+1)$, with $\Delta_\phi$ the dimension of the exchanged scalar. Let $E_0=\omA(2I_r+J)$, $r_0^2=E_0/(\mu_m\omA^2)$ and $e^2=1-\omA^2J^2/E_0^2$. The mean squared source-frame radius and the squared eccentricity of that radius have the expansions
\begin{gather}
\mathmakebox[81.8176pt][r]{\frac{R_+^2+R_-^2}{2r_0^2}={}}\mathmakebox[265.6507pt][l]{{}1+\frac{E_0}{\mu_mc^2}\left[\nu_m+\frac{1-\nu_m}{2}e^2\right]
 +\left(\frac{E_0}{\mu_mc^2}\right)^2\frac{\nu_m e^2}{2}+O(c^{-6}),}\\
\begin{split}
\mathmakebox[81.8176pt][r]{\left(\frac{R_+^2-R_-^2}{R_+^2+R_-^2}\right)^2={}}&\mathmakebox[265.6507pt][l]{{}e^2+\frac{E_0}{\mu_mc^2}(1-\nu_m)e^2(1-e^2)}\\
\mathmakebox[81.8176pt][r]{}&\mathmakebox[265.6507pt][l]{{}+\left(\frac{E_0}{\mu_mc^2}\right)^2\frac{e^2(e^2-1)}4
 [3(1-\nu_m)^2 e^2-4\nu_m^2]+O(c^{-6}).}
\end{split}
\end{gather}
The singular scalar radial solution, normalized to its Newtonian power, has the local expansion $R^{- 2 \DeltaZero}\sum_{q=0}^2 A_q(R^2/L^2)^q$. Here $R$ is the physical source-frame radius and $q$ labels the curvature power. These $A_q$ agree with the scalar specialization of the crossed-block coefficients which we later calculate in Eq.~\eqref{eq:match:Ascalar} using crossed conformal blocks. At generic dimension the coefficients are
\begin{equation}
 A_q=\frac{(\Delta_\phi/2-q)_q(\Delta_\phi/2-\DeltaZero)_q}{q!\,(1-\DeltaZero)_q},\qquad q\geq0.
\end{equation}
Only $q=0,1,2$ are required in the following 2PN average.
Along the free timelike geodesic the squared source-frame radius varies sinusoidally in proper time between $R_-^2$ and $R_+^2$. Averaging the displayed scalar powers over this period using Eq.\eqref{eq:classical:average}, gives the single-exchange energy through 2PN:
\begin{equation}
\begin{split}
\delta E_{\rm sing}^{(1)}={}&-g\sum_{q=0}^2\frac{A_q}{L^{2q}}
 \left(\frac{R_+^2+R_-^2}{2}\right)^{q-\DeltaZero}\\
&\times {}_2F_1\!\left(\frac{\DeltaZero-q}{2},\frac{\DeltaZero-q+1}{2};1;
 \frac{(R_+^2-R_-^2)^2}{(R_+^2+R_-^2)^2}\right)+O(gc^{-6}).
\end{split}
\end{equation}
Expansion at fixed $E_0,J$ reproduces the single-exchange terms of the Delaunay Hamiltonian in Supplementary Note~2 after the scalar coefficients are substituted.

\subsubsection*{Radiative contribution at Odd D : Direct calculation}
The same free geodesic gives a way to calculate the radiative contribution without expanding each multipole in the centroid frame. We use the static potential $U_{\rm reg}(R)$ and its normalization in Eq.~\eqref{eq:classical:regularorigin}.
At a collision of radial exponents these expressions denote continuations from general dimension. The first-order connected energy is obtained by averaging $U_{\rm reg}(R)$ along the free geodesic, as in Eq.~\eqref{eq:classical:sourceaverage}. We use the dressed constituent masses, so that the one-body shifts of the external dimensions are not included a second time. Expanding the regular solution about the origin gives
\begin{equation}
\begin{split}
 U_{\rm reg}(R)=U_{\rm reg}(0)\bigg[1&-\frac{\Delta_\phi((2\DeltaZero+2)-\Delta_\phi)}{4 \left(\DeltaZero + 1\right)}\frac{R^2}{L^2}\\
 &+\frac{\Delta_\phi((2\DeltaZero+2)-\Delta_\phi)[\Delta_\phi((2\DeltaZero+2)-\Delta_\phi)+4(\DeltaZero+2)]}{32 \left(\DeltaZero + 1\right) \left(\DeltaZero + 2\right)}\frac{R^4}{L^4}\\
 &+O(R^6/L^6)\bigg].
\end{split}
\end{equation}
The constant term shifts every energy level equally. The first term depending on the separation shifts the frequencies of the oscillator. To include this and the next term at finite eccentricity we need the free averages of $R^2$ and $R^4$.
From the two invariants in Eq.~\eqref{eq:classical:sourceextrema} we obtain the proper-time averages
\begin{gather}
\mathmakebox[31.6600pt][r]{\left\langle\frac{R^2}{L^2}\right\rangle}\mathmakebox[249.8076pt][l]{{}=\frac{E_0}{\mu_mc^2}+\frac{(1+\nu_m)E_0^2+(\nu_m-1)\omA^2J^2}{2\mu_m^2c^4}+O(c^{-6}),}\\
\mathmakebox[31.6600pt][r]{\left\langle\frac{R^4}{L^4}\right\rangle}\mathmakebox[249.8076pt][l]{{}=\frac{3E_0^2-\omA^2J^2}{2\mu_m^2c^4}+O(c^{-6}).}
\end{gather}
Combining the averages with the expansion of the field, the radiative contribution to the energy at single exchange is
\begin{equation}\label{eq:classical:regularenergy}
\begin{split}
 \delta E_{\rm reg}^{(1)}=U_{\rm reg}(0)\bigg[1&-\frac{\Delta_\phi((2\DeltaZero+2)-\Delta_\phi)}{4 \left(\DeltaZero + 1\right)}\frac{E_0}{\mu_mc^2}\\
 &+\frac{\Delta_\phi((2\DeltaZero+2)-\Delta_\phi)}{16(2\DeltaZero+2)(2 \left(\DeltaZero + 2\right))\mu_m^2c^4}\bigg(3\Delta_\phi((2\DeltaZero+2)-\Delta_\phi)E_0^2\\
 &\qquad-\Delta_\phi((2\DeltaZero+2)-\Delta_\phi)\omA^2J^2\\
 &\qquad+2(2 \left(\DeltaZero + 2\right))(1-2\nu_m)(E_0^2+\omA^2J^2)\bigg)+O(c^{-6})\bigg].
\end{split}
\end{equation}
Here $E_0=\omA(2I_r+J)$, and the overall factor $U_{\rm reg}(0)\propto c^{- 2 \DeltaZero}$ must also be counted in the PN expansion. In particular, in three spatial dimensions the radiative field contributes at half-PN and 1.5PN, while in five spatial dimensions it contributes only at 1.5PN. The explicit results are
\begin{equation}
\begin{split}
 \left.\delta E_{\rm reg}^{(1)}\right|_{D=3}&=\frac{2g}{L}\frac{\Gamma(\Delta_\phi/2)^2}{\Gamma((\Delta_\phi-1)/2)^2}
 \left[1+\frac{\Delta_\phi(\Delta_\phi-3)}6\frac{E_0}{\mu_mc^2}\right],\\
 \left.\delta E_{\rm reg}^{(1)}\right|_{D=5}&=-\frac{8g}{3L^3}\frac{\Gamma(\Delta_\phi/2)^2}{\Gamma((\Delta_\phi-3)/2)^2}.
\end{split}
\end{equation}
In $D=3$ both the monopole and dipole in the centroid frame are needed to obtain the coefficient of $E_0$. The direct worldline calculation below includes the subtraction of the one-body energy shifts. These contributions can be added separately to the integer-PN potential spectrum. For $D=2,4,6$ we instead add the potential and radiative first-order energies at fixed actions before taking the dimensional limit, using the common coupling prescription of \S~\ref{sec:match:continuation}. At fixed Newtonian-normalized coupling the two scalar energy contributions cancel through 2PN at $D=2$. A nonzero logarithmic scalar force instead requires the physical coupling normalization described below.

\subsubsection*{Radiative contribution at Odd D : multipole expansion}
\phantomsection\label{app:regularmultipoles}
The static source-frame calculation above can be checked by a direct multipole calculation in the centroid frame. We illustrate this for $D=3,5$. We use the scalar boundary condition of the static subdominant solution and the time-symmetric radiative response. In the origin normalization of Ref.~\cite{LW}, $\Xi_{\rm Reg}\sim r^l/(2l+2\DeltaZero)$. Specializing the origin-to-boundary coefficient to $D=3$ gives
\begin{gather}
\mathmakebox[65.7169pt][r]{K_{\rm Sub}(0,0)}\mathmakebox[125.0723pt][l]{{}=\frac{2}{L}\frac{\Gamma(\Delta_\phi/2)^2}{\Gamma((\Delta_\phi-1)/2)^2},}\\
\mathmakebox[65.7169pt][r]{K_{\rm Sub}(\omA,1)}\mathmakebox[125.0723pt][l]{{}=\frac{\Delta_\phi(3-\Delta_\phi)}{L^2}K_{\rm Sub}(0,0).}
\end{gather}
Here $L=c/\omA$, and $\Delta_\phi$ is the boundary dimension of the exchanged scalar. The second equality follows from the Gamma-function recurrence in the boundary coefficient and is important: \textbf{the dipole must be evaluated at the oscillator frequency, not at zero frequency.} As explained in Ref.\cite{LW}, the connection coefficient $K_{\rm Sub}$ controls the radiative loss of a source as corrected by finite cavity reflection effects in AdS. So the above formula should be thought of as an AdS analogue of Larmor  formula for dipole radiation: in AdS, there is no energy loss as the radiation echoes against AdS boundary, but radiative effects due to such echoes nevertheless show up within binding energies (and in dual CFT anomalous dimensions).

Given the interesting physics involved, let us work this out in some detail. In the leading centroid frame the individual radii are $\vec r_1=(m_2/M)\vec r$ and $\vec r_2=-(m_1/M)\vec r$. The leading dipole kernel has the product of two factors $r/3$ from the regular radial solutions, and a factor of three from the spherical harmonic addition theorem. For $D=3$, denoting the angular-normalized scalar charges by $Q_a$ (so $Q_1Q_2=g$ and $Q_1/Q_2=m_1/m_2$ for the mass-proportional coupling in \S~\ref{sec:scalar}), the orbit-averaged dipole contribution is
\begin{equation}
 \frac{K_{\rm Sub}(\omA,1)}{6}\sum_{a=1}^2 Q_a^2\langle r_a^2\rangle_0
 +\frac{gK_{\rm Sub}(\omA,1)}{3}\langle\vec r_1\cdot\vec r_2\rangle_0 .
\end{equation}
The terms quadratic in a single charge describe one-body dressing due to dipole radiative effects. The cross term describes the interaction where the dipole radiation of one particle affects the other. The monopole, in turn, receives corrections from the radial mode and the worldline proper-time factors. Using the free virial relation $\langle v_a^2\rangle_0=\omA^2\langle r_a^2\rangle_0$, the four contributions at relative order $c^{-2}$, in units of $gK_{\rm Sub}(0,0)E_0/(\mu_mc^2)$, are
\begin{equation}
\begin{array}{c|cc}
 &\text{monopole}&\text{dipole}\\ \hline
 \text{cross}&(1-2\nu_m)\Delta_\phi(\Delta_\phi-3)/6
 &2\nu_m\Delta_\phi(\Delta_\phi-3)/6\\
 \text{self}&2\nu_m\Delta_\phi(\Delta_\phi-3)/6
 &-2\nu_m\Delta_\phi(\Delta_\phi-3)/6
\end{array}
\end{equation}
where $E_0$ is the rest-energy-subtracted free oscillator energy. In particular, the action-dependent self terms cancel, leaving a constant $K_{\rm Sub}(0,0)(Q_1^2+Q_2^2)/2$ to be included in the definition of the one-particle masses. The connected correction is
\begin{equation}
 \left.\delta E_{\rm reg}^{(1)}\right|_{D=3}
 =gK_{\rm Sub}(0,0)\left[1+\frac{\Delta_\phi(\Delta_\phi-3)}6\frac{E_0}{\mu_mc^2}\right].
\end{equation}
The first term is at half-PN order and the next at 1.5PN. Both the monopole and the dipole are necessary to obtain the mass-ratio-independent coefficient of $E_0$. At $D=5$ only the leading constant monopole is required; with the normalization $-g/r^{2 \DeltaZero}$ the connected energy is
\begin{equation}
 \left.\delta E_{\rm reg}^{(1)}\right|_{D=5}
 =-\frac{8g}{3L^3}\frac{\Gamma(\Delta_\phi/2)^2}{\Gamma((\Delta_\phi-3)/2)^2}.
\end{equation}
In particular there is no state dependence in this contribution through 2PN.  These expressions describe the connected energy at single scalar exchange; we have not  determined the response at higher exchange orders.

\subsection{Even D case : Potential and Radiative contributions }\label{sec:classical:eccentricEven}
To interpret the single-exchange scalar energies in even dimensions we apply the dimensional prescription of \S~\ref{sec:match:continuation} to the explicit scalar Hamiltonian. The first step is to combine the potential and radiative parts of the interaction before evaluating the finite energy. Their relative normalization is known from the bulk Green's function. The explicit Laurent expansion below gives through 2PN, including the finite shifts of the Wilson coefficients. At each of the following dimensions a different order of the local expansion first overlaps the radiative monopole.

In two spatial dimensions the leading potential itself requires special treatment. At fixed Newtonian-normalized $g$, the singular term $-g/r^{2 \DeltaZero}$ becomes a constant at $D=2$, and the radiative field cancels it. A nonzero two-dimensional scalar force is obtained instead by keeping the residue of the physical coupling fixed, $g_{2+\epsilon}=g_{\log}r_*^\epsilon/\epsilon$. The flat-space monopole Green's function is proportional to $r^{- 2 \DeltaZero}/[(2 \DeltaZero)\Omega_{D-1}]$, with $\Omega_{D-1}$ the area of the unit sphere. Keeping the physical charge product fixed therefore requires this pole in $g_D$. The two radial solutions then separately contain constant poles. Combining the Newtonian potential with Eq.~\eqref{eq:classical:regularorigin} before taking the limit gives
\begin{equation}
\begin{split}
 &\lim_{\epsilon\to0}\left[-\frac{g_{\log}}{\epsilon}\left(\frac{r_*}{r}\right)^\epsilon+U_{\rm reg}(0)\right]\\
 &\qquad=g_{\log}\left[\log\frac{r}{L}+\psi(\Delta_\phi/2)-\psi(1)\right],
\end{split}
\end{equation}
where $\psi(z)=\Gamma'(z)/\Gamma(z)$ in the digamma function and the regular potential is evaluated with $D=2+\epsilon$ and the same continued coupling.
The radial derivative of this potential gives the expected inverse-distance force. Notice also that the boundary condition determines the additive constant of the potential. At 1PN and 2PN the combined scalar Hamiltonian has additional poles, but their residues are precisely the two commutators in \S~\ref{sec:match:continuation} and can hence be dropped. After their canonical subtraction the logarithms must still be retained. The finite coefficient calculation is given below. This is a different continuation from merely setting $D=2$ in a fixed-$g$ interaction.

In four spatial dimensions the Newtonian potential is a genuine inverse-square interaction. It is the 1PN curvature term which first becomes a constant times a divergent coefficient. The radiative monopole enters at precisely this order and supplies the compensating pole. The combined finite interaction and the 2PN canonical subtraction are given in Eq.~\eqref{eq:classical:scalarD4finite} and the subsequent discussion.

In six spatial dimensions the radiative field first enters at 2PN. At that order only the constant part of the radiative monopole is needed; it cancels the constant pole of the $\mathscr C_{212}$ interaction. Its finite contribution contains $\log(L/r)$ and a boundary-dependent constant, given explicitly below. All other single-exchange coefficients are regular at this dimension. This example is the direct higher-dimensional analogue of the 1PN scalar monopole cancellation in $D=4$.

\phantomsection\label{app:match:scalar-even}
For scalar exchange we know the radiative contribution from the source-frame calculation. To combine it with the oscillator Hamiltonian it is useful to express its energy as an average of local functions of the oscillator position and momentum. The free orbit obeys
\begin{gather}
\mathmakebox[76.5032pt][r]{\omA^2\langle r^2\rangle_0}\mathmakebox[127.3313pt][l]{{}=E_0/\mu_m,}\\
\mathmakebox[76.5032pt][r]{\omA^4\langle r^4\rangle_0}\mathmakebox[127.3313pt][l]{{}=(3E_0^2-\omA^2J^2)/(2\mu_m^2),}\\
\mathmakebox[76.5032pt][r]{\omA^2\langle p^2r^2\rangle_0/\mu_m^2}\mathmakebox[127.3313pt][l]{{}=(E_0^2+\omA^2J^2)/(2\mu_m^2).}
\end{gather}

Using these relations in Eq.~\eqref{eq:classical:regularenergy}, one obtains a local interaction with the same classical first-order average:
\begin{equation}
\begin{split}
 U_{\rm reg}(0)\bigg[1&-\frac{\Delta_\phi((2\DeltaZero+2)-\Delta_\phi)}{4 \left(\DeltaZero + 1\right)}\frac{\omA^2r^2}{c^2}\\
 &-\frac{\Delta_\phi((2\DeltaZero+2)-\Delta_\phi)(\nu_m-1/2)}{4 \left(\DeltaZero + 1\right)}\frac{\omA^2r^2p^2}{\mu_m^2c^4}\\
 &+\frac{\Delta_\phi^2((2\DeltaZero+2)-\Delta_\phi)^2}{32 \left(\DeltaZero + 1\right) \left(\DeltaZero + 2\right)}\frac{\omA^4r^4}{c^4}\bigg].
\end{split}
\end{equation}
At even $D$ the radial powers in this expression coincide with those of the potential Hamiltonian. At $D=4$ the constant, $p^2$ and $r^2$ structures at 1PN and 2PN are those multiplying $\mathscr C_{111}$, $\mathscr C_{211}$ and $\mathscr C_{212}$. At $D=6$ the constant at 2PN is the structure multiplying $\mathscr C_{212}$. At fixed normalized coupling in $D=2$, $U_{\rm reg}(0)=g$ and the radiative field shifts the coefficients by
\begin{equation}
\begin{split}
 \delta\mathscr C_{010}&=1,\qquad \delta\mathscr C_{111}=-\frac{\Delta_\phi(2-\Delta_\phi)}4,\\
 \delta\mathscr C_{211}&=-\frac{\Delta_\phi(2-\Delta_\phi)(\nu_m-1/2)}4,\qquad
 \delta\mathscr C_{212}=\frac{\Delta_\phi^2(2-\Delta_\phi)^2}{64}.
\end{split}
\end{equation}
In $D=4,6$ the shifts of the constant terms are the finite parts of the continued regular interaction. With $D=D_0+\epsilon$ and $g_D=g_{D_0}r_*^\epsilon$, they are
\begin{equation}
\begin{split}
 D_0=4:\quad \delta\mathscr C_{111}&=\operatorname{FP}_{D=4}\frac{L^2U_{\rm reg}(0)}{g_4},\\
 \delta\mathscr C_{212}&=-\operatorname{FP}_{D=4}\left[\frac{L^2U_{\rm reg}(0)}{g_4}\frac{\Delta_\phi((2\DeltaZero+2)-\Delta_\phi)}{4 \left(\DeltaZero + 1\right)}\right],\\
 D_0=6:\quad \delta\mathscr C_{212}&=\operatorname{FP}_{D=6}\frac{L^4U_{\rm reg}(0)}{g_6}.
\end{split}
\end{equation}
At $D=4$ the finite shift of the sum $\mathscr C_{211}+\mathscr C_{212}$ has been assigned to $\mathscr C_{212}$ using the oscillator virial relation. This assignment is a canonical choice at single exchange. In addition to these constant shifts, the logarithms from the singular field must be retained.

The Laurent expansion of Eq.~\eqref{eq:classical:regularorigin} supplies these finite parts. For $D_0=2k$, $k=2,3$, one obtains
\begin{equation}
\begin{split}
 \frac{L^{2k-2}U_{\rm reg}(0)}{g_{2k}}
 ={}&-\frac{2(-1)^k\Gamma(\Delta_\phi/2)^2}{(k-1)!(k-2)!\Gamma(1+\Delta_\phi/2-k)^2}\\
 &\times\left[\frac1\epsilon+\log\frac{r_*}{L}+\psi(1+\Delta_\phi/2-k)
 -\frac{\psi(k)+\psi(k-1)}2+O(\epsilon)\right].
\end{split}
\end{equation}
The finite part for the curvature correction in $D=4$ is obtained by expanding its explicit polynomial factor in the previous display through first order in $\epsilon$ before multiplying. These expressions can be continued to isolated values of $\Delta_\phi$ where individual Gamma functions have poles. We now apply the prescription at each even dimension relevant through 2PN.

\paragraph{Two spatial dimensions.} At fixed Newtonian-normalized coupling, the potential and radiative classical spectra cancel through 2PN. To obtain a nonzero scalar force we instead keep the residue of the physical coupling fixed, $g_{2+\epsilon}=g_{\log}r_*^\epsilon/\epsilon$. The expansion of Eq.~\eqref{eq:classical:regularorigin} gives
\begin{equation}
 U_{\rm reg}(0)=g_{\log}\left[\frac1\epsilon+\log\frac{r_*}{L}+\psi(\Delta_\phi/2)-\psi(1)+O(\epsilon)\right].
\end{equation}
Combining this with $-g_{2+\epsilon}/r^\epsilon$ produces the finite logarithmic Newtonian potential. At higher PN orders the finite local contribution is obtained by multiplying this expansion by the explicit momentum and curvature terms above, retaining their first derivatives with respect to $\epsilon$ at fixed target dimension (equivalently $\tfrac12\partial_{\DeltaZero}$). The logarithms from the continued singular potential must be retained as well.

After cancellation of the constant Newtonian pole, the remaining scalar pole through 2PN in the combined Hamiltonian is
\begin{equation}
\begin{split}
 H_{\rm pole}=\frac{g_{\log}}{\epsilon}\bigg[&\frac{1-\nu_m}{4c^2}\left(\frac{p^2}{\mu_m^2}-\omA^2r^2\right)\\
 &+\frac{\nu_m^2+2\nu_m-1}{16c^4}\left(\frac{p^4}{\mu_m^4}-\omA^4r^4\right)\bigg].
\end{split}
\end{equation}

Both differences in this residue are the total time derivatives exhibited in \S~\ref{sec:match:continuation}. The first-order spectrum is finite, with logarithms remaining from the dimensional continuation of the radial powers.

\paragraph{Four spatial dimensions.} The radiative monopole first contributes at 1PN and cancels the constant pole multiplying $\mathscr C_{111}$. Adding the finite parts from the two field solutions gives the following contribution to the 1PN interaction:
\begin{equation}\label{eq:classical:scalarD4finite}
\begin{split}
 \frac{g_4}{L^2}\bigg[\frac{\nu_m-\Delta_\phi+2}{2}
 +\frac{(\Delta_\phi-2)^2}{2}\bigg(&\log\frac{L}{r}-\psi(\Delta_\phi/2-1)\\
 &+\frac{\psi(2)+\psi(1)}2\bigg)\bigg].
\end{split}
\end{equation}

The scale $r_*$ has cancelled between the two solutions, and the logarithm measures the orbital separation relative to the AdS radius. The Newtonian near-zone expansion cannot by itself determine this boundary-dependent length. The other 1PN term, proportional to $\mathscr C_{110}$, is finite and is included in the same energy calculation. At 2PN the combined scalar pole is
\begin{equation}
 H_{\rm pole}=\frac{g_4\omA^2(\Delta_\phi-2)^2(\nu_m-1)}{8c^4\epsilon}
 \left(\frac{p^2}{\mu_m^2}-\omA^2r^2\right),\qquad D=4+\epsilon.
\end{equation}

This is again proportional to a free Hamiltonian bracket. Its subtraction leaves the finite logarithms and the finite shifts of the 2PN coefficients.

\paragraph{Six spatial dimensions.} Only the leading radiative monopole contributes through 2PN. Its pole cancels the constant 2PN singular pole in $\mathscr C_{212}$. The finite contribution to the Hamiltonian is
\begin{equation}
 \frac{g_6}{L^4}\left[\operatorname{FP}_{D=6}\mathscr C_{212}
 +\operatorname{Res}_{D=6}\mathscr C_{212}\left(\log\frac{L}{r}-\psi(\Delta_\phi/2-2)
 +\frac{\psi(3)+\psi(2)}{2}\right)\right],
\end{equation}
where the residue and finite part are given in Eq.~\eqref{eq:match:scalar-laurent6}. The other potential coefficients are regular at this dimension and enter the energy in the usual way.

The same procedure can be carried out directly at the level of the anomalous dimensions. At each of these even dimensions the classical single-exchange result follows from
\begin{equation}
 \hbar\omA\gamma_{n,j}^{(1)}\ \longrightarrow\
 \operatorname{FP}_{D=D_0}\left[\delta E_{\rm sing}^{(1)}(I_r,J;D)+\delta E_{\rm reg}^{(1)}(I_r,J;D)\right],
\end{equation}

The singular energy is given by Eq.~\eqref{eq:classical:sourceaverage} or by the single-exchange part of Eq.~(1.15) of Supplementary Note~2. The radiative energy is obtained from the same source-frame average, with both energies continued using the same coupling. We use $I_r\simeq\hbar n$ and $J\simeq\hbar j$ in this classical comparison. The equality of the circular spectra at general dimension and the equal-mass radial coefficients of \S~\ref{sec:match:representations} implies equality of their jointly continued Laurent limits. Thus the scalar calculation provides a comparison which includes the boundary condition, beyond the matching of the ordinary PN coefficients.

\subsection{non-linear exchange and action--energy reversion}\label{sec:classical:non-linear}\label{sec:match:non-linear-dim}
Let us now consider the terms in the energy which are quadratic and cubic in $g$. In this subsection we calculate the contribution from the local PN Hamiltonian. A complete non-linear boundary-dependent spectrum in dimensions where the radiative field contributes would require additional information about that field at higher exchange order. We will ignore non-linear radiative corrections in this work along with the regularisation issues they bring.

There are two different ways in which potential terms can arise. For instance, in calculating the coefficient of $g^2$ in the circular energy, we must include the term in the Hamiltonian which is explicitly proportional to $g^2$. In addition, the first-order force displaces the circular orbit by an amount of order $g$, so that its radius has the expansion $r_{\rm circ}(g)=r_{\rm circ}(0)+O(g)$. Substituting the displaced radius in both the free Hamiltonian and the first-order potential gives further terms of order $g^2$. The latter contribution is determined entirely by the lower-order Hamiltonian. It would be present even if we retained only the Newtonian Hamiltonian of two particles in a harmonic potential interacting via $-g/r^{2 \DeltaZero}$. In this simple example there are no independent non-linear interaction terms in the Hamiltonian, but there are non-linear terms in the energy of the interacting circular orbit at fixed $J$. We use exchange order to count powers of $g$ in the spectrum; repeated action of an interaction can generate such terms even when the mediating field is free.

For eccentric orbits the interaction changes the entire radial trajectory. We first solve the energy shell at fixed $E,J$, expand the radial momentum in powers of $g$, and integrate it over the free radial contour. We then invert the resulting radial action at fixed $I_r,J$. The quadratic and cubic terms receive contributions both from the lower-order terms in the energy shell and from varying the energy argument of the lower-order actions. Supplementary Note~2 gives the explicit reversion through triple exchange and the resulting energies at finite eccentricity; Supplementary Note~3 gives the near-circular quantum spectrum.

A useful check of the non-linear calculation is the Newtonian oscillator with an inverse-square interaction, obtained at $D=4$. The radial shell is that of the free oscillator with $J^2$ replaced by $J^2-2\mu_m g$. On the stable branch $J^2>2\mu_m g$, its exact action--energy relation and expansion are
\begin{equation}
\begin{split}
 E(I_r,J)&=\omA\left(2I_r+\sqrt{J^2-2\mu_m g}\right),\\
 \delta E&=-\omA\left(\frac{\mu_m g}{J}+\frac{\mu_m^2g^2}{2J^3}+\frac{\mu_m^3g^3}{2J^5}\right)+O(g^4).
\end{split}
\end{equation}
The non-linear shifts are independent of the radial action in this example. In particular the quadratic and cubic Newtonian coefficients below reduce to $1/2$ at $D=4$. This is a check of the local Newtonian Hamiltonian; the higher-PN terms at this dimension require the prescription in \S~\ref{sec:match:dimensions}.

For illustration, let us give the results for the circular orbit. We use $r_c^2=J/(\mu_m\omA)$ and $x=\omA J/(\mu_m c^2)$, the free oscillator radius squared and the dimensionless PN parameter for a circular orbit, respectively. At exchange order $b$, the Newtonian circular energy scale is $g^b/[r_c^{b(2 \DeltaZero)}(\omA J)^{b-1}]$. In the expressions below, $[x^a]$ extracts the coefficient of $x^a$ in the energy shift after dividing out this scale (with a minus sign). This normalization remains useful when the Newtonian coefficient vanishes. These are the general-dimensional integer-PN results of the local Hamiltonian. In exceptional dimensions one must use the dimensional prescription of \S~\ref{sec:match:dimensions}; the explicit radiative-response comparison there is at single exchange, and does not yet establish the non-linear completion.

At double exchange the coefficients at Newtonian, 1PN and 2PN order are respectively

\begin{equation}\begin{split}
[x^0]\left[-\frac{r_c^{4\DeltaZero}(\omA J)}{g^2}\delta E^{(2)}(0,J)\right]&=\frac{\DeltaZero^{2}}{2}.\end{split}\label{main:eq:DelaunayCircle2PN0}\end{equation}
\begin{equation}\begin{split}
[x^1]\left[-\frac{r_c^{4\DeltaZero}(\omA J)}{g^2}\delta E^{(2)}(0,J)\right]&=-\mathscr C_{110}\DeltaZero(\DeltaZero+1)
-\mathscr C_{111}\DeltaZero(\DeltaZero-1)-\mathscr C_{120}.\end{split}\label{main:eq:DelaunayCircle2PN1}\end{equation}
\begin{equation}\begin{split}
[x^2]\left[-\frac{r_c^{4\DeltaZero}(\omA J)}{g^2}\delta E^{(2)}(0,J)\right]&={\mathscr C_{110}}^2\frac{(\DeltaZero+1)^2}{2}
\\ &\quad+\mathscr C_{110}\mathscr C_{111}(\DeltaZero-1)(\DeltaZero+1)
+{\mathscr C_{111}}^2\frac{\left(\DeltaZero - 1\right)^{2}}{2}\\
&-\mathscr C_{210}(\DeltaZero \left(\DeltaZero + 2\right))-\mathscr C_{211}\DeltaZero^2
-\mathscr C_{212}(\DeltaZero \left(\DeltaZero - 2\right))\\
&-\mathscr C_{220}-\mathscr C_{221}.\end{split}\label{main:eq:DelaunayCircle2PN2}\end{equation}

The first coefficient in Eq.~\eqref{main:eq:DelaunayCircle2PN0} depends only on $\DeltaZero$, as it comes entirely from the repeated action of the Newtonian potential. One can see this directly by considering the Newtonian circular energy at fixed $J$. In the notation of \S~\ref{sec:classical:circular} we have $F_0=J^2/(2\mu_mr^2)+\mu_m\omA^2r^2/2$ and $F_1=-r^{- 2 \DeltaZero}$. Extremizing $F_0+gF_1$ gives the displacement $\delta r=-gF_1'(r_c)/F_0''(r_c)+O(g^2)$. Since $F_0''(r_c)=4\mu_m\omA^2$, the energy shift at double exchange at Newtonian order is
\begin{equation}
\begin{split}
\left.\delta E^{(2)}(0,J)\right|_{\rm N}
&=\frac12F_0''(r_c)(\delta r)^2+gF_1'(r_c)\delta r\\
&=-\frac{g^2[F_1'(r_c)]^2}{2F_0''(r_c)}
=-\frac{g^2}{r_c^{4\DeltaZero}\omA J}\frac{\DeltaZero^{2}}{2}.
\end{split}
\end{equation}
This gives precisely the coefficient above without any explicit quadratic term in the Newtonian Hamiltonian. Let us extend the same calculation to 1PN. At fixed $J$ the circular Hamiltonian is $F_0+gF_1+g^2F_2+O(g^3)$, where through 1PN
\begin{equation}
\begin{split}
F_1(r,J)&=-r^{- 2 \DeltaZero}+\frac{1}{c^2}\left[
\mathscr C_{110}\frac{J^2}{\mu_m^2}r^{- 2 \left(\DeltaZero + 1\right)}
+\mathscr C_{111}\omA^2r^{- 2 \left(\DeltaZero - 1\right)}\right],\\
F_2(r,J)&=\frac{\mathscr C_{120}}{\mu_m c^2}r^{-4\DeltaZero}.
\end{split}
\end{equation}
There is no change in the free circular radius or in $F_0''(r_c)$ at 1PN in the oscillator gauge. The first-order displacement is still $-gF_1'(r_c)/F_0''(r_c)$, but it now includes a 1PN contribution. Keeping the explicit quadratic term as well, the quadratic energy is $g^2[F_2(r_c)-F_1'(r_c)^2/(2F_0''(r_c))]$. In particular,
\begin{equation}
F_1'(r_c)=r_c^{- 2 \DeltaZero - 1}\left[2\DeltaZero-x\bigl((2\DeltaZero+2)\mathscr C_{110}
+(2 \left(\DeltaZero - 1\right))\mathscr C_{111}\bigr)\right]+O(c^{-4}),
\end{equation}
which gives the following part of the energy at 1PN:
\begin{equation}
\begin{split}
\left.\delta E^{(2)}(0,J)\right|_{\rm 1PN}
={}&\frac{g^2}{\mu_mc^2r_c^{4\DeltaZero}}\left[\mathscr C_{120}
+\DeltaZero\left((\DeltaZero+1)\mathscr C_{110}+ \left(\DeltaZero - 1\right)\mathscr C_{111}\right)\right].
\end{split}
\end{equation}
This agrees with Eq.~\eqref{main:eq:DelaunayCircle2PN1} with the normalization of the circular coefficients defined above. The terms involving $\mathscr C_{110}$ and $\mathscr C_{111}$ in Eq.~\eqref{main:eq:DelaunayCircle2PN1} involve one Newtonian and one 1PN interaction, while the term involving $\mathscr C_{120}$ comes from the explicit quadratic interaction in the 1PN Hamiltonian. At 2PN there are also terms involving two 1PN single-exchange interactions, terms involving one Newtonian and one 2PN single-exchange interaction, and terms from the explicit $g^2$ part of the 2PN Hamiltonian. Thus even if we have only determined the single-exchange Hamiltonian from the CFT, we have already determined all the terms in these coefficients except those involving the independent quadratic Hamiltonian coefficients. In the scalar example the latter coefficients are known independently from the bulk calculation of \S~\ref{sec:scalar}.

At triple exchange, the same extremization gives a compact expression for the energy in terms of the interactions already used at quadratic order. Write the fixed-$J$ Hamiltonian as $F_0+gF_1+g^2F_2+g^3F_3+O(g^4)$, where $F_b$ is the coefficient at order $g^b$ in Eq.~\eqref{eq:intro:ansatz} with $p^2=J^2/r^2$. Using the first-order displacement and the stationarity condition for $F_0$, we obtain
\begin{equation}
 \delta E^{(3)}(0,J)=g^3\left[F_3-\frac{F_1'F_2'}{F_0''}
 +\frac{(F_1')^2F_1''}{2(F_0'')^2}
 -\frac{F_0^{\prime\prime\prime}(F_1')^3}{6(F_0'')^3}\right]_{r_c}.
\end{equation}
The terms involving the second-order displacement cancel because $F_0''\delta r+gF_1'=O(g^2)$. The first term is the independent cubic interaction, the second involves one linear and one quadratic interaction, and the last two depend on the linear interaction alone. Expanding this expression through 2PN gives the following coefficients for the circular orbit.

\begin{equation}\begin{split}
[x^0]\left[-\frac{r_c^{6\DeltaZero}(\omA J)^{2}}{g^3}\delta E^{(3)}(0,J)\right]&=\frac{\DeltaZero^{4}}{2}.\end{split}\label{main:eq:DelaunayCircle3PN0}\end{equation}
\begin{equation}\begin{split}
[x^1]\left[-\frac{r_c^{6\DeltaZero}(\omA J)^{2}}{g^3}\delta E^{(3)}(0,J)\right]&=-\mathscr C_{110}\frac{\DeltaZero^{2} \left(\DeltaZero + 1\right) \left(3 \DeltaZero + 1\right)}{2}
-\mathscr C_{111}\frac{\DeltaZero^{2} \left(\DeltaZero - 1\right) \left(3 \DeltaZero - 1\right)}{2}\\
&-\mathscr C_{120}(2 \DeltaZero^{2}).\end{split}\label{main:eq:DelaunayCircle3PN1}\end{equation}
\begin{equation}\begin{split}
[x^2]\left[-\frac{r_c^{6\DeltaZero}(\omA J)^{2}}{g^3}\delta E^{(3)}(0,J)\right]&={\mathscr C_{110}}^2\frac{\DeltaZero \left(\DeltaZero + 1\right)^{2} \left(3 \DeltaZero + 2\right)}{2}
\\ &\quad+3\mathscr C_{110}\mathscr C_{111}\DeltaZero^2(\DeltaZero-1)(\DeltaZero+1)\\
&+\mathscr C_{110}\mathscr C_{120}(2 \DeltaZero \left(\DeltaZero + 1\right))
+{\mathscr C_{111}}^2\frac{\DeltaZero \left(\DeltaZero - 1\right)^{2} \left(3 \DeltaZero - 2\right)}{2}\\
&+\mathscr C_{111}\mathscr C_{120}(2 \DeltaZero \left(\DeltaZero - 1\right))
-\mathscr C_{210}\frac{\DeltaZero^{2} \left(\DeltaZero + 2\right) \left(3 \DeltaZero + 2\right)}{2}\\
&-\mathscr C_{211}\frac{3 \DeltaZero^{4}}{2}
-\mathscr C_{212}\frac{\DeltaZero^{2} \left(\DeltaZero - 2\right) \left(3 \DeltaZero - 2\right)}{2}\\
&-\mathscr C_{220}(\DeltaZero \left(2 \DeltaZero + 1\right))
-\mathscr C_{221}(\DeltaZero \left(2 \DeltaZero - 1\right))-\mathscr C_{230}.\end{split}\label{main:eq:DelaunayCircle3PN2}\end{equation}

Notice that the Newtonian result at triple exchange again involves no parameter other than the normalization of the Newtonian potential. At 1PN, in addition to iterations of the linear 1PN interaction, there are iterations involving the quadratic coefficient $\mathscr C_{120}$. At 2PN there is a term involving the cubic Hamiltonian coefficient $\mathscr C_{230}$, as well as terms involving the quadratic coefficients and the products of lower-order coefficients. The structure of the PN expansion is such that each additional explicit power of $g$ in the interaction Hamiltonian comes with an additional suppression by $1/c^2$ (with the appropriate powers of radius and mass). On the other hand, arbitrarily high powers of $g$ in the energy can arise from repeated action of the Newtonian interaction, without any relativistic suppression. It is for this reason that one needs to distinguish the PN order of a contribution from its exchange order when studying these results.

Although we have displayed the circular results here, the same coefficients of the Hamiltonian also determine the non-linear energies for eccentric orbits. The dependence on the eccentricity becomes more involved: for instance, the second-order terms involve periods with higher inverse powers of the free radial momentum, and reversion introduces derivatives of the first-order periods. These are the functions evaluated in Supplementary Note~2. Expanding in the radial action gives the classical near-circular spectrum. In Supplementary Note~3 we also give the full quantum radial polynomials through inverse-spin order three, at each PN order and at single, double and triple exchange. Their highest radial powers give the classical action derivatives. In particular, changing the nature of the exchanged field while retaining the same Hamiltonian basis changes the values of the $\mathscr C_{\alpha_1\alpha_2\alpha_3}$, but not the functions of the actions multiplying their products.

From the CFT perspective, the terms involving only the single-exchange coefficients give a part of the higher-exchange anomalous dimensions that can be obtained once the single-exchange data have been matched. The remaining terms require knowledge of the coefficients of the quadratic and cubic interactions in the Hamiltonian. For scalar exchange we have that information from the bulk calculation; for a general exchanged operator the determination of such independent higher-exchange coefficients is a further matching problem. 

The freedom to choose canonical variables at exceptional dimension has an additional implication for the non-linear calculation. For a Hamiltonian $H_0+gV_1+g^2V_2+O(g^3)$, a canonical transformation generated by $gS$ acts as $\exp([\,\cdot\,,gS]_{\rm PB})$. The first two interaction terms become
\begin{equation}
\begin{split}
 V_1'&=V_1+[H_0,S]_{\rm PB},\\
 V_2'&=V_2+[V_1,S]_{\rm PB}+\tfrac12[[H_0,S]_{\rm PB},S]_{\rm PB}.
\end{split}
\end{equation}
\phantomsection\label{app:match:non-linear}
The removal of a pole by a canonical transformation at single exchange also affects higher orders in the interaction. A quantum transformation generated by a Hermitian $\widehat F$ changes the Hamiltonian according to
\begin{equation}
 e^{-\compi\widehat F/\hbar}\widehat H e^{\compi\widehat F/\hbar}
 =\widehat H+\frac{\compi}{\hbar}[\widehat H,\widehat F]+\cdots.
\end{equation}

The first-order average of the added bracket vanishes, but the quadratic interaction also changes. The energy at fixed actions is invariant under the complete transformation. The transformation used to remove a redundant single-exchange term also acts on the Newtonian interaction. The quantum version of the same canonical identity makes this particularly transparent. For example, at $D=4$ the Newtonian interaction is $-g_4/r^2$. The dilation generator satisfies
\begin{equation}
 \frac{\compi}{\hbar}[\widehat H_0-g_4/r^2,\widehat{\mathcal D}]
 =\frac{\widehat p^2}{\mu_m}-\mu_m\omA^2r^2-\frac{2g_4}{r^2}.
\end{equation}
Thus removing a redundant term at single exchange necessarily changes the double-exchange potential. In particular a transformation generated by $tg_4\omA^2\widehat{\mathcal D}/(\mu_mc^4)$, where $t$ is a dimensionless parameter, changes $\mathscr C_{211}$ by $t$, $\mathscr C_{212}$ by $-t$, and $\mathscr C_{221}$ by $-2t$. The first two changes cancel in every first-order orbit average; the third is required for the invariance of the spectrum at the next exchange order. At $D=2$ the canonical transformation begins at 1PN and its iterated commutators also contribute through 2PN. In the scalar example there are also higher-exchange poles in Eq.~\eqref{eq:scalar:C2b}; in particular at $D=4$,
\begin{equation}
 \mathop{\rm Res}_{D=4}\mathscr C_{221}=\frac{(\Delta_\phi-2)^2(\nu_m-1)}4,
 \qquad
 \mathop{\rm Res}_{D=4}\mathscr C_{230}=\frac{\nu_m}{2}.
\end{equation}

The radiative response must be included in the higher-order interaction and its iterations to determine the physical spectrum in these dimensions. In $D=2$ the powers of the physical logarithmic coupling must be continued along with the radial factors. The non-linear formulas above give the local integer-PN spectrum in the specified canonical gauge. It is in this common canonical convention that the lower-order iterations must be subtracted from future multi-exchange CFT data.

We give the finite-eccentricity expressions through double and triple exchange in Supplementary Note~2. Their circular limits and the complete fixed-radial-level quantum expansion are given in Supplementary Note~3.In what follows we will discuss how the higher-order terms arise and display some of the resulting coefficients for circular motion. These are useful for understanding how much of the non-linear spectral information is already encoded in the lower-order terms of the Hamiltonian.

\section{Quantum corrections: perturbation theory in the oscillator gauge}\label{sec:quantum}
In this section, we will treat the bulk PN Hamiltonian as a genuine quantum Hamiltonian 
and then study its spectrum in perturbation theory. As a prelude to the full quantum discussion, we will begin by recasting some of the classical results of the last subsection into a semi-classical avatar: this is old quantum mechanics in the style of Bohr-Sommerfeld that already goes quite a way before we do genuine quantisation. 

\subsection{The classical information carried by the radial CFT families}
The significance of the dependence of the classical energy on $I_r$ becomes particularly clear when one quantizes the actions. At leading semiclassical order the angular momentum $J$ is related to the spin of the double-twist primary by $J\simeq\hbar j$, while the radial action is related to the radial level by $I_r\simeq\hbar n$. The precise relations also contain shifts of order $\hbar$ associated with the quantization of the oscillator; these shifts must be accounted for in comparing the subleading terms in the semiclassical expansion. In particular, the free oscillator and the free CFT double-twist spectrum differ only by the zero-point terms which are already included in the single-particle dimensions.

There are two semiclassical limits of interest here. If we want to describe a classical orbit with finite eccentricity, we should hold both actions fixed as $\hbar\to0$, so that both $j$ and $n$ become large. In contrast, suppose we are interested in the anomalous dimensions of a family of double-twist primaries at a given radial level $n$ as we take the spin to be large. The ratio $I_r/J$ is then of order $n/j$ (up to the order-$\hbar$ shifts), and the corresponding classical orbit approaches a circular orbit. In this limit we can substitute the quantized radial action into the expansion of the Delaunay energy in Eq.~\eqref{eq:classical:derivs}. For example, the term in the classical interaction energy linear in $I_r$ gives a contribution proportional to $\hbar n$ times the interaction correction to the radial frequency. The term quadratic in $I_r$ gives a contribution proportional to $\hbar^2n^2$ times the second derivative of the interaction energy. Dividing the interaction energy by $\hbar\omA$ converts these terms to corrections to the conformal dimensions. Thus the part obtained by substituting the leading semiclassical actions can be displayed as
\begin{equation}
\begin{split}
\left.\frac{\delta E(I_r,J)}{\hbar\omA}\right|_{I_r=\hbar n,\,J=\hbar j}
={}&\frac{\delta E(0,\hbar j)}{\hbar\omA}
+\frac{n}{\omA}\left.\partial_{I_r}\delta E\right|_{0,\hbar j}\\
&+\frac{\hbar n^2}{2\omA}\left.\partial_{I_r}^2\delta E\right|_{0,\hbar j}+\cdots .
\end{split}
\end{equation}
Here $\delta E$ denotes the interaction-dependent part of the Delaunay energy. This expression gives the classical origin of the highest-degree radial terms in the quantum anomalous dimension.

Even for a fixed radial excitation, the quantum state has a spread in the radial coordinate. In addition to the classical action dependence, its energy contains corrections from the quantization of the actions and from the matrix elements of the interaction in oscillator states. These corrections are important in extracting the Hamiltonian from the CFT data at fixed $n$. The classical calculation is particularly useful in determining the highest powers of $n$ in the fixed-radial-level expansion.

To explain this, consider the inverse-spin expansion of a given contribution to the anomalous dimension. It is convenient to expand at fixed radial level in inverse powers of $j+\DeltaZero$, using $J=\hbar(j+\DeltaZero)$ as the shifted angular action for this expansion. The coefficient $f_k(n)$ multiplying $(j+\DeltaZero)^{-k}$ is a polynomial of degree at most $k$ in the radial level (after extracting the overall spin and coupling dependence of the contribution). The part of this coefficient proportional to $n^k$ can be isolated by taking $\lim_{n\to\infty}f_k(n)/n^k$. It does not involve taking the large-$n$ limit of the anomalous dimension before expanding in inverse spin. The distinction is important: when $n$ is comparable to $j$, the terms at successive inverse-spin orders with the highest powers of $n$ can all be comparable in size. To describe this limit one must retain the dependence on the ratio of the two actions, as in the finite-eccentricity calculation.

The highest-degree radial coefficients thus follow from the Delaunay energy, including its finite-eccentricity continuation. The lower-degree terms require the quantum oscillator calculation.

\subsection{The free radial oscillator and its normalized wavefunctions}\label{sec:quantum:free}
The classical action dependence does not give the complete anomalous dimension at finite spin. Even in the lowest radial state at large spin, the radial wavefunction has a finite spread about the circular radius, so that $\langle r^{- 2 \DeltaZero}\rangle$ need not equal $r_c^{- 2 \DeltaZero}$. Radial excitations change the wavefunction further. These effects also allow us to test the interaction at finite spin, when a classical orbital interpretation may not be appropriate.

In the oscillator gauge the relativistic free relative Hamiltonian retains the harmonic-oscillator spectrum. We can therefore use the free oscillator eigenfunctions, expanding in both $g$ and $1/c^2$. For instance, the matrix elements of the 1PN interaction linear in $g$ and the Newtonian interaction together contribute at order $g^2$. We illustrate this perturbation theory below. Supplementary Note~3 gives the general matrix elements, and the same note collects the explicit radial polynomials through 2PN and third inverse-spin order.

Let us first consider the quantum mechanics of the relative coordinate in the absence of the interaction. Since the Hamiltonian is invariant under rotations in the $D$ spatial dimensions, we can choose the wavefunction to be a product of a radial function $R_{n,j}(r)$ and a spherical harmonic $Y_{j,\alpha}(\Omega)$ on $S^{2 \DeltaZero + 1}$. Here $\Omega$ denotes the angular coordinates of the relative position and $\alpha$ labels the states within the spin-$j$ representation. We suppress $\alpha$ in $|n,j\rangle$ because the rotationally invariant Hamiltonian acts identically on each such state. Denote the free relative Hamiltonian by $\widehat H_0$ and its energy eigenvalue in the state $|n,j\rangle$ by $E^{(0)}_{n,j}$. The eigenvalue of the angular Laplacian is $-j(j+2\DeltaZero)$, so that the equation for the radial wavefunction is
\begin{equation}
\left[-\frac{\hbar^2}{2\mu_m}\left(\frac{d^2}{dr^2}
 +\frac{2 \DeltaZero + 1}{r}\frac{d}{dr}-\frac{j(j+2\DeltaZero)}{r^2}\right)
 +\frac12\mu_m\omA^2r^2\right]R_{n,j}(r)
 =E^{(0)}_{n,j}R_{n,j}(r).
\end{equation}
The two terms in the effective radial potential are the centrifugal term and the confining potential due to the curvature of the background. For large $j$, the minimum of this potential is close to the radius of the classical circular orbit. The radial kinetic term also contributes to the energy of the lowest quantum radial state. To find the wavefunction we measure the radial distance in units of the free oscillator length. The resulting dimensionless variable is
\begin{equation}
 \xi=\frac{\mu_m\omA r^2}{\hbar}.
\end{equation}
Factoring out the regular behavior at the origin and the Gaussian falloff at infinity, we write $R_{n,j}(r)\propto r^je^{-\xi/2}y(\xi)$. The resulting equation is of confluent hypergeometric type. Denoting derivatives with respect to $\xi$ by primes, we obtain
\begin{equation}
 \xi y''+(j+\DeltaZero+1-\xi)y'+\frac12\left(\frac{E^{(0)}_{n,j}}{\hbar\omA}-j-\DeltaZero-1\right)y=0.
\end{equation}
The solution regular at the origin grows exponentially at large $\xi$ unless the hypergeometric series terminates. Requiring it to terminate at degree $n$ gives the spectrum of the free oscillator:

\begin{equation}\label{eq:quant:free}
\widehat H_0|n,j\rangle=\hbar\omA\left(2n+j+(\DeltaZero + 1)\right)|n,j\rangle.
\end{equation}
The relative oscillator contributes a zero-point energy $(\DeltaZero+1)\hbar\omA$. In the free Newtonian two-particle description the centroid contributes another $(\DeltaZero+1)\hbar\omA$ in its ground state. Together these account for the two $(\DeltaZero+1)$ terms in the heavy-mass expansions of $\Delta_1$ and $\Delta_2$; exciting the centroid produces descendants. Beyond Newtonian order we use the exact free one-particle energies given by Eq.~\eqref{eq:intro:mass}. Our matching uses interaction-dependent energy differences, so these state-independent free offsets cancel.

The spacing between successive radial states of a given spin is $2\hbar\omA$. This is the quantum counterpart of the radial frequency $2\omA$ of the classical free oscillator. Recall that the free double-twist dimensions are $\Delta_1+\Delta_2+2n+j$. The oscillator therefore reproduces precisely the dependence on $n$ and $j$ of the free CFT spectrum; the additive, state-independent part of the energy is fixed by the constituent dimensions and does not enter the anomalous dimensions. Although there are degeneracies in the free oscillator spectrum between states of different spins, the perturbation is a rotational scalar. It has no matrix elements between these different angular representations and acts identically on the states labeled by $\alpha$ within a given representation. Hence the radial perturbation problem at fixed $j$ is nondegenerate.

With the spherical harmonics normalized to unity, the normalization of the wavefunction is fixed by $\int_0^\infty dr\,r^{2 \DeltaZero + 1}|R_{n,j}(r)|^2=1$. Using the orthogonality of the associated Laguerre polynomials, or equivalently of the terminating hypergeometric functions, we obtain

\begin{equation}\label{eq:quant:wf}
R_{n,j}(r)=\left[\frac{2(\mu_m\omA/\hbar)^{j+\DeltaZero+1}\Gamma(n+j+\DeltaZero+1)}{n!\Gamma(j+\DeltaZero+1)^2}\right]^{1/2}
 r^j e^{-\xi/2}\,{}_1F_1(-n;j+\DeltaZero+1;\xi).
\end{equation}

The interaction Hamiltonian contains several different powers of the relative radius. It is useful to calculate their matrix elements together by considering an arbitrary power $r^{2q}$. For a diagonal matrix element we write $\langle F\rangle_n=\langle n,j|F|n,j\rangle$, with the spin held fixed. Substituting the radial wavefunctions, the matrix element of $r^{2q}$ reduces to an integral of two polynomials with weight $\xi^{j+\DeltaZero+1+q-1}e^{-\xi}$. In particular, the polynomials for the two lowest radial levels are $1$ and $1-\xi/(j+\DeltaZero+1)$. Inserting these into the radial integral and using $\Gamma(z+1)=z\Gamma(z)$, we obtain
\begin{equation}
\begin{split}
 \langle r^{2q}\rangle_0&=\left(\frac{\hbar}{\mu_m\omA}\right)^q
 \frac{\Gamma(j+\DeltaZero+1+q)}{\Gamma(j+\DeltaZero+1)},\\
 \langle r^{2q}\rangle_1&=\langle r^{2q}\rangle_0
 \left[1+\frac{q(q+1)}{j+\DeltaZero+1}\right].
\end{split}
\end{equation}
These expressions are exact whenever the radial integrals converge. Since the regular wavefunctions behave as $r^j$ near the origin, the integrand of the moment behaves as $r^{2(j+\DeltaZero+1)-1+2q}$. The condition for convergence is therefore $j+\DeltaZero+1+q>0$. Singular interactions and their iterations need not satisfy this condition at small spin; formal continuation of a Gamma-function expression does not by itself specify a short-distance completion. The moments of the leading radial state also give a simple measure of the spread of its wavefunction. In fact, $\langle r^2\rangle_0=(j+\DeltaZero+1)\hbar/(\mu_m\omA)$ and $\langle r^4\rangle_0=(j+\DeltaZero+1)(j+\DeltaZero+2)\hbar^2/(\mu_m^2\omA^2)$, so that
\begin{equation}
 \frac{\langle r^4\rangle_0-\langle r^2\rangle_0^2}
 {\langle r^2\rangle_0^2}=\frac{1}{j+\DeltaZero+1}.
\end{equation}
Thus in the limit of large spin the relative spread in $r^2$ is of order $1/\sqrt{j}$, even though the energy corrections obtained from averaging a smooth radial potential can be of order $1/j$. For the first few radial states one can calculate the moments directly in this manner. More generally, expanding the terminating polynomials gives the finite Gamma-function sum in Supplementary Note~3. We will also need its off-diagonal version when considering multiple exchanges.

\subsection{The quantum Hamiltonian}\label{sec:quantum:operator}

The quantum calculation below quantizes the local potential Hamiltonian at generic dimension. The chosen Hermitian ordering is a prescription for this calculation; it is not uniquely implied by the classical canonical transformation. At single exchange, the classical radiative contribution of \S~\ref{sec:classical:eccentric} can be compared separately with the CFT data, but we do not obtain the full quantum or non-linear radiative response by quantizing the potential alone. The general interaction Hamiltonian of \S~\ref{sec:oscillator} contains, in addition to functions of the relative coordinate, terms which depend on the relative momentum. Classically one could eliminate the momentum in favor of the energy and the radial coordinate, as we did in the radial-action calculation. In quantum mechanics the two operators do not commute. We use a Hermitian prescription in which the momentum operator acts at the two ends of the product. Its usefulness is that we can calculate the quantum spectrum with the coefficients left arbitrary and then use the finite-spin CFT data to investigate the physical quantum interaction. In particular, the operator associated with a classical term $p^{2a}F(r)$, where $F(r)$ is a real radial function, is defined to be

\begin{equation}\label{eq:quant:order}
\widehat{p^{2a}F(r)}=\frac12\bigl\{(\widehat p^2)^a,F(r)\bigr\}.
\end{equation}

Here hats denote quantum operators and the braces denote the anticommutator. The full quantum relative Hamiltonian corresponding to Eq.~\eqref{eq:intro:ansatz} is then
\begin{samepage}
\begin{equation}\label{eq:quant:Hrel}
\begin{split}
\widehat H_{\mathrm{rel}}={}&\frac{\widehat p^2}{2\mu_m}+\frac12\mu_m\omA^2r^2\\
&+\frac{\mu_mc^2}{2}\sum_{\alpha_1=0}^{2}\sum_{\alpha_2=1}^{\alpha_1+1}
 \sum_{\alpha_3=0}^{\alpha_1+1-\alpha_2}\mathscr C_{\alpha_1\alpha_2\alpha_3}
\left\{\left(\frac{\widehat p^2}{\mu_m^2c^2}\right)^{\alpha_1+1-\alpha_2-\alpha_3},\right.\\
&\hspace{32mm}\left.\left(\frac{g}{\mu_mc^2r^{2 \DeltaZero}}\right)^{\alpha_2}
 \left(\frac{\omA^2r^2}{c^2}\right)^{\alpha_3}\right\}.
\end{split}
\end{equation}
\end{samepage}
The dimensional prescription of \S~\ref{sec:match:continuation} also applies to the quantum Hamiltonian. In taking an even-dimensional limit, the anticommutator in Eq.~\eqref{eq:quant:order} must act on the whole continued radial function, including any logarithms generated by the poles of the coefficients. A pole multiplying a commutator with the free Hamiltonian can be removed by a unitary change of variables at single exchange; the accompanying finite logarithmic term can still have a nonzero diagonal matrix element. We give an explicit example using the stress-tensor coefficients in \S~\ref{sec:match:stress-even}. This does not replace the independent calculation of the quantum radiative field when the latter contributes. The coupling normalization in this prescription is discussed in \S~\ref{sec:generalspin}, where the quantum spectral terms are compared separately from the classical matching.

An important feature of this prescription, as we will see in \S~\ref{sec:match:finite}, is that the comparison with the CFT spectrum at single exchange through 2PN does not require quantum corrections to the coefficients $\mathscr C_{\alpha_1\alpha_2\alpha_3}$. The same coefficients that determine the classical spectrum also determine its quantum corrections through the matrix elements of the quantum Hamiltonian.

The above prescription gives symmetric matrix elements on the oscillator states for which the integrations by parts are valid. For instance, a radial multiplication operator $r^{-b}$ has finite diagonal matrix elements at the origin if $2(j+\DeltaZero+1)>b$, as follows from the radial measure $r^{2 \DeltaZero + 1}dr$ and the behavior $R_{n,j}(r)\sim r^j$. Momentum insertions and sums over intermediate states require their own convergence checks. For singular attractive interactions, this need not specify a self-adjoint Hamiltonian at small spin; our calculation concerns its perturbative large-spin spectrum. It is useful to see explicitly how the Newtonian and 1PN terms in the Hamiltonian act on the oscillator states. The interaction through 1PN takes the form
\begin{equation}
\begin{split}
 \widehat H_{\rm rel}-\widehat H_0={}&-g r^{-2\DeltaZero}\\
 &+\frac{g}{c^2}\left[\frac{\mathscr C_{110}}{2\mu_m^2}
 \{\widehat p^2,r^{-2\DeltaZero}\}
 +\mathscr C_{111}\omA^2r^{2-2\DeltaZero}\right]\\
 &+\frac{g^2}{\mu_m c^2}\mathscr C_{120}r^{-4\DeltaZero}
 +O(c^{-4}).
\end{split}
\end{equation}
The terms linear in $g$ determine the single-exchange spectrum through 1PN. The quadratic interaction enters the double-exchange energy at 1PN. In order to calculate the momentum-dependent matrix element, we use the following identity of operators in the free oscillator Hilbert space:
\begin{equation}
 \widehat p^2=2\mu_m\widehat H_0-\mu_m^2\omA^2r^2.
\end{equation}
In the two parts of the anticommutator the oscillator Hamiltonian can act on the bra and the ket, respectively. Thus we have, for arbitrary radial levels $m$ and $n$,
\begin{equation}
\begin{split}
 \langle m,j|\tfrac12\{\widehat p^2,r^{2q}\}|n,j\rangle
 ={}&\mu_m(E^{(0)}_{m,j}+E^{(0)}_{n,j})\langle m,j|r^{2q}|n,j\rangle\\
 &-\mu_m^2\omA^2 \langle m,j|r^{2q+2}|n,j\rangle.
\end{split}
\end{equation}
This relation is particularly convenient for the higher-exchange calculations, where we need the off-diagonal matrix elements as well. For the perturbation theory in exchange order, we separate the interaction according to its powers of $g$, writing $\widehat H_{\rm rel}-\widehat H_0=\sum_{k\geq1}g^k\widehat V_k$. Each $\widehat V_k$ has its own PN expansion. We denote its matrix elements at fixed spin by $V^{(k)}_{mn}=\langle m,j|\widehat V_k|n,j\rangle$. The preceding identity then gives the linear interaction matrix elements through 1PN as
\begin{equation}
\begin{split}
 V^{(1)}_{mn}={}&-\langle m,j|r^{-2\DeltaZero}|n,j\rangle\\
 &+\frac{1}{c^2}\left[
 \frac{E^{(0)}_{m,j}+E^{(0)}_{n,j}}{\mu_m}\mathscr C_{110}\langle m,j|r^{-2\DeltaZero}|n,j\rangle
 \right.\\[-1mm]
 &\hspace{18mm}\left.+\omA^2(\mathscr C_{111}-\mathscr C_{110})\langle m,j|r^{2-2\DeltaZero}|n,j\rangle\right]
 +O(c^{-4}).
\end{split}
\end{equation}
At 2PN we also encounter the anticommutator of $(\widehat p^2)^2$ with a function of the radius. It is instructive to consider the diagonal matrix element of this operator. Substituting the free identity twice introduces an additional commutator when the first oscillator Hamiltonian acts on the product of $r^2$ and the wavefunction. For an arbitrary radial power $r^\beta$, the double commutator $[r^\beta,[\widehat H_0,r^2]]=2\hbar^2\beta r^\beta/\mu_m$ then gives
\begin{equation}
\begin{split}
\langle\tfrac12\{(\widehat p^2)^2,r^\beta\}\rangle_n
={}&4\mu_m^2(E^{(0)}_{n,j})^2\langle r^\beta\rangle_n\\
&-4\mu_m^3\omA^2 E^{(0)}_{n,j}\langle r^{\beta+2}\rangle_n
 +\mu_m^4\omA^4\langle r^{\beta+4}\rangle_n\\
&-2\mu_m^2\omA^2\hbar^2\beta\langle r^\beta\rangle_n.
\end{split}
\end{equation}
The last term has no counterpart in the classical substitution of the momentum in terms of the energy. In the large-spin expansion it contributes to the lower powers of the radial quantum number that we could not determine using the classical radial action. The above relations illustrate how the momentum insertions are reduced to the radial moments. They are used in the comparison to the CFT spectrum. At higher exchange orders the off-diagonal matrix elements of the same operators enter the perturbation sums.

\subsection{Perturbing the spectrum through triple exchange}\label{sec:quantum:perturbation}

We now turn to the perturbation theory in the strength of the interaction. In the classical calculation, the energy at higher exchange order receives contributions both from the terms of the Hamiltonian at that order and from the perturbation of the orbit by the lower-order terms. In the quantum calculation the latter arise from the perturbation of the wavefunction. To see this, we expand the perturbed eigenstate $|\psi_{n,j}\rangle$ in powers of $g$ using the operators $\widehat V_k$ introduced above. In intermediate normalization, the overlap of this state with the unperturbed state is unity. The first correction to the state is
\begin{equation}
 |\psi_{n,j}\rangle=|n,j\rangle+g\sum_{m\ne n}
 \frac{V^{(1)}_{mn}}{E^{(0)}_{n,j}-E^{(0)}_{m,j}}|m,j\rangle+O(g^2).
\end{equation}
Projecting the eigenvalue equation onto the unperturbed state now gives the energy correction. We denote the term of order $g^k$ in the energy shift (including the power of $g$ itself) by $\delta E^{(k)}_{n,j}$. At quadratic order in $g$, the correction to the state displayed above combines with the first-order interaction to give a contribution to the energy, in addition to the diagonal matrix element of the explicit quadratic interaction. Repeating the procedure at the next order gives the following expressions through triple exchange:

\begin{gather}
\mathmakebox[39.9569pt][r]{\delta E_{n,j}^{(1)}={}}\mathmakebox[321.1723pt][l]{{}gV^{(1)}_{nn},}\label{eq:quant:series}\\
\mathmakebox[39.9569pt][r]{\delta E_{n,j}^{(2)}={}}\mathmakebox[321.1723pt][l]{{}g^2\left[V^{(2)}_{nn}+\sum_{m\neq n}\frac{V^{(1)}_{nm}V^{(1)}_{mn}}{E^{(0)}_{n,j}-E^{(0)}_{m,j}}\right],}\label{eq:quant:series2}\\
\begin{split}
\mathmakebox[39.9569pt][r]{\delta E_{n,j}^{(3)}={}}&\mathmakebox[321.1723pt][l]{{}g^3\left[V^{(3)}_{nn}+\sum_{m\neq n}\frac{V^{(1)}_{nm}V^{(2)}_{mn}+V^{(2)}_{nm}V^{(1)}_{mn}}{E^{(0)}_{n,j}-E^{(0)}_{m,j}}\right.}\\
\mathmakebox[39.9569pt][r]{}&\mathmakebox[321.1723pt][l]{{}\left.\hspace{4mm}+\sum_{m,k\neq n}\frac{V^{(1)}_{nm}V^{(1)}_{mk}V^{(1)}_{kn}}{(E^{(0)}_{n,j}-E^{(0)}_{m,j})(E^{(0)}_{n,j}-E^{(0)}_{k,j})}
-V^{(1)}_{nn}\sum_{m\neq n}\frac{|V^{(1)}_{nm}|^2}{(E^{(0)}_{n,j}-E^{(0)}_{m,j})^2}\right].}
\end{split}\label{eq:quant:series3}
\end{gather}

In the cubic expression, the term with three single-exchange insertions has a subtraction proportional to $V^{(1)}_{nn}$. This arises because the first-order correction to the energy also appears in the equation for the second-order correction to the state. Equivalently, in a formulation using normalized states it accounts for the normalization contributions. The subtraction must be retained even when we are interested only in the part of the cubic spectrum determined by the single-exchange Hamiltonian.

Let us illustrate the PN expansion of these expressions at double exchange. The Newtonian part of $V^{(1)}_{mn}$ is $-\langle m,j|r^{-2\DeltaZero}|n,j\rangle$, whereas the first contribution to $V^{(2)}_{nn}$ occurs at 1PN and is $\mathscr C_{120}\langle r^{-4\DeltaZero}\rangle_n/(\mu_m c^2)$. Denote by $\left.V^{(1)}_{mn}\right|_{\rm 1PN}$ the term proportional to $1/c^2$ in the linear matrix element, including the factor $1/c^2$. Since the radial wavefunctions can be chosen real, the radial matrix elements in this basis are real. Using the free oscillator spacing, the Newtonian and 1PN double-exchange energies are
\begin{equation}
\begin{split}
 \left.\delta E^{(2)}_{n,j}\right|_{\rm N}={}&g^2\sum_{m\ne n}\frac{\langle m,j|r^{-2\DeltaZero}|n,j\rangle^2}{2\hbar\omA(n-m)},\\
 \left.\delta E^{(2)}_{n,j}\right|_{\rm 1PN}={}&\frac{g^2\mathscr C_{120}}{\mu_m c^2}\langle r^{-4\DeltaZero}\rangle_n\\
 &-g^2\sum_{m\ne n}\frac{\langle m,j|r^{-2\DeltaZero}|n,j\rangle\left.V^{(1)}_{mn}\right|_{\rm 1PN}}{\hbar\omA(n-m)}.
\end{split}
\end{equation}
In particular, at Newtonian order the double-exchange energy is entirely determined by the single-exchange potential. At 1PN there is both an iteration of this potential with the relativistic correction to it and a new contribution from $\mathscr C_{120}$. The first of these is fixed once the two single-exchange coefficients have been determined. The second requires information about the quadratic Hamiltonian. This is the quantum counterpart of the distinction we encountered in \S~\ref{sec:classical} when perturbing the classical circular orbit.

For a concrete example of the sum over radial states, consider $n=0$. Integrating the polynomial in $R_{m,j}$ against the lowest radial wavefunction gives the following expression in terms of the Pochhammer symbol $(a)_m=\Gamma(a+m)/\Gamma(a)$ (understood by continuation when necessary):
\begin{equation}
 \langle m,j|r^{2q}|0,j\rangle=\langle r^{2q}\rangle_0\frac{(-q)_m}{\sqrt{m!(j+\DeltaZero+1)_m}}.
\end{equation}
The Newtonian double-exchange energy of the lowest radial state is therefore
\begin{equation}
 \left.\delta E^{(2)}_{0,j}\right|_{\rm N}
 =-\frac{g^2 \langle r^{-2\DeltaZero}\rangle_0^2}{2\hbar\omA}
 \sum_{m=1}^\infty\frac{(\DeltaZero)_m^2}{m\,m!(j+\DeltaZero+1)_m}.
\end{equation}
The negative sign follows from the fact that the intermediate states all have energy larger than that of the lowest radial state at fixed spin. The convergence of this sum must be checked separately from the existence of the first-order diagonal matrix element. At generic $\DeltaZero$ the squared Newtonian matrix element scales as $m^{\DeltaZero-j-2}$, and the energy denominator supplies another inverse power of $m$. Thus the Newtonian sum converges for $j>\DeltaZero-2$. Momentum insertions through 2PN can supply up to two additional powers of $m$, giving the sufficient convergence condition $j>\DeltaZero$ for this sum through 2PN. Higher-exchange terms require their own convergence checks. We use the triple-exchange sums formally, or in their fixed-radial-level large-spin expansion, where convergence has not been established separately. For an attractive potential more singular than the inverse-square potential, a globally defined quantum Hamiltonian would also require a short-distance prescription. We restrict the evaluation of these sums to large $j$ at fixed $\DeltaZero$. At large $j$ the term $m=1$ gives the leading contribution, proportional to $\DeltaZero^2/(j+\DeltaZero+1)$. Since $\langle r^{-2\DeltaZero}\rangle_0\simeq r_c^{-2\DeltaZero}$ and $\hbar(j+\DeltaZero+1)\simeq J$, we recover the leading semiclassical result
\begin{equation}
 \left.\delta E^{(2)}_{0,j}\right|_{\rm N}\simeq
 -\frac{g^2}{r_c^{4\DeltaZero}\omA J}\frac{\DeltaZero^{2}}{2}.
\end{equation}
This is precisely the Newtonian double-exchange correction obtained by perturbing the circular orbit in \S~\ref{sec:classical}. The terms with larger $m$, together with the subleading terms in the expansion of $\langle r^{-2\DeltaZero}\rangle_0$, give quantum corrections to this result. The 1PN sum can be evaluated in the same manner, using the two moments $\langle m,j|r^{-2\DeltaZero}|0,j\rangle$ and $\langle m,j|r^{2-2\DeltaZero}|0,j\rangle$ in the linear matrix element. In particular, the leading contribution at large $j$ comes from the direct quadratic interaction and the cross term between the Newtonian and 1PN matrix elements connecting the lowest radial state to the first excited radial state. Evaluating these matrix elements gives
\begin{equation}
\begin{split}
 \left.V^{(1)}_{10}\right|_{\rm N}&=-\frac{\DeltaZero}{\sqrt{j+\DeltaZero+1}}\langle r^{-2\DeltaZero}\rangle_0,\\
 \left.V^{(1)}_{10}\right|_{\rm 1PN}&=\frac{\hbar\omA}{\mu_m c^2}\frac{\langle r^{-2\DeltaZero}\rangle_0}{\sqrt{j+\DeltaZero+1}}
 \big[2(j+\DeltaZero+2)\DeltaZero\mathscr C_{110}\\
 &\hspace{24mm}+(j+1)(\DeltaZero-1)(\mathscr C_{111}-\mathscr C_{110})\big].
\end{split}
\end{equation}
Inserting these into the double-exchange formula and using $\langle r^{-4\DeltaZero}\rangle_0\simeq \langle r^{-2\DeltaZero}\rangle_0^2\simeq r_c^{-4\DeltaZero}$, we obtain at leading semiclassical order
\begin{equation}
\begin{split}
 \left.\delta E^{(2)}_{0,j}\right|_{\rm 1PN}\simeq
 \frac{g^2}{\mu_mc^2r_c^{4\DeltaZero}}\big[&\mathscr C_{120}
 +\DeltaZero(\DeltaZero+1)\mathscr C_{110}\\
 &+\DeltaZero(\DeltaZero-1)\mathscr C_{111}\big].
\end{split}
\end{equation}
This again agrees with the result of the circular-orbit calculation, now through 1PN. For fixed $n$ and large $j$ the matrix elements with a large change of radial level are suppressed by powers of inverse spin. At any fixed order in this expansion, therefore, only finitely many intermediate radial levels need be retained. We work in the large-spin regime where the radial integrals and the perturbative sums are well defined; singular low-spin matrix elements may require a separate short-distance prescription. The 2PN calculation proceeds by retaining the next PN terms in these matrix elements and in the direct quadratic and cubic interactions. As a check beyond the lowest radial family, the $D=4$ Newtonian inverse-square oscillator discussed in \S~\ref{sec:classical:non-linear} is also exactly soluble in quantum mechanics on the regular radial branch connected to the free oscillator. The centrifugal parameter $j+1$ in the radial equation is replaced by $\sqrt{(j+1)^2-2\mu_m g/\hbar^2}$, giving $E_{n,j}=\hbar\omA(2n+1)+\omA\sqrt{J^2-2\mu_m g}$ with $J=\hbar(j+1)$. Its interaction-induced shifts are thus exactly the same functions of $J$ as in the classical example. In particular, the second-order sum at $n=0$ reduces to $1/(j+1)$, and the second- and third-order sums reproduce the expansion of the square root also at higher radial levels.

We can use the solvability of this Newtonian problem to test the first-PN terms in the non-linear energy as well. Let $E_{\rm N}$ denote the exact Newtonian energy just obtained, and let $J_*=\sqrt{J^2-2\mu_m g}$. The radial wavefunctions are those of the free radial oscillator with the centrifugal parameter replaced by $J_*/\hbar$. Their moments are
\begin{equation}
 \langle r^{-2}\rangle_{\rm N}=\frac{\mu_m\omA}{J_*},\qquad
 \langle r^{-4}\rangle_{\rm N}=\frac{\mu_m^2\omA E_{\rm N}}{J_*(J_*^2-\hbar^2)}.
\end{equation}
The second moment is finite on the branch $J_*>\hbar$. The Newtonian eigenvalue equation gives $\widehat p^2|\psi_{\rm N}\rangle=(2\mu_m E_{\rm N}-\mu_m^2\omA^2r^2+2\mu_m g/r^2)|\psi_{\rm N}\rangle$. We can therefore calculate the first-PN energy of the local oscillator Hamiltonian at $D=4$, to all orders in the Newtonian interaction, by a single first-order expectation value:
\begin{equation}
\begin{split}
 \left.\delta E_{n,j}\right|_{\rm 1PN}={}&\frac{g\mathscr C_{110}}{\mu_m^2c^2}
 \big[2\mu_m E_{\rm N}\langle r^{-2}\rangle_{\rm N}-\mu_m^2\omA^2\big]\\
 &+\frac{g\mathscr C_{111}\omA^2}{c^2}
 +\frac{g^2(2\mathscr C_{110}+\mathscr C_{120})}{\mu_m c^2}
 \langle r^{-4}\rangle_{\rm N}.
\end{split}
\end{equation}
Expanding this expression in $g$ reproduces the mixed Newtonian and first-PN perturbation sums in Eqs.~\eqref{eq:quant:series}--\eqref{eq:quant:series3} through triple exchange. This provides a test with arbitrary finite local coefficients, independently of the dimensional completion of the physical scalar interaction.

\subsection{The first excited radial state as a check}\label{sec:quantum:firststate}

It will be useful for our subsequent comparison with the CFT to see how the single-exchange spectrum depends on the radial level already at Newtonian and 1PN order. Since the single-exchange energy is just the diagonal matrix element of the linear interaction, the expectation values of $r^{2q}$ in the two lowest radial states give the Newtonian energies of the two lowest radial states. Their ratio is

\begin{equation}\label{eq:quant:ratio}
\frac{\delta E_{1,j}^{(1)}}{\delta E_{0,j}^{(1)}}=
1+\frac{\DeltaZero \left(\DeltaZero - 1\right)}{j+\DeltaZero+1}.
\end{equation}

In this equation only the Newtonian contributions to the single-exchange energies are understood, at the same spin $j$. At $D=2$ the power-law expression at fixed normalized $g$ must be analytically continued to describe the physical logarithmic scalar potential. For example, in $D=3$, the ratio is $1-1/[4(j+3/2)]$. The correction becomes small at large spin because the two radial states approach the same circular orbit. More generally, the factor $q(q+1)$ in the moment ratio implies that the effect of increasing the radial excitation depends on the power of the radius appearing in the interaction. The vanishing of this correction for $D=4$ in the Newtonian example is a simple illustration of this dependence.

Let us now include the 1PN terms. From the diagonal matrix element of $\widehat V_1$ we obtain, at arbitrary radial level,
\begin{equation}
\begin{split}
 \delta E^{(1)}_{n,j}={}&-g \langle r^{-2\DeltaZero}\rangle_n\\
 &+\frac{g}{c^2}\left[\frac{2E^{(0)}_{n,j}}{\mu_m}\mathscr C_{110}\langle r^{-2\DeltaZero}\rangle_n
 +\omA^2(\mathscr C_{111}-\mathscr C_{110})\langle r^{2-2\DeltaZero}\rangle_n\right]
 +O(gc^{-4}).
\end{split}
\end{equation}
For the lowest radial state we have $\langle r^{2-2\DeltaZero}\rangle_0=\hbar(j+1)\langle r^{-2\DeltaZero}\rangle_0/(\mu_m\omA)$. Hence the single-exchange energy through 1PN simplifies to
\begin{equation}
 \delta E^{(1)}_{0,j}=g \langle r^{-2\DeltaZero}\rangle_0\left[-1
 +\frac{\hbar\omA}{\mu_mc^2}\left((j+(2\DeltaZero+1))\mathscr C_{110}
 +(j+1)\mathscr C_{111}\right)\right]+O(gc^{-4}).
\end{equation}
For the first excited radial state, one must also account for the change in the free particle energy from $\hbar\omA(j+\DeltaZero+1)$ to $\hbar\omA(j+\DeltaZero+1+2)$ and the different radial moments in the two 1PN terms. Using the explicit ratio of the moments of the first excited and lowest radial states, we find
\begin{equation}
\begin{split}
 \delta E^{(1)}_{1,j}=g \langle r^{-2\DeltaZero}\rangle_0\bigg[&-\left(1+\frac{\DeltaZero \left(\DeltaZero - 1\right)}{j+\DeltaZero+1}\right)\\
 &+\frac{\hbar\omA}{\mu_mc^2}\bigg(2(j+\DeltaZero+1+2)\mathscr C_{110}\left(1+\frac{\DeltaZero \left(\DeltaZero - 1\right)}{j+\DeltaZero+1}\right)\\
 &\hspace{4mm}+(j+1)(\mathscr C_{111}-\mathscr C_{110})\left(1+\frac{\left(\DeltaZero - 2\right) \left(\DeltaZero - 1\right)}{j+\DeltaZero+1}\right)\bigg)\bigg]
 +O(gc^{-4}).
\end{split}
\end{equation}
Since the two radial powers have different moment ratios, the 1PN correction for the first excited state cannot be obtained by multiplying that for the lowest state by the Newtonian ratio in Eq.~\eqref{eq:quant:ratio}. Subtracting the 1PN energies of the two states and expanding at large $j$ gives
\begin{equation}
\begin{split}
 \left.\delta E^{(1)}_{1,j}-\delta E^{(1)}_{0,j}\right|_{\rm 1PN}
 ={}&\frac{g\hbar\omA}{\mu_mc^2}\langle r^{-2\DeltaZero}\rangle_0\big[\big(\DeltaZero^2+\DeltaZero+2\big)\mathscr C_{110}\\
 &+(\DeltaZero-1)(\DeltaZero-2)\mathscr C_{111}+O(j^{-1})\big].
\end{split}
\end{equation}
The leading term agrees with the derivative of the classical single-exchange energy with respect to the radial action, evaluated at the circular orbit, upon increasing $I_r$ by $\hbar$. The subleading terms in the exact expression contain additional quantum information. The calculation also makes explicit why the near-circular radial dependence is useful in reconstructing the interaction: the leading circular energy only fixes the combination $\mathscr C_{110}+\mathscr C_{111}$ at 1PN, while the dependence on the radial level gives a different linear combination of these two coefficients.

In the CFT the energy shift computed here corresponds to $\gamma_{n,j}=\delta E_{n,j}/(\hbar\omA)$. For the comparison it is convenient to expand the above moments in inverse powers of $j+\DeltaZero$ at fixed $n$. For instance, the asymptotic expansion of the lowest radial moment in this variable gives
\begin{equation}
 \langle r^{-2\DeltaZero}\rangle_0=\left(\frac{\mu_m\omA}{\hbar(j+\DeltaZero)}\right)^{\DeltaZero}
 \left[1+\frac{\DeltaZero \left(\DeltaZero - 1\right)}{2(j+\DeltaZero)}+O((j+\DeltaZero)^{-2})\right].
\end{equation}
Already at Newtonian order the Gamma ratio generates a subleading contribution to the anomalous dimension of the lowest radial family. In matching to the CFT this contribution must be retained together with the radial-level dependence. The three energy shifts in Eqs.~\eqref{eq:quant:series}--\eqref{eq:quant:series3} and the explicit matrix elements in Eqs.~(1.7) and~(1.8) of Supplementary Note~3 specify the quantum spectrum at arbitrary radial level through 2PN and triple exchange in the adopted ordering. The resummed finite-spin Mellin--Barnes expressions and the full inverse-spin polynomials at all three exchange orders are also given in Supplementary Note~3. For the scalar example all nine coefficients are known; for general exchange the non-linear coefficients require additional data. In Part~\ref{part:cft} we turn to the single-exchange calculation on the CFT side.

\clearpage
\addtocontents{toc}{\protect\parttocend}
\part{CFT anomalous dimensions and Hamiltonian reconstruction}\label{part:cft}
\addtocontents{toc}{\protect\parttocstart}

The exchange of a primary in the crossed channel of a four-point function changes the energies of the two-particle states in AdS. In Part~\ref{part:bulk} we studied how these changes depend on the radial and angular motion of the binary. We can now use this dependence to address the inverse problem of determining the interaction from the spectrum. The leading radial family gives the energy of the circular orbit in the semiclassical limit. The changes in energy as we move to higher radial families probe additional combinations of the momentum- and curvature-dependent terms in the Hamiltonian. Together these families supply the spectral data needed to determine the interaction coefficients.

In \S~\ref{sec:inversion} we review the non-relativistic limit of Lorentzian inversion and Zhou's crossed-channel Casimir recursion. Using these existing results, we organize the projected single-exchange anomalous dimensions in the same PN and inverse-spin expansion as the bulk spectrum. In \S~\ref{sec:generalspin} we reconstruct the five classical single-exchange coefficients through 2PN for general spin exchange, study scalar, conserved-current and stress-tensor exchange, and compare the finite-spin spectrum with the quantum oscillator calculation. Supplementary Note~4 gives the unexpanded projected anomalous dimensions of the leading and first three excited radial families, while Supplementary Note~5 gives the inverse-spin coefficients before the PN expansion.

\section{Anomalous dimensions from Lorentzian inversion}\label{sec:inversion}

The bulk spectrum calculated in \S~\ref{sec:classical} and~\S~\ref{sec:quantum} determines how the binding energy depends on the coefficients of the relative Hamiltonian. We now calculate the anomalous dimensions which supply the corresponding spectral data in the CFT. At single exchange the Lorentzian inversion formula of Caron-Huot~\cite{Caron-Huot:2017vep} gives access to these dimensions from the crossed-channel exchange. Maxfield and Zahraee~\cite{Maxfield:2022nat} related the saddle of the leading-family inversion integral to the circular orbit and also studied the higher radial families in the Newtonian limit, including a check for current exchange. To calculate the relativistic radial dependence, we use Zhou's crossed-channel Casimir recursion~\cite{Zhou:2018rec} at finite external dimensions and spin before taking the PN limit. The block and inversion conventions used below are related to those of Refs.~\cite{Kaplan:AdSCFT,Penedones:2016voo,Bissi:2022mrs,Simmons-Duffin:2016gjk}.

\needspace{7\baselineskip}
\subsection{Double-twist primaries and their four-point function}\label{sec:cft:fourpoint}

The dimensions of the double-twist primaries $[\Phi_1\Phi_2]_{n,j}$ measure the internal energies of the binary. To study their shifts under the interaction, we consider the four-point function of the constituent scalar operators and their conjugates,

\begin{equation}\label{eq:cft:correlator}
 \bigl\langle\Phi_1(x_1)\Phi_2(x_2)
 \Phi_2^\dagger(x_3)\Phi_1^\dagger(x_4)\bigr\rangle.
\end{equation}
The two species are taken to be distinguishable, with dimensions $\Delta_1$ and $\Delta_2$ which may also be equal. The OPE of the operators at $x_1$ and $x_2$ creates the two-particle states. By expanding the four-point function in this channel, we can read off the dimensions of the primaries and their overlaps with the pair of constituent operators. In the crossed channel we bring together $\Phi_2$ and $\Phi_2^\dagger$ at $x_2$ and $x_3$, and $\Phi_1$ and $\Phi_1^\dagger$ at $x_1$ and $x_4$. The exchange of a primary of dimension $\Delta_{\rm ex}$ and spin $s_{\rm ex}$ between these pairs describes the bulk interaction between the two species. Crossing relates this exchange contribution to the spectrum of the binary in the $12$ channel.

Conformal invariance fixes the position dependence of the four-point function up to a function of the cross ratios
\begin{equation}\label{eq:cft:crossratios}
 u=\frac{x_{12}^2x_{34}^2}{x_{13}^2x_{24}^2}=z\bar z,
 \qquad
 v=\frac{x_{14}^2x_{23}^2}{x_{13}^2x_{24}^2}=(1-z)(1-\bar z),
\end{equation}
where $x_{ab}=x_a-x_b$. It is convenient to factor out the position dependence associated with the dimensions of the external operators in the $12$ channel. We write Eq.~\eqref{eq:cft:correlator} as
\begin{equation}
 \frac{\bigl(x_{14}^2/x_{24}^2\bigr)^{(\Delta_2-\Delta_1)/2}
       \bigl(x_{14}^2/x_{13}^2\bigr)^{(\Delta_2-\Delta_1)/2}}
      {(x_{12}^2 x_{34}^2)^{(\Delta_1+\Delta_2)/2}}
 \mathcal G(z,\bar z).
\end{equation}
In the generalized-free limit, the two species propagate independently. With unit-normalized diagonal two-point functions, the four-point function is then the product of the $14$ and $23$ two-point functions, $1/[(x_{14}^2)^{\Delta_1}(x_{23}^2)^{\Delta_2}]$. Dividing by the position-dependent prefactor above, we obtain the reduced correlator
\begin{equation}
 \mathcal G^{(0)}(z,\bar z)=\frac{(z\bar z)^{(\Delta_1+\Delta_2)/2}}{[(1-z)(1-\bar z)]^{\Delta_2}}.
\end{equation}
This is the contribution of the identity in the $23$ channel.

\needspace{4\baselineskip}
In the $12$ channel the same function is reproduced by a tower of double-twist conformal multiplets. For the interacting correlator we have the expansion
\begin{equation}\label{eq:cft:blockdecomp}
 \mathcal G(z,\bar z)=\sum_{n,j}a_{n,j}\,g_{\Delta_{n,j},j}(z,\bar z)+\cdots.
\end{equation}
Here $g_{\Delta,j}$ is the conformal block of a primary of dimension $\Delta$ and spin $j$, which includes the contributions of its descendants. The ellipsis allows for other primary families. The coefficient $a_{n,j}$ is the product of the two OPE coefficients coupling the double-twist primary to the external pairs. In a reflection-positive pairwise-conjugate correlator it is the absolute square of the corresponding OPE coefficient.

The generalized-free double-twist dimensions are $\Delta^{(0)}_{n,j}=\Delta_1+\Delta_2+2n+j$, where $n$ is the radial excitation number and $j$ the spin. The associated OPE products $a^{(0)}_{n,j}$ follow from the block expansion of $\mathcal G^{(0)}$. We assume that each primary of the two-particle family is isolated among primaries of the same unperturbed dimension, spin and other quantum numbers. In a degenerate sector the following calculation gives an OPE-weighted sum of anomalous dimensions; further correlators are needed to resolve the mixing and determine the individual shifts.

When the particles interact, both the dimensions and the OPE coefficients change. We write $\Delta_{n,j}=\Delta^{(0)}_{n,j}+\gamma_{n,j}$ and $a_{n,j}=a^{(0)}_{n,j}+\delta a_{n,j}$. Our interest is in $\gamma_{n,j}$, which measures the change in the energy of the binary in units of $\hbar\omA$. Throughout this section we work at single exchange, writing the shift as $\gamma_{n,j}^{(1)}$ when the exchange order is displayed. Expanding a block in the small change in its dimension gives

\begin{equation}\label{eq:cft:log}
 g_{\Delta^{(0)}_{n,j}+\gamma_{n,j},j}
=g_{\Delta^{(0)}_{n,j},j}+\gamma_{n,j}\,\partial_{\Delta}g_{\Delta,j}|_{\Delta=\Delta^{(0)}_{n,j}}+\cdots.
\end{equation}
Consequently, the change in the reduced correlator due to the double-twist primaries is
\begin{equation}
 \delta\mathcal G=\sum_{n,j}\left[\delta a_{n,j}\,g_{\Delta^{(0)}_{n,j},j}
 +a_{n,j}^{(0)}\gamma_{n,j}\left.\partial_\Delta g_{\Delta,j}\right|_{\Delta=\Delta^{(0)}_{n,j}}\right].
\end{equation}
The small-$z$ expansion of this expression provides a way of measuring the energy shifts. A conformal block begins at order $z^{(\Delta-j)/2}$, and differentiating this power with respect to $\Delta$ produces the logarithm $\tfrac12 z^{(\Delta-j)/2}\log z$. Thus the logarithmic part of $\delta\mathcal G$ depends only on the products $a^{(0)}_{n,j}\gamma_{n,j}$ at this order. The expansion of these logarithms in powers of $z$ organizes the contributions of the different radial families~\cite{Zhou:2018rec,AldayBissiPerlmutter}.

\subsection{Collinear expansion and the subtraction of descendants}\label{sec:cft:lightcone}\label{sec:cft:descendants}

Increasing the radial excitation number $n$ by one raises the generalized-free twist $\tau=\Delta-j$ by two. The expansion in $z$ gives us a way of organizing the contributions of the successive radial families to the four-point function. We expand the direct-channel conformal blocks at small $z$, keeping $\bar z$ fixed,

\begin{equation}\label{eq:cft:collinear}
 g_{\Delta,j}(z,\bar z)
 =z^{(\Delta-j)/2}\bigl[k_{\Delta+j}(\bar z)+\order{z}\bigr],
 \qquad z\to0,\quad 0<\bar z<1,
\end{equation}
where the leading term is given by the collinear block. For the arrangement of external operators in Eq.~\eqref{eq:cft:correlator}, this block is
\begin{equation}
 k_{\Delta+j}(\bar z)=\bar z^{(\Delta+j)/2}
 {}_2F_1\!\left(\frac{\Delta+j+\Delta_2-\Delta_1}{2},
 \frac{\Delta+j+\Delta_2-\Delta_1}{2};\Delta+j;\bar z\right).
\end{equation}
Here ${}_2F_1$ is the Gauss hypergeometric function. For a primary in the $n$-th radial family, $(\Delta^{(0)}_{n,j}-j)/2=(\Delta_1+\Delta_2)/2+n$. Its leading logarithm is thus proportional to $z^{(\Delta_1+\Delta_2)/2+n}\log z$. The leading logarithm of the double-twist contribution therefore measures the anomalous dimensions of the $n=0$ family. At the next power, the leading terms of the $n=1$ blocks appear together with the subleading terms of the $n=0$ blocks.

At fixed external dimensions, the conventional large-spin bootstrap uses the double-lightcone limit, with $\bar z\to1$ as well as $z\to0$. In this limit, an exchanged primary of twist $\tau_{\mathrm{ex}}=\Delta_{\mathrm{ex}}-s_{\mathrm{ex}}$ contributes a power $j^{-\tau_{\mathrm{ex}}}$ to the leading anomalous dimensions~\cite{FitzpatrickKaplan,KomargodskiZhiboedov,Alday:2015ewa,Alday2016}. For the small orbits studied here we need the full $\bar z$ dependence of the collinear expansion; the relation between the orbital size and the inversion kinematics is developed in \S~\ref{sec:cft:NRinversion}. At each higher power of $z$ we must subtract the descendants of the lower radial families.

The need for this subtraction has a simple interpretation in the bulk. Raising the radial quantum number of the relative oscillator by one costs two units of AdS energy in the generalized-free limit. Two units of excitation energy can also be carried by the centroid oscillator. These states belong to conformal multiplets of lower radial primaries and their energies are already fixed by the dimensions of those primaries.

\needspace{4\baselineskip}
Consider, for example, the scalar operators formed from two constituent fields and two derivatives. The level-two descendant $\partial^2(\Phi_1\Phi_2)$ contains the three structures $(\partial^2\Phi_1)\Phi_2$, $2\partial_\mu\Phi_1\partial^\mu\Phi_2$ and $\Phi_1\partial^2\Phi_2$. The divergence of the spin-one bilinear provides another scalar descendant at the same dimension. The $n=1$, $j=0$ primary also has generalized-free dimension $\Delta_1+\Delta_2+2$. To construct it, we require that the special conformal generators annihilate the linear combination of the three structures at the origin. At the origin, the special conformal generator $K_\nu$ acts as $K_\nu\partial_\mu\Phi_i=2\Delta_i\delta_{\nu\mu}\Phi_i$ and $K_\nu\partial^2\Phi_i=4(\Delta_i-\DeltaZero)\partial_\nu\Phi_i$. The coefficients can thus be chosen so that the two independent first-derivative terms cancel, giving the primary proportional to
\begin{equation}
 \frac{\Delta_2}{2(\Delta_1-\DeltaZero)}(\partial^2\Phi_1)\Phi_2
 -\partial_\mu\Phi_1\partial^\mu\Phi_2
 +\frac{\Delta_1}{2(\Delta_2-\DeltaZero)}\Phi_1\partial^2\Phi_2.
\end{equation}
This construction assumes generic constituent dimensions for which the descendants are non-null. The new primary describes an excitation of the internal motion of the binary. Its anomalous dimension can be independent of the shifts in the lower conformal multiplets.

The same separation can be carried out at the level of the four-point function, using the expansion of the conformal blocks. Several methods for extracting the higher radial data have been developed~\cite{KavirajSenSinha:2015ep,KavirajSenSinha:2015pk,Sleight:2018smb}. To illustrate the subtraction, we consider the first two powers of $z$ in the logarithmic part of $\delta\mathcal G$. We remove the common power $z^{(\Delta_1+\Delta_2)/2}$ of the double-twist contribution. In the following, $[z^p]$ denotes the coefficient of $z^p$ in a series about $z=0$, and $[z^p\log z]$ denotes the coefficient of $z^p\log z$ in its logarithmic part. From Eq.~\eqref{eq:cft:collinear}, the coefficient at the lowest power is
\begin{equation}
 [z^0\log z]\left(z^{-(\Delta_1+\Delta_2)/2}\delta\mathcal G\right)
 =\frac12\sum_j a_{0,j}^{(0)}\gamma_{0,j}k_{\Delta_1+\Delta_2+2j}(\bar z).
\end{equation}
The collinear blocks on the right-hand side carry the spin dependence of the $n=0$ spectrum. Once their coefficients have been determined, we also know the logarithmic contributions of these conformal multiplets at every higher power of $z$. In particular, the coefficient at the next power is
\begin{equation}
\begin{split}
 [z^1\log z]\left(z^{-(\Delta_1+\Delta_2)/2}\delta\mathcal G\right)
 ={}&\frac12\sum_j a_{1,j}^{(0)}\gamma_{1,j}k_{\Delta_1+\Delta_2+2+2j}(\bar z)\\
 &+\frac12\sum_j a_{0,j}^{(0)}\gamma_{0,j}
 [z^1]\left(z^{-(\Delta_1+\Delta_2)/2}
 g_{\Delta^{(0)}_{0,j},j}(z,\bar z)\right).
\end{split}
\end{equation}
The second sum comes from the order-$z$ term in the $n=0$ blocks. The conformal algebra fixes the descendant contributions in this sum once the leading-family data are known. Subtracting this sum leaves the collinear expansion of the $n=1$ primary contribution, from which we can extract $a_{1,j}^{(0)}\gamma_{1,j}$ for each spin. At order $z^n$, the same procedure involves the descendants of all the radial families with excitation number smaller than $n$. In this way the block expansion resolves the degeneracy between relative and centroid excitations.

Explicit subtraction requires the direct-channel blocks and the inversion kernel to successively higher orders in $z$. The Casimir relation of \S~\ref{sec:cft:casimir} will allow us to organize the higher radial data through its action on entire blocks. We first calculate the starting data $\gamma_{0,j}$ by Lorentzian inversion.

\needspace{7\baselineskip}
\subsection{The physical input of Lorentzian inversion}\label{sec:cft:physical}

A useful simplification in the calculation of the leading radial dimensions comes from the analytic structure of the crossed-channel correlator. The Lorentzian inversion formula relates the direct-channel OPE data to a particular combination of analytic continuations of the crossed-channel correlator, known as the double discontinuity~\cite{Caron-Huot:2017vep,Simmons-Duffin:2017nub,Cardona:2018qrt,Albayrak:2019gnz}. Holding $z$ fixed, we analytically continue $\bar z$ around $1$ in the anticlockwise and clockwise directions, denoting the resulting functions by $\mathcal G^{\circlearrowleft}$ and $\mathcal G^{\circlearrowright}$. For the external dimensions in Eq.~\eqref{eq:cft:correlator}, the double discontinuity is
\begin{equation}
\begin{split}
 \operatorname{dDisc}\mathcal G={}&\cos[\pi(\Delta_2-\Delta_1)]\mathcal G\\
 &-\tfrac12 e^{\compi\pi(\Delta_2-\Delta_1)}\mathcal G^{\circlearrowleft}
 -\tfrac12 e^{-\compi\pi(\Delta_2-\Delta_1)}\mathcal G^{\circlearrowright}.
\end{split}
\end{equation}
A term of the form $(1-\bar z)^p$ times a function analytic at $\bar z=1$ acquires the phases $e^{\pm2\pi\compi p}$ under these continuations. Substituting these phases in the definition above, we find that the double discontinuity multiplies the term by
\begin{equation}
 2\sin(\pi p)\sin[\pi(p+\Delta_2-\Delta_1)].
\end{equation}
The generalized-free double traces in the crossed channel are made from either $\Phi_1$ and $\Phi_1^\dagger$ or $\Phi_2$ and $\Phi_2^\dagger$. Their twists, together with the crossing prefactor, give powers $p=\Delta_1-\Delta_2+n$ and $p=n$, respectively, with further integer shifts from descendants. One of the sine factors vanishes for each of these powers. At single exchange, these double traces enter the correlator with perturbatively small OPE products, so their dimensions can be evaluated at their generalized-free values. Their double discontinuity vanishes at this order. We can thus calculate the single-exchange contribution to the anomalous dimensions using the crossed block of the exchanged primary alone. At higher exchange orders the crossed double traces acquire anomalous dimensions, which shift the powers in the sine factors, as well as corrections to their OPE products. Their contributions must then be examined anew.

The inversion formula includes contributions from the $23$ and $13$ channels, with a factor of $(-1)^j$ multiplying the latter. We assume that there is no independent single-trace exchange in the $13$ channel at the order of interest and calculate the $23$ contribution. For identical real scalar constituents the two crossed channels instead give the even-spin projection. We also restrict the spin to the domain in which the Regge boundary term vanishes. Under the usual assumptions this includes $j>1$ for a full unitary correlator; the spin range for an individual perturbative exchange may be more restrictive. The large spins of interest here are taken within this domain. Low-spin contributions invisible to inversion and independent contact interactions require additional input, including when we subsequently use the Casimir recurrence.

To see how inversion measures the energy shift, consider the inversion coefficient $c(\Delta,j)$ at fixed spin. Its poles as a function of the trial dimension $\Delta$ give the dimensions of the direct-channel primaries. In the standard inversion convention their OPE products are $a_{n,j}=-\operatorname{Res}_{\Delta=\Delta_{n,j}}c(\Delta,j)$. When a primary dimension shifts by $\gamma_{n,j}$, the corresponding pole in $-c$ is displaced from $\Delta^{(0)}_{n,j}$ to $\Delta^{(0)}_{n,j}+\gamma_{n,j}$. Expanding its contribution at single exchange, and suppressing the separate correction to the residue, gives

\begin{equation}\label{eq:cft:doublepole}
 \frac{a_{n,j}^{(0)}}{\Delta-\Delta^{(0)}_{n,j}-\gamma_{n,j}}
 =\frac{a_{n,j}^{(0)}}{\Delta-\Delta^{(0)}_{n,j}}
 +\frac{a_{n,j}^{(0)}\gamma_{n,j}}{(\Delta-\Delta^{(0)}_{n,j})^2}
 +\cdots.
\end{equation}
The double pole thus measures the same product $a^{(0)}_{n,j}\gamma_{n,j}$ as the logarithmic coefficient in \S~\ref{sec:cft:fourpoint}. We extract it at fixed quantum numbers and divide by the generalized-free OPE product before taking the correlated limit of \S~\ref{sec:intro:heavy}.

For the $n=0$ family we need the leading term of the inversion kernel at small $z$. Following Ref.~\cite{Maxfield:2022nat}, we use $\beta=\Delta+j$, twice the collinear conformal weight of the trial direct-channel primary. The kernel is then expressed in terms of the collinear block $k_\beta(\bar z)$ introduced in \S~\ref{sec:cft:lightcone}, with normalization
\begin{equation}
 \kappa_\beta=\frac{\Gamma((\beta+\Delta_1-\Delta_2)/2)^2
 \Gamma((\beta+\Delta_2-\Delta_1)/2)^2}{2\pi^2\Gamma(\beta-1)\Gamma(\beta)}.
\end{equation}
The $23$ channel contribution to the collinear generating function is
\begin{equation}
 \mathcal C^t(z,\beta)=\kappa_\beta\int_z^1\frac{d\bar z}{\bar z^2}
 (1-\bar z)^{\Delta_2-\Delta_1}k_\beta(\bar z)
 \operatorname{dDisc}\mathcal G(z,\bar z).
\end{equation}
The coefficient of the lowest double-twist power of $z$ in this generating function determines the leading-family pole. Direct inversion of the higher radial families would also require the higher powers of $z$ in the full inversion kernel. Our first task is to obtain the normalization of the $n=0$ data. Inserting the identity contribution $\mathcal G^{(0)}$ of \S~\ref{sec:cft:fourpoint} and extracting the coefficient of $z^{(\Delta_1+\Delta_2)/2}$ gives
\begin{equation}
 I(\beta)=\kappa_\beta\int_0^1\frac{d\bar z}{\bar z^2}
 (1-\bar z)^{\Delta_2-\Delta_1}k_\beta(\bar z)
 \operatorname{dDisc}\left[\frac{\bar z^{(\Delta_1+\Delta_2)/2}}
 {(1-\bar z)^{\Delta_2}}\right].
\end{equation}
For this leading pole we can extend the lower limit to zero within the spin domain specified above. The integral is understood by analytic continuation of the inversion prescription when its real-axis representation is divergent. To evaluate it, we use the double discontinuity of $(1-\bar z)^{-\Delta_2}$, which gives the factor $2\sin(\pi\Delta_1)\sin(\pi\Delta_2)$. Inserting the collinear block, the remaining integral contains the weight $\bar z^{(\beta+\Delta_1+\Delta_2)/2-2}(1-\bar z)^{-\Delta_1}$ multiplying its hypergeometric function. Integrating using the Euler integral gives
\begin{equation}
\begin{split}
 I(\beta)={}&\frac{\Gamma((\beta+\Delta_1-\Delta_2)/2)
 \Gamma((\beta+\Delta_2-\Delta_1)/2)}{\Gamma(\Delta_1)\Gamma(\Delta_2)\Gamma(\beta-1)}\\
 &\times\frac{\Gamma((\beta+\Delta_1+\Delta_2)/2-1)}
 {\Gamma((\beta-\Delta_1-\Delta_2)/2+1)}.
\end{split}
\end{equation}
At the generalized-free $n=0$ pole we have $\Delta=\Delta_1+\Delta_2+j$. Evaluating the integral at this dimension and using the Pochhammer symbol $(a)_j=\Gamma(a+j)/\Gamma(a)$, we recover the free OPE product
\begin{equation}
 I(\Delta_1+\Delta_2+2j)=a_{0,j}^{(0)}=
 \frac{(\Delta_1)_j(\Delta_2)_j}{j!(\Delta_1+\Delta_2+j-1)_j}.
\end{equation}

With this normalization we can calculate the energy shift due to the exchange of a primary of dimension $\Delta_{\rm ex}$ and spin $s_{\rm ex}$. We write $g^t_{\Delta_{\rm ex},s_{\rm ex}}(z,\bar z)$ for its conformal block evaluated at the crossed coordinates $1-z,1-\bar z$. If $f_{\rm ex}$ is the product of its OPE couplings to the two constituent pairs, its contribution to the correlator for purposes of inversion is $f_{\rm ex}\mathcal G^{(0)}g^t_{\Delta_{\rm ex},s_{\rm ex}}$. To obtain the energy shift we expand at small $z$ and retain the leading logarithm. Including the factor $(1-z)^{-\Delta_2}$ from $\mathcal G^{(0)}$, we define its coefficient by
\begin{equation}
 \frac{g^t_{\Delta_{\rm ex},s_{\rm ex}}(z,\bar z)}{(1-z)^{\Delta_2}}
 = H^{\log,0}(\bar z)\log z+\text{terms regular at }z=0+O(z\log z).
\end{equation}
The superscript $\log,0$ indicates the coefficient of $z^0\log z$ in this expansion. The dependence of $H^{\log,0}(\bar z)$ on the exchanged dimension and spin is left implicit. The coefficient of $z^{(\Delta_1+\Delta_2)/2}\log z$ in the generating function is then $f_{\rm ex}I^{\log,0}(\beta)$, where
\begin{equation}
\begin{split}
 I^{\log,0}(\beta)={}&\kappa_\beta\int_0^1\frac{d\bar z}{\bar z^2}
 (1-\bar z)^{\Delta_2-\Delta_1}k_\beta(\bar z)\\
 &\hspace{8mm}\times\operatorname{dDisc}\left[\frac{\bar z^{(\Delta_1+\Delta_2)/2}}
 {(1-\bar z)^{\Delta_2}}H^{\log,0}(\bar z)\right].
\end{split}
\end{equation}
We can now read off the shift of the leading radial dimensions. The corresponding free generating function begins at $I(\beta)z^{(\Delta_1+\Delta_2)/2}$. The shift of the dimension changes the exponent to $(\Delta_1+\Delta_2+\gamma_{0,j})/2$ and generates a logarithmic coefficient $\gamma_{0,j}I(\beta)/2$. Equating this to the logarithmic coefficient from the crossed block and evaluating $\beta$ at the free dimension yields

\begin{equation}\label{eq:cft:seed}
\gamma_{0,j}=2\fex\frac{I^{\log,0}(\beta_0)}{I(\beta_0)},\qquad
\beta_0=\Delta_1+\Delta_2+2j,
\end{equation}

where $\beta_0$ is the conformal spin evaluated at the free pole. The expansion of the logarithmic profile about small $\bar z$ gives the Newtonian and PN contributions to this shift. They are calculated in \S~\ref{sec:match:input}.

To see how these powers enter the spectrum, consider the term $((1-\bar z)/\bar z)^p$ with unit coefficient in the logarithmic profile. Multiplying this term by the identity prefactor gives $\bar z^{(\Delta_1+\Delta_2)/2-p}(1-\bar z)^{-\Delta_2+p}$. This is precisely the prefactor in the identity integral with both external dimensions shifted by $-p$. The difference of their dimensions is unchanged, so $\kappa_\beta$ and $k_\beta$ remain the same at fixed $\beta$. We can therefore evaluate the logarithmic moment of this power using the identity integral and divide by its free value at $\beta_0$:
\begin{equation}
\begin{split}
 \left.\frac{I^{\log,0}(\beta_0)}{I(\beta_0)}\right|_{((1-\bar z)/\bar z)^p}
 ={}&\frac{\Gamma(\Delta_1)\Gamma(\Delta_2)}
 {\Gamma(\Delta_1-p)\Gamma(\Delta_2-p)}\\
 &\times\frac{\Gamma(j+1)\Gamma(\Delta_1+\Delta_2+j-1-p)}
 {\Gamma(j+1+p)\Gamma(\Delta_1+\Delta_2+j-1)}.
\end{split}
\end{equation}
The moment is exact for this power and applies also to negative and nonintegral $p$ by analytic continuation where required. A useful example is stress-tensor exchange, for which $\Delta_{\rm ex}=2\DeltaZero+2$ and $s_{\rm ex}=2$. Its leading-collinear logarithmic profile is proportional to the power with $p=\DeltaZero$~\cite{Maxfield:2022nat}. At fixed external dimensions and large $j$, the two Gamma-function ratios on the second line together give the falloff $j^{-2\DeltaZero}$. For $1\ll j\ll\Delta_{1,2}$ the last ratio is governed by $\Delta_1+\Delta_2$, and the spin dependence at fixed heavy dimensions is $j^{-\DeltaZero}$. The origin of this change of power becomes apparent when we relate the inversion integral to the size of the orbit.

\subsection{The non-relativistic and semiclassical limits of inversion}\label{sec:cft:NRinversion}

The spin dependence of the inversion moments in the previous subsection suggests that the integral probes different orbital scales as we vary the spin relative to the dimensions of the constituents. To relate its expansion to the bulk calculation, we use the mass--dimension relation~\eqref{eq:intro:mass},

\begin{equation}\label{eq:cft:mass}
\Delta_i(\Delta_i-(2\DeltaZero+2))=\frac{m_i^2c^4}{\hbar^2\omA^2},
\end{equation}
on the branch appropriate to heavy positive-dimension primaries. At fixed masses and angular action $J$, taking $\hbar\to0$ gives $\Delta_i\sim m_ic^2/(\hbar\omA)$ and $j\sim J/\hbar$. For a nearly circular orbit the PN expansion further requires $\omA J/(\mu_m c^2)\ll1$. Thus the ratios $j/\Delta_i$ are small and fixed in the semiclassical limit, with $1\ll j\ll\Delta_{1,2}$.

The size of the orbit must also be compatible with weak binding. The interaction energy should be small compared to the free circular energy $\omA J$. In CFT units this condition is $|\gamma_{0,j}^{(1)}|/j\ll1$, since the single-exchange shift is $\hbar\omA\gamma_{0,j}^{(1)}$. For example, in $D>2$ the magnitude of the Newtonian gravitational potential is of order $G_Nm_1m_2/r_c^{2\DeltaZero}$, where $G_N$ is the bulk Newton constant. Dividing by $\omA J$ and using the stress-tensor two-point normalization $C_T\sim c^3L^{2\DeltaZero+1}/(\hbar G_N)$ together with Eq.~\eqref{eq:intro:radiusratio}, we obtain
\begin{equation}\tag{\ref*{eq:cft:mass}a}\label{eq:cft:weakbinding}
 \frac{|\gamma_{0,j}^{(1)}|}{j}\sim\frac{\Delta_1+\Delta_2}{C_T}
 \left[\frac{\Delta_1\Delta_2}{j(\Delta_1+\Delta_2)}\right]^{\DeltaZero+1}.
\end{equation}
At fixed constituent masses, decreasing the angular momentum decreases the orbital velocity and increases the relative strength of gravity. The PN and weak-binding conditions thus constrain the orbital size from opposite sides.

One can also impose the weak-binding and small-orbit conditions in a correlated large-$N$ limit, allowing the constituent mass ratio to vary with $N$. Consider the scaling with $C_T\sim N^2$, $\Delta_i\sim N^{\zeta_i}$, $\zeta_1\geq\zeta_2$, and $j\sim N^{\zeta_j}$. The sum $\Delta_1+\Delta_2$ scales as $N^{\zeta_1}$ and $\Delta_1\Delta_2/(\Delta_1+\Delta_2)$ as $N^{\zeta_2}$. Requiring the ratio in Eq.~\eqref{eq:cft:weakbinding} to vanish gives
\begin{equation}\tag{\ref*{eq:cft:mass}b}\label{eq:cft:weakbindingN}
 \zeta_1+(\DeltaZero+1)(\zeta_2-\zeta_j)<2.
\end{equation}
The semiclassical PN hierarchy also requires $0<\zeta_j<\zeta_2$. For the shift of an individual mean-field dimension to be small, we require $|\gamma_{0,j}^{(1)}|\ll1$. Multiplication of Eq.~\eqref{eq:cft:weakbinding} by $j$ gives the stronger large-$N$ condition $\zeta_1+(\DeltaZero+1)\zeta_2-\DeltaZero\zeta_j<2$. At large $j$ a shift can exceed a quantum of AdS energy while remaining small on the scale of the orbital energy. The single-exchange coefficient can be studied as a formal interaction expansion in this wider classical regime.

The effective bulk description also requires adequate spatial resolution. The length scale associated with omitted modes of gap $\Delta_{\rm gap}$ is of order $L/\Delta_{\rm gap}$. A sufficient condition for the orbit to remain large compared to this scale is $\Delta_{\rm gap}\gg L/r_c$, with the inner turning radius used for eccentric motion.

Let us now study how the orbital scale appears in the inversion integral. The leading power in the small-$z$ expansion selects the lowest radial family, and the remaining $\bar z$ integral can be evaluated semiclassically when both constituent dimensions and the spin are large. Maxfield and Zahraee~\cite{Maxfield:2022nat} deform the contour representation of the Lorentzian inversion integral to a path of steepest descent. For the identity contribution the saddle of the analytically continued kernel is located at
\begin{equation}\label{eq:cft:saddle-beta}
 \bar z_*(\beta)=\frac{\beta^2-(\Delta_1+\Delta_2)^2}{\beta^2-(\Delta_1-\Delta_2)^2},
 \qquad \beta=\Delta_1+\Delta_2+2j.
\end{equation}
Inserting the free conformal spin in terms of $j$ gives
\begin{equation}\label{eq:cft:saddle-j}
 \boxed{\displaystyle
 \bar z_* =\frac{j(j+\Delta_1+\Delta_2)}{(j+\Delta_1)(j+\Delta_2)},
 \qquad 1-\bar z_* =\frac{\Delta_1\Delta_2}{(j+\Delta_1)(j+\Delta_2)}.}
\end{equation}
The same saddle determines the leading semiclassical single-exchange shift: in the ratio of the logarithmic and identity integrals, the common saddle weight cancels, leaving the logarithmic profile evaluated at $\bar z_*$~\cite{Maxfield:2022nat}. The region of the crossed block that we need to expand is therefore determined by the orbital quantum numbers. For $1\ll j\ll\Delta_1,\Delta_2$ we have
\begin{equation}\label{eq:cft:saddle-PN}
 \bar z_*\simeq j\left(\frac1{\Delta_1}+\frac1{\Delta_2}\right)\ll1.
\end{equation}
This is the circular-radius scaling of Eq.~\eqref{eq:intro:radiusratio}. The small-$z$ projection gives the ordered region $z\ll\bar z_*\ll1$. For $j\gg\Delta_1,\Delta_2$, we have
\begin{equation}\label{eq:cft:saddle-lightcone}
 1-\bar z_*\simeq\frac{\Delta_1\Delta_2}{j^2}\ll1.
\end{equation}
This gives the double-lightcone kinematics of the usual large-spin bootstrap. With unequal dimensions, $1-\bar z_*\ll1$ also holds in the intermediate hierarchy $\Delta_2\ll j\ll\Delta_1$. When $j$ and both dimensions are comparable, Eq.~\eqref{eq:cft:saddle-j} instead gives an interior saddle. For equal dimensions this interpolation is given by $\bar z_*=j(j+2\Delta_1)/(j+\Delta_1)^2$.

The moment calculated in the preceding subsection provides a direct check of the saddle approximation. Using $\Gamma(y+p)/\Gamma(y)\simeq y^p$ at large $y$ and fixed $p$, its classical limit is
\begin{equation}
 \left[\frac{\Delta_1\Delta_2}{j(\Delta_1+\Delta_2+j)}\right]^p
 =\left(\frac{1-\bar z_*}{\bar z_*}\right)^p.
\end{equation}
To compare the saddle with the PN calculation, we express the radius in terms of the angular action. With $J\simeq\hbar j$ and the circular PN parameter $x=\omA J/(\mu_m c^2)$, the ratio in Eq.~\eqref{eq:cft:saddle-j} becomes
\begin{equation}
 \frac{\bar z_*}{1-\bar z_*}=x(1+\nu_m x)+O(j^{-1}),
 \qquad \bar z_*=x+(\nu_m-1)x^2+O(x^3)+O(j^{-1}).
\end{equation}
Here we used the heavy-mass limit of Eq.~\eqref{eq:cft:mass} and the symmetric mass ratio $\nu_m=\mu_m/(m_1+m_2)$. In particular, $\bar z_* /(1-\bar z_*)=R_J^2/L^2$ in the classical limit, with $R_J$ the radius in the source-frame  given in Eq.~\eqref{eq:classical:RJ}. The term $\nu_m x^2$ in this ratio is the relativistic correction to the free circular radius.

We can now calculate the PN energy by expanding the crossed-block logarithmic profile at this radius. At generic $D>2$, the potential contribution has a leading power $((1-\bar z)/\bar z)^{\DeltaZero}$. Writing its relative corrections in powers of $\bar z/(1-\bar z)$, we obtain the normalized profile
\begin{equation}
 \left(\frac{1-\bar z}{\bar z}\right)^{\DeltaZero}
 \sum_{k=0}^{\infty}A_k\left(\frac{\bar z}{1-\bar z}\right)^k.
\end{equation}
We set $A_0=1$; the remaining $A_k$ depend on the exchanged representation. Their general-spin expressions are given in \S~\ref{sec:match:input}; through 2PN we need only $A_1$ and $A_2$. We absorb the overall normalization, including $f_{\rm ex}$, into the coupling $g$ by matching the Newtonian circular energy $-g/r_c^{2\DeltaZero}$. At 1PN the leading power contributes the factor $(1+\nu_m x)^{-\DeltaZero}=1-\DeltaZero\nu_m x+O(x^2)$ relative to its Newtonian value. The first correction to the profile contributes $A_1x$ at this order. Converting the anomalous dimension to the energy, the potential contribution at general dimension is
\begin{equation}
 \hbar\omA\gamma_{0,j}\big|_{\rm cl}
 =\frac{g}{r_c^{2 \DeltaZero}}\left[-1+x(-A_1+\DeltaZero\nu_m)+O(x^2)\right],
 \qquad r_c^2=\frac{J}{\mu_m\omA}.
\end{equation}
The $A_1$ term measures the first correction to the interaction profile, and the $\DeltaZero\nu_m$ term comes from evaluating the leading interaction at the relativistic radius. The oscillator Hamiltonian gives the circular energy $g[-1+x(\mathscr C_{110}+\mathscr C_{111})]/r_c^{2\DeltaZero}$. Equating the two energies determines $\mathscr C_{110}+\mathscr C_{111}=-A_1+\DeltaZero\nu_m$.

We can also use the inversion moments at finite spin to compare with the quantum oscillator. In the Newtonian limit $\Delta_i\to\infty$ at fixed $j$, the normalized contribution of the leading power $p=\DeltaZero$ becomes
\begin{equation}
 \hbar\omA\gamma_{0,j}\big|_{\rm N}
 =-g\left(\frac{\mu_m\omA}{\hbar}\right)^{\DeltaZero}
 \frac{\Gamma(j+1)}{\Gamma(j+1+\DeltaZero)}.
\end{equation}
The energy is $-g$ times the matrix element of $r^{-2\DeltaZero}$ in the lowest radial oscillator state of \S~\ref{sec:quantum}. Expanding the Gamma ratio at large $j$ gives the circular Newtonian energy and the corrections due to the finite width of the wavefunction.

The stress-tensor example of \S~\ref{sec:cft:physical} has $A_1=0$, so the 1PN finite-spin correction follows from the expansion of the leading moment with the overall coefficient factored out. To expand the moment in the heavy dimensions at fixed masses, we use
\begin{equation}
 \Delta_i=\frac{m_ic^2}{\hbar\omA}+(\DeltaZero + 1)+O(c^{-2}),\qquad
 \frac{\Gamma(y+p)}{\Gamma(y)}=y^p\left[1+\frac{p(p-1)}{2y}+O(y^{-2})\right],
\end{equation}
where $y$ is a large Gamma-function argument and $p$ is fixed. The ratio containing only $j$ and $\DeltaZero$ is kept exact. With the overall OPE product still factored out, the normalized stress-tensor contribution is
\begin{equation}
\begin{split}
 \left.\hbar\omA\gamma_{0,j}\right|_{\text{stress tensor}}
 ={}&-g\left(\frac{\mu_m\omA}{\hbar}\right)^{\DeltaZero}
 \frac{\Gamma(j+1)}{\Gamma(j+1+\DeltaZero)}\\
 &\times\bigg[1+\frac{\hbar\omA}{\mu_mc^2}
 \left(-\DeltaZero\nu_m(j+\DeltaZero)+\frac{\DeltaZero \left(\DeltaZero + 1\right)}{2}(1-\nu_m)\right)\\
 &\qquad+O(c^{-4})\bigg].
\end{split}
\end{equation}
In the correlated classical limit, $\hbar(j+\DeltaZero)\to J$. The term containing $j+\DeltaZero$ then produces the $\DeltaZero\nu_m$ correction to the circular energy. The remaining term is suppressed by $\hbar/J$. To compare this finite-spin correction with a quantum Hamiltonian at fixed physical masses, the physical OPE product must be restored; we carry out the comparison in \S~\ref{sec:match:finite}.

The relation between $\bar z_*$ and the circular radius also allows us to identify the radiative response of the bulk field in the CFT expansion. For scalar exchange, analytic continuation of the logarithmic profile to small $\bar z$ yields the origin-singular potential and the branch regular at the origin. The latter is fixed by the AdS boundary condition. Relative to the leading singular contribution its leading harmonic carries the suppression
\begin{equation}\label{eq:cft:regularscaling}
 \left(\frac{\omA J}{\mu_m c^2}\right)^{\DeltaZero}
 \sim \bar z_*^{\DeltaZero}
 \qquad (1\ll j\ll\Delta_1,\Delta_2).
\end{equation}
This reproduces the factor $c^{-2\DeltaZero}$ of the bulk monopole in Eq.~\eqref{eq:scalar:radiativepower}; each additional bulk multipole adds two powers of $1/c$. For the scalar, the radiative branch therefore contributes half-integer PN powers in $D=3,5$ through 2PN. In $D=2,4,6$ the branches overlap at integer orders and must be combined before taking the dimensional limit, giving possible logarithms and finite coefficient shifts.

The radial recursion acts on the full single-exchange data. To extract the potential coefficients we distinguish the radiative powers by their $D$ dependence at general dimension, or work at $D\geq7$ through 2PN, where the radiative branch is beyond the retained order. The continuation to lower dimensions follows the bulk prescription of \S~\ref{sec:match:dimensions}.

For the scalar, the classical saddle gives an explicit check of this identification. The regular crossed-block profile in the inversion result of Ref.~\cite{Maxfield:2022nat} is the hypergeometric function appearing in the static potential $U_{\rm reg}$ of \S~\ref{sec:classical:circular}. The same connection formula fixes its normalization once the Newtonian coupling is matched, giving
\begin{equation}
 \hbar\omA\gamma_{0,j}^{(1),\rm reg}\ \longrightarrow\ U_{\rm reg}(R_J),\qquad
 \frac{R_J^2}{L^2}=\frac{\bar z_*}{1-\bar z_*},\qquad J\simeq\hbar j.
\end{equation}
Expanding the radiative field and the radius in Eq.~\eqref{eq:classical:RJ} gives the circular PN energy. This fixes the scalar circular contribution to the comparison in \S~\ref{sec:match:representations}. We can now turn to the radial variations of the energy.

\subsection{Zhou's crossed-channel Casimir recursion}\label{sec:cft:casimir}\label{sec:cft:dimension}

The circular calculation fixes the sum $\mathscr C_{110}+\mathscr C_{111}$ at 1PN. Radial excitation samples the interaction at different radii and momenta and thus provides a second measurement with which to separate these coefficients. To obtain the corresponding CFT data, we use the equation obeyed by the crossed conformal block. Zhou showed that the crossed-channel quadratic Casimir acts on each direct-channel block by a five-term shift relation (Eqs.~(4.42)--(4.43) of Ref.~\cite{Zhou:2018rec}); see also the partial-wave identities of Dolan and Osborn~\cite{DolanOsborn2011}. We derive the radial recurrence for the projected single-exchange data at finite external dimensions and spin. The five-term action on entire blocks incorporates the descendants discussed in \S~\ref{sec:cft:lightcone}.

Consider the contribution of an exchanged primary of dimension $\Dex$ and spin $s_{\rm ex}$. The eigenvalue of its quadratic Casimir is
\begin{equation}\label{eq:cft:excasimir}
 2\lambda_{\rm ex}=\Dex(\Dex-2\DeltaZero-2)+s_{\rm ex}(s_{\rm ex}+2\DeltaZero).
\end{equation}
The crossed-channel block $g^t_{\Dex,s_{\rm ex}}(z,\bar z)$ is evaluated at $1-z,1-\bar z$. Each pair of external operators in this channel consists of a scalar and its conjugate, so the two external-dimension differences of this block vanish. Half the quadratic Casimir in the original cross ratios is then
\begin{equation}\tag{\ref*{eq:cft:excasimir}a}\label{eq:cft:Dt}
\begin{split}
\mathcal D_t={}&z(1-z)^2\partial_z^2+(1-z)^2\partial_z\\
&+\bar z(1-\bar z)^2\partial_{\bar z}^2+(1-\bar z)^2\partial_{\bar z}\\
&+2\DeltaZero\frac{(1-z)(1-\bar z)}{z-\bar z}
\left(z\partial_z-\bar z\partial_{\bar z}\right).
\end{split}
\end{equation}
The derivatives hold the other cross ratio fixed. The crossed block obeys $\mathcal D_t g^t_{\Dex,s_{\rm ex}}=\lambda_{\rm ex}g^t_{\Dex,s_{\rm ex}}$. In the reduced four-point function of \S~\ref{sec:cft:fourpoint} this block is multiplied by $\mathcal G^{(0)}=(z\bar z)^{(\Delta_1+\Delta_2)/2}/[(1-z)(1-\bar z)]^{\Delta_2}$. We therefore conjugate the differential operator by this prefactor and shift it by the exchanged eigenvalue, using Zhou's sign and normalization~\cite{Zhou:2018rec}:
\begin{equation}\tag{\ref*{eq:cft:excasimir}b}\label{eq:cft:Et}
 \mathcal E_t[f]=2\lambda_{\rm ex} f-2\mathcal G^{(0)}\mathcal D_t\left[\frac{f}{\mathcal G^{(0)}}\right].
\end{equation}
This defines $\mathcal E_t$ on an arbitrary reduced-correlator function $f(z,\bar z)$. The eigenvalue equation consequently takes the form
\begin{equation}\tag{\ref*{eq:cft:excasimir}c}\label{eq:cft:Etannihilation}
 \mathcal E_t\left[\mathcal G^{(0)}g^t_{\Dex,s_{\rm ex}}\right]=0.
\end{equation}
For use directly on the $12$-channel blocks it is useful to write the differential operator explicitly. In conjugating each derivative, we use
$\mathcal G^{(0)}\partial_\xi(f/\mathcal G^{(0)})=\partial_\xi f-[ (\Delta_1+\Delta_2)/(2\xi)+\Delta_2/(1-\xi)]f$,
where $\xi$ runs over $z,\bar z$. Applying this rule twice to the second derivatives in Eq.~\eqref{eq:cft:Dt} gives
\begin{equation}\tag{\ref*{eq:cft:excasimir}d}\label{eq:cft:Etexplicit}
\begin{split}
\mathcal E_t={}&2\lambda_{\rm ex}+4\DeltaZero\Delta_2
 -4\DeltaZero\frac{(1-z)(1-\bar z)}{z-\bar z}(z\partial_z-\bar z\partial_{\bar z})\\
&-2\sum_{\xi\in\{z,\bar z\}}\bigg[\xi(1-\xi)^2\partial_\xi^2\\
&\quad +(1-\xi)\big[(1-\Delta_1-\Delta_2)(1-\xi)-2\Delta_2\xi\big]\partial_\xi\\
&\quad +\frac{(\Delta_1+\Delta_2)^2(1-\xi)^2}{4\xi}
 +\Delta_2(\Delta_1+\Delta_2-1)(1-\xi)\\
&\quad +\Delta_2(\Delta_2-1)\xi\bigg].
\end{split}
\end{equation}
The constant $4\DeltaZero\Delta_2$ comes from the conjugation of the mixed-coordinate term in Eq.~\eqref{eq:cft:Dt}. The differential equation \eqref{eq:cft:Etannihilation} thus acts on the crossed contribution expressed with the same prefactor as the direct-channel expansion.

The inversion in \S~\ref{sec:cft:physical} determines the physical primary data from the double discontinuity. To use the homogeneous equation \eqref{eq:cft:Etannihilation} for those data, we assume that the projection onto the physical contribution preserves the equation for the derivative-block coefficients. The shadow of dimension $D-\Dex$ has the same Casimir eigenvalue, so the inversion prescription is needed to select the physical branch. A complete exchange Witten diagram can also have a contact source in its Casimir equation. The following recurrence is for the projected contribution, within the spin domain and mixing assumptions of \S~\ref{sec:cft:physical} and \S~\ref{sec:cft:fourpoint}.

To turn the Casimir equation into a relation among the direct-channel coefficients, it is convenient to use Zhou's normalization of the blocks,
\begin{equation}\label{eq:cft:Fdefinition}
 F_{\Delta,j}=\frac{(\DeltaZero)_j}{(2\DeltaZero)_j}\,g_{\Delta,j},
\end{equation}
using the Pochhammer symbol introduced in \S~\ref{sec:cft:physical}. In this normalization, the action of the explicit operator \eqref{eq:cft:Etexplicit} on a block is given by Zhou's five-term identity
\begin{equation}\label{eq:cft:five}
\begin{split}
\mathcal E_tF_{\Delta,j}={}&R_{\Delta,j}F_{\Delta-1,j+1}+S_{\Delta,j}F_{\Delta-1,j-1}\\
&+T_{\Delta,j}F_{\Delta+1,j+1}+U_{\Delta,j}F_{\Delta+1,j-1}
+W_{\Delta,j}F_{\Delta,j}.
\end{split}
\end{equation}
The coefficients in this identity are functions of the direct-channel dimension and spin. Specializing Zhou's result to our pairwise-conjugate correlator gives the dimension-lowering coefficients
\begin{equation}\tag{\ref*{eq:cft:five}a}\label{eq:cft:Rlocal}
\begin{split}
 R_{\Delta,j}&=-\frac{(j+2\DeltaZero)(\Delta-\Delta_1-\Delta_2-j)^2}{2(j+\DeltaZero)},\\
 S_{\Delta,j}&=R_{\Delta,-j-2\DeltaZero}.
\end{split}
\end{equation}
and the dimension-raising coefficients
\begin{equation}\tag{\ref*{eq:cft:five}b}\label{eq:cft:Tlocal}
\begin{split}
 T_{\Delta,j}={}&-
 \frac{[(\Delta+j)^2-(\Delta_1-\Delta_2)^2]^2(\Delta+\Delta_1+\Delta_2+j-2\DeltaZero-2)^2}
 {32(\Delta-\DeltaZero)(\Delta-\DeltaZero-1)(\Delta+j)^2}\\
 &\times\frac{(\Delta-1)(\Delta-2\DeltaZero)(j+2\DeltaZero)}
 {(\Delta+j-1)(\Delta+j+1)(j+\DeltaZero)},\\[3pt]
 U_{\Delta,j}={}&T_{\Delta,-j-2\DeltaZero}.
\end{split}
\end{equation}
The spin reflection in these formulas is at fixed $\Delta$. For the diagonal term, define the quadratic Casimir of a representation as $C(\Delta,j)=\Delta(\Delta-2\DeltaZero-2)+j(j+2\DeltaZero)$. Then
\begin{equation}\tag{\ref*{eq:cft:five}c}\label{eq:cft:Wlocal}
\begin{split}
 W_{\Delta,j}={}&2\lambda_{\rm ex}+\tfrac12\big[C(\Delta,j)-2C(\Delta_1,0)-2C(\Delta_2,0)\big]\\
 &+\frac{(\Delta_1-\Delta_2)^2(\Delta_1+\Delta_2-2\DeltaZero-2)^2[C(\Delta,j)+4\DeltaZero]}
 {2(\Delta+j-2)(\Delta+j)(-\Delta+j+2\DeltaZero)(-\Delta+j+2\DeltaZero+2)}.
\end{split}
\end{equation}
The dependence on the exchanged representation enters through $2\lambda_{\rm ex}$ in the diagonal term. The shift coefficients and their rational combinations are also collected in \S~\ref{app:cft:recursion} for use in the explicit spectral calculations.

To understand how this identity relates the radial energies, we express its shifts in terms of the radial and angular quantum numbers. At the generalized-free dimension $\Delta=\Delta^{(0)}_{n,j}=\Delta_1+\Delta_2+2n+j$, the change in radial level is half the change in twist. For example, the term proportional to $R$ lowers the dimension by one and raises the spin by one, thereby lowering $n$ by one. The term proportional to $T$ raises both the dimension and spin by one, leaving $n$ unchanged. Table~\ref{tab:cft:casimirshifts} lists the five shifts. We use subscripts $n,j$ on the coefficients to denote their evaluation at $\Delta^{(0)}_{n,j}$.

\begin{table}[H]
\centering
\begin{tabular}{c c c}
\toprule
Coefficient & $(\Delta,j)$ of the resulting block & $(n,j)$ of the resulting block \\
\midrule
$R_{n,j}$ & $(\Delta-1,j+1)$ & $(n-1,j+1)$ \\
$S_{n,j}$ & $(\Delta-1,j-1)$ & $(n,j-1)$ \\
$T_{n,j}$ & $(\Delta+1,j+1)$ & $(n,j+1)$ \\
$U_{n,j}$ & $(\Delta+1,j-1)$ & $(n+1,j-1)$ \\
$W_{n,j}$ & $(\Delta,j)$ & $(n,j)$ \\
\bottomrule
\end{tabular}
\caption{The shifts produced by the crossed-channel Casimir acting on a direct-channel double-twist block of dimension $\Delta=\Delta^{(0)}_{n,j}$. The dimension changes in the middle column follow Zhou's five-term identity; the right column expresses the same changes in terms of the radial quantum number.}
\label{tab:cft:casimirshifts}
\end{table}

We now apply the identity to the direct-channel expansion at single exchange. As in Eq.~\eqref{eq:cft:log}, shifting a primary dimension by $\gamma_{n,j}$ generates a dimension derivative of its conformal block. Expressed in the normalization of Eq.~\eqref{eq:cft:Fdefinition}, the coefficient of this derivative is
\begin{equation}\label{eq:cft:Bdef}
 \mathcal B_{n,j}=\frac{(2\DeltaZero)_j}{(\DeltaZero)_j}\,a^{(0)}_{n,j}\gamma_{n,j},
\end{equation}
where $a^{(0)}_{n,j}$ is the generalized-free OPE product of the two constituent operators. Its explicit expression is given below. The equation for these coefficients can be obtained by differentiating Eq.~\eqref{eq:cft:five} with respect to $\Delta$ at fixed spin and fixed external and exchanged dimensions. Since $\mathcal E_t$ is independent of the trial dimension $\Delta$, it commutes with this derivative. For the term proportional to $R$, for example, the product rule gives
\begin{equation}\tag{\ref*{eq:cft:Bdef}a}\label{eq:cft:derivativeR}
\begin{split}
\partial_\Delta\big(R_{\Delta,j}F_{\Delta-1,j+1}\big)
={}&R_{\Delta,j}\partial_\Delta F_{\Delta-1,j+1}\\
&+(\partial_\Delta R_{\Delta,j})F_{\Delta-1,j+1}.
\end{split}
\end{equation}
The first term carries the derivative of the shifted block and therefore contributes to the logarithmic part of the correlator. The second term is an ordinary block, as are the contributions obtained by applying Eq.~\eqref{eq:cft:five} to the ordinary blocks multiplying the shifts of the OPE products. Consequently the logarithmic terms, with the descendants organized into blocks, give a closed equation for $\mathcal B_{n,j}$. To convert these coefficients to energies, we use the free OPE products of the two distinguishable scalars (in the normalization of $g_{\Delta,j}$)~\cite{Fitzpatrick:2011dm,Karateev:2018oml}:
\begin{equation}\tag{\ref*{eq:cft:Bdef}b}\label{eq:cft:OPElocal}
\begin{split}
a^{(0)}_{n,j}={}&\frac{(\Delta_1-\DeltaZero)_n(\Delta_2-\DeltaZero)_n
(\Delta_1)_{n+j}(\Delta_2)_{n+j}}
{n!j!\,(j+\DeltaZero+1)_n(\Delta_1+\Delta_2+n-2\DeltaZero-1)_n}\\
&\times\frac{1}{(\Delta_1+\Delta_2+2n+j-1)_j
(\Delta_1+\Delta_2+n+j-\DeltaZero-1)_n}.
\end{split}
\end{equation}
This expression fixes the normalization at every radial level.

To construct the radial recurrence, collect the coefficient of the dimension derivative of the block at $(n,j+1)$ in the homogeneous Casimir equation. Reading the shifts in Table~\ref{tab:cft:casimirshifts} in reverse identifies the five contributing blocks. The $R$ shift arrives from $(n+1,j)$, the $T,W,S$ shifts arrive from $(n,j)$, $(n,j+1)$ and $(n,j+2)$ respectively, and the $U$ shift arrives from $(n-1,j+2)$. Thus
\begin{equation}\label{eq:cft:recB}
\begin{split}
0={}&R_{n+1,j}\mathcal B_{n+1,j}+T_{n,j}\mathcal B_{n,j}
+W_{n,j+1}\mathcal B_{n,j+1}\\
&+S_{n,j+2}\mathcal B_{n,j+2}+U_{n-1,j+2}\mathcal B_{n-1,j+2}.
\end{split}
\end{equation}
The only unknown from the next radial family in this equation is $\mathcal B_{n+1,j}$. Its coefficient, $R_{n+1,j}=-2(n+1)^2(j+2\DeltaZero)/(j+\DeltaZero)$, is nonzero at generic parameters in our spin range. Substituting Eq.~\eqref{eq:cft:Bdef} and dividing by this coefficient and by the corresponding free normalization gives the recurrence for the anomalous dimensions,
\begin{equation}\label{eq:cft:rec}
\begin{split}
\gamma_{n+1,j}={}&C^{(0)}_{n,j}\gamma_{n,j}+C^{(1)}_{n,j}\gamma_{n,j+1}\\
&+C^{(2)}_{n,j}\gamma_{n,j+2}+C^{(3)}_{n,j}\gamma_{n-1,j+2},
\end{split}
\end{equation}
where
\begin{equation}\label{eq:cft:recweights}
\begin{aligned}
C^{(0)}_{n,j}&=-\frac{T_{n,j}}{R_{n+1,j}}\frac{a^{(0)}_{n,j}}{a^{(0)}_{n+1,j}},
& C^{(1)}_{n,j}&=-\frac{W_{n,j+1}}{R_{n+1,j}}\frac{j+2\DeltaZero}{j+\DeltaZero}\frac{a^{(0)}_{n,j+1}}{a^{(0)}_{n+1,j}},\\[3pt]
C^{(2)}_{n,j}&=-\frac{S_{n,j+2}}{R_{n+1,j}}\frac{(j+2\DeltaZero)_2}{(j+\DeltaZero)_2}\frac{a^{(0)}_{n,j+2}}{a^{(0)}_{n+1,j}},
& C^{(3)}_{n,j}&=-\frac{U_{n-1,j+2}}{R_{n+1,j}}\frac{(j+2\DeltaZero)_2}{(j+\DeltaZero)_2}\frac{a^{(0)}_{n-1,j+2}}{a^{(0)}_{n+1,j}}.
\end{aligned}
\end{equation}
The ratios of the generalized-free OPE products convert the recurrence for block coefficients into a recurrence for energies. Explicit rational expressions for these weights are collected in \S~\ref{app:cft:recursion}. The lower boundary of the radial spectrum is at $n=0$: the dimension-lowering coefficient $R_{0,j}$ vanishes there, and we omit the term involving $\gamma_{-1,j+2}$ before evaluating its weight. Thus the recurrence can be started with the leading family alone.

The starting function $\gamma_{0,j}$ is obtained by inverting $H^{\log,0}(\bar z)$ according to Eq.~\eqref{eq:cft:seed}. For the potential profile of \S~\ref{sec:cft:NRinversion}, denote its overall coefficient by $\mathcal N_{\rm ex}$, so that the coefficient of $((1-\bar z)/\bar z)^{\DeltaZero-k}$ in $H^{\log,0}$ is $\mathcal N_{\rm ex} A_k$, with $A_0=1$. The representation determines $A_1,A_2$ through 2PN as described in \S~\ref{sec:match:input}. The exact moment of each of these powers from \S~\ref{sec:cft:physical} gives the finite-spin input
\begin{equation}\tag{\ref*{eq:cft:recweights}a}\label{eq:cft:localinversion}
\begin{split}
\gamma_{0,j}\big|_{\rm pot}={}&2f_{\rm ex}\mathcal N_{\rm ex}\sum_{k=0}^2 A_k
 \frac{\Gamma(\Delta_1)\Gamma(\Delta_2)}{\Gamma(\Delta_1-p)\Gamma(\Delta_2-p)}\\
&\times\frac{\Gamma(j+1)\Gamma(\Delta_1+\Delta_2+j-1-p)}
 {\Gamma(j+1+p)\Gamma(\Delta_1+\Delta_2+j-1)},\qquad p=\DeltaZero-k.
\end{split}
\end{equation}
Here the sum is truncated for the integer-PN potential calculation; the radiative profile is inverted separately and included when it contributes at the retained orders. The full normalization $2f_{\rm ex}\mathcal N_{\rm ex}$ is common to the different spins of this family. Its relation to the bulk coupling, including finite-mass corrections, is discussed in \S~\ref{sec:match:finite}. Inserting the leading-family function at three neighboring spins in Eq.~\eqref{eq:cft:rec}, with $n=0$, gives the first excited radial family,
\begin{equation}\label{eq:cft:n1explicit}
 \gamma_{1,j}=C^{(0)}_{0,j}\gamma_{0,j}+C^{(1)}_{0,j}\gamma_{0,j+1}+C^{(2)}_{0,j}\gamma_{0,j+2}.
\end{equation}
To find the second excited family at the same spin we set $n=1$ in the recurrence,
\begin{equation}\tag{\ref*{eq:cft:n1explicit}a}\label{eq:cft:n2explicit}
\begin{split}
\gamma_{2,j}={}&C^{(0)}_{1,j}\gamma_{1,j}+C^{(1)}_{1,j}\gamma_{1,j+1}\\
&+C^{(2)}_{1,j}\gamma_{1,j+2}+C^{(3)}_{1,j}\gamma_{0,j+2}.
\end{split}
\end{equation}
The three values of $\gamma_{1,j}$ with their respective spin shifts are obtained by evaluating Eq.~\eqref{eq:cft:n1explicit} at $j$, $j+1$ and $j+2$. Hence the second radial level is determined by five values of the leading-family function, from $j$ to $j+4$. The same construction for the third level is illustrated in Table~\ref{tab:cft:radialband}. From the second excited level onwards each row is calculated from the preceding two rows: for instance, the last entry $\gamma_{3,j}$ uses $\gamma_{2,j}$, $\gamma_{2,j+1}$, $\gamma_{2,j+2}$ and $\gamma_{1,j+2}$.

\begin{table}[H]
\centering
\setlength{\tabcolsep}{4pt}
\begin{tabular}{c c c c c c c c}
\toprule
Radial level & $j$ & $j+1$ & $j+2$ & $j+3$ & $j+4$ & $j+5$ & $j+6$ \\
\midrule
$n=0$ & $\gamma_{0,j}$ & $\gamma_{0,j+1}$ & $\gamma_{0,j+2}$ & $\gamma_{0,j+3}$ & $\gamma_{0,j+4}$ & $\gamma_{0,j+5}$ & $\gamma_{0,j+6}$ \\
$n=1$ & $\gamma_{1,j}$ & $\gamma_{1,j+1}$ & $\gamma_{1,j+2}$ & $\gamma_{1,j+3}$ & $\gamma_{1,j+4}$ & & \\
$n=2$ & $\gamma_{2,j}$ & $\gamma_{2,j+1}$ & $\gamma_{2,j+2}$ & & & & \\
$n=3$ & $\gamma_{3,j}$ & & & & & & \\
\bottomrule
\end{tabular}
\caption{Illustration of the radial recursion for the target $\gamma_{3,j}$. The leading-family data occupy a band of seven spins. At each subsequent radial level the band is shortened by two spins. All the entries in a row are evaluated before proceeding to the next row.}
\label{tab:cft:radialband}
\end{table}

In general, to reach $(n,j)$ we start with the leading-family data at the $2n+1$ spins from $j$ to $j+2n$. For the projected contribution the same OPE coupling product multiplies every radial level. The leading-family inversion, the Casimir eigenvalue and the generalized-free coefficients then determine its radial dependence. We apply it separately to each exchanged primary before summing the contributions. The neighboring spins must be kept distinct in the calculation: terms subleading in an individual large-spin expansion can contribute to the leading radial variation after the shifts have been combined. Supplementary Note~4 gives the full leading-family inversion and the explicit first three excited families obtained by this recurrence, as well as the conserved-exchange specialization. Its expressions are unexpanded in the constituent dimensions and spin; the projection is the one used in this section.

The scalar and conserved-exchange comparisons below provide checks of the use of the projected data in this recurrence. An independent physical inversion and projection at higher radial levels for generic spinning exchange with unequal external dimensions remains to be carried out; the closed-form lightcone expansions of Ref.~\cite{LiLightcone2019} provide input for that calculation. At exceptional dimensions we take the limit of the complete relations, including the block normalization, and identify the physical exchange contributions separately in two dimensions. The spin domain remains that specified in \S~\ref{sec:cft:physical}.

Through 2PN the first three radial families suffice to measure the classical near-circular coefficients, with the third excited family providing a further test. To make use of these data, we must relate the quantum level spacings to the derivatives of the classical energy with respect to radial action.

\subsection{Radial recursion and the spectrum}\label{sec:cft:radialrecursion}

The spacings of the first three radial levels measure the frequency of small radial oscillations about the circular orbit and its variation with eccentricity. In \S~\ref{sec:classical} we described this dependence using the radial action $I_r=(2\pi)^{-1}\oint p_r\,dr$, where $p_r$ is the radial momentum. The circular orbit has $I_r=0$. Let $\delta E(I_r,J)$ be the single-exchange correction to the classical Delaunay energy at fixed angular action $J$. The corresponding quantum energy shift is $\hbar\omA\gamma_{n,j}$, where we suppress the superscript denoting single exchange in the following argument.

Raising $n$ by one increases the semiclassical radial action by $\hbar$. The free radial spacing is $2\hbar\omA$, and the interaction changes this spacing between the first two levels by $\hbar\omA(\gamma_{1,j}-\gamma_{0,j})$. Dividing by $\hbar$ and taking the classical limit at fixed $J\simeq\hbar j$, masses and classical interaction strength gives the correction to the radial frequency,

\begin{equation}\label{eq:cft:radialderivative}
\lim_{\hbar\to0}\omA(\gamma_{1,j}-\gamma_{0,j})
=\left.\partial_{I_r}\delta E(I_r,J)\right|_{I_r=0},
\end{equation}
The classical radial frequency is $\partial E/\partial I_r$, and is equal to $2\omA$ for the free oscillator. We can similarly obtain its first variation with the radial action by comparing the spacings between the first and second excited levels and between the ground and first excited levels. In a Taylor expansion of $\delta E(I_r,J)$ about $I_r=0$, the second difference cancels the constant and linear terms, leaving $\hbar^2\partial^2_{I_r}\delta E(0,J)$ to leading order. The lowest radial energy and the second difference therefore give
\begin{equation}\tag{\ref*{eq:cft:radialderivative}a}\label{eq:cft:radialderivative2}
\begin{split}
\lim_{\hbar\to0}\hbar\omA\gamma_{0,j}&=\delta E(0,J),\\
\lim_{\hbar\to0}\frac{\omA}{\hbar}
(\gamma_{2,j}-2\gamma_{1,j}+\gamma_{0,j})
&=\left.\partial^2_{I_r}\delta E(I_r,J)\right|_{I_r=0}.
\end{split}
\end{equation}
These limits assume a smooth semiclassical expansion near the circular orbit, including the quantum corrections. To see how the limits are realized in the CFT calculation, we will need to resolve the dependence on $n$ at each order in the inverse spin.

For the integer-PN potential calculation we use Eq.~\eqref{eq:cft:localinversion} in the recurrence \eqref{eq:cft:rec}, with the projection specified in \S~\ref{sec:cft:casimir}. The external dimensions and the exchanged representation are held fixed at all the neighboring spins. The mass--dimension relation \eqref{eq:cft:mass}, on its positive-dimension branch, then gives $\Delta_i=\DeltaZero+1+\sqrt{(\DeltaZero+1)^2+m_i^2c^4/(\hbar^2\omA^2)}$. We expand the result in $1/c^2$ at fixed $n,j$, followed by the large-$j$ expansion at fixed $n$.

As in the quantum oscillator calculation, we use $J=\hbar(j+\DeltaZero)$, $r_c^2=J/(\mu_m\omA)$ and $x=\omA J/(\mu_mc^2)$. When the leading-family function is evaluated at a neighboring spin $j+r$, the angular action changes to $J+\hbar r$. The corresponding circular energy scale is $g/r_c^{2\DeltaZero}\,[1+r/(j+\DeltaZero)]^{-\DeltaZero}$ and the PN parameter becomes $x[1+r/(j+\DeltaZero)]$. Including these changes in the expansion of the recurrence gives the energy in units of the circular energy scale at spin $j$. For the integer-PN potential contribution we obtain
\begin{equation}\tag{\ref*{eq:cft:radialderivative}b}\label{eq:cft:radialgrading}
\begin{split}
\hbar\omA\gamma_{n,j}^{(1)}={}&\frac{g}{r_c^{2\DeltaZero}}
\sum_{\alpha_1=0}^2 x^{\alpha_1}
\bigg[f_{00}^{(\alpha_1,1)}\\
&+\frac{f_{10}^{(\alpha_1,1)}+n f_{11}^{(\alpha_1,1)}}{j+\DeltaZero}\\
&+\frac{f_{20}^{(\alpha_1,1)}+n f_{21}^{(\alpha_1,1)}+n^2 f_{22}^{(\alpha_1,1)}}{(j+\DeltaZero)^2}
+O((j+\DeltaZero)^{-3})\bigg]+O(gc^{-6}).
\end{split}
\end{equation}
Here $f_{kq}^{(\alpha_1,1)}$ is the coefficient of $n^q/(j+\DeltaZero)^k$ at PN order $\alpha_1$ and single exchange. The polynomial in $n$ has degree at most $k$ at inverse-spin order $k$ for the spectrum considered here. \S~\ref{app:cft} gives the coefficients up to $k=3$. The radiative response is treated with the dimensional prescription of \S~\ref{sec:cft:NRinversion} wherever it contributes through 2PN.

Consider the energy differences at a given PN order. The first difference cancels the terms independent of $n$, and the second difference also cancels the terms linear in $n$. From Eq.~\eqref{eq:cft:radialgrading}, the leading terms in the three measurements are
\begin{equation}\tag{\ref*{eq:cft:radialderivative}c}\label{eq:cft:radialdifferences}
\begin{array}{c@{\quad}l}
 \text{Leading family}: & f_{00}^{(\alpha_1,1)}+O((j+\DeltaZero)^{-1}),\\[3pt]
 \text{First radial difference}: & \displaystyle\frac{f_{11}^{(\alpha_1,1)}}{j+\DeltaZero}+O((j+\DeltaZero)^{-2}),\\[8pt]
 \text{Second radial difference}: & \displaystyle\frac{2 f_{22}^{(\alpha_1,1)}}{(j+\DeltaZero)^2}+O((j+\DeltaZero)^{-3}).
\end{array}
\end{equation}
Multiplying these expressions by $gx^{\alpha_1}/r_c^{2\DeltaZero}$ gives the energy combinations in Eqs.~\eqref{eq:cft:radialderivative} and~\eqref{eq:cft:radialderivative2}. Since $\hbar(j+\DeltaZero)=J$, dividing the first and second differences of the energies by $\hbar$ and $\hbar^2$, respectively, gives finite limits. In particular, the first three terms in the classical Taylor expansion in $I_r/J$ have coefficients $f_{00}^{(\alpha_1,1)}$, $f_{11}^{(\alpha_1,1)}$ and $f_{22}^{(\alpha_1,1)}$ in units of $gx^{\alpha_1}/r_c^{2\DeltaZero}$. More generally, the replacement $n\simeq I_r/\hbar$ in the highest-degree terms identifies the classical Taylor coefficients, since $n^q/(j+\DeltaZero)^k\simeq I_r^q\hbar^{k-q}/J^k$. The lower radial powers give quantum corrections. In particular a finite zero-point shift of $n$ changes only the lower powers and leaves the extracted classical derivatives unchanged. This argument extracts local Taylor coefficients around the circular orbit from the fixed-$n$ expansion.

The Newtonian spectrum illustrates the procedure and allows us to compare the radial recursion directly with the quantum oscillator. In the leading-family Newtonian energy of \S~\ref{sec:cft:NRinversion}, the spin dependence is entirely in the ratio $\Gamma(j+1)/\Gamma(j+1+\DeltaZero)$. The identity $\Gamma(y+r)/\Gamma(y)=(y)_r$ gives the ratio of the shifts at spins $j+r$ and $j$ as $(j+1)_r/(j+1+\DeltaZero)_r$. In the same heavy-dimension limit at fixed $j$, exchanged Casimir and nonzero mass ratio, the three weights needed for the first radial step of Eq.~\eqref{eq:cft:recweights} become
\begin{equation}\tag{\ref*{eq:cft:radialderivative}c.i}\label{eq:cft:Newtonianweights}
\begin{split}
 C^{(0)}_{0,j}\big|_{\rm N}&=-(j+\DeltaZero+1),\\
 C^{(1)}_{0,j}\big|_{\rm N}&=\frac{2(j+\DeltaZero+1)(j+\DeltaZero+2)}{j+1},\\
 C^{(2)}_{0,j}\big|_{\rm N}&=-\frac{(j+\DeltaZero+2)(j+2\DeltaZero+1)}{j+1}.
\end{split}
\end{equation}
Dividing Eq.~\eqref{eq:cft:n1explicit} by the Newtonian shift at spin $j$ and substituting the three weights and the moment ratios gives $-(j+\DeltaZero+1)+2(j+\DeltaZero+2)-(j+2\DeltaZero+1)(j+2)/(j+\DeltaZero+1)$. Combining these terms we obtain
\begin{equation}
 \frac{\gamma_{1,j}|_{\rm N}}{\gamma_{0,j}|_{\rm N}}
 =1+\frac{\DeltaZero \left(\DeltaZero - 1\right)}{j+\DeltaZero+1}.
\end{equation}
The ratio agrees with Eq.~\eqref{eq:quant:ratio} at finite spin. The leading-family energy tends to $-g/r_c^{2\DeltaZero}$ at large spin, giving $f_{00}^{(0,1)}=-1$. The leading difference of the two radial energies is then $-g\DeltaZero(\DeltaZero-1)/[r_c^{2\DeltaZero}(j+\DeltaZero)]$, so that $f_{11}^{(0,1)}=-\DeltaZero(\DeltaZero-1)$. This coefficient also follows from the classical average of the Newtonian interaction on a free eccentric orbit in \S~\ref{sec:classical}. The subleading inverse-spin terms provide a comparison with the finite-width quantum oscillator states.

At 1PN the leading-family inversion contains the first correction $A_1$ to the crossed-block profile and the relativistic correction to the leading moment. The recurrence weights also receive a correction from the mass dependence of the external dimensions. We write $|_{[a]}$ for the contribution at $a$PN, including its power of $1/c$. Expanding the first radial step gives
\begin{equation}\tag{\ref*{eq:cft:radialderivative}c.ii}\label{eq:cft:1PNproduct}
\begin{split}
 \gamma_{1,j}\big|_{[1]}=\sum_{r=0}^2\big[&C^{(r)}_{0,j}\big|_{[0]}\gamma_{0,j+r}\big|_{[1]}\\
 &+C^{(r)}_{0,j}\big|_{[1]}\gamma_{0,j+r}\big|_{[0]}\big].
\end{split}
\end{equation}
We can use this expression to calculate the first radial variation at 1PN explicitly. First expand the Gamma-function moments in Eq.~\eqref{eq:cft:localinversion} as in \S~\ref{sec:cft:NRinversion}. In the following 1PN ratios we hold the common normalization at its Newtonian value; the correction to it is restored for physical finite-spin comparisons. The $A_1$ moment is suppressed relative to the leading moment by $\hbar\omA(j+\DeltaZero)/(\mu_mc^2)$ at Newtonian order in the moment ratio. Together with the heavy-dimension correction to the leading moment this gives, at the neighboring spin $j+r$,
\begin{equation}\tag{\ref*{eq:cft:radialderivative}c.iii}\label{eq:cft:seed1PNratio}
\begin{split}
\frac{\gamma_{0,j+r}|_{[1]}}{\gamma_{0,j+r}|_{[0]}}
=\frac{\hbar\omA}{\mu_mc^2}\bigg[&(A_1-\DeltaZero\nu_m)(j+r+\DeltaZero)\\
&+\frac{\DeltaZero(\DeltaZero+1)}{2}(1-\nu_m)\bigg].
\end{split}
\end{equation}
The term proportional to $j+\DeltaZero$ at $r=0$ determines the circular 1PN energy. A correction to the common OPE normalization of order $\hbar\omA/(\mu_mc^2)$ is independent of $r$ and affects the finite-spin terms, as discussed in \S~\ref{sec:match:finite}.

Next consider the second term in Eq.~\eqref{eq:cft:1PNproduct}. In this term the ratio of the neighboring leading-family shifts is the Newtonian Pochhammer ratio calculated above. Expanding the exact weights \eqref{eq:cft:recweights} using the mass--dimension relation and summing with this ratio gives
\begin{equation}\tag{\ref*{eq:cft:radialderivative}c.iv}\label{eq:cft:weight1PNsum}
\begin{split}
\sum_{r=0}^2 C^{(r)}_{0,j}|_{[1]}\frac{(j+1)_r}{(j+1+\DeltaZero)_r}
=\frac{\hbar\omA}{\mu_mc^2}\big[\lambda_{\rm ex}+\DeltaZero(\DeltaZero+1)(1-\nu_m)\big].
\end{split}
\end{equation}
The mass ratio is held fixed in this expansion. The exchanged Casimir enters through the diagonal coefficient $W$ in Eq.~\eqref{eq:cft:Wlocal}. This combination of weights has a finite large-spin coefficient even though the individual weights grow with spin.

To form the radial difference, subtract $\gamma_{0,j}|_{[1]}$ from Eq.~\eqref{eq:cft:1PNproduct}. The first term of that equation contains the Newtonian weights multiplying the 1PN seed at the three spins. Their sum against the Newtonian moment ratios is the Newtonian radial ratio derived above. The part due to the spin shifts is fixed by $\sum_{r=0}^{2}r C^{(r)}_{0,j}|_{[0]}(j+1)_r/(j+1+\DeltaZero)_r=2\DeltaZero(\DeltaZero-1)/(j+\DeltaZero+1)$. Combining these results with Eq.~\eqref{eq:cft:weight1PNsum} gives the leading large-spin radial difference,
\begin{equation}\tag{\ref*{eq:cft:radialderivative}c.v}\label{eq:cft:1PNdiffexplicit}
\begin{split}
\frac{(\gamma_{1,j}-\gamma_{0,j})|_{[1]}}{\gamma_{0,j}|_{[0]}}
={}&\frac{\hbar\omA}{\mu_mc^2}\big[\DeltaZero(\DeltaZero-1)(A_1-\DeltaZero\nu_m)\\
&+\lambda_{\rm ex}+\DeltaZero(\DeltaZero+1)(1-\nu_m)
+O((j+\DeltaZero)^{-1})\big].
\end{split}
\end{equation}
The factor $\hbar\omA/(\mu_mc^2)$ is $x/(j+\DeltaZero)$, precisely the factor multiplying the first classical radial variation at 1PN. Since the Newtonian circular energy is negative in our normalization, the coefficients of the circular term and the first radial variation in Eq.~\eqref{eq:cft:radialgrading} are
\begin{equation}\tag{\ref*{eq:cft:radialderivative}d}\label{eq:cft:1PNradialexample}
\begin{split}
f_{00}^{(1,1)}={}&-A_1+\DeltaZero\nu_m,\\
f_{11}^{(1,1)}={}&-A_1\DeltaZero(\DeltaZero-1)-\lambda_{\rm ex}\\
&+\nu_m\DeltaZero(\DeltaZero^2+1)-\DeltaZero(\DeltaZero+1).
\end{split}
\end{equation}
The circular energy depends on $A_1$ and the mass ratio, while the radial frequency also depends on the Casimir of the exchanged representation. These are the two spectral measurements that will determine the momentum and curvature terms in the 1PN interaction.

At 2PN we need the second radial difference as well. In Eq.~\eqref{eq:cft:1PNproduct} the product of a weight and a leading-family shift is now expanded to include the 2PN correction to either factor times its Newtonian partner and the product of their 1PN corrections. The second radial step then uses the four terms of Eq.~\eqref{eq:cft:n2explicit}, with the first radial family already evaluated to the same PN order. Expanding the resulting expression at large spin gives the three leading radial coefficients $f_{00}^{(2,1)}$, $f_{11}^{(2,1)}$ and $f_{22}^{(2,1)}$. The explicit polynomials through 2PN, including the subleading quantum terms, are collected in \S~\ref{app:cft}; the representation-dependent input is evaluated in \S~\ref{sec:match:input} and Supplementary Notes~4 and~5. Table~\ref{tab:cft:PNradialdata} summarizes how the first three radial families supply the data for the local classical interaction at generic dimension.

\begin{table}[H]
\centering
\begin{tabular}{c l l}
\toprule
PN order & Classical spectral data & Single-exchange coefficients \\
\midrule
N & $f_{00}^{(0,1)}$ & $\mathscr C_{010}$ (normalization) \\
1PN & $f_{00}^{(1,1)},\ f_{11}^{(1,1)}$ & $\mathscr C_{110},\ \mathscr C_{111}$ \\
2PN & $f_{00}^{(2,1)},\ f_{11}^{(2,1)},\ f_{22}^{(2,1)}$ & $\mathscr C_{210},\ \mathscr C_{211},\ \mathscr C_{212}$ \\
\bottomrule
\end{tabular}
\caption{The radial data needed for the classical single-exchange inverse problem through 2PN at generic dimension. The coefficients in the middle column are obtained successively from the leading-family inversion and the Casimir recursion, followed by the PN and inverse-spin expansion. Section~\ref{sec:match:reconstruction} relates them to the independent Hamiltonian coefficients.}
\label{tab:cft:PNradialdata}
\end{table}

\Needspace{7\baselineskip}
\section{General-spin exchange and the Wilson coefficients}\label{sec:generalspin}

The radial coefficients obtained in \S~\ref{sec:cft:radialrecursion} supply the data for reconstructing the relative Hamiltonian of Eq.~\eqref{eq:intro:ansatz}, using the bulk spectral relations of Part~\ref{part:bulk}. We first give the exact radial recurrence coefficients and determine how the local classical interaction enters the free-orbit averages. The dimension and spin of the exchanged primary then supply the input for the PN and inverse-spin expansion of the CFT spectral data. The reconstruction is carried out at generic dimension and single exchange, using the projected data of \S~\ref{sec:cft:casimir}. 

We test the resulting coefficients against the direct bulk scalar calculation of \S~\ref{sec:scalar}, specialize them to conserved exchanges and study the dimensional continuation for stress-tensor exchange. Finally, we compare the finite-spin CFT data with the spectrum of the quantum Hamiltonian in the anticommutator prescription of \S~\ref{sec:quantum:operator}. We show that the coefficients reconstructed from the classical spectrum also reproduce the quantum spectral coefficients without requiring any further corrections to the interaction coefficients.

\subsection{Exact radial recurrence}\label{app:cft:recursion}

For completeness we collect the shift coefficients entering Eq.~\eqref{eq:cft:five} and the explicitly evaluated anomalous-dimension recurrence. The coefficients below are the specialization of Eq.~(4.43) of Ref.~\cite{Zhou:2018rec} to $\Delta_3=\Delta_2$, $\Delta_4=\Delta_1$ in the block normalization of Eq.~\eqref{eq:cft:Fdefinition}. The five shifts are Zhou's relation in the rescaled block convention; the OPE normalization converts the derivative-block coefficients to anomalous dimensions. The dimension-lowering coefficients are
\begin{equation}\label{eq:cft:Rlattice}
\begin{aligned}
 R_{\Delta,j}&=-\frac{(j+2\DeltaZero)(\Delta-\Delta_1-\Delta_2-j)^2}{2(j+\DeltaZero)},
 & S_{\Delta,j}&=R_{\Delta,-j-2\DeltaZero},\\
 R_{n,j}&=-\frac{2n^2(j+2\DeltaZero)}{j+\DeltaZero},
 & S_{n,j}&=-\frac{2j(n+j+\DeltaZero)^2}{j+\DeltaZero}.
\end{aligned}
\end{equation}
The two dimension-raising coefficients can be written in terms of the same function of $\Delta$ and $j$:
\begin{equation}\label{eq:cft:TUlattice}
\begin{split}
 T_{\Delta,j}={}&-
 \frac{[(\Delta+j)^2-(\Delta_1-\Delta_2)^2]^2(\Delta+\Delta_1+\Delta_2+j-(2\DeltaZero+2))^2}
 {32(\Delta-\DeltaZero)(\Delta-\DeltaZero-1)(\Delta+j)^2}\\
 &\times\frac{(\Delta-1)(\Delta-2\DeltaZero)(j+2\DeltaZero)}
 {(\Delta+j-1)(\Delta+j+1)(j+\DeltaZero)},\\[3pt]
 T_{n,j}={}&T_{\Delta^{(0)}_{n,j},j},\qquad
 U_{n,j}=T_{\Delta^{(0)}_{n,j},-j-2\DeltaZero}.
\end{split}
\end{equation}
In the last expression the reflection of the spin is performed at fixed dimension $\Delta=\Delta^{(0)}_{n,j}$, not at fixed radial level in the reflected coefficient. Finally, writing the quadratic Casimir of a general representation as $C(\Delta,j)=\Delta(\Delta-(2\DeltaZero+2))+j(j+2\DeltaZero)$, the diagonal coefficient is
\begin{equation}\label{eq:cft:Wlattice}
\begin{split}
 W_{\Delta,j}={}&2\lambda_{\rm ex}+\tfrac12\big[C(\Delta,j)-2C(\Delta_1,0)-2C(\Delta_2,0)\big]\\
 &+\frac{\tfrac12(\Delta_1-\Delta_2)^2(\Delta_1+\Delta_2-2\DeltaZero-2)^2[C(\Delta,j)+4\DeltaZero]}
 {(\Delta+j-2)(\Delta+j)(-\Delta+j+2\DeltaZero)(-\Delta+j+2\DeltaZero+2)},\\[2pt]
 W_{n,j}={}&W_{\Delta^{(0)}_{n,j},j}.
\end{split}
\end{equation}

Only the diagonal coefficient depends on the exchanged representation. The zeros $R_{0,j}=0$ and $S_{n,0}=U_{n,0}=0$ are consistent with the boundaries of the radial and spin lattice at generic parameters. The normalization has the continuation $\lim_{\DeltaZero\to0}(2\DeltaZero)_j/(\DeltaZero)_j=1$ for $j=0$ and $2$ for $j>0$.

The four coefficients in Eq.~\eqref{eq:cft:recweights} can also be evaluated once and for all using Eq.~\eqref{eq:cft:OPElocal}. To keep their rational expressions short, use $s=(\Delta_1+\Delta_2)/2$, $t=(\Delta_1-\Delta_2)/2$, $h=s+n$ and $B=h+j$ locally in the following formulas. With the common factor
\begin{equation}
 \mathcal K_n=\frac{(h-\DeltaZero)(2h-2\DeltaZero-1)}{(n+1)[(h-\DeltaZero)^2-t^2](n+2s-2\DeltaZero-1)},
\end{equation}
the result is
\begin{equation}\label{app:cft:radialweights}
\begin{split}
C^{(0)}_{n,j}={}&-\mathcal K_n\frac{(j+2h-2\DeltaZero)(j+n+\DeltaZero+1)(B^2-t^2)(j+h+s-\DeltaZero-1)}{B(j+2h)(2B+1)},\\[4pt]
C^{(1)}_{n,j}={}&\mathcal K_n\frac{(j+\DeltaZero+1)(j+2h-\DeltaZero)}{(j+1)(j+2h)}W_{n,j+1},\\[4pt]
C^{(2)}_{n,j}={}&-\mathcal K_n\frac{(j+2\DeltaZero+1)(j+h+s-\DeltaZero)(j+n+\DeltaZero+2)[(B+1)^2-t^2]}{(j+1)(B+1)(2B+1)},\\[4pt]
C^{(3)}_{n,j}={}&-\mathcal K_n\frac{n(j+2\DeltaZero+1)(j+2h-2\DeltaZero)}{(j+1)(j+2h)}\\
&\qquad\times\frac{(n+2s-2\DeltaZero-2)[(h-\DeltaZero-1)^2-t^2]}{(h-\DeltaZero-1)(2h-2\DeltaZero-1)}.
\end{split}
\end{equation}
In the same notation the diagonal coefficient needed here reduces to
\begin{equation}\label{app:cft:radialW}
\begin{split}
W_{n,j+1}={}&2\lambda_{\rm ex}+h(h-2\DeltaZero-1)+B(B+1)-2(s^2+t^2)+4(\DeltaZero+1)s\\
&+\frac{t^2(s-\DeltaZero-1)^2}{(h-\DeltaZero)(h-\DeltaZero-1)}
\left[1+\frac{(h-1)(h-2\DeltaZero)}{B(B+1)}\right].
\end{split}
\end{equation}
These are equivalent to the normalization-ratio form in Eq.~\eqref{eq:cft:recweights}; the latter is convenient for tracking the origin of each term. For $n=0$, one omits $C^{(3)}_{0,j}$, and for exceptional parameters one takes the limit of the complete relation. All the coefficients are independent of the interaction normalization.

\subsection{Reconstructing the interaction from the spectrum}\label{sec:match:reconstruction}

We begin at 1PN, where the single-exchange part of the relative Hamiltonian in Eq.~\eqref{eq:intro:ansatz} is
\begin{equation}
 \left.H_{\rm rel}\right|_{g,\,1\mathrm{PN}}
 =\frac{g}{c^2r^{2\DeltaZero}}\left(\mathscr C_{110}\frac{p^2}{\mu_m^2}
 +\mathscr C_{111}\omA^2r^2\right).
\end{equation}

The first term depends on the relative momentum and the second describes a curvature correction to the static potential. On the free circular orbit the two factors satisfy $p^2/\mu_m^2=\omA^2r_c^2$. A radial excitation at fixed angular momentum varies the momentum and radius along the orbit, so the two terms contribute differently to the radial variation of the energy.

To calculate this change we use the single-exchange energy shift at fixed actions $I_r,J$, given by the time average of the interaction on the free orbit (\S~\ref{sec:classical}). We denote this average by $\langle\cdot\rangle_0$. The free particle energy is $E_0=\omA(J+2I_r)$, and energy conservation gives $p^2/\mu_m^2=2E_0/\mu_m-\omA^2r^2$ along the orbit. Substituting this relation into the 1PN interaction reduces the energy shift to two radial moments,
\begin{equation}
 \left.\delta E^{(1)}\right|_{1\mathrm{PN}}=
 \frac{g}{c^2}\left[\frac{2E_0}{\mu_m}\mathscr C_{110}\langle r^{-2\DeltaZero}\rangle_0
 +\omA^2(\mathscr C_{111}-\mathscr C_{110})\langle r^{2-2\DeltaZero}\rangle_0\right].
\end{equation}

These moments follow from Eq.~\eqref{eq:classical:average}. The free circular radius is $r_c^2=J/(\mu_m\omA)$. To extract the circular energy and the first two radial variations we expand the moments about $I_r=0$. Using $E_0/(\mu_m\omA^2)=r_c^2(1+2I_r/J)$ and the free eccentricity $e^2=1-(1+2I_r/J)^{-2}$ in Eq.~\eqref{eq:classical:average} gives, for any radial power $r^{2q}$,
\begin{equation}
 \frac{\langle r^{2q}\rangle_0}{r_c^{2q}}
 =1+q(q+1)\frac{I_r}{J}
 +\frac{q(q+1)(q-1)(q+2)}{4}\left(\frac{I_r}{J}\right)^2
 +O\left(\frac{I_r^3}{J^3}\right).
\end{equation}

We can now compare the expansion of this orbital average with the spectral coefficients obtained from inversion and the recursion. For convenience we write the integer-PN part of the single-exchange energy of Eq.~\eqref{eq:cft:radialgrading} as a series in inverse spin, with $J=\hbar(j+\DeltaZero)$ and $x=\omA J/(\mu_mc^2)$:
\begin{equation}
 \hbar\omA\gamma_{n,j}^{(1)}
 =\frac{g}{r_c^{2 \DeltaZero}}\sum_{\alpha_1=0}^{2}x^{\alpha_1}
 \sum_{k\geq0}\frac{1}{(j+\DeltaZero)^k}
 \sum_{q=0}^{k} f_{kq}^{(\alpha_1,1)}n^q+O(gc^{-6}).
\end{equation}

Here $f_{kq}^{(\alpha_1,1)}$ is the coefficient of $n^q/(j+\DeltaZero)^k$ at $\alpha_1$PN and single exchange; in particular $f_{00}^{(0,1)}=-1$. The coefficients in \S~\ref{app:cft} use the common spectral normalization determined in \S~\ref{sec:match:finite}. Its finite-mass corrections carry explicit powers of $\hbar$ and do not enter the classical matching at fixed actions. The classical radial Taylor coefficients are read from the terms of highest radial degree at each inverse-spin order, as explained in \S~\ref{sec:cft:radialrecursion}. Indeed, substituting $n=I_r/\hbar$ to extract these classical terms gives
\begin{equation}
 \frac{n^q}{(j+\DeltaZero)^k}=\frac{I_r^q}{J^k}\hbar^{k-q}.
\end{equation}

Thus $f_{kk}^{(\alpha_1,1)}$ multiplies $(I_r/J)^k$ in the classical energy in units of $gx^{\alpha_1}/r_c^{2\DeltaZero}$. At 1PN we need the moments with $q=-\DeltaZero$ and $q=1-\DeltaZero$. Their linear terms in $I_r/J$ have coefficients $\DeltaZero(\DeltaZero-1)$ and $(\DeltaZero-1)(\DeltaZero-2)$, respectively. The factor $2E_0/\mu_m$ in the energy shift is $2\omA^2r_c^2(1+2I_r/J)$, so the coefficient multiplying $\mathscr C_{110}$ in the first radial variation is $2[2+\DeltaZero(\DeltaZero-1)]-(\DeltaZero-1)(\DeltaZero-2)$. Equating the circular energy and the first radial variation of the two spectra gives
\begin{equation}\label{eq:match:linear-system1}
\begin{split}
 f_{00}^{(1,1)}&=\mathscr C_{110}+\mathscr C_{111},\\
 f_{11}^{(1,1)}&=(\DeltaZero^2+\DeltaZero+2)\mathscr C_{110}
 +(\DeltaZero-1)(\DeltaZero-2)\mathscr C_{111}.
\end{split}
\end{equation}

The determinant of this system is $-4\DeltaZero$. For $\DeltaZero\ne0$, the circular energy and the shift of the radial frequency at $I_r=0$ therefore determine the two 1PN coefficients:
\begin{equation}
 \mathscr C_{110}=\frac{f_{11}^{(1,1)}-(\DeltaZero-1)(\DeltaZero-2)f_{00}^{(1,1)}}{4\DeltaZero},
 \qquad \mathscr C_{111}=f_{00}^{(1,1)}-\mathscr C_{110}.
\end{equation}

The first two radial families supply these measurements through Eq.~\eqref{eq:cft:radialdifferences}. More generally, the highest-degree coefficient at inverse-spin order $k$ is obtained from the $k$th finite difference:
\begin{equation}
 f_{kk}^{(\alpha_1,1)}=\frac{1}{k!}\sum_{m=0}^{k}(-1)^{k-m}\binom{k}{m}
 \sum_{q=0}^{k} f_{kq}^{(\alpha_1,1)}m^q.
\end{equation}

The uniqueness of this solution refers to the chosen canonical gauge. To see why the two structures in the 1PN Hamiltonian suffice, consider the canonical freedom in the interaction.

A local, rotationally invariant, time-reversal-even 1PN interaction could also contain a term proportional to $r^{-2\DeltaZero}p_r^2$, where $p_r=\vec r\cdot\vec p/r$. The energy at fixed actions is invariant under canonical transformations preserving the orbital cycles. At single exchange a transformation generated by a function of order $g$ changes the interaction by a Poisson bracket with the free Hamiltonian. Along the free orbit this bracket is a total time derivative, up to the sign convention for the generator, and its average over a closed period vanishes. In particular the oscillator equations give $\dot r=p_r/\mu_m$ and $d(\vec r\cdot\vec p)/dt=p^2/\mu_m-\mu_m\omA^2r^2$. The product rule then gives
\begin{equation}\label{eq:match:radialredundancy}
\frac{d}{dt}(r^{-2\DeltaZero}\vec r\cdot\vec p)
=\frac{r^{-2\DeltaZero}}{\mu_m}(p^2-2\DeltaZero p_r^2)
 -\mu_m\omA^2r^{2-2\DeltaZero}.
\end{equation}

The average of the left-hand side vanishes over a radial period. For $\DeltaZero\ne0$ the resulting relation expresses $\langle r^{-2\DeltaZero}p_r^2\rangle_0$ in terms of the two radial moments already used in the 1PN energy. Equivalently, a canonical transformation with a generator proportional to $g r^{-2\DeltaZero}\vec r\cdot\vec p$ eliminates this radial-momentum term. This explains why two coefficients suffice in the chosen representative of the local interaction. The same transformation induces contributions at higher orders in $g$, which must be included when reconstructing the multiple-exchange Hamiltonian. At $\DeltaZero=0$ the elimination degenerates, and the continued interaction must be treated separately.

For the same class of local classical single-exchange interactions, the reduction at generic dimension leaves three terms at 2PN, proportional to $p^4$, $r^2p^2$ and $r^4$ times the common Newtonian radial power. The general generator is obtained by applying the free oscillator equations to an odd polynomial in the radial momentum. The radiative response requires additional information about the global boundary condition. The sufficiency of the classical interaction coefficients in determining the quantum spectrum will be examined in \S~\ref{sec:match:finite}. In the local classical problem the two 1PN and three 2PN coefficients are determined by the corresponding radial Taylor coefficients. We next evaluate their dependence on the exchanged representation.

At higher PN orders, for a local, rotationally invariant and time-reversal-even polynomial interaction with radial dependence $r^{-2\DeltaZero+2\alpha_3}$, the analogous canonical transformation is generated by terms of the form $r^{2\alpha_3-2\DeltaZero+1}p_r^{2h+1}(p^2)^q$, where $\alpha_3+h+q=\alpha_1-1$ and $\alpha_3,h,q$ are nonnegative integers. The free oscillator gives
\begin{equation}\label{eq:match:generator-general}
\begin{split}
&\frac{d}{dt}\big[r^{2\alpha_3-2\DeltaZero+1}p_r^{2h+1}(p^2)^q\big]\\
&=\frac{r^{2\alpha_3-2\DeltaZero}}{\mu_m}(p^2)^q
 \big[(2\alpha_3-2\DeltaZero-2h)p_r^{2h+2}+(2h+1)p^2p_r^{2h}\big]\\
&\quad-\mu_m\omA^2r^{2\alpha_3-2\DeltaZero+2}
 \big[(2h+1)p_r^{2h}(p^2)^q+2q p_r^{2h+2}(p^2)^{q-1}\big].
\end{split}
\end{equation}

The term containing $q(p^2)^{q-1}$ is zero for $q=0$. The elimination of the highest radial-momentum term requires $\alpha_3-\DeltaZero-h\ne0$; when this factor vanishes the corresponding structure must be reconsidered in the continued basis. At a given power of curvature we can eliminate successively the highest radial momentum powers and then repeat the procedure for the terms generated at the next power of curvature. This gives the two and three structures at 1PN and 2PN respectively, at generic dimension. The argument establishes canonical equivalence at single exchange within this class of interactions. Nonlocal interactions and independent quantum terms require separate information.

\subsection{Dependence on the exchanged representation}\label{sec:match:input}

The required spectral coefficients follow from the near-$\bar z=0$ expansion of the crossed block and the Casimir recurrence. In the non-relativistic inversion of \S~\ref{sec:cft:NRinversion}~\cite{Caron-Huot:2017vep,Maxfield:2022nat}, the singular part of the logarithmic profile $H^{\log,0}(\bar z)$ is normalized by its leading Newtonian coefficient:
\begin{equation}\label{eq:match:Adefinition}
\left(\frac{1-\bar z}{\bar z}\right)^{\DeltaZero}
\sum_{k=0}^{\infty}A_k\left(\frac{\bar z}{1-\bar z}\right)^k,
\qquad A_0=1.
\end{equation}
At the saddle of \S~\ref{sec:cft:NRinversion}, $\bar z_*/(1-\bar z_*)=x(1+\nu_m x)+O(x^3)$, with $x=\omA J/(\mu_m c^2)$. Thus only $A_1$ and $A_2$ are required through 2PN, along with the mass-ratio corrections to the saddle. The radial spectrum also probes the exchanged Casimir. Recall from \S~\ref{sec:cft:casimir} that the quadratic Casimir of the exchanged representation has eigenvalue $2\lambda_{\rm ex}$, with
\begin{equation}\label{eq:match:Casimir}
\lambda_{\rm ex}=\tfrac12\big[\Dex(\Dex-(2\DeltaZero+2))+s_{\rm ex}(s_{\rm ex}+2\DeltaZero)\big].
\end{equation}
The Casimir recursion introduces this eigenvalue into the radial anomalous dimensions. Thus $A_1,A_2$ and $\lambda_{\rm ex}$ determine the normalized local classical spectral coefficients through 2PN. The overall strength is fixed by the crossed-channel OPE product and the leading logarithmic normalization; its finite-spin matching is discussed in \S~\ref{sec:match:finite}.

To evaluate $A_k$, we use Li's expression for the crossed block (Eqs.~(4.3)--(4.8) of Ref.~\cite{Li:2019lightcone}). Since each crossed pair consists of a constituent and its conjugate, both external dimension differences of this block vanish, even for unequal constituent masses. The logarithmic coefficient can then be written as a sum of $s_{\rm ex}+1$ Gauss hypergeometric functions, where the summation index runs from zero to the exchanged spin. The argument of each function is $-(1-\bar z)/\bar z$. Near $\bar z=0$ we use the Gauss connection formula to expand about large negative argument. Each summand has a branch proportional to $((1-\bar z)/\bar z)^{\DeltaZero}$ times a power series in $\bar z/(1-\bar z)$. The coefficients of this common branch can be summed at each order; the other branch contributes to the radiative response. The connection coefficients and their weights determine the representation dependence.

Introducing the exchanged twist $\tau_{\rm ex}=\Dex-s_{\rm ex}$, the remaining finite sum at order $k$ is
\begin{equation}\label{eq:match:spin-hypergeom}
\mathcal F_k={}_4F_3\left(\begin{matrix}
-s_{\rm ex},\;1-2\DeltaZero-s_{\rm ex},\;\tfrac{\tau_{\rm ex}}2-\DeltaZero,\;\tfrac{\tau_{\rm ex}}2-\DeltaZero+k\\
\tau_{\rm ex}-2\DeltaZero,\;1-\DeltaZero-s_{\rm ex},\;1-\DeltaZero-s_{\rm ex}+k
\end{matrix};1\right).
\end{equation}
In the generalized hypergeometric series ${}_4F_3(1)$ the $q$th summand is the product of the four numerator Pochhammer symbols divided by $q!$ and the three denominator Pochhammer symbols, with $(a)_q=\Gamma(a+q)/\Gamma(a)$. The parameter $-s_{\rm ex}$ terminates the sum at $q=s_{\rm ex}$ for nonnegative integer spin. When expanding the Gauss functions, factors of the form $(a)_q(a+q)_k$ combine to $(a)_k(a+k)_q$. This is what allows the dependence on the expansion order $k$ to be incorporated into the parameters of the finite sum. Dividing by the coefficient of the leading power gives
\begin{equation}\label{eq:match:spin-seed-evaluated}
 A_k=\frac{\left(\tfrac{\Dex+s_{\rm ex}}{2}-k\right)_k
 \left(\tfrac{\tau_{\rm ex}}{2}-\DeltaZero\right)_k}
 {k!\,(1-\DeltaZero-s_{\rm ex})_k}
 \frac{\mathcal F_k}{\mathcal F_0},\qquad k\geq0.
\end{equation}
The formula is evaluated at generic parameters with nonzero leading normalization. At shortened representations one takes the appropriate limit of the combined expression. When the potential and radiative powers coincide, their dimensional continuation must be carried out together, as explained in \S~\ref{sec:match:dimensions}. The full inverse-spin coefficient functions are collected in Supplementary Note~5.

For the evaluation of this finite sum, write
\begin{equation}
 y=\frac{1-\bar z}{\bar z},\qquad
 a=\frac{\Dex+s_{\rm ex}}2,\qquad b=\frac{\tau_{\rm ex}}2-\DeltaZero.
\end{equation}
The logarithmic part of the crossed block described above is, up to an overall normalization,
\begin{gather}
\mathmakebox[42.1472pt][r]{H^{\log,0}(\bar z)}\mathmakebox[208.0445pt][l]{{}\propto\sum_{q=0}^{s_{\rm ex}} c_q\, y^{\tau_{\rm ex}/2+q}
 {}_2F_1(a,b+q;a+b+q;-y),}\\
\mathmakebox[42.1472pt][r]{c_q}\mathmakebox[208.0445pt][l]{{}=\binom{s_{\rm ex}}q
 \frac{(1-2\DeltaZero-s_{\rm ex})_q(b)_q^2}
 {(2b)_q(1-\DeltaZero-s_{\rm ex})_q(a+b)_q}.}\label{eq:match:spin-block-sum}
\end{gather}
Here $q$ indexes the finite spin sum and is unrelated to the radial excitation. The Gauss connection formula about $y=\infty$ separates the two radial behaviours. The branch with leading power $y^{\DeltaZero}$ gives the local potential:
\begin{equation}\label{eq:match:spin-connection}
\begin{split}
&\left[y^{\tau_{\rm ex}/2+q}{}_2F_1(a,b+q;a+b+q;-y)\right]_{\rm sing}\\
&\qquad=\frac{\Gamma(a+b+q)\Gamma(a-b-q)}{\Gamma(a)^2}
 y^{\DeltaZero}{}_2F_1\left(b+q,1-a;1-a+b+q;-\frac1y\right).
\end{split}
\end{equation}
The other branch has leading power $y^{q-s_{\rm ex}}$ in each summand. At generic dimension it is analytic in $1/y$ and does not enter the potential coefficients; the two branches must be combined before taking exceptional limits when they coalesce. Multiplying the connection coefficient by $c_q$ and dividing by its value at $q=0$ yields
\begin{equation}\label{eq:match:spin-weights}
W_q=\frac{(-s_{\rm ex})_q(1-2\DeltaZero-s_{\rm ex})_q(b)_q^2}
{q!(2b)_q(1-\DeltaZero-s_{\rm ex})_q^2}.
\end{equation}
We have used $1-a+b=1-\DeltaZero-s_{\rm ex}$ and $\Gamma(a-b-q)/\Gamma(a-b)=(-1)^q/(1-a+b)_q$. Expanding in $1/y$ and dividing by the leading coefficient $\sum_q W_q$ gives
\begin{equation}\label{eq:match:spin-normalized-sum}
 A_k=\frac{(-1)^k(1-a)_k}{k!}
 \frac{\displaystyle\sum_{q=0}^{s_{\rm ex}}W_q\,(b+q)_k/(1-a+b+q)_k}
 {\displaystyle\sum_{q=0}^{s_{\rm ex}}W_q}.
\end{equation}
The identity $(v)_q(v+q)_k=(v)_k(v+k)_q$ reduces the ratio of the two finite sums to $\mathcal F_k/\mathcal F_0$ and gives Eq.~\eqref{eq:match:spin-seed-evaluated}. The two sums in the ratio are terminating balanced ${}_4F_3(1)$ series. In the conserved limit $b\to0$ at generic dimension, the logarithmic coefficient is proportional to $y^{\DeltaZero}$ and $A_{k\geq1}=0$.

For scalar exchange the sum contains only its $q=0$ term, so $\mathcal F_k=\mathcal F_0=1$. Equation~\eqref{eq:match:spin-seed-evaluated} becomes
\begin{equation}\label{eq:match:Ascalar}
 A_k^{\rm scalar}=
 \frac{(\Dex/2-k)_k(\Dex/2-\DeltaZero)_k}{k!\,(1-\DeltaZero)_k}.
\end{equation}
The numerator contains the products of factors $\Dex/2-h$ and $\Dex/2-\DeltaZero+h-1$ for $h=1,\ldots,k$. Under $\Dex\to 2\DeltaZero+2-\Dex$, the two factors in each pair are interchanged with opposite signs, leaving their product invariant. Equivalently the numerator is a polynomial in $(\Dex-\DeltaZero-1)^2$, which is fixed by the bulk scalar mass. This reflects the mass dependence of the local singular solution; the boundary condition selects the physical dimension.

\subsection{Post-Newtonian and inverse-spin expansion}\label{app:cft}

The matching to a bulk Hamiltonian requires more than a single anomalous dimension: it requires a controlled pattern of coefficients across the radial families. This section gives the expansion of the CFT data in the same PN and inverse-spin grading as the quantum oscillator calculation. For the projected single-block contribution of \S~\ref{sec:cft:casimir}, we use the leading-family anomalous dimensions and their generalized-free OPE normalization to obtain the higher radial coefficients by Casimir recursion. Their expansion gives radial polynomials which can be compared term by term with the matrix elements of the nine-coefficient Hamiltonian.

For the fixed-radial-level expansion we use the shifted angular action $J=\hbar(j+\DeltaZero)$. The natural scale is fixed by the unperturbed circular orbit, $r_c^2=J/(\mu_m\omA)$, which gives the single-exchange energy scale $g/r_c^{2 \DeltaZero}$. Dividing by $\hbar\omA$ converts it to an anomalous dimension. The correlated heavy-state expansion then uses $\omA J/(\mu_mc^2)$ as its PN parameter and the inverse shifted spin to resolve the radial dependence. The explicit polynomials below provide the quantitative checks underlying the single-exchange coefficient reconstruction.

The following formula records the integer-PN coefficients at general dimension. At $D=3,5$ the radiative energy shifts must also be included, and at $D=2,4,6$ the combined spectral expression must be continued before taking its finite part, as described in \S~\ref{sec:match:continuation}. The remainder in the displayed expansion refers to the integer-PN series.

\begin{equation}\label{app:cft:fk}
\gamma_{n,j}^{(1)}=\frac{g}{\hbar\omA r_c^{2 \DeltaZero}}
\sum_{\alpha_1=0}^2\left(\frac{\omA J}{\mu_mc^2}\right)^{\alpha_1}
\sum_{k=0}^3\frac{f_k^{(\alpha_1,1)}(n)}{(j+\DeltaZero)^k}+
O(c^{-6},j^{-4}),\qquad r_c^2=\frac{J}{\mu_m\omA}.
\end{equation}
Here the superscripts denote the PN and exchange grades  as in \S~\ref{sec:match:reconstruction}. These functions are polynomials in the radial quantum number. Their degree is bounded by the inverse-spin order $k$. At leading Newtonian order the overall normalization fixes the first coefficient. The highest radial power in $f_k$ is determined by a derivative of the classical Delaunay energy, whereas the lower powers contain finite-$\hbar$ corrections from the quantum wavefunctions. The limit $f_k(n)/n^k$ at large $n$ is used below to isolate the leading coefficient of an already determined polynomial.

The generalized-free coefficients in Eq.~\eqref{eq:cft:OPElocal} enter the anomalous-dimension recursion in Eq.~\eqref{eq:cft:recweights}. Applying Eq.~\eqref{eq:cft:rec} successively determines the higher radial anomalous dimensions directly from the two preceding families. The exact external mass dictionary in Eq.~\eqref{eq:cft:mass} is then used to form the correlated non-relativistic expansion. The order of operations matters: the external dimensions grow together with $j$, so prematurely expanding at fixed $\Delta_i$ can lose terms in the finite-$\hbar$ spectrum.

The five shift coefficients in Eqs.~\eqref{eq:cft:Rlattice}--\eqref{eq:cft:Wlattice} and the anomalous-dimension recursion in Eq.~\eqref{eq:cft:rec} suffice to generate these bands; Supplementary Note~4 gives the first three steps explicitly. The general-spin crossed-block coefficients were obtained in \S~\ref{sec:match:input}; Supplementary Note~5 gives the coefficient functions before the PN expansion. Substituting these expressions and expanding systematically yields the functions $f_k^{(\alpha_1,1)}(n)$ in Eq.~\eqref{app:cft:fk}. The same functions encode the continued single-exchange spectral data against which the oscillator spectrum is matched, subject to the physical projection discussed in \S~\ref{sec:cft:casimir}. Closed conserved-current radial families prior to the PN expansion are collected in Supplementary Note~4.

For clarity, expand the fixed-radial-level polynomials as
\begin{equation}\label{app:cft:fpoly}
f_k^{(\alpha_1,1)}(n)=\sum_{q=0}^{k} f_{kq}^{(\alpha_1,1)}n^q,
\qquad \alpha_1=0,1,2,\quad k=0,1,2,3.
\end{equation}
We list the spectral coefficients obtained from the continued crossed-block expression below in the common normalization of Eq.~\eqref{eq:match:ACconversion} and the anticommutator prescription of Eq.~\eqref{eq:quant:order}. The higher-radial physical projection for generic spinning exchange remains subject to the qualifications in \S~\ref{sec:generalspin}. The circular and leading radial powers at each PN order are the classical data used in the reconstruction; the lower radial powers at fixed inverse-spin order encode the finite-spin terms.
Their dependence on the exchanged representation is carried by $A_1,A_2$ and
$\lambda_{\rm ex}$, which are defined in \S~\ref{sec:match:input} and enter the inversion moments. For convenience, the 2PN entries $f_{20}^{(2,1)}$, $f_{30}^{(2,1)}$, and $f_{31}^{(2,1)}$ below are quoted using the matched Hamiltonian coefficient $\mathscr C_{210}$ as it appears in Eq.~\eqref{eq:match:C210}. 
\paragraph{Newtonian spectrum.}
\begin{equation}f_{00}^{(0,1)}=-1\label{app:fk:p0k0j0}\end{equation}
\begin{equation}f_{10}^{(0,1)}=- \frac{\DeltaZero \left(\DeltaZero - 1\right)}{2}\label{app:fk:p0k1j0}\end{equation}
\begin{equation}f_{11}^{(0,1)}=- \DeltaZero \left(\DeltaZero - 1\right)\label{app:fk:p0k1j1}\end{equation}
\begin{equation}f_{20}^{(0,1)}=- \frac{\DeltaZero \left(\DeltaZero - 1\right) \left(\DeltaZero + 1\right) \left(3 \DeltaZero - 2\right)}{24}\label{app:fk:p0k2j0}\end{equation}
\begin{equation}f_{21}^{(0,1)}=- \frac{\DeltaZero \left(\DeltaZero - 2\right) \left(\DeltaZero - 1\right) \left(\DeltaZero + 1\right)}{4}\label{app:fk:p0k2j1}\end{equation}
\begin{equation}f_{22}^{(0,1)}=- \frac{\DeltaZero \left(\DeltaZero - 2\right) \left(\DeltaZero - 1\right) \left(\DeltaZero + 1\right)}{4}\label{app:fk:p0k2j2}\end{equation}
\begin{equation}f_{30}^{(0,1)}=- \frac{\DeltaZero^{2} \left(\DeltaZero - 1\right)^{2} \left(\DeltaZero + 1\right) \left(\DeltaZero + 2\right)}{48}\label{app:fk:p0k3j0}\end{equation}
\begin{equation}f_{31}^{(0,1)}=- \frac{\DeltaZero \left(\DeltaZero - 1\right) \left(\DeltaZero + 1\right) \left(\DeltaZero + 2\right) \left(2 \DeltaZero^{2} - 4 \DeltaZero + 3\right)}{36}\label{app:fk:p0k3j1}\end{equation}
\begin{equation}f_{32}^{(0,1)}=- \frac{\DeltaZero \left(\DeltaZero - 3\right) \left(\DeltaZero - 2\right) \left(\DeltaZero - 1\right) \left(\DeltaZero + 1\right) \left(\DeltaZero + 2\right)}{24}\label{app:fk:p0k3j2}\end{equation}
\begin{equation}f_{33}^{(0,1)}=- \frac{\DeltaZero \left(\DeltaZero - 3\right) \left(\DeltaZero - 2\right) \left(\DeltaZero - 1\right) \left(\DeltaZero + 1\right) \left(\DeltaZero + 2\right)}{36}\label{app:fk:p0k3j3}\end{equation}

\paragraph{1PN spectrum.}
\begin{equation}f_{00}^{(1,1)}=- A_{1} + \nu_m \DeltaZero\label{app:fk:p1k0j0}\end{equation}
\begin{equation}f_{10}^{(1,1)}=-\frac{A_{1} \DeltaZero^{2} - A_{1} \DeltaZero + \DeltaZero^{2} + \DeltaZero + \lambda_{\rm ex}}{2} + \nu_m \frac{\DeltaZero \left(\DeltaZero^{2} + 1\right)}{2}\label{app:fk:p1k1j0}\end{equation}
\begin{equation}f_{11}^{(1,1)}=-\bigl(A_{1} \DeltaZero^{2} - A_{1} \DeltaZero + \DeltaZero^{2} + \DeltaZero + \lambda_{\rm ex}\bigr) + \nu_m \DeltaZero \left(\DeltaZero^{2} + 1\right)\label{app:fk:p1k1j1}\end{equation}
\begin{equation}\begin{split}
 f_{20}^{(1,1)}&=\frac{1}{24}\Bigl[ -6 \lambda_{\rm ex} \DeltaZero \left(\DeltaZero - 1\right) -A_{1} \DeltaZero \left(\DeltaZero - 1\right) \left(\DeltaZero + 1\right) \left(3 \DeltaZero - 2\right) -6 \DeltaZero^{2} \left(\DeltaZero - 1\right) \left(\DeltaZero + 1\right)\\
 &\quad +\nu_m \DeltaZero^{2} \left(\DeltaZero - 1\right) \left(\DeltaZero + 1\right) \left(3 \DeltaZero + 4\right)\Bigr].
\end{split}\label{app:fk:p1k2j0}\end{equation}
\begin{equation}\begin{split}
 f_{21}^{(1,1)}&=\frac{1}{4}\Bigl[ -2 \lambda_{\rm ex} \DeltaZero \left(\DeltaZero - 1\right) -A_{1} \DeltaZero \left(\DeltaZero - 1\right) \left(\DeltaZero^{2} - \DeltaZero + 2\right) -2 \DeltaZero^{2} \left(\DeltaZero - 1\right) \left(\DeltaZero + 1\right)\\
 &\quad +\nu_m \DeltaZero^{2} \left(\DeltaZero - 1\right) \left(\DeltaZero^{2} + \DeltaZero + 4\right)\Bigr].
\end{split}\label{app:fk:p1k2j1}\end{equation}
\begin{equation}\begin{split}
 f_{22}^{(1,1)}&=\frac{1}{4}\Bigl[ -2 \lambda_{\rm ex} \DeltaZero \left(\DeltaZero - 1\right) -A_{1} \DeltaZero \left(\DeltaZero - 1\right) \left(\DeltaZero^{2} - \DeltaZero + 2\right) -2 \DeltaZero^{2} \left(\DeltaZero - 1\right) \left(\DeltaZero + 1\right)\\
 &\quad +\nu_m \DeltaZero^{2} \left(\DeltaZero - 1\right) \left(\DeltaZero^{2} + \DeltaZero + 4\right)\Bigr].
\end{split}\label{app:fk:p1k2j2}\end{equation}
\begin{equation}\begin{split}
 f_{30}^{(1,1)}&=\frac{1}{48}\Bigl[ -\lambda_{\rm ex} \DeltaZero \left(\DeltaZero - 1\right) \left(\DeltaZero + 1\right) \left(3 \DeltaZero - 2\right) -A_{1} \DeltaZero^{2} \left(\DeltaZero - 1\right)^{2} \left(\DeltaZero + 1\right) \left(\DeltaZero + 2\right)\\
 &\quad -\DeltaZero^{2} \left(\DeltaZero - 1\right) \left(\DeltaZero + 1\right)^{2} \left(3 \DeltaZero - 2\right)\\
 &\quad +\nu_m \DeltaZero^{2} \left(\DeltaZero - 1\right) \left(\DeltaZero + 1\right) \left(\DeltaZero^{3} + 4 \DeltaZero^{2} - \DeltaZero - 2\right)\Bigr].
\end{split}\label{app:fk:p1k3j0}\end{equation}
\begin{equation}\begin{split}
 f_{31}^{(1,1)}&=\frac{1}{36}\Bigl[ -6 \lambda_{\rm ex} \DeltaZero \left(\DeltaZero - 1\right)^{2} \left(\DeltaZero + 1\right) -A_{1} \DeltaZero \left(\DeltaZero - 1\right) \left(\DeltaZero + 1\right) \left(2 \DeltaZero^{3} + \DeltaZero - 6\right)\\
 &\quad -6 \DeltaZero^{2} \left(\DeltaZero - 1\right)^{2} \left(\DeltaZero + 1\right)^{2}\\
 &\quad +\nu_m \DeltaZero^{2} \left(\DeltaZero - 1\right) \left(\DeltaZero + 1\right) \left(2 \DeltaZero^{3} + 6 \DeltaZero^{2} + \DeltaZero - 12\right)\Bigr].
\end{split}\label{app:fk:p1k3j1}\end{equation}
\begin{equation}\begin{split}
 f_{32}^{(1,1)}&=\frac{1}{24}\Bigl[ -3 \lambda_{\rm ex} \DeltaZero \left(\DeltaZero - 2\right) \left(\DeltaZero - 1\right) \left(\DeltaZero + 1\right)\\
 &\quad -A_{1} \DeltaZero \left(\DeltaZero - 2\right) \left(\DeltaZero - 1\right) \left(\DeltaZero + 1\right) \left(\DeltaZero^{2} - \DeltaZero + 6\right)\\
 &\quad -3 \DeltaZero^{2} \left(\DeltaZero - 2\right) \left(\DeltaZero - 1\right) \left(\DeltaZero + 1\right)^{2}\\
 &\quad +\nu_m \DeltaZero^{2} \left(\DeltaZero - 2\right) \left(\DeltaZero - 1\right) \left(\DeltaZero + 1\right) \left(\DeltaZero^{2} + 2 \DeltaZero + 9\right)\Bigr].
\end{split}\label{app:fk:p1k3j2}\end{equation}
\begin{equation}\begin{split}
 f_{33}^{(1,1)}&=\frac{1}{36}\Bigl[ -3 \lambda_{\rm ex} \DeltaZero \left(\DeltaZero - 2\right) \left(\DeltaZero - 1\right) \left(\DeltaZero + 1\right)\\
 &\quad -A_{1} \DeltaZero \left(\DeltaZero - 2\right) \left(\DeltaZero - 1\right) \left(\DeltaZero + 1\right) \left(\DeltaZero^{2} - \DeltaZero + 6\right)\\
 &\quad -3 \DeltaZero^{2} \left(\DeltaZero - 2\right) \left(\DeltaZero - 1\right) \left(\DeltaZero + 1\right)^{2}\\
 &\quad +\nu_m \DeltaZero^{2} \left(\DeltaZero - 2\right) \left(\DeltaZero - 1\right) \left(\DeltaZero + 1\right) \left(\DeltaZero^{2} + 2 \DeltaZero + 9\right)\Bigr].
\end{split}\label{app:fk:p1k3j3}\end{equation}

\paragraph{2PN spectrum.}
\begin{equation}f_{00}^{(2,1)}=-A_{2} + \nu_m A_{1} \left(\DeltaZero - 1\right) - \nu_m^{2} \frac{\DeltaZero \left(\DeltaZero + 1\right)}{2}\label{app:fk:p2k0j0}\end{equation}
\begin{equation}\begin{split}
 f_{10}^{(2,1)}&=\frac{1}{4}\Bigl[ -2 A_{1} \lambda_{\rm ex} -2 A_{1} \left(\DeltaZero - 1\right) \left(\DeltaZero + 2\right) -2 A_{2} \left(\DeltaZero - 2\right) \left(\DeltaZero + 1\right)\\
 &\quad +\nu_m\bigl(2 \lambda_{\rm ex} \DeltaZero +2 A_{1} \left(\DeltaZero - 1\right) \left(\DeltaZero^{2} + 2\right) +2 \DeltaZero^{2} \left(\DeltaZero + 1\right)\bigr)\\
 &\quad -\nu_m^{2} \DeltaZero \left(\DeltaZero + 1\right) \left(\DeltaZero^{2} + \DeltaZero + 2\right)\Bigr].
\end{split}\label{app:fk:p2k1j0}\end{equation}
\begin{equation}\begin{split}
 f_{11}^{(2,1)}&=\frac{1}{2}\Bigl[ -2 A_{1} \lambda_{\rm ex} -2 A_{1} \left(\DeltaZero - 1\right) \left(\DeltaZero + 2\right) -2 A_{2} \left(\DeltaZero - 2\right) \left(\DeltaZero + 1\right)\\
 &\quad +\nu_m\bigl(2 \lambda_{\rm ex} \DeltaZero +2 A_{1} \left(\DeltaZero - 1\right) \left(\DeltaZero^{2} + 2\right) +2 \DeltaZero^{2} \left(\DeltaZero + 1\right)\bigr)\\
 &\quad -\nu_m^{2} \DeltaZero \left(\DeltaZero + 1\right) \left(\DeltaZero^{2} + \DeltaZero + 2\right)\Bigr].
\end{split}\label{app:fk:p2k1j1}\end{equation}
\begin{equation}\begin{split}
 f_{20}^{(2,1)}&=\mathscr C_{210}\,4\DeltaZero + \frac{1}{48 \left(\DeltaZero + 1\right)}\Bigl[\\
 &\quad -6 \lambda_{\rm ex}^{2} \DeltaZero -12 A_{1} \lambda_{\rm ex} \left(\DeltaZero^{3} - 2 \DeltaZero + 2\right) -12 \lambda_{\rm ex} \DeltaZero \left(\DeltaZero^{2} + \DeltaZero - 1\right)\\
 &\quad -12 A_{1} \left(\DeltaZero - 1\right) \left(\DeltaZero^{4} + 2 \DeltaZero^{3} - \DeltaZero^{2} - 2 \DeltaZero + 4\right)\\
 &\quad -2 A_{2} \left(\DeltaZero - 2\right) \left(3 \DeltaZero^{4} + 7 \DeltaZero^{3} - 3 \DeltaZero^{2} - 7 \DeltaZero + 24\right)\\
 &\quad -6 \DeltaZero^{2} \left(\DeltaZero - 1\right) \left(\DeltaZero + 1\right) \left(\DeltaZero + 2\right)\\
 &\quad +\nu_m\bigl(12 \lambda_{\rm ex} \DeltaZero^{3} \left(\DeltaZero + 1\right) +2 A_{1} \DeltaZero \left(\DeltaZero - 1\right) \left(\DeltaZero + 1\right)^{2} \left(3 \DeltaZero^{2} + \DeltaZero + 2\right)\\
 &\quad +12 \DeltaZero^{4} \left(\DeltaZero + 1\right)^{2}\bigr)\\
 &\quad -\nu_m^{2} \DeltaZero^{2} \left(\DeltaZero + 1\right) \left(3 \DeltaZero^{4} + 13 \DeltaZero^{3} + 13 \DeltaZero^{2} - 7 \DeltaZero + 26\right)\Bigr]
\end{split}\label{app:fk:p2k2j0}\end{equation}
\begin{equation}\begin{split}
 f_{21}^{(2,1)}&=\frac{1}{8}\Bigl[ -2 \lambda_{\rm ex}^{2} -4 A_{1} \lambda_{\rm ex} \left(\DeltaZero^{2} - \DeltaZero + 1\right) -4 \lambda_{\rm ex} \left(\DeltaZero^{2} + \DeltaZero - 1\right)\\
 &\quad -4 A_{1} \left(\DeltaZero - 1\right) \left(\DeltaZero^{3} + \DeltaZero^{2} + 2\right) -2 A_{2} \left(\DeltaZero - 2\right) \left(\DeltaZero + 1\right) \left(\DeltaZero^{2} - \DeltaZero + 4\right)\\
 &\quad -2 \DeltaZero \left(\DeltaZero - 1\right) \left(\DeltaZero + 1\right) \left(\DeltaZero + 2\right)\\
 &\quad +\nu_m\bigl(4 \lambda_{\rm ex} \left(\DeltaZero^{3} + 3 \DeltaZero - 2\right) +2 A_{1} \DeltaZero \left(\DeltaZero - 1\right) \left(\DeltaZero^{3} + 9 \DeltaZero - 2\right)\\
 &\quad +4 \DeltaZero \left(\DeltaZero + 1\right) \left(\DeltaZero^{3} + 3 \DeltaZero - 2\right)\bigr)\\
 &\quad -\nu_m^{2} \DeltaZero \left(\DeltaZero + 1\right) \left(\DeltaZero^{4} + 2 \DeltaZero^{3} + 9 \DeltaZero^{2} + 4\right)\Bigr].
\end{split}\label{app:fk:p2k2j1}\end{equation}
\begin{equation}\begin{split}
 f_{22}^{(2,1)}&=\frac{1}{8}\Bigl[ -2 \lambda_{\rm ex}^{2} -4 A_{1} \lambda_{\rm ex} \left(\DeltaZero^{2} - \DeltaZero + 1\right) -4 \lambda_{\rm ex} \left(\DeltaZero^{2} + \DeltaZero - 1\right)\\
 &\quad -4 A_{1} \left(\DeltaZero - 1\right) \left(\DeltaZero^{3} + \DeltaZero^{2} + 2\right) -2 A_{2} \left(\DeltaZero - 2\right) \left(\DeltaZero + 1\right) \left(\DeltaZero^{2} - \DeltaZero + 4\right)\\
 &\quad -2 \DeltaZero \left(\DeltaZero - 1\right) \left(\DeltaZero + 1\right) \left(\DeltaZero + 2\right)\\
 &\quad +\nu_m\bigl(4 \lambda_{\rm ex} \left(\DeltaZero^{3} + 3 \DeltaZero - 2\right) +2 A_{1} \DeltaZero \left(\DeltaZero - 1\right) \left(\DeltaZero^{3} + 9 \DeltaZero - 2\right)\\
 &\quad +4 \DeltaZero \left(\DeltaZero + 1\right) \left(\DeltaZero^{3} + 3 \DeltaZero - 2\right)\bigr)\\
 &\quad -\nu_m^{2} \DeltaZero \left(\DeltaZero + 1\right) \left(\DeltaZero^{4} + 2 \DeltaZero^{3} + 9 \DeltaZero^{2} + 4\right)\Bigr].
\end{split}\label{app:fk:p2k2j2}\end{equation}
\begin{equation}\begin{split}
 f_{30}^{(2,1)}&=\mathscr C_{210}\,2\DeltaZero^2(\DeltaZero-1) + \frac{1}{96 \left(\DeltaZero + 1\right)}\Bigl[\\
 &\quad -6 \lambda_{\rm ex}^{2} \DeltaZero^{2} \left(\DeltaZero - 1\right) -2 A_{1} \lambda_{\rm ex} \DeltaZero \left(\DeltaZero - 1\right) \left(3 \DeltaZero^{3} + 4 \DeltaZero^{2} - 7 \DeltaZero + 10\right)\\
 &\quad -12 \lambda_{\rm ex} \DeltaZero^{2} \left(\DeltaZero - 1\right) \left(\DeltaZero^{2} + \DeltaZero - 1\right)\\
 &\quad -2 A_{1} \DeltaZero \left(\DeltaZero - 1\right)^{2} \left(3 \DeltaZero^{4} + 10 \DeltaZero^{3} + 7 \DeltaZero^{2} - 4 \DeltaZero + 20\right)\\
 &\quad -2 A_{2} \DeltaZero \left(\DeltaZero - 2\right) \left(\DeltaZero - 1\right) \left(\DeltaZero^{4} + 5 \DeltaZero^{3} + 5 \DeltaZero^{2} - \DeltaZero + 22\right)\\
 &\quad -6 \DeltaZero^{3} \left(\DeltaZero - 1\right)^{2} \left(\DeltaZero + 1\right) \left(\DeltaZero + 2\right)\\
 &\quad +\nu_m\bigl(2 \lambda_{\rm ex} \DeltaZero^{2} \left(\DeltaZero - 1\right) \left(\DeltaZero + 1\right) \left(3 \DeltaZero^{2} + 7 \DeltaZero - 2\right)\\
 &\quad +2 A_{1} \DeltaZero \left(\DeltaZero - 1\right)^{2} \left(\DeltaZero + 1\right) \left(\DeltaZero^{4} + 5 \DeltaZero^{3} + 6 \DeltaZero^{2} + 10 \DeltaZero - 4\right)\\
 &\quad +2 \DeltaZero^{3} \left(\DeltaZero - 1\right) \left(\DeltaZero + 1\right)^{2} \left(3 \DeltaZero^{2} + 7 \DeltaZero - 2\right)\bigr)\\
 &\quad -\nu_m^{2} \DeltaZero^{2} \left(\DeltaZero - 1\right) \left(\DeltaZero + 1\right) \left(\DeltaZero^{5} + 9 \DeltaZero^{4} + 21 \DeltaZero^{3} + 9 \DeltaZero^{2} + 28 \DeltaZero - 4\right)\Bigr]
\end{split}\label{app:fk:p2k3j0}\end{equation}
\begin{equation}\begin{split}
 f_{31}^{(2,1)}&=\mathscr C_{210}\,4\DeltaZero^2(\DeltaZero-1) + \frac{1}{72 \left(\DeltaZero + 1\right)}\Bigl[\\
 &\quad -3 \lambda_{\rm ex}^{2} \DeltaZero \left(\DeltaZero - 1\right) \left(4 \DeltaZero + 1\right) -6 A_{1} \lambda_{\rm ex} \DeltaZero \left(\DeltaZero - 1\right) \left(2 \DeltaZero^{3} + 2 \DeltaZero^{2} - 2 \DeltaZero + 7\right)\\
 &\quad -6 \lambda_{\rm ex} \DeltaZero \left(\DeltaZero - 1\right) \left(4 \DeltaZero + 1\right) \left(\DeltaZero^{2} + \DeltaZero - 1\right)\\
 &\quad -12 A_{1} \DeltaZero \left(\DeltaZero - 1\right)^{2} \left(\DeltaZero^{4} + 3 \DeltaZero^{3} + 3 \DeltaZero^{2} + 2 \DeltaZero + 7\right)\\
 &\quad -2 A_{2} \DeltaZero \left(\DeltaZero - 2\right) \left(\DeltaZero - 1\right) \left(2 \DeltaZero^{4} + 8 \DeltaZero^{3} + 13 \DeltaZero^{2} + 10 \DeltaZero + 39\right)\\
 &\quad -3 \DeltaZero^{2} \left(\DeltaZero - 1\right)^{2} \left(\DeltaZero + 1\right) \left(\DeltaZero + 2\right) \left(4 \DeltaZero + 1\right)\\
 &\quad +\nu_m\bigl(6 \lambda_{\rm ex} \DeltaZero \left(\DeltaZero - 1\right) \left(\DeltaZero + 1\right) \left(2 \DeltaZero^{3} + 4 \DeltaZero^{2} + 3 \DeltaZero - 2\right)\\
 &\quad +2 A_{1} \DeltaZero \left(\DeltaZero - 1\right)^{2} \left(\DeltaZero + 1\right)^{2} \left(2 \DeltaZero^{3} + 6 \DeltaZero^{2} + 13 \DeltaZero + 6\right)\\
 &\quad +6 \DeltaZero^{2} \left(\DeltaZero - 1\right) \left(\DeltaZero + 1\right)^{2} \left(2 \DeltaZero^{3} + 4 \DeltaZero^{2} + 3 \DeltaZero - 2\right)\bigr)\\
 &\quad -\nu_m^{2} \DeltaZero^{2} \left(\DeltaZero - 1\right) \left(\DeltaZero + 1\right) \left(2 \DeltaZero^{5} + 16 \DeltaZero^{4} + 45 \DeltaZero^{3} + 35 \DeltaZero^{2} + 70 \DeltaZero + 12\right)\Bigr]
\end{split}\label{app:fk:p2k3j1}\end{equation}
\begin{equation}\begin{split}
 f_{32}^{(2,1)}&=\frac{1}{48}\Bigl[ -6 \lambda_{\rm ex}^{2} \DeltaZero \left(\DeltaZero - 1\right) -6 A_{1} \lambda_{\rm ex} \DeltaZero \left(\DeltaZero - 1\right) \left(\DeltaZero^{2} - \DeltaZero + 4\right)\\
 &\quad -12 \lambda_{\rm ex} \DeltaZero \left(\DeltaZero - 1\right) \left(\DeltaZero^{2} + \DeltaZero - 1\right) -6 A_{1} \DeltaZero \left(\DeltaZero - 1\right)^{2} \left(\DeltaZero^{3} + \DeltaZero^{2} + 4 \DeltaZero + 8\right)\\
 &\quad -2 A_{2} \DeltaZero \left(\DeltaZero - 2\right) \left(\DeltaZero - 1\right) \left(\DeltaZero + 1\right) \left(\DeltaZero^{2} - \DeltaZero + 12\right)\\
 &\quad -6 \DeltaZero^{2} \left(\DeltaZero - 1\right)^{2} \left(\DeltaZero + 1\right) \left(\DeltaZero + 2\right)\\
 &\quad +\nu_m\bigl(6 \lambda_{\rm ex} \DeltaZero \left(\DeltaZero - 1\right) \left(\DeltaZero^{3} + \DeltaZero^{2} + 8 \DeltaZero - 4\right)\\
 &\quad +2 A_{1} \DeltaZero \left(\DeltaZero - 1\right)^{2} \left(\DeltaZero^{4} + \DeltaZero^{3} + 20 \DeltaZero^{2} + 8 \DeltaZero + 24\right)\\
 &\quad +6 \DeltaZero^{2} \left(\DeltaZero - 1\right) \left(\DeltaZero + 1\right) \left(\DeltaZero^{3} + \DeltaZero^{2} + 8 \DeltaZero - 4\right)\bigr)\\
 &\quad -\nu_m^{2} \DeltaZero^{2} \left(\DeltaZero - 1\right) \left(\DeltaZero + 1\right) \left(\DeltaZero^{4} + 4 \DeltaZero^{3} + 23 \DeltaZero^{2} + 20 \DeltaZero + 36\right)\Bigr].
\end{split}\label{app:fk:p2k3j2}\end{equation}
\begin{equation}\begin{split}
 f_{33}^{(2,1)}&=\frac{1}{72}\Bigl[ -6 \lambda_{\rm ex}^{2} \DeltaZero \left(\DeltaZero - 1\right) -6 A_{1} \lambda_{\rm ex} \DeltaZero \left(\DeltaZero - 1\right) \left(\DeltaZero^{2} - \DeltaZero + 4\right)\\
 &\quad -12 \lambda_{\rm ex} \DeltaZero \left(\DeltaZero - 1\right) \left(\DeltaZero^{2} + \DeltaZero - 1\right) -6 A_{1} \DeltaZero \left(\DeltaZero - 1\right)^{2} \left(\DeltaZero^{3} + \DeltaZero^{2} + 4 \DeltaZero + 8\right)\\
 &\quad -2 A_{2} \DeltaZero \left(\DeltaZero - 2\right) \left(\DeltaZero - 1\right) \left(\DeltaZero + 1\right) \left(\DeltaZero^{2} - \DeltaZero + 12\right)\\
 &\quad -6 \DeltaZero^{2} \left(\DeltaZero - 1\right)^{2} \left(\DeltaZero + 1\right) \left(\DeltaZero + 2\right)\\
 &\quad +\nu_m\bigl(6 \lambda_{\rm ex} \DeltaZero \left(\DeltaZero - 1\right) \left(\DeltaZero^{3} + \DeltaZero^{2} + 8 \DeltaZero - 4\right)\\
 &\quad +2 A_{1} \DeltaZero \left(\DeltaZero - 1\right)^{2} \left(\DeltaZero^{4} + \DeltaZero^{3} + 20 \DeltaZero^{2} + 8 \DeltaZero + 24\right)\\
 &\quad +6 \DeltaZero^{2} \left(\DeltaZero - 1\right) \left(\DeltaZero + 1\right) \left(\DeltaZero^{3} + \DeltaZero^{2} + 8 \DeltaZero - 4\right)\bigr)\\
 &\quad -\nu_m^{2} \DeltaZero^{2} \left(\DeltaZero - 1\right) \left(\DeltaZero + 1\right) \left(\DeltaZero^{4} + 4 \DeltaZero^{3} + 23 \DeltaZero^{2} + 20 \DeltaZero + 36\right)\Bigr].
\end{split}\label{app:fk:p2k3j3}\end{equation}

\subsection{The single-exchange Hamiltonian through 2PN}\label{sec:match:coefficients}

We can now give the CFT input to the 1PN matching problem explicitly. The circular inversion and the first radial difference calculated in \S~\ref{sec:cft:radialrecursion} give, with the normalization of \S~\ref{app:cft},
\begin{equation}\label{eq:match:system1}
\begin{split}
 f_{00}^{(1,1)}={}&-A_1+\DeltaZero\nu_m,\\
 f_{11}^{(1,1)}={}&-A_1\DeltaZero(\DeltaZero-1)-\lambda_{\rm ex}-\DeltaZero(\DeltaZero+1)
 +\nu_m(\DeltaZero^3+\DeltaZero).
\end{split}
\end{equation}

Substituting the spectral coefficients of Eq.~\eqref{eq:match:system1} into the solution of the 1PN matching equations of \S~\ref{sec:match:reconstruction} gives
\begin{equation}\C{1}{0}=\frac{- 2 A_{1} \DeltaZero + 2 A_{1} - \lambda_{\rm ex} - \DeltaZero^{2} - \DeltaZero + \nu_{m} \DeltaZero(3\DeltaZero-1)}{4 \DeltaZero}\label{eq:match:C110}\end{equation}
\begin{equation}\C{1}{1}=\frac{- 2 A_{1} \DeltaZero - 2 A_{1} + \lambda_{\rm ex} + \DeltaZero^{2} + \DeltaZero + \nu_{m} \DeltaZero(\DeltaZero+1)}{4 \DeltaZero}\label{eq:match:C111}\end{equation}

The Casimir enters the two coefficients with opposite signs and cancels from their circular sum. Its contribution to the radial frequency will distinguish representations with identical normalized circular spectra, as illustrated in \S~\ref{sec:match:currents}. At 2PN we can resolve a third interaction coefficient by measuring how this frequency changes with radial action. The single-exchange energy at fixed $I_r,J$ is again the average of the interaction over the free orbit,
\begin{equation}
\begin{split}
 \left.\delta E^{(1)}\right|_{2\mathrm{PN}}=\frac{g}{c^4}\bigg[&\frac{\mathscr C_{210}}{\mu_m^4}\langle p^4r^{-2\DeltaZero}\rangle_0
 +\frac{\mathscr C_{211}\omA^2}{\mu_m^2}\langle p^2r^{2-2\DeltaZero}\rangle_0\\
 &+\mathscr C_{212}\omA^4\langle r^{4-2\DeltaZero}\rangle_0\bigg].
\end{split}
\end{equation}

To evaluate these averages, we use the free particle energy shell $p^2/\mu_m^2=2E_0/\mu_m-\omA^2r^2$. The term quartic in momentum gives three radial moments,
\begin{equation}
 \frac{\langle p^4r^{-2\DeltaZero}\rangle_0}{\mu_m^4}
 =\frac{4E_0^2}{\mu_m^2}\langle r^{-2\DeltaZero}\rangle_0
 -\frac{4E_0\omA^2}{\mu_m}\langle r^{2-2\DeltaZero}\rangle_0
 +\omA^4\langle r^{4-2\DeltaZero}\rangle_0.
\end{equation}

For the mixed term the same substitution gives $\langle p^2r^{2-2\DeltaZero}\rangle_0/\mu_m^2=(2E_0/\mu_m)\langle r^{2-2\DeltaZero}\rangle_0-\omA^2\langle r^{4-2\DeltaZero}\rangle_0$. The three moments are thus those of $r^{2q}$ with $q=-\DeltaZero,1-\DeltaZero,2-\DeltaZero$. We expand them to quadratic order in $I_r/J$ using the radial-moment expansion of \S~\ref{sec:match:reconstruction}. In doing so, the factors of $E_0$ also vary with radial action: $E_0=\omA J(1+2I_r/J)$. For example, in units of $gx^2/r_c^{2\DeltaZero}$, the circular contribution multiplying $\mathscr C_{210}$ is $4-4+1=1$. Its linear contribution is $4[4+\DeltaZero(\DeltaZero-1)]-4[2+(\DeltaZero-1)(\DeltaZero-2)]+(\DeltaZero-2)(\DeltaZero-3)$. This simplifies to $\DeltaZero^2+3\DeltaZero+6$. The quadratic contribution follows by retaining the terms through $(I_r/J)^2$ in the same products. Equating the three Taylor coefficients of the energy to the corresponding CFT coefficients gives
\begin{equation}\label{eq:match:system2}
\begin{split}
 f_{00}^{(2,1)}={}&\mathscr C_{210}+\mathscr C_{211}+\mathscr C_{212},\\
 f_{11}^{(2,1)}={}&(\DeltaZero^2+3\DeltaZero+6)\mathscr C_{210}
 +(\DeltaZero^2-\DeltaZero+2)\mathscr C_{211}\\
 &+(\DeltaZero-3)(\DeltaZero-2)\mathscr C_{212},\\
 4f_{22}^{(2,1)}={}&(\DeltaZero^4+6\DeltaZero^3+19\DeltaZero^2+14\DeltaZero+24)\mathscr C_{210}\\
 &+(\DeltaZero-2)(\DeltaZero-1)(\DeltaZero^2+\DeltaZero+4)\mathscr C_{211}\\
 &+(\DeltaZero-4)(\DeltaZero-3)(\DeltaZero-2)(\DeltaZero-1)\mathscr C_{212}.
\end{split}
\end{equation}

The determinant of this system, after dividing the last equation by four, is $-32\DeltaZero(\DeltaZero-1)(\DeltaZero+1)$. Hence the three radial coefficients uniquely fix the local interaction in our canonical gauge at generic dimension. In the physical range $D\geq2$, the determinant vanishes at $D=2,4$. For example, at $D=4$ the second and third columns of the system coincide, in agreement with the orbital-average identity of \S~\ref{sec:match:continuation}. At the level of this local polynomial system evaluated directly at $D=4$, the spectrum measures $\mathscr C_{210}$ and the sum $\mathscr C_{211}+\mathscr C_{212}$. We reconstruct the coefficients at generic dimension and apply the joint continuation of the interaction and its radial powers to the energy, including the radiative response where required.

The spectral data are obtained by the procedure of \S~\ref{sec:cft:radialrecursion}. The expansion of the circular saddle gives
\begin{equation}
 f_{00}^{(2,1)}=-A_2+(\DeltaZero-1)\nu_m A_1
 -\frac{\DeltaZero \left(\DeltaZero + 1\right)}{2}\nu_m^2.
\end{equation}

The first and second radial differences of the CFT spectrum give $f_{11}^{(2,1)}$ and $f_{22}^{(2,1)}$, respectively, after the PN and inverse-spin expansions of \S~\ref{sec:cft:radialrecursion}. Their explicit expressions are Eqs.~\eqref{app:fk:p2k1j1} and~\eqref{app:fk:p2k2j2}. Substituting these three spectral coefficients into Eq.~\eqref{eq:match:system2} and solving the linear system gives
\begin{equation}\begin{split}
 \C{2}{0}&=\frac{1}{32 \DeltaZero \left(\DeltaZero + 1\right)}\Bigl[ -\lambda_{\rm ex}^{2} -2 A_{1} \lambda_{\rm ex} \left(2 \DeltaZero - 1\right)\\
 &\quad -2 \lambda_{\rm ex} \left(\DeltaZero^{2} + \DeltaZero - 1\right) -4 A_{1} \left(\DeltaZero - 1\right) \left(\DeltaZero^{2} + 2 \DeltaZero - 1\right)\\
 &\quad -8 A_{2} \DeltaZero \left(\DeltaZero - 2\right) -\DeltaZero \left(\DeltaZero - 1\right) \left(\DeltaZero + 1\right) \left(\DeltaZero + 2\right)\\
 &\quad +\nu_{m}\bigl(2 \lambda_{\rm ex} \left(\DeltaZero + 1\right) \left(3 \DeltaZero - 2\right)\\
 &\quad \qquad +4 A_{1} \left(\DeltaZero - 1\right) \left(\DeltaZero + 1\right) \left(3 \DeltaZero - 2\right)\\
 &\quad \qquad +2 \DeltaZero \left(\DeltaZero + 1\right)^{2} \left(3 \DeltaZero - 2\right)\bigr)\\
 &\quad -\nu_{m}^{2} \DeltaZero \left(\DeltaZero + 1\right) \left(9 \DeltaZero^{2} + \DeltaZero - 2\right)\Bigr].
\end{split}\label{eq:match:C210}\end{equation}
\begin{equation}\begin{split}
 \C{2}{1}&=\frac{1}{16 \left(\DeltaZero - 1\right) \left(\DeltaZero + 1\right)}\Bigl[ \lambda_{\rm ex}^{2} -6 A_{1} \lambda_{\rm ex}\\
 &\quad +2 \lambda_{\rm ex} \left(\DeltaZero^{2} + \DeltaZero - 1\right) -4 A_{1} \left(\DeltaZero - 1\right) \left(\DeltaZero + 3\right)\\
 &\quad -8 A_{2} \left(\DeltaZero - 2\right) \left(\DeltaZero + 2\right) +\DeltaZero \left(\DeltaZero - 1\right) \left(\DeltaZero + 1\right) \left(\DeltaZero + 2\right)\\
 &\quad -\nu_{m}\bigl(2 \lambda_{\rm ex} \left(\DeltaZero - 2\right) \left(\DeltaZero + 1\right)\\
 &\quad \qquad -8 A_{1} \left(\DeltaZero - 1\right)^{2} \left(\DeltaZero + 1\right)\\
 &\quad \qquad +2 \DeltaZero \left(\DeltaZero - 2\right) \left(\DeltaZero + 1\right)^{2}\bigr)\\
 &\quad -3 \nu_{m}^{2} \DeltaZero \left(\DeltaZero - 1\right) \left(\DeltaZero + 1\right) \left(\DeltaZero + 2\right)\Bigr].
\end{split}\label{eq:match:C211}\end{equation}
\begin{equation}\begin{split}
 \C{2}{2}&=\frac{1}{32 \DeltaZero \left(\DeltaZero - 1\right)}\Bigl[ -\lambda_{\rm ex}^{2} +2 A_{1} \lambda_{\rm ex} \left(2 \DeltaZero + 1\right)\\
 &\quad -2 \lambda_{\rm ex} \left(\DeltaZero^{2} + \DeltaZero - 1\right) +4 A_{1} \left(\DeltaZero - 1\right) \left(\DeltaZero + 1\right)^{2}\\
 &\quad -8 A_{2} \DeltaZero \left(\DeltaZero + 2\right) -\DeltaZero \left(\DeltaZero - 1\right) \left(\DeltaZero + 1\right) \left(\DeltaZero + 2\right)\\
 &\quad -\nu_{m}\bigl(2 \lambda_{\rm ex} \left(\DeltaZero^{2} - \DeltaZero + 2\right)\\
 &\quad \qquad -4 A_{1} \left(\DeltaZero - 1\right)^{2} \left(\DeltaZero + 2\right)\\
 &\quad \qquad +2 \DeltaZero \left(\DeltaZero + 1\right) \left(\DeltaZero^{2} - \DeltaZero + 2\right)\bigr)\\
 &\quad -\nu_{m}^{2} \DeltaZero \left(\DeltaZero - 1\right) \left(\DeltaZero + 1\right) \left(\DeltaZero + 2\right)\Bigr].
\end{split}\label{eq:match:C212}\end{equation}

Together with $\mathscr C_{010}=-1$, these coefficients give the local classical single-exchange Hamiltonian of Eq.~\eqref{eq:intro:ansatz} through 2PN in the oscillator gauge, retaining the full mass-ratio dependence. Their orbital averages give the Delaunay energy at finite eccentricity within the weak-binding and PN regime of \S~\ref{sec:classical}. The terms quadratic in the exchanged Casimir cancel in the circular energy and enter the higher radial variations. In particular, the Hamiltonian predicts radial Taylor coefficients beyond those used in its reconstruction. For this calculation it is convenient to write $\eta=1+2I_r/J$. On the free ellipse, $r^2/r_c^2=\eta+\sqrt{\eta^2-1}\cos(2\omA t)$, up to a choice of the origin of time. Averaging its $\alpha$th power over one radial period gives the integral representation of the Legendre function $P_\alpha(\eta)$ of the first kind, with $P_\alpha(1)=1$. Expanding about $\eta=1$ gives
\begin{equation}\label{eq:match:legendre}
 P_\alpha(1+2I_r/J)=\sum_{m\geq0}
 \frac{\prod_{i=0}^{m-1}(\alpha-i)(\alpha+i+1)}{(m!)^2}
 \left(\frac{I_r}{J}\right)^m.
\end{equation}

In particular, the 2PN orbital energy in units of $gx^2/r_c^{2\DeltaZero}$ can be written in terms of the three Legendre functions corresponding to the three radial moments above. Using the free particle energy shell, with $E_0=\omA J\eta$, gives
\begin{equation}\label{eq:match:outofsample}
\begin{split}
&\mathscr C_{210}\big[4\eta^2P_{-\DeltaZero}(\eta)-4\eta P_{1-\DeltaZero}(\eta)+P_{2-\DeltaZero}(\eta)\big]\\
&\quad+\mathscr C_{211}\big[2\eta P_{1-\DeltaZero}(\eta)-P_{2-\DeltaZero}(\eta)\big]
+\mathscr C_{212}P_{2-\DeltaZero}(\eta).
\end{split}
\end{equation}

The cubic term of this expression in $I_r/J$ determines $f_{33}^{(2,1)}$. At 1PN the two radial moments suffice in the same way to predict $f_{22}^{(1,1)}$. We can express both predictions directly in terms of the CFT data used to reconstruct the Hamiltonian: expanding the Legendre functions and eliminating the interaction coefficients with Eqs.~\eqref{eq:match:linear-system1} and~\eqref{eq:match:system2} gives
\begin{equation}\label{eq:match:radial-identities}
\begin{split}
f_{22}^{(1,1)}={}&\frac{\DeltaZero(\DeltaZero-1)}{2}f_{11}^{(1,1)}\\
&-\frac{\DeltaZero(\DeltaZero-1)(\DeltaZero-2)(\DeltaZero+1)}{4}f_{00}^{(1,1)},\\[3pt]
f_{33}^{(2,1)}={}&\frac{\DeltaZero(\DeltaZero-1)}{3}f_{22}^{(2,1)}\\
&-\frac{\DeltaZero(\DeltaZero-1)(\DeltaZero-2)(\DeltaZero+1)}{12}f_{11}^{(2,1)}\\
&+\frac{\DeltaZero(\DeltaZero-1)(\DeltaZero-2)(\DeltaZero-3)(\DeltaZero+1)(\DeltaZero+2)}{36}f_{00}^{(2,1)}.
\end{split}
\end{equation}
The two relations follow from the allowed local bulk interactions at generic dimension. They can be tested using the second radial difference at 1PN and the third at 2PN, which supply higher radial data that were not used to determine the coefficients. Substituting the CFT expressions for the lower radial coefficients into Eq.~\eqref{eq:match:radial-identities} reproduces Eqs.~\eqref{app:fk:p1k2j2} and~\eqref{app:fk:p2k3j3} for the continued single-block data. This is a consistency test of the predicted radial-action dependence for the continued data, at arbitrary mass ratio and generic exchanged representation. At exceptional dimensions the identities are interpreted with the dimensional prescription applied to the observables. For scalar exchange we can also test the reconstruction independently against the bulk Hamiltonian.

\subsection{Scalar exchange: comparison with the bulk calculation}\label{sec:match:representations}

In \S~\ref{sec:scalar} the bulk scalar Green's function and canonical transformation gave the relative Hamiltonian in oscillator gauge. We specialize the reconstructed coefficients of \S~\ref{sec:match:coefficients} to this same scalar theory. The Newtonian normalization is $\mathscr C_{010}=-1$ in both calculations, and we compare the terms linear in $g$ at generic dimension.

The exchanged primary is a scalar of dimension $\Dex=\Delta_\phi$ and spin $s_{\rm ex}=0$. In terms of the bulk mass parameter $\mu_\phi$ introduced in Eq.~\eqref{eq:scalar:phimass}, the exchanged Casimir is
\begin{equation}
 \lambda_{\rm ex}=\frac12\Dex(\Dex-(2\DeltaZero+2))
 =\frac12\left(\mu_\phi^2-(\DeltaZero+1)^2\right),\qquad
 \mu_\phi^2=(\Dex-\DeltaZero-1)^2.
\end{equation}

For this representation, Eq.~\eqref{eq:match:Ascalar} gives $A_1^{\rm scalar}=(\mu_\phi^2-(\DeltaZero-1)^2)/[4(1-\DeltaZero)]$. Substituting this expression and $\lambda_{\rm ex}$ into Eqs.~\eqref{eq:match:C110} and~\eqref{eq:match:C111} gives
\begin{equation}
\begin{split}
 \mathscr C_{110}\big|_{s_{\rm ex}=0}&=\frac{1-\DeltaZero+(3\DeltaZero-1)\nu_m}{4},\\
 \mathscr C_{111}\big|_{s_{\rm ex}=0}&=\frac{\mu_\phi^2}{4(\DeltaZero-1)}+\frac{\DeltaZero+1}{4}\nu_m.
\end{split}
\end{equation}

These are precisely the two single-exchange coefficients in Eq.~\eqref{eq:scalar:C1}. In $\mathscr C_{110}$ the scalar mass dependence of the inversion moment cancels against that of the Casimir. The mass dependence thus first appears in the term with an explicit curvature factor, $\mathscr C_{111}$. At 2PN the $k=2$ term of Eq.~\eqref{eq:match:Ascalar} gives
\begin{equation}\label{eq:match:scalar:A2explicit}
 A_2^{\rm scalar}=\frac{[\mu_\phi^2-(\DeltaZero-1)^2][\mu_\phi^2-(\DeltaZero-3)^2]}{32(1-\DeltaZero)(2-\DeltaZero)}.
\end{equation}
Using the same $A_1^{\rm scalar}$ and $\lambda_{\rm ex}$ together with this $A_2^{\rm scalar}$ in Eq.~\eqref{eq:match:C210}, we find that the term quartic in momentum is again independent of the scalar mass:
\begin{equation}
 \mathscr C_{210}\big|_{s_{\rm ex}=0}=-\frac{\left(\DeltaZero - 2\right) \left(\DeltaZero - 1\right)}{32}
 +\frac{\left(\DeltaZero - 1\right) \left(3 \DeltaZero - 2\right)}{16}\nu_m-\frac{9 \DeltaZero^{2} + \DeltaZero - 2}{32}\nu_m^2.
\end{equation}

The other two coefficients follow by the same substitution into Eqs.~\eqref{eq:match:C211} and~\eqref{eq:match:C212}: they reproduce $\mathscr C_{211}$ and $\mathscr C_{212}$ of Eq.~\eqref{eq:scalar:C2a}, including their dependence on $\mu_\phi$ and $\nu_m$. All five independent classical relativistic single-exchange coefficients therefore agree at general mass ratio in the common oscillator gauge.

The local coefficients account for the singular branch of the crossed block. A second test concerns the radiative response, which is fixed independently by the boundary condition. Its normalization $U_{\rm reg}(0)$ is fixed by the subdominant boundary condition, as in Eq.~\eqref{eq:classical:regularorigin}, and its dependence on the orbital actions was calculated in Eq.~\eqref{eq:classical:regularenergy}. On the CFT side, this energy is encoded in the radiative branch of the crossed block. For equal external dimensions, we expand the scalar crossing-kernel result of Ref.~\cite{Sleight:2018ryu}, retain that branch and take the classical near-circular limit. With $x=\omA J/(\mu_mc^2)$ and the same $U_{\rm reg}(0)$ normalization, the energy through quadratic order in $x$ is
\begin{equation}
\begin{split}
\delta E_{\rm reg}^{(1)}=U_{\rm reg}(0)\bigg[1&-\frac{\Delta_\phi((2\DeltaZero+2)-\Delta_\phi)}{4 \left(\DeltaZero + 1\right)}x\left(1+2\frac{I_r}{J}\right)\\
 &+\frac{\Delta_\phi((2\DeltaZero+2)-\Delta_\phi)x^2}{32 \left(\DeltaZero + 1\right) \left(\DeltaZero + 2\right)}\bigg(\Delta_\phi((2\DeltaZero+2)-\Delta_\phi)+2(\DeltaZero+2)\\
 &\qquad+2[3\Delta_\phi((2\DeltaZero+2)-\Delta_\phi)+2(\DeltaZero+2)]\left(\frac{I_r}{J}+\frac{I_r^2}{J^2}\right)\bigg)\bigg].
\end{split}
\end{equation}
To compare with the bulk energy, we set $\nu_m=1/4$ in Eq.~\eqref{eq:classical:regularenergy} and use $E_0/(\mu_mc^2)=x(1+2I_r/J)$. The two combinations of actions in its quadratic term reduce to $3E_0^2-\omA^2J^2=2\omA^2J^2[1+6(I_r/J+I_r^2/J^2)]$ and $E_0^2+\omA^2J^2=2\omA^2J^2[1+2(I_r/J+I_r^2/J^2)]$. The resulting constant, linear and quadratic terms in $I_r/J$ reproduce the CFT expression above. The separate circular comparison using the inversion saddle in \S~\ref{sec:cft:NRinversion} holds at arbitrary mass ratio. The powers of $x$ in this expansion count orders relative to $U_{\rm reg}(0)\propto c^{-2\DeltaZero}$. Through 2PN the radiative branch contributes at 0.5PN and 1.5PN in $D=3$, and at 1.5PN in $D=5$. These are the shifts obtained in \S~\ref{sec:classical:eccentric} upon identifying $I_r\simeq\hbar n$ and $J\simeq\hbar j$.

For the oscillator quantization of the term proportional to the free particle energy in $D=3$, $E_0$ is replaced by $\hbar\omA(2n+j+3/2)$. The constant in $D=5$ is independent of both actions.

In even dimensions the potential and radiative branches can have overlapping radial powers. We therefore add their first-order energies at fixed actions and with a common coupling before taking the dimensional limit, as in \S~\ref{sec:match:continuation}.  The agreement at generic dimension implies agreement of the jointly continued Laurent limits for the circular energy at arbitrary mass ratio and for its first two classical radial variations at equal mass. The agreement of these classical limits does not establish the general unequal-mass quantum spectrum at exceptional dimensions.

For conserved exchange, the representation-dependent coefficients simplify further, allowing us to isolate the role of the Casimir in the radial spectrum.

At an even dimension $D_0$ where the radial powers of the two field branches can coincide, the coefficient in the integer-PN Hamiltonian is continued from $D=D_0+\epsilon$ along a specified exchange path. For scalar exchange we hold $\Delta_{\rm ex}$ fixed; for conserved exchange we hold $s_{\rm ex}$ fixed and impose $\Delta_{\rm ex}=s_{\rm ex}+2\DeltaZero$ throughout. The single-exchange coefficients in the two families have only simple poles. The expressions below give the Laurent expansion of each interaction coefficient, displaying the pole and the finite term explicitly and omitting terms of order $\epsilon$. Here these Laurent coefficients refer to the local branch before the radiative field is included. At fixed normalized coupling, after pole subtraction, the finite local radial coefficient is obtained by replacing $\mathscr C_{\alpha_1 1 \alpha_3}$ by
\begin{equation}
\left[\mathscr C_{\alpha_1 1 \alpha_3}(D_0+\epsilon)
\left(\frac{r_*}{r}\right)^\epsilon\right]_{\epsilon^0}
\end{equation}
where $[\cdot]_{\epsilon^0}$ denotes the term independent of $\epsilon$. This replacement is made inside the anticommutator in Eq.~\eqref{eq:quant:Hrel}, with the scale $r_*$ defined by $g_D=g_{D_0}r_*^\epsilon$. For the stress tensor, simply set $s_{\rm ex}=2$ in the conserved-current tables. These are the coefficients of the continued local integer-PN branch. At a collision of scalar branches the physical finite answer also includes the regular Green's-function contribution as described in \S~\ref{sec:classical:eccentric}. The Newtonian coefficient remains $\mathscr C_{010}=-1$ at fixed normalized coupling. For the physical logarithmic scalar interaction at $D_0=2$, the additional coupling limit of \S~\ref{sec:classical:eccentricEven} must be taken.

For scalar exchange at $D_0=2$ the coefficients are
\begin{align}
\mathscr C_{110}&=\frac{1}{4} - \frac{\nu_m}{4},\\[3pt]
\mathscr C_{111}&=- \frac{\left(\Delta_{\rm ex} - 1\right)^{2}}{4} +\frac{\nu_m}{4},\\[3pt]
\mathscr C_{210}&=- \frac{1}{16} +\frac{\nu_m}{8} +\frac{\nu_m^{2}}{16},\\[3pt]
\mathscr C_{211}&=\frac{\Delta_{\rm ex} \left(\Delta_{\rm ex} - 2\right)}{8} - \frac{\Delta_{\rm ex} \nu_m \left(\Delta_{\rm ex} - 2\right)}{4},\\[3pt]
\mathscr C_{212}&=- \frac{\left(\Delta_{\rm ex}^{2} - 2 \Delta_{\rm ex} - 2\right) \left(\Delta_{\rm ex}^{2} - 2 \Delta_{\rm ex} + 2\right)}{64} - \frac{\nu_m}{8} - \frac{\nu_m^{2}}{16}.
\end{align}
For scalar exchange at $D_0=4$ the coefficients are
\begin{align}
\mathscr C_{110}&=\frac{\nu_m}{2},\\[3pt]
\mathscr C_{111}&=\frac{1}{\epsilon}\left[\frac{\left(\Delta_{\rm ex} - 2\right)^{2}}{2}\right] -\frac{\Delta_{\rm ex} - 2}{2} +\frac{\nu_m}{2},\\[3pt]
\mathscr C_{210}&=- \frac{\nu_m^{2}}{4},\\[3pt]
\mathscr C_{211}&=\frac{1}{\epsilon}\left[- \frac{\left(\Delta_{\rm ex} - 2\right)^{2}}{8} +\frac{\nu_m \left(\Delta_{\rm ex} - 2\right)^{2}}{8}\right] \notag\\
&\quad +\frac{\Delta_{\rm ex}^{2} - 2 \Delta_{\rm ex} - 1}{16} - \frac{\nu_m \left(3 \Delta_{\rm ex}^{2} - 10 \Delta_{\rm ex} + 6\right)}{16} - \frac{9 \nu_m^{2}}{16},\\[3pt]
\mathscr C_{212}&=\frac{1}{\epsilon}\left[\frac{\left(\Delta_{\rm ex} - 2\right)^{2} \left(\Delta_{\rm ex}^{2} - 4 \Delta_{\rm ex} + 2\right)}{16} - \frac{\nu_m \left(\Delta_{\rm ex} - 2\right)^{2}}{8}\right] \notag\\
&\quad +\frac{\Delta_{\rm ex}^{4} - 12 \Delta_{\rm ex}^{3} + 46 \Delta_{\rm ex}^{2} - 68 \Delta_{\rm ex} + 34}{32} - \frac{\nu_m \left(\Delta_{\rm ex}^{2} - 6 \Delta_{\rm ex} + 10\right)}{16} - \frac{3 \nu_m^{2}}{16}.
\end{align}
For scalar exchange at $D_0=6$ the coefficients are
\begin{align}\label{eq:match:scalar-laurent6}
\mathscr C_{110}&=- \frac{1}{4} +\frac{5 \nu_m}{4},\\[3pt]
\mathscr C_{111}&=\frac{\left(\Delta_{\rm ex} - 3\right)^{2}}{4} +\frac{3 \nu_m}{4},\\[3pt]
\mathscr C_{210}&=\frac{\nu_m}{4} - \frac{9 \nu_m^{2}}{8},\\[3pt]
\mathscr C_{211}&=- \frac{\nu_m \left(\Delta_{\rm ex} - 4\right) \left(\Delta_{\rm ex} - 2\right)}{8} - \frac{3 \nu_m^{2}}{2},\\[3pt]
\mathscr C_{212}&=\frac{1}{\epsilon}\left[- \frac{\left(\Delta_{\rm ex} - 4\right)^{2} \left(\Delta_{\rm ex} - 2\right)^{2}}{16}\right] \notag\\
&\quad +\frac{\left(\Delta_{\rm ex} - 4\right) \left(\Delta_{\rm ex} - 2\right) \left(\Delta_{\rm ex}^{2} - 2 \Delta_{\rm ex} - 4\right)}{32} - \frac{\nu_m \left(\Delta_{\rm ex}^{2} - 6 \Delta_{\rm ex} + 10\right)}{8} - \frac{3 \nu_m^{2}}{8}.
\end{align}

\subsection{Conserved-current exchange}\label{sec:match:currents}

A conserved symmetric traceless primary of spin $s_{\rm ex}\geq1$ has dimension $\Delta_{\rm ex}=s_{\rm ex}+2\DeltaZero$, so its twist is $\tau_{\rm ex}=2\DeltaZero$, independently of the spin. In the finite spin sum for the leading logarithmic profile, Eq.~\eqref{eq:match:spin-block-sum}, the terms with summation index $q\geq1$ contain the ratio
$(\tau_{\rm ex}/2-\DeltaZero)_q^2/(\tau_{\rm ex}-2\DeltaZero)_q$. As $\tau_{\rm ex}\to2\DeltaZero$ the ratio vanishes linearly, while the remaining factors are finite at generic dimension. The $q=0$ term survives and its Gauss hypergeometric function becomes unity because its second numerator parameter vanishes. The normalized logarithmic profile is then $((1-\bar z)/\bar z)^{\DeltaZero}$, giving $A_k=0$ for every $k\geq1$ in Eq.~\eqref{eq:match:Adefinition}. This limit is taken before specializing to exceptional dimensions.

The singular circular profile is therefore common to all conserved exchanges after Newtonian normalization. The radial recursion still depends on spin through the Casimir. Substituting the conserved dimension into Eq.~\eqref{eq:match:Casimir} gives
\begin{equation}
 \lambda_{\rm ex}=(s_{\rm ex}-1)(s_{\rm ex}+2\DeltaZero).
\end{equation}

Setting $A_1=A_2=0$ in the general coefficients of \S~\ref{sec:match:coefficients} gives the local classical single-exchange interaction. For example, the mass-ratio-independent terms in the numerator of Eq.~\eqref{eq:match:C210} factorize as $-[\lambda_{\rm ex}+\DeltaZero(\DeltaZero+1)][\lambda_{\rm ex}+(\DeltaZero-1)(\DeltaZero+2)]$. The five coefficients become
\begin{equation}\label{eq:match:conservedC}
\boxed{\begin{aligned}
\mathscr C_{110}&=-\frac{\lambda_{\rm ex}+\DeltaZero(\DeltaZero+1)}{4\DeltaZero}+\frac{(3\DeltaZero-1)\nu_m}{4},\\
\mathscr C_{111}&=\frac{\lambda_{\rm ex}+\DeltaZero(\DeltaZero+1)}{4\DeltaZero}+\frac{(\DeltaZero+1)\nu_m}{4},\\[3pt]
\mathscr C_{210}&=-\frac{[\lambda_{\rm ex}+\DeltaZero(\DeltaZero+1)][\lambda_{\rm ex}+(\DeltaZero-1)(\DeltaZero+2)]}{32 \DeltaZero \left(\DeltaZero + 1\right)}\\
&\quad+\frac{[\lambda_{\rm ex}+\DeltaZero(\DeltaZero+1)](3\DeltaZero-2)\nu_m}{16\DeltaZero}
-\frac{(9\DeltaZero^2+\DeltaZero-2)\nu_m^2}{32},\\
\mathscr C_{211}&=\frac{[\lambda_{\rm ex}+\DeltaZero(\DeltaZero+1)][\lambda_{\rm ex}+(\DeltaZero-1)(\DeltaZero+2)]}{16 \left(\DeltaZero - 1\right) \left(\DeltaZero + 1\right)}\\
&\quad-\frac{[\lambda_{\rm ex}+\DeltaZero(\DeltaZero+1)](\DeltaZero-2)\nu_m}{8 \left(\DeltaZero - 1\right)}
-\frac{3\DeltaZero(\DeltaZero+2)\nu_m^2}{16},\\
\mathscr C_{212}&=-\frac{[\lambda_{\rm ex}+\DeltaZero(\DeltaZero+1)][\lambda_{\rm ex}+(\DeltaZero-1)(\DeltaZero+2)]}{32 \DeltaZero \left(\DeltaZero - 1\right)}\\
&\quad-\frac{[\lambda_{\rm ex}+\DeltaZero(\DeltaZero+1)](\DeltaZero^2-\DeltaZero+2)\nu_m}{16 \DeltaZero \left(\DeltaZero - 1\right)}
-\frac{(\DeltaZero+1)(\DeltaZero+2)\nu_m^2}{32}.
\end{aligned}}
\end{equation}

On the free circular orbit, $p^2/\mu_m^2=\omA^2r^2$, so only the sum of coefficients at each PN order enters the energy. The Casimir cancels in these sums, leaving $\DeltaZero\nu_m$ at 1PN and $-\DeltaZero(\DeltaZero+1)\nu_m^2/2$ at 2PN. At fixed masses and with a common Newtonian normalization, the local classical single-exchange circular energies thus coincide through 2PN.

For the spin-one current $\lambda_{\rm ex}=0$ and for the stress tensor $\lambda_{\rm ex}=2\DeltaZero+2$. Equation~\eqref{eq:match:system1} with $A_1=0$ gives the circular and radial-frequency differences at fixed $J$:
\begin{equation}
 f_{00}^{(1,1)}\big|_{s_{\rm ex}=2}-f_{00}^{(1,1)}\big|_{s_{\rm ex}=1}=0,\qquad
 f_{11}^{(1,1)}\big|_{s_{\rm ex}=2}-f_{11}^{(1,1)}\big|_{s_{\rm ex}=1}=-(2\DeltaZero+2).
\end{equation}

The first radial variation already distinguishes the two conserved representations. A direct comparison with bulk Maxwell and gravitational interactions would test these projected CFT predictions independently. We now specialize to the stress tensor and examine the exceptional-dimensional continuation.

For conserved-current exchange at $D_0=2$ the coefficients are
\begin{align}
\mathscr C_{110}&=\frac{1}{\epsilon}\left[- \frac{s_{\rm ex} \left(s_{\rm ex} - 1\right)}{2}\right] -\frac{2 s_{\rm ex} - 1}{4} - \frac{\nu_m}{4},\\[3pt]
\mathscr C_{111}&=\frac{1}{\epsilon}\left[\frac{s_{\rm ex} \left(s_{\rm ex} - 1\right)}{2}\right]+\frac{2 s_{\rm ex} - 1}{4} +\frac{\nu_m}{4},\\[3pt]
\mathscr C_{210}&=\frac{1}{\epsilon}\left[- \frac{s_{\rm ex} \left(s_{\rm ex} - 2\right) \left(s_{\rm ex} - 1\right) \left(s_{\rm ex} + 1\right)}{16} - \frac{s_{\rm ex} \nu_m \left(s_{\rm ex} - 1\right)}{4}\right] \notag\\
&\quad +\frac{s_{\rm ex}^{4} - 6 s_{\rm ex}^{3} + 5 s_{\rm ex}^{2} + 4 s_{\rm ex} - 2}{32} +\frac{\nu_m \left(s_{\rm ex} - 2\right) \left(3 s_{\rm ex} - 1\right)}{16} +\frac{\nu_m^{2}}{16},\\[3pt]
\mathscr C_{211}&=- \frac{s_{\rm ex} \left(s_{\rm ex} - 2\right) \left(s_{\rm ex} - 1\right) \left(s_{\rm ex} + 1\right)}{16} - \frac{s_{\rm ex} \nu_m \left(s_{\rm ex} - 1\right)}{4},\\[3pt]
\mathscr C_{212}&=\frac{1}{\epsilon}\left[\frac{s_{\rm ex} \left(s_{\rm ex} - 2\right) \left(s_{\rm ex} - 1\right) \left(s_{\rm ex} + 1\right)}{16} +\frac{s_{\rm ex} \nu_m \left(s_{\rm ex} - 1\right)}{4}\right] \notag\\
&\quad +\frac{s_{\rm ex}^{4} + 2 s_{\rm ex}^{3} - 7 s_{\rm ex}^{2} + 2}{32} +\frac{\nu_m \left(s_{\rm ex}^{2} + 3 s_{\rm ex} - 2\right)}{16} - \frac{\nu_m^{2}}{16}.
\end{align}
For conserved-current exchange at $D_0=4$ the coefficients are
\begin{align}
\mathscr C_{110}&=- \frac{s_{\rm ex} \left(s_{\rm ex} + 1\right)}{4} +\frac{\nu_m}{2},\\[3pt]
\mathscr C_{111}&=\frac{s_{\rm ex} \left(s_{\rm ex} + 1\right)}{4} +\frac{\nu_m}{2},\\[3pt]
\mathscr C_{210}&=- \frac{s_{\rm ex} \left(s_{\rm ex} - 1\right) \left(s_{\rm ex} + 1\right) \left(s_{\rm ex} + 2\right)}{64} +\frac{s_{\rm ex} \nu_m \left(s_{\rm ex} + 1\right)}{16} - \frac{\nu_m^{2}}{4},\\[3pt]
\mathscr C_{211}&=\frac{1}{\epsilon}\left[\frac{s_{\rm ex} \left(s_{\rm ex} - 1\right) \left(s_{\rm ex} + 1\right) \left(s_{\rm ex} + 2\right)}{16} +\frac{s_{\rm ex} \nu_m \left(s_{\rm ex} + 1\right)}{4}\right] \notag\\
&\quad -\frac{s_{\rm ex}^{4} - 6 s_{\rm ex}^{3} - 13 s_{\rm ex}^{2} + 2 s_{\rm ex} + 4}{64} - \frac{\nu_m \left(s_{\rm ex}^{2} - s_{\rm ex} - 1\right)}{8} - \frac{9 \nu_m^{2}}{16},\\[3pt]
\mathscr C_{212}&=\frac{1}{\epsilon}\left[- \frac{s_{\rm ex} \left(s_{\rm ex} - 1\right) \left(s_{\rm ex} + 1\right) \left(s_{\rm ex} + 2\right)}{16} - \frac{s_{\rm ex} \nu_m \left(s_{\rm ex} + 1\right)}{4}\right] \notag\\
&\quad +\frac{s_{\rm ex}^{4} - 2 s_{\rm ex}^{3} - 7 s_{\rm ex}^{2} + 2}{32} +\frac{\nu_m \left(s_{\rm ex}^{2} - 3 s_{\rm ex} - 2\right)}{16} - \frac{3 \nu_m^{2}}{16}.
\end{align}
For conserved-current exchange at $D_0=6$ the coefficients are
\begin{align}
\mathscr C_{110}&=- \frac{\left(s_{\rm ex} + 1\right) \left(s_{\rm ex} + 2\right)}{8} +\frac{5 \nu_m}{4},\\[3pt]
\mathscr C_{111}&=\frac{\left(s_{\rm ex} + 1\right) \left(s_{\rm ex} + 2\right)}{8} +\frac{3 \nu_m}{4},\\[3pt]
\mathscr C_{210}&=- \frac{s_{\rm ex} \left(s_{\rm ex} + 1\right) \left(s_{\rm ex} + 2\right) \left(s_{\rm ex} + 3\right)}{192} +\frac{\nu_m \left(s_{\rm ex} + 1\right) \left(s_{\rm ex} + 2\right)}{8} - \frac{9 \nu_m^{2}}{8},\\[3pt]
\mathscr C_{211}&=\frac{s_{\rm ex} \left(s_{\rm ex} + 1\right) \left(s_{\rm ex} + 2\right) \left(s_{\rm ex} + 3\right)}{48} - \frac{3 \nu_m^{2}}{2},\\[3pt]
\mathscr C_{212}&=- \frac{s_{\rm ex} \left(s_{\rm ex} + 1\right) \left(s_{\rm ex} + 2\right) \left(s_{\rm ex} + 3\right)}{64} - \frac{\nu_m \left(s_{\rm ex} + 1\right) \left(s_{\rm ex} + 2\right)}{8} - \frac{3 \nu_m^{2}}{8}.
\end{align}

\subsection{Stress-tensor exchange}\label{sec:match:stress-even}

The stress tensor describes the gravitational interaction in the bulk. For this representation $s_{\rm ex}=2$, $\Delta_{\rm ex}=2\DeltaZero+2=D$ and $\lambda_{\rm ex}=2\DeltaZero+2$. The substitution into Eq.~\eqref{eq:match:conservedC} uses $\lambda_{\rm ex}+\DeltaZero(\DeltaZero+1)=(\DeltaZero+1)(\DeltaZero+2)$ and $\lambda_{\rm ex}+(\DeltaZero-1)(\DeltaZero+2)=\DeltaZero(\DeltaZero+3)$. We obtain the local single-exchange coefficients in oscillator gauge:
\begin{equation}\label{eq:match:stressC}
\boxed{\begin{aligned}
\mathscr C_{110}&=-\frac{(\DeltaZero+1)(\DeltaZero+2)}{4\DeltaZero}+\frac{3\DeltaZero-1}{4}\nu_m,\\[3pt]
\mathscr C_{111}&=\frac{(\DeltaZero+1)(\DeltaZero+2)}{4\DeltaZero}+\frac{\DeltaZero+1}{4}\nu_m,\\[3pt]
\mathscr C_{210}&=-\frac{(\DeltaZero+2)(\DeltaZero+3)}{32}
 +\frac{(\DeltaZero+1)(\DeltaZero+2)(3\DeltaZero-2)}{16\DeltaZero}\nu_m\\
&\quad-\frac{9\DeltaZero^2+\DeltaZero-2}{32}\nu_m^2,\\[3pt]
\mathscr C_{211}&=\frac{\DeltaZero(\DeltaZero+2)(\DeltaZero+3)}{16(\DeltaZero-1)}\\
&\quad-\frac{(\DeltaZero+1)(\DeltaZero-2)(\DeltaZero+2)}{8(\DeltaZero-1)}\nu_m
 -\frac{3\DeltaZero(\DeltaZero+2)}{16}\nu_m^2,\\[3pt]
\mathscr C_{212}&=-\frac{(\DeltaZero+1)(\DeltaZero+2)(\DeltaZero+3)}{32(\DeltaZero-1)}\\
&\quad-\frac{(\DeltaZero+1)(\DeltaZero+2)(\DeltaZero^2-\DeltaZero+2)}{16\DeltaZero(\DeltaZero-1)}\nu_m\\
&\quad-\frac{(\DeltaZero+1)(\DeltaZero+2)}{32}\nu_m^2.
\end{aligned}}
\end{equation}

The conserved circular sums of \S~\ref{sec:match:currents} give, with $x=\omA J/(\mu_mc^2)=\omA^2r_c^2/c^2$, the local gravitational energy shift at arbitrary mass ratio
\begin{equation}
 \left.\delta E^{(1)}_{\rm circ}\right|_T
 =\frac{g}{r_c^{2 \DeltaZero}}\left[-1+\DeltaZero\nu_m x
 -\frac{\DeltaZero \left(\DeltaZero + 1\right)}{2}\nu_m^2x^2+O(x^3)\right].
\end{equation}

In the probe limit $\nu_m\to0$ the local single-exchange circular energy reduces to its Newtonian form through 2PN. The individual momentum and curvature interactions remain nonzero and determine the eccentric-orbit energy through the averages of \S~\ref{sec:match:coefficients}. Equation~\eqref{eq:match:stressC} is a prediction of the projected CFT reconstruction for an independent gravitational two-body calculation in AdS (see \S~\ref{sec:conclusion:directions}).

The poles at $D=2$ and $D=4$ illustrate how canonical degeneracy can leave a finite spectral correction after dimensional continuation. We keep the stress tensor conserved, $\Dex=D$, as we vary $D=D_0+\epsilon$, and continue the coupling as $g_D=g_{D_0}r_*^\epsilon$ at fixed Newtonian normalization, as in \S~\ref{sec:match:continuation}. Here $g_2$ and $g_4$ are the finite couplings at the corresponding dimensions and $r_*$ is a reference length. Every single-exchange term in Eq.~\eqref{eq:quant:Hrel} then contains the factor $(r_*/r)^\epsilon=1+\epsilon\log(r_*/r)+O(\epsilon^2)$. A pole in the Hamiltonian thus generates a finite logarithmic operator even when its residue has vanishing diagonal matrix elements. We denote these operators by $\widehat H_{\rm pole}$ and $\widehat H_{\log}$ and use the ordering of Eq.~\eqref{eq:quant:order}. The following calculation concerns the logarithmic part of the continued local interaction; the radiative gravitational response is needed separately for the complete spectrum.

\phantomsection\label{app:match:stress-even}
\paragraph{Two spatial dimensions.} At $D=2+\epsilon$ we have $\DeltaZero=\epsilon/2$. The Laurent coefficients are
\begin{equation}
\begin{split}
 \mathscr C_{110}&=-\frac{1}{\epsilon}-\frac{3+\nu_m}{4}+O(\epsilon),\\
 \mathscr C_{111}&=\frac{1}{\epsilon}+\frac{3+\nu_m}{4}+O(\epsilon),\\
 \mathscr C_{210}&=-\frac{\nu_m}{2\epsilon}+\frac{\nu_m^2-3}{16}+O(\epsilon),\\
 \mathscr C_{211}&=-\frac{\nu_m}{2}+O(\epsilon),\\
 \mathscr C_{212}&=\frac{\nu_m}{2\epsilon}+\frac{3+8\nu_m-\nu_m^2}{16}+O(\epsilon).
\end{split}
\end{equation}
Substituting into the Hamiltonian gives
\begin{equation}\label{eq:match:stress:pole2}
\begin{split}
 \widehat H_{\rm pole}=-\frac{g_2}{\epsilon}\bigg[&\frac{1}{c^2}
 \left(\frac{\widehat p^2}{\mu_m^2}-\omA^2r^2\right)+\frac{\nu_m}{2c^4}\left(\frac{\widehat p^4}{\mu_m^4}-\omA^4r^4\right)\bigg].
\end{split}
\end{equation}
Both differences are proportional to the dilation commutators of \S~\ref{sec:match:continuation}. Their matrix elements within an eigenspace of $\widehat H_0$ vanish. They can be cancelled by adding $\compi[\widehat H_0,\widehat F]/\hbar$, where
\begin{equation}
 \widehat F=\frac{g_2}{\epsilon}\left[
 \frac{\widehat{\mathcal D}}{\mu_mc^2}
 +\frac{\nu_m\{\widehat H_0,\widehat{\mathcal D}\}}{2\mu_m^2c^4}\right].
\end{equation}
A canonical subtraction of the pole leaves the logarithmic terms from the radial power,
\begin{equation}\label{eq:match:stress:log2}
\begin{split}
 \widehat H_{\log}=-\frac{g_2}{c^2}\bigg[&\frac{\{\widehat p^2,\log(r_*/r)\}}{2\mu_m^2}
 -\omA^2r^2\log\frac{r_*}{r}\bigg]\\
 -\frac{g_2\nu_m}{2c^4}\bigg[&\frac{\{\widehat p^4,\log(r_*/r)\}}{2\mu_m^4}
 -\omA^4r^4\log\frac{r_*}{r}\bigg].
\end{split}
\end{equation}
To calculate their energy shifts, use $\widehat p^2=2\mu_m\widehat H_0-\mu_m^2\omA^2r^2$ with $\widehat H_0|n,j\rangle=E_{n,j}^{(0)}|n,j\rangle$ and $E_{n,j}^{(0)}=\hbar\omA(2n+j+D/2)$. The two logarithmic oscillator moments follow by differentiating the radial moments in Supplementary Note~3. Writing $\psi(y)=\Gamma'(y)/\Gamma(y)$, they are
\begin{equation}\label{eq:match:stress:logmoments}
\begin{split}
 \left\langle\log\frac{\mu_m\omA r^2}{\hbar}\right\rangle_n&=\psi(n+j+D/2),\\
 \left\langle\frac{\mu_m\omA r^2}{\hbar}\log\frac{\mu_m\omA r^2}{\hbar}\right\rangle_n
 &=(2n+j+D/2)\psi(n+j+D/2)+2n+1.
\end{split}
\end{equation}
The expectation value of the first square bracket in Eq.~\eqref{eq:match:stress:log2} is therefore $\hbar\omA(2n+1)/\mu_m$: the terms containing $\psi$ and the constant part of $\log(r_*/r)$ cancel by the free particle energy relation. For the quartic momentum term, differentiate the anticommutator identity in Eq.~(1.5) of Supplementary Note~3 with respect to the radial exponent and use $\log(r_*/r)=\log r_*-\log r$. Writing the derivative as the logarithmic radial moment gives
\begin{equation}\label{app:match:directlog}
\begin{split}
 &\left\langle\frac{\{\widehat p^4,\log(r_*/r)\}}{2\mu_m^4}-\omA^4r^4\log\frac{r_*}{r}\right\rangle_n\\
 &\qquad=\frac{2E_{n,j}^{(0)}}{\mu_m}\left\langle\frac{\{\widehat p^2,\log(r_*/r)\}}{2\mu_m^2}-\omA^2r^2\log\frac{r_*}{r}\right\rangle_n
 +\frac{2\hbar^2\omA^2}{\mu_m^2}.
\end{split}
\end{equation}
The final term follows from $r\partial_r\log(r_*/r)=-1$. Both expressions are evaluated on the noncollisional domain of the oscillator matrix elements. At $D=2$ we obtain
\begin{equation}
 \langle n,j|\widehat H_{\log}|n,j\rangle
 =-\frac{g_2\hbar\omA}{\mu_mc^2}(2n+1)
 -\frac{g_2\nu_m(\hbar\omA)^2}{\mu_m^2c^4}
 \left[(2n+j+1)(2n+1)+1\right].
\end{equation}
In the classical limit at fixed actions, $\hbar(2n+1)\to2I_r$ and $\hbar(2n+j+1)\to2I_r+J$. The explicitly quantum term vanishes and the energy becomes
\begin{equation}
 \left.\delta E_{\log}^{(1)}\right|_{D=2}
 =-\frac{2g_2\omA I_r}{\mu_mc^2}
 -\frac{2g_2\nu_m\omA^2 I_r(2I_r+J)}{\mu_m^2c^4}.
\end{equation}
The logarithmic energy vanishes at $I_r=0$. Its derivative with respect to $I_r$ at fixed $J$ is finite there, giving a shift of the radial frequency already at 1PN.

\paragraph{Four spatial dimensions.} At $D=4+\epsilon$ we have $\DeltaZero=1+\epsilon/2$. Only two of the single-exchange gravitational coefficients have poles:
\begin{equation}
\begin{split}
 \mathscr C_{211}&=\frac{3(1+\nu_m)}{2\epsilon}
 +\frac{19}{16}-\frac{\nu_m}{8}-\frac{9\nu_m^2}{16}+O(\epsilon),\\
 \mathscr C_{212}&=-\frac{3(1+\nu_m)}{2\epsilon}
 -\frac{13}{16}-\frac{\nu_m}{4}-\frac{3\nu_m^2}{16}+O(\epsilon).
\end{split}
\end{equation}
In the singular terms the factor $r^{-2}$ cancels one power of $r^2$, giving
\begin{equation}
 \widehat H_{\rm pole}=\frac{3g_4\omA^2(1+\nu_m)}{2c^4\epsilon}
 \left(\frac{\widehat p^2}{\mu_m^2}-\omA^2r^2\right).
\end{equation}
This pole is again proportional to the dilation commutator. The logarithmic operator left by the continuation is
\begin{equation}\label{eq:match:stress:log4}
 \widehat H_{\log}=\frac{3g_4\omA^2(1+\nu_m)}{2c^4}
 \left[\frac{\{\widehat p^2,\log(r_*/r)\}}{2\mu_m^2}
 -\omA^2r^2\log\frac{r_*}{r}\right].
\end{equation}
The bracket is the same as at 1PN in Eq.~\eqref{eq:match:stress:log2}, with the moments in Eq.~\eqref{eq:match:stress:logmoments} now evaluated at $D=4$. We find
\begin{equation}
 \langle n,j|\widehat H_{\log}|n,j\rangle
 =\frac{3g_4\hbar\omA^3(1+\nu_m)}{2\mu_mc^4}(2n+1).
\end{equation}
Classically this gives $3g_4\omA^3(1+\nu_m)I_r/(\mu_mc^4)$, a shift of the radial frequency at 2PN. In both dimensions the shift is independent of $r_*$, since changing the constant in the logarithm adds a linear combination of dilation commutators. These shifts illustrate why the dimensional limit must be applied to the interaction including its radial power. The same result follows classically by integrating the logarithm-weighted virial difference by parts along the orbit, giving $\langle p_r^2\rangle_0/\mu_m^2$.

The local stress-tensor coefficients at $D=6$ are regular through 2PN. The boundary-dependent gravitational response can nevertheless contribute at the overlapping PN orders in even dimensions, including in $\mathrm{AdS}_3$; the complete gravitational energy requires that additional calculation. Away from the exceptional-dimensional limits, the local Hamiltonian also predicts the finite-spin coefficients in the anticommutator prescription. Their comparison requires a common normalization of the CFT and oscillator energies.

\subsection{Comparison at finite spin}\label{sec:match:finite}

The classical reconstruction in \S~\ref{sec:match:coefficients} determines the five relativistic single-exchange coefficients from the highest radial powers of the CFT spectrum. The lower radial powers in Eq.~\eqref{eq:cft:radialgrading} contain information about the quantum corrections. They allow us to ask whether the same five coefficients also describe the quantum Hamiltonian, or whether these coefficients must themselves receive corrections that vanish in the classical limit. We show below that, with the anticommutator prescription of Eq.~\eqref{eq:quant:order}, no such corrections are required through 2PN. There are quantum corrections to the relation between the bulk coupling $g$ and the CFT OPE product, but the dimensionless interaction coefficients retain their classical values. We work throughout with the local integer-PN contribution at generic dimension.

Restoring the overall normalization of the potential branch in \S~\ref{sec:match:input}, the inversion formula~\eqref{eq:cft:localinversion} gives
\begin{equation}\label{eq:match:direct-seed}
\begin{split}
 \left.\gamma_{0,j}\right|_{\rm pot}={}&-2f_{\rm ex}
 \frac{\Gamma(\Delta_{\rm ex}+s_{\rm ex})\Gamma(\Delta_{\rm ex}-\DeltaZero)
 \Gamma(s_{\rm ex}+\DeltaZero)}{\Gamma\left(\frac{\Delta_{\rm ex}+s_{\rm ex}}{2}\right)^4}
 \mathcal F_0\sum_{k=0}^2 A_k\\
 &\times\frac{\Gamma(\Delta_1)\Gamma(\Delta_2)}
 {\Gamma(\Delta_1-\DeltaZero+k)\Gamma(\Delta_2-\DeltaZero+k)}\\
 &\times\frac{\Gamma(j+1)\Gamma(\Delta_1+\Delta_2+j-\DeltaZero+k-1)}
 {\Gamma(j+\DeltaZero-k+1)\Gamma(\Delta_1+\Delta_2+j-1)}.
\end{split}
\end{equation}
Here $f_{\rm ex}$ is the crossed-channel OPE product, and $\mathcal F_0$ and $A_k$ are given in Eqs.~\eqref{eq:match:spin-hypergeom} and~\eqref{eq:match:spin-seed-evaluated}. In the block convention with unit leading collinear coefficient, the coefficient of the leading collinear logarithm is $-\Gamma(\Delta_{\rm ex}+s_{\rm ex})/\Gamma((\Delta_{\rm ex}+s_{\rm ex})/2)^2$. Multiplying this by the connection coefficient of Eq.~\eqref{eq:match:spin-connection} at $q=0$ and summing the relative weights in Eq.~\eqref{eq:match:spin-weights} gives the prefactor in Eq.~\eqref{eq:match:direct-seed}. The sum over $k$ is truncated at the order needed for the local potential through 2PN; the Gamma-function moments themselves are exact in the external dimensions and spin. The radiative contribution is treated separately as in \S~\ref{sec:match:dimensions}.

On the bulk side we have defined $g$ by fixing $\mathscr C_{010}=-1$, so that the interaction starts with $-g/r^{2\DeltaZero}$. The relation between $g$ and $f_{\rm ex}$ is therefore part of the matching of the two spectra. In particular, at finite $\hbar$ this relation can receive corrections even though the coefficient $\mathscr C_{010}$ is fixed. To determine it through 2PN we evaluate the single-exchange oscillator energy without expanding in inverse spin. Here $\langle\cdot\rangle_n$ denotes a diagonal matrix element in the free oscillator state of radial quantum number $n$ and spin $j$, with energy $E^{(0)}_{n,j}=\hbar\omA(2n+j+\DeltaZero+1)$.

Using $\widehat p^2=2\mu_m\widehat H_0-\mu_m^2\omA^2r^2$ and the anticommutator prescription of Eq.~\eqref{eq:quant:order}, the momentum insertions reduce to radial moments. In particular, the quartic insertion is (Supplementary Note~3)
\begin{equation}\label{eq:match:finite:orderingdiff}
\begin{split}
 \left\langle\tfrac12\{\widehat p^4,r^{-2\DeltaZero}\}\right\rangle_n={}&
 4\mu_m^2\left[(E_{n,j}^{(0)})^2+\DeltaZero\hbar^2\omA^2\right]
 \langle r^{-2\DeltaZero}\rangle_n\\
 &-4\mu_m^3\omA^2E_{n,j}^{(0)}\langle r^{2-2\DeltaZero}\rangle_n
 +\mu_m^4\omA^4\langle r^{4-2\DeltaZero}\rangle_n.
\end{split}
\end{equation}
The term proportional to $\hbar^2$ arises from the action of the kinetic operator on the factor of $r^2$ multiplying the free wavefunction. Combining the momentum and curvature terms gives the single-exchange energy through 2PN,
\begin{equation}\label{eq:match:ACnorm}
\begin{split}
 \delta E^{(1)}_{n,j}={}&-g\langle r^{-2\DeltaZero}\rangle_n\\
 &+\frac{g}{c^2}\bigg[\frac{2E_{n,j}^{(0)}}{\mu_m}\mathscr C_{110}\langle r^{-2\DeltaZero}\rangle_n\\
 &\qquad+\omA^2(\mathscr C_{111}-\mathscr C_{110})\langle r^{2-2\DeltaZero}\rangle_n\bigg]\\
 &+\frac{g}{c^4}\bigg[\frac{4\mathscr C_{210}}{\mu_m^2}\left[(E_{n,j}^{(0)})^2+\DeltaZero\hbar^2\omA^2\right]
 \langle r^{-2\DeltaZero}\rangle_n\\
 &\qquad+\frac{2\omA^2E_{n,j}^{(0)}}{\mu_m}(\mathscr C_{211}-2\mathscr C_{210})\langle r^{2-2\DeltaZero}\rangle_n\\
 &\qquad+\omA^4(\mathscr C_{210}-\mathscr C_{211}+\mathscr C_{212})\langle r^{4-2\DeltaZero}\rangle_n\bigg]
 +O(gc^{-6}).
\end{split}
\end{equation}
For the lowest radial family, the radial moments in \S~\ref{sec:quantum:free} reduce to
\begin{equation}\label{eq:match:finite:moment}
\begin{split}
 \langle r^{-2\DeltaZero}\rangle_0&=\left(\frac{\mu_m\omA}{\hbar}\right)^{\DeltaZero}
 \frac{\Gamma(j+1)}{\Gamma(j+\DeltaZero+1)},\\
 \langle r^{2-2\DeltaZero}\rangle_0&=(j+1)\frac{\hbar}{\mu_m\omA}\langle r^{-2\DeltaZero}\rangle_0,\\
 \langle r^{4-2\DeltaZero}\rangle_0&=(j+1)(j+2)\left(\frac{\hbar}{\mu_m\omA}\right)^2\langle r^{-2\DeltaZero}\rangle_0.
\end{split}
\end{equation}
Thus the oscillator energy, keeping the spin dependence exact, is
\begin{equation}\label{eq:match:finite:oscillator2PN}
\begin{split}
 \frac{\delta E^{(1)}_{0,j}}{g\langle r^{-2\DeltaZero}\rangle_0}={}&-1
 +\frac{\hbar\omA}{\mu_mc^2}\left[(j+2\DeltaZero+1)\mathscr C_{110}+(j+1)\mathscr C_{111}\right]\\
 &+\left(\frac{\hbar\omA}{\mu_mc^2}\right)^2\bigg[4\mathscr C_{210}\left[(j+\DeltaZero+1)^2+\DeltaZero\right]\\
 &\qquad+2(j+\DeltaZero+1)(j+1)(\mathscr C_{211}-2\mathscr C_{210})\\
 &\qquad+(j+1)(j+2)(\mathscr C_{210}-\mathscr C_{211}+\mathscr C_{212})\bigg]
 +O(c^{-6}).
\end{split}
\end{equation}

We expand Eq.~\eqref{eq:match:direct-seed} at fixed constituent masses and spin, using the mass--dimension relation~\eqref{eq:cft:mass}. To the required order the external dimensions are
\begin{equation}
 \Delta_i=\frac{m_ic^2}{\hbar\omA}+\DeltaZero+1
 +\frac{(\DeltaZero+1)^2}{2}\frac{\hbar\omA}{m_ic^2}+O(c^{-6}).
\end{equation}
All three Gamma-function ratios containing the external dimensions must be expanded together. For example, the two ratios involving the individual dimensions give
\begin{equation}
\begin{split}
 &\prod_{i=1}^{2}\frac{\Gamma(\Delta_i)}{\Gamma(\Delta_i-\DeltaZero)}
 \left(\frac{\hbar\omA}{m_ic^2}\right)^{\DeltaZero}\\
 &\qquad=1+\frac{\DeltaZero(\DeltaZero+1)}2\frac{\hbar\omA}{\mu_mc^2}\\
 &\qquad\quad+\left(\frac{\hbar\omA}{\mu_mc^2}\right)^2
 \left[\frac{\DeltaZero^2(\DeltaZero+1)^2}{8}
 +\frac{\DeltaZero(\DeltaZero+1)(4\DeltaZero+5)}{12}(1-2\nu_m)\right]+O(c^{-6}).
\end{split}
\end{equation}
The remaining ratio involving $\Delta_1+\Delta_2$ is expanded at fixed $j$ using the same mass--dimension relation and the asymptotic expansion of the Gamma function. In particular the terms with $k=1,2$ in Eq.~\eqref{eq:match:direct-seed}, relative to the $k=0$ term and with the factors $A_k$ omitted, give
\begin{equation}
\begin{split}
 &\frac{(j+\DeltaZero)(\Delta_1+\Delta_2+j-\DeltaZero-1)}{(\Delta_1-\DeltaZero)(\Delta_2-\DeltaZero)}\\
 &\qquad=(j+\DeltaZero)\frac{\hbar\omA}{\mu_mc^2}\left[1+\frac{\hbar\omA}{\mu_mc^2}\big[\nu_m(j+\DeltaZero+1)-1\big]\right]\\ &\qquad\quad+O(c^{-6}),\\
 &\frac{(j+\DeltaZero-1)_2(\Delta_1+\Delta_2+j-\DeltaZero-1)_2}{(\Delta_1-\DeltaZero)_2(\Delta_2-\DeltaZero)_2}\\
 &\qquad=(j+\DeltaZero-1)_2\left(\frac{\hbar\omA}{\mu_mc^2}\right)^2+O(c^{-6}).
\end{split}
\end{equation}
Equating the resulting expression for $\hbar\omA\gamma_{0,j}|_{\rm pot}$ to the oscillator energy in Eq.~\eqref{eq:match:finite:oscillator2PN}, and substituting the five coefficients in Eqs.~\eqref{eq:match:C110}--\eqref{eq:match:C212}, we find that the common Gamma-function moment cancels and the relation between $g$ and $f_{\rm ex}$ is independent of $j$. Through 2PN it is given by
\begin{equation}\label{eq:match:ACconversion}
\begin{split}
 g={}&2\hbar\omA f_{\rm ex}\left(\frac{c}{\omA}\right)^{2\DeltaZero}
 \frac{\Gamma(\Delta_{\rm ex}+s_{\rm ex})\Gamma(\Delta_{\rm ex}-\DeltaZero)
 \Gamma(s_{\rm ex}+\DeltaZero)}{\Gamma\left(\frac{\Delta_{\rm ex}+s_{\rm ex}}2\right)^4}\mathcal F_0\\
 &\times\Bigg\{1-\frac{\lambda_{\rm ex}}2\frac{\hbar\omA}{\mu_mc^2}
 +\left(\frac{\hbar\omA}{\mu_mc^2}\right)^2\bigg[\frac{\lambda_{\rm ex}^2}{8}
 +\frac{\lambda_{\rm ex}}4(1-A_1)\\
 &\qquad\quad-\frac{A_1(\DeltaZero-1)(\DeltaZero+1)}2+(2-\DeltaZero)A_2
 +\frac{\DeltaZero(\DeltaZero+1)(\DeltaZero+2)}3\\
 &\qquad\quad+\nu_m\bigg(\frac{\lambda_{\rm ex}(\DeltaZero-1)}2
 +A_1(\DeltaZero-1)(2\DeltaZero-1)\\
 &\qquad\qquad\quad-\frac{\DeltaZero(\DeltaZero+1)(4\DeltaZero+11)}6\bigg)
 -\nu_m^2\frac{\DeltaZero(\DeltaZero+1)(5\DeltaZero-2)}6\bigg]+O(c^{-6})\Bigg\}.
\end{split}
\end{equation}
The OPE product in Eq.~\eqref{eq:match:ACconversion} is the physical one at the given external dimensions; it has not been PN expanded. The leading term gives the Newtonian relation between the bulk coupling and the OPE product.

The cancellation of the spin dependence in this relation is a first indication that the classical coefficients, together with the anticommutator prescription, also describe the quantum spectrum. The comparison with the lowest radial family alone, however, does not exclude further quantum corrections to the coefficients of the Hamiltonian. We must compare different radial families using the same coupling.

For the first excited radial family, the three oscillator moments appearing in Eq.~\eqref{eq:match:ACnorm} follow from the lowest-family moments in Eq.~\eqref{eq:match:finite:moment}:
\begin{equation}\label{eq:match:finite:firstmoments}
 \langle r^{2q}\rangle_1=\langle r^{2q}\rangle_0
 \left[1+\frac{q(q+1)}{j+\DeltaZero+1}\right],
 \qquad q=-\DeltaZero,\ 1-\DeltaZero,\ 2-\DeltaZero.
\end{equation}
On the CFT side, setting $n=0$ in the radial recurrence~\eqref{eq:cft:rec}, with the weights given in Eq.~\eqref{app:cft:radialweights}, expresses the first excited family in terms of the lowest family:
\begin{equation}\label{eq:match:finite:firstrecursion}
\begin{split}
 \left.\gamma_{1,j}\right|_{\rm pot}={}&C^{(0)}_{0,j}\left.\gamma_{0,j}\right|_{\rm pot}
 +C^{(1)}_{0,j}\left.\gamma_{0,j+1}\right|_{\rm pot}
 +C^{(2)}_{0,j}\left.\gamma_{0,j+2}\right|_{\rm pot}.
\end{split}
\end{equation}
We substitute Eq.~\eqref{eq:match:direct-seed} into this expression and expand both the recurrence coefficients and the inversion moments through $c^{-4}$, at fixed masses and spin. On the bulk side we use Eq.~\eqref{eq:match:finite:firstmoments} in Eq.~\eqref{eq:match:ACnorm}, with $E^{(0)}_{1,j}=\hbar\omA(j+\DeltaZero+3)$. With the five classical coefficients of Eqs.~\eqref{eq:match:C110}--\eqref{eq:match:C212} and the same coupling~\eqref{eq:match:ACconversion}, we obtain
\begin{equation}\label{eq:match:finite:quantumagreement}
 \frac{\hbar\omA\left.\gamma_{n,j}\right|_{\rm pot}-\delta E^{(1)}_{n,j}}
 {g\langle r^{-2\DeltaZero}\rangle_0}=O(c^{-6}),\qquad n=0,1.
\end{equation}
The equality holds at finite spin, for arbitrary $A_1,A_2,\lambda_{\rm ex}$ and mass ratio, at generic dimension in the domain of the moments (or their continuation where appropriate). The equality~\eqref{eq:match:finite:quantumagreement} for the first excited family therefore requires, at generic dimension and to the order retained,
\begin{equation}\label{eq:match:finite:noquantumcoefficients}
 \boxed{\delta\mathscr C_{110}=\delta\mathscr C_{111}=0\ .}
\end{equation}
 Corrections to the 2PN coefficients that carry an additional factor of $\hbar\omA/(\mu_mc^2)$ first enter at 3PN. Thus, within the operator basis of Eq.~\eqref{eq:quant:Hrel}, all five relativistic single-exchange coefficients retain precisely their classical values through 2PN when the Hamiltonian is quantized using the anticommutator prescription. This result applies to general exchange and, in particular, to scalar, conserved-current and stress-tensor exchanges.

For stress-tensor exchange, $\Delta_{\rm ex}=2\DeltaZero+2$, $s_{\rm ex}=2$, $\lambda_{\rm ex}=2(\DeltaZero+1)$, $A_1=A_2=0$ and $\mathcal F_0=1$ at generic dimension. Equation~\eqref{eq:match:direct-seed} reduces to
\begin{equation}
\begin{split}
 \left.\gamma_{0,j}\right|_T={}&-2\left.f_{\rm ex}\right|_T
 \frac{\Gamma(2\DeltaZero+4)}{\Gamma(\DeltaZero+2)^2}
 \frac{\Gamma(\Delta_1)\Gamma(\Delta_2)}{\Gamma(\Delta_1-\DeltaZero)\Gamma(\Delta_2-\DeltaZero)}\\
 &\times\frac{\Gamma(j+1)\Gamma(\Delta_1+\Delta_2+j-\DeltaZero-1)}
 {\Gamma(j+\DeltaZero+1)\Gamma(\Delta_1+\Delta_2+j-1)}.
\end{split}
\end{equation}
Substituting the stress-tensor representation in Eq.~\eqref{eq:match:ACconversion} gives
\begin{equation}\label{eq:match:finite:stresscoupling}
\begin{split}
 \left.g\right|_T={}&2\hbar\omA\left.f_{\rm ex}\right|_T\left(\frac{c}{\omA}\right)^{2\DeltaZero}
 \frac{\Gamma(2\DeltaZero+4)}{\Gamma(\DeltaZero+2)^2}\\
 &\times\Bigg\{1-(\DeltaZero+1)\frac{\hbar\omA}{\mu_mc^2}
 +\frac{\DeltaZero+1}{6}\left(\frac{\hbar\omA}{\mu_mc^2}\right)^2\\
 &\qquad\times\big[2\DeltaZero^2+7\DeltaZero+6
 -\nu_m(4\DeltaZero^2+5\DeltaZero+6)\\
 &\qquad\qquad-\nu_m^2\DeltaZero(5\DeltaZero-2)\big]+O(c^{-6})\Bigg\}.
\end{split}
\end{equation}
In this case the OPE product is itself fixed by the conformal Ward identity. In the two-point normalization of Ref.~\cite{Maxfield:2022nat}, for which $C_T=D/(D-1)$ for a free scalar, it is
\begin{equation}
 \left.f_{\rm ex}\right|_T=\left(\frac{\DeltaZero+1}{2\DeltaZero+1}\right)^2\frac{\Delta_1\Delta_2}{C_T}.
\end{equation}
Using the mass--dimension relation and $1/m_1+1/m_2=1/\mu_m$, we have
\begin{equation}
 \frac{\Delta_1\Delta_2}{m_1m_2c^4/(\hbar\omA)^2}
 =1+(\DeltaZero+1)\frac{\hbar\omA}{\mu_mc^2}
 +\frac{(\DeltaZero+1)^2}{2}\left(\frac{\hbar\omA}{\mu_mc^2}\right)^2+O(c^{-6}).
\end{equation}
The complete relation between the gravitational coupling in the oscillator Hamiltonian and the stress-tensor two-point normalization is therefore
\begin{equation}\label{eq:match:finite:wardcheck}
\begin{split}
 \left.g\right|_T={}&\frac{2m_1m_2c^4}{\hbar\omA C_T}\left(\frac{c}{\omA}\right)^{2\DeltaZero}
 \left(\frac{\DeltaZero+1}{2\DeltaZero+1}\right)^2
 \frac{\Gamma(2\DeltaZero+4)}{\Gamma(\DeltaZero+2)^2}\\
 &\times\Bigg\{1+\frac{\DeltaZero+1}{6}\left(\frac{\hbar\omA}{\mu_mc^2}\right)^2
 \big[2\DeltaZero^2+4\DeltaZero+3\\
 &\qquad\qquad-\nu_m(4\DeltaZero^2+5\DeltaZero+6)
 -\nu_m^2\DeltaZero(5\DeltaZero-2)\big]+O(c^{-6})\Bigg\}.
\end{split}
\end{equation}
The first quantum correction to the relation between $g$ and the stress-tensor OPE product cancels against the correction to the OPE product itself when expressed in terms of the constituent masses. Thus the first correction to the Newtonian relation between $g$ and $C_T$ occurs at 2PN. This is a prediction for the coupling of the anticommutator-ordered oscillator Hamiltonian reconstructed from the CFT spectrum; an independent quantization of the gravitational two-body Hamiltonian at fixed $C_T$ could test this relation.

The same coupling~\eqref{eq:match:ACconversion} must also be used for all the higher radial families. Expanding the three radial moments in Eq.~\eqref{eq:match:ACnorm} at fixed $n$ and $x$, we find agreement with the spectral coefficients in \S~\ref{app:cft} through $0\leq q\leq k\leq3$ at each PN order. In particular, the term proportional to $\DeltaZero\hbar^2\omA^2$ in the quartic momentum matrix element contributes $4\DeltaZero\mathscr C_{210}\langle r^{-2\DeltaZero}\rangle_n r_c^{2\DeltaZero}/(j+\DeltaZero)^2$ to the 2PN polynomial and enters $f_{20}^{(2,1)}$, $f_{30}^{(2,1)}$ and $f_{31}^{(2,1)}$. The lower radial powers, which were not used in the classical reconstruction, therefore provide further checks of the quantum spectrum. For general exchanged spin the higher-radial comparison is with the continued CFT data, subject to the physical-primary projection assumption discussed in \S~\ref{sec:cft:casimir}. The exceptional-dimensional and radiative terms require the separate treatment of \S~\ref{sec:match:dimensions}.

The agreement of the lower radial powers is a nontrivial result of this comparison. The Wilson coefficients were reconstructed entirely from the classical spectrum, using only the highest radial powers at each inverse-spin order. With the anticommutator prescription of Eq.~\eqref{eq:quant:order}, these same coefficients reproduce the quantum spectral coefficients through $0\leq q\leq k\leq3$ at each PN order. Thus, once the relation between the bulk coupling $g$ and the CFT OPE coefficients has been fixed, no quantum corrections to the five single-exchange Wilson coefficients are required through 2PN. The quantum corrections to the anomalous dimensions arise from the quantum oscillator matrix elements of the classical interaction Hamiltonian. This holds for the continued general-spin spectral data and, in particular, for scalar, conserved-current and stress-tensor exchange.

At higher exchange orders, off-diagonal oscillator matrix elements enter the perturbative spectrum along with new interaction coefficients. The calculation of \S~\ref{sec:quantum:perturbation} determines the contributions from iterations of lower-order interactions. It would be interesting to extend the quantum matching developed here to higher exchange orders once the corresponding CFT data become available.

\clearpage
\addtocontents{toc}{\protect\parttocend}
\addtocontents{toc}{\protect\addvspace{1em}}
\bookmarksetup{startatroot}
\section{Summary and discussion}\label{sec:conclusion}

\subsection{Summary of results}\label{sec:conclusion:results}

The main result of this work is that the anomalous dimensions of double-twist primary operators across Regge trajectories and exchange orders admit a common description in terms of a bulk two-body post-Newtonian (PN) Hamiltonian. Through 2PN, the local interaction is characterised by nine symmetry-independent coefficients in addition to the overall Newtonian coupling. The spectral relations that follow from this description considerably reduce the amount of independent CFT data needed to determine the anomalous dimensions.

The construction of the canonical oscillator gauge has played a central role in establishing this result. In this gauge, the collective motion of the two-body system is independent of its internal dynamics, and the internal Hamiltonian determines the invariant mass of the system and hence the spectrum of the dual double-twist primaries through Eq.~\eqref{eq:intro:spectralform}. We have shown that the charges in Eq.~\eqref{eq:osc:complex-charge} realise the conformal algebra of Eq.~\eqref{eq:osc:algebra} through 2PN for an arbitrary rotationally invariant internal interaction. The interaction coefficients therefore encode the dynamical information that is independent of conformal symmetry. For two particles interacting through a scalar field, we have explicitly constructed the canonical transformation to the oscillator gauge and determined all nine coefficients in Eqs.~\eqref{eq:scalar:C1}--\eqref{eq:scalar:C2b}.

In Part~\ref{part:bulk}, we have solved the spectral problem through 2PN and triple exchange while keeping the interaction coefficients arbitrary. The radial-action calculation gives the classical spectrum for orbits of arbitrary eccentricity, and quantum oscillator perturbation theory gives the spectrum at finite spin and radial quantum number. The circular energies are given in Eqs.~\eqref{main:eq:DelaunayCircle2PN0}--\eqref{main:eq:DelaunayCircle3PN2}, with the more general results collected in Supplementary Notes~2 and~3. In particular, we have obtained 36 spectral polynomials describing the anomalous dimensions through third inverse-spin order. The highest powers of the radial quantum number in these polynomials reproduce the near-circular expansion of the classical spectrum obtained independently from the radial action. Their lower powers determine the corresponding quantum corrections. We have also obtained a Mellin--Barnes representation of the quantum spectrum for general spin and radial quantum number.

An important consequence of the Hamiltonian description is the relation between the anomalous dimensions at different exchange orders. A substantial part of the double- and triple-exchange spectrum is determined by perturbative iterations of lower-order interactions. Through 2PN, the new dynamical information beyond single exchange is contained in four coefficients: $\mathscr C_{120}$ at 1PN and $\mathscr C_{220},\mathscr C_{221},\mathscr C_{230}$ at 2PN. For scalar exchange, we have determined these coefficients from the bulk calculation and obtained their spectral contributions. For general exchange, our results establish the relation between these four coefficients and the higher-exchange anomalous dimensions.

In Part~\ref{part:cft}, we have demonstrated that the single-exchange Hamiltonian can be reconstructed from a small subset of the CFT spectrum using existing results from Lorentzian inversion and Zhou's Casimir recurrence. At 1PN, the circular energy and its first radial variation determine the two independent interaction coefficients. At 2PN, the circular energy and its first two radial variations determine the three independent coefficients at generic dimension. We have thus obtained the five relativistic single-exchange coefficients in Eqs.~\eqref{eq:match:C110}--\eqref{eq:match:C212} for general spin exchange. Their dependence on the exchanged conformal representation is encoded in $\lambda_{\rm ex}$, $A_1$ and $A_2$. The reconstruction also establishes relations among the higher radial variations of the anomalous dimensions, given in Eq.~\eqref{eq:match:radial-identities}. In particular, the third radial variation of the continued CFT spectrum agrees with the Hamiltonian prediction without having been used in its reconstruction. The scope of the higher-radial recurrence for generic spinning exchange with unequal external dimensions is discussed in \S~\ref{sec:cft:casimir}.

All five single-exchange coefficients reconstructed from the CFT for scalar exchange agree with those obtained independently from the bulk PN calculation. This provides a quantitative check of the Hamiltonian approach beyond the Newtonian limit. We have also reconstructed the conservative Hamiltonians for conserved-current and stress-tensor exchange in Eq.~\eqref{eq:match:conservedC}, including the gravitational interaction at arbitrary mass ratio in Eq.~\eqref{eq:match:stressC}. A particularly interesting physical result of these comparisons is that different bulk interactions can have identical normalised circular energies while producing different spectra of radial excitations. The higher Regge trajectories thus carry information about the momentum dependence of the bulk interaction that is inaccessible from the leading trajectory alone.

A further result of the single-exchange matching is that, with the anticommutator prescription for the quantum oscillator Hamiltonian, the interaction coefficients do not require quantum corrections through 2PN. The five coefficients reconstructed from the classical anomalous dimensions also reproduce the lower radial powers of the spectral polynomials, which encode the quantum corrections to the spectrum. Once the coupling normalization has been fixed, the classical interaction Hamiltonian therefore contains the information needed to determine both the classical and quantum spectra at the orders considered.

We have also established how the global AdS boundary condition enters the PN expansion. For scalar exchange, the radiative response gives rise to half-integer PN corrections in $D=3,5$, while in $D=2,4,6$ it contributes finite shifts or logarithms to the interaction. In $D\geq7$, the radiative response does not contribute through 2PN. The different dimensional dependence of these contributions allows us to distinguish them from the local potential terms. The dimensional prescription developed in \S~\ref{sec:match:boundary} accounts for their contributions to the single-exchange spectrum.

Taken together, our results establish the utility of organising holographic CFT data at the level of the bulk Hamiltonian. The determination of the interaction coefficients from crossing symmetry and the calculation of their spectral consequences can be treated as separate problems. Having solved the latter through 2PN and triple exchange, we have obtained a common set of spectral relations applicable to different bulk interactions. The successful reconstruction at single exchange demonstrates how these relations can be used both to predict CFT spectral data and to determine the underlying bulk dynamics.

\subsection{Further directions}\label{sec:conclusion:directions}

At higher exchange orders, the Hamiltonian approach allows us to separate the contributions to the anomalous dimensions arising from iterations of lower-order interactions from those arising from new interactions. The latter can be used to determine the four remaining coefficients in the oscillator Hamiltonian through 2PN. From the CFT perspective, extracting these contributions requires accounting for lower-order anomalous dimensions and OPE coefficients, as well as new contributions to the correlator, including contact terms and operator mixing. It would be interesting to study multiple exchanges in the non-relativistic expansion and use the resulting spectral data to reconstruct the non-linear terms in the bulk Hamiltonian.

The reconstruction of the Hamiltonian from CFT data is also of interest from the perspective of bulk gravitational dynamics. Our results for stress-tensor exchange suggest that crossing symmetry can be used to determine the conservative gravitational interaction in AdS. An independent gravitational PN calculation would provide a direct comparison with these results and allow us to study the canonical oscillator gauge and the gravitational radiative response. A similar comparison can be made between conserved-current exchange and the bulk electromagnetic interaction.

At single exchange, the canonical oscillator Hamiltonian contains $a+1$ independent classical interaction coefficients at $a$PN. Our reconstruction through 2PN suggests that these coefficients can be determined from the first $a+1$ classical radial coefficients of the anomalous dimensions. Establishing this correspondence at arbitrary PN order would provide a systematic method for reconstructing bulk interactions and predicting the spectrum across Regge trajectories from a small subset of the CFT data.

So far, we have focused on the anomalous dimensions of double-twist primaries. Their OPE coefficients contain information about how the boundary constituent operators create the interacting two-particle states in the bulk. In the Newtonian limit, Maxfield and Zahraee related these coefficients to the asymptotic normalization of the relative wavefunctions~\cite{Maxfield:2022hkd}. Extending this relation to higher PN orders would allow us to extract a broader class of CFT data from the bulk two-body problem.

Another interesting direction is to use the Hamiltonian to relate the spectrum of double-twist primaries to bulk scattering observables. In the Newtonian limit, Maxfield and Zahraee obtained the flat-space relation $\gamma\simeq-2\delta/\pi$ between the anomalous dimension and the elastic partial-wave phase shift $\delta$~\cite{Maxfield:2022hkd}. Our formulation in terms of the radial action provides a natural starting point for extending this relation to higher PN orders using the methods developed for relating bound and scattering dynamics~\cite{KalinPorto1,KalinPorto2}.

The central idea of our approach is to organise CFT data at the level of the underlying bulk interaction. The oscillator Hamiltonian provides a common framework in which to study the spectrum, reconstruct bulk interactions from crossing symmetry, and explore the connections between holographic CFT data and gravitational observables.

\section*{Acknowledgments}
The work presented in this paper benefited from numerous discussions with colleagues over the last few years. In particular, we would like to thank Saikat Bera, Simon Caron-Huot, Parashar Chatterjee, Abhijit Gadde, Tamanna Jain, Apratim Kaviraj, Prayush Kumar, Alok Laddha, Godwin Martin, Rahul Metya, Shiraz Minwalla, Sridip Pal, David Poland, Mukund Rangamani, Arnab Rudra, M. V. S. Saketh, Ashoke Sen, Omkar Shetye, Kaustubh Singhi, Farman Ullah, Spenta Wadia and many others for valuable discussions and insights. Various aspects of this work were presented in a poster at Strings 2026 and a string seminar talk at TIFR, Mumbai. We acknowledge the support of the Department of Atomic Energy, Government of India, under Project No. RTI4019.

\section*{Declaration of AI use and scientific contributions}

The research reported in this paper was carried out by the authors with substantial assistance from OpenAI's GPT models. We describe below the nature of the respective contributions, recognizing that much of the research developed through sustained interaction between the authors and GPT.

\textbf{Contributions of the authors.} The authors conceived the programme of using relativistic bulk Hamiltonians to organize the spectral solutions of crossing in holographic CFTs. Their scientific contributions included:

\begin{itemize}
\item Developing the physical framework for relativistic two-body dynamics in AdS, building upon their earlier work on invariant mass, conserved charges and scalar-mediated interactions.
\item Formulating the canonical oscillator description, in which the collective motion is separated from the relative dynamics and the free relative Hamiltonian retains the oscillator spectrum.
\item Specifying the post-Newtonian interaction basis, its organization in powers of the interaction strength, momenta and background curvature, and the canonical conventions used to eliminate redundant interaction structures.
\item Identifying the classical radial action and the quantum oscillator spectrum as complementary means of relating bulk dynamics to the dimensions of double-twist primaries.
\item Formulating the reconstruction of the relativistic Hamiltonian as an inverse spectral problem, using the circular spectrum and successive radial variations to distinguish independent interaction coefficients.
\item Identifying the relevant correlated heavy-dimension, large-spin and non-relativistic limits of the CFT data, and establishing the mathematical objectives of the matching calculation.
\item Recognizing the importance of separating non-linear spectral contributions generated by lower-order interactions from those measuring genuinely new terms in the Hamiltonian.
\item Determining the physical scope of the local Hamiltonian description, the treatment of the radiative AdS response, the distinction between classical and quantum reconstruction, and the relationship of these problems to future multi-exchange bootstrap calculations.
\end{itemize}

\textbf{Contributions of GPT.} In addition to assisting the authors in exploring these physical questions, GPT undertook substantial parts of the mathematical development and analytical calculations. These included:

\begin{itemize}
\item Constructing candidate perturbative canonical transformations, working out their generators and calculating the resulting oscillator Hamiltonian coefficients.
\item Evaluating radial-action integrals, performing action--energy reversion and obtaining explicit classical spectral expressions at finite eccentricity and through cubic order in the interaction.
\item Developing quantum oscillator perturbation theory for arbitrary interaction coefficients, evaluating radial matrix elements and intermediate-state sums, and calculating inverse-spin expansions of the spectrum.
\item Constructing and analysing inverse spectral reconstruction matrices, investigating their ranks and identifying interaction combinations that become spectrally indistinguishable in exceptional dimensions.
\item Applying and specializing existing conformal-bootstrap results, particularly the crossed-channel Casimir recursion, to obtain higher radial anomalous dimensions and their non-relativistic expansions.
\item Performing the analytical matching between the CFT spectral data and the oscillator spectrum, and obtaining explicit interaction coefficients for scalar, conserved-current, stress-tensor and more general exchanged representations.
\item Investigating alternative conformal-block representations, operator-ordering differences, canonical redundancies and the dimensional continuation of interaction operators.
\item Developing computer algebra programs, performing symbolic and numerical calculations, proposing consistency relations and identifying discrepancies between different derivations.
\end{itemize}

In a number of these investigations, GPT supplied not only the detailed calculations but also mathematical strategies, intermediate conjectures and subsidiary research questions that had not been specified by the authors.

\textbf{Interactive development of the research.} The above distinction is not intended to suggest a rigid separation between scientific conception and mathematical execution. The research developed through regular discussions between the authors, their interactions with GPT, and the subsequent exchange and refinement of the results. The authors frequently supplied physical arguments, mathematical inputs and alternative approaches during the course of a calculation, while GPT contributed mathematical observations and suggestions that influenced the direction of subsequent investigations. Both contributed to the development of the methodology, the identification of errors, the formulation of consistency checks and the interpretation of the results. The origins of particular intermediate ideas are consequently not always separable.

\textbf{Scientific verification.} The AI-assisted investigations involved unsuccessful approaches and incorrect intermediate results as well as successful calculations. The authors distinguish the generation of a mathematical result from the establishment of its scientific validity. The verification process involved both human and AI-assisted investigations, including computer algebra, comparisons with known results, independently structured derivations and comparisons between the bulk and CFT calculations. The grounds for accepting the scientific results are the mathematical arguments and specifically scoped checks presented in the paper and its supplementary material, rather than the assurances of the AI systems used in obtaining them.

GPT also assisted with literature searches, the preparation of research notes, mathematical exposition, manuscript organization and critical reviews of the scientific content.

The authors gratefully acknowledge the substantial intellectual and computational contributions of GPT to this research and take full responsibility for the scientific content, accuracy, originality and conclusions of the manuscript.

\begingroup
\setstretch{1.08}
\bibliographystyle{jhepbibstyle}
\bibliography{references}

\providecommand{\href}[2]{#2}\begingroup\raggedright\begin{thebibliography}{10}

\bibitem{Kaplan:AdSCFT}
J.~Kaplan, ``Lectures on {AdS/CFT} from the bottom up.''
  \href{https://sites.krieger.jhu.edu/jared-kaplan/files/2016/05/AdSCFTCourseNotesCurrentPublic.pdf}{Lecture
  notes, Johns Hopkins University}, 2015.

\bibitem{Penedones:2016voo}
J.~Penedones, \emph{{TASI lectures on AdS/CFT.}},  in \emph{{Theoretical
  Advanced Study Institute in Elementary Particle Physics}: {New Frontiers in
  Fields and Strings}}, pp.~75--136, 2017,
  \href{https://doi.org/10.1142/9789813149441_0002}{DOI}
  [\href{https://arxiv.org/abs/1608.04948}{{\ttfamily 1608.04948}}].

\bibitem{FitzpatrickKaplan}
A.L.~Fitzpatrick, J.~Kaplan, D.~Poland and D.~Simmons-Duffin, \emph{The
  analytic bootstrap and {AdS} superhorizon locality}, {\emph{JHEP} {\bfseries
  12} (2013) 004} [\href{https://arxiv.org/abs/1212.3616}{{\ttfamily
  1212.3616}}].

\bibitem{KomargodskiZhiboedov}
Z.~Komargodski and A.~Zhiboedov, \emph{Convexity and liberation at large spin},
  \href{https://doi.org/10.1007/JHEP11(2013)140}{\emph{JHEP} {\bfseries 11}
  (2013) 140} [\href{https://arxiv.org/abs/1212.4103}{{\ttfamily 1212.4103}}].

\bibitem{FitzpatrickKaplanWalters2014}
A.L.~Fitzpatrick, J.~Kaplan and M.T.~Walters, \emph{Universality of
  long-distance {AdS} physics from the {CFT} bootstrap},
  \href{https://doi.org/10.1007/JHEP08(2014)145}{\emph{JHEP} {\bfseries 08}
  (2014) 145} [\href{https://arxiv.org/abs/1403.6829}{{\ttfamily 1403.6829}}].

\bibitem{LiMeltzerPoland2015}
D.~Li, D.~Meltzer and D.~Poland, \emph{Non-abelian binding energies from the
  lightcone bootstrap},
  \href{https://doi.org/10.1007/JHEP02(2016)149}{\emph{JHEP} {\bfseries 02}
  (2016) 149} [\href{https://arxiv.org/abs/1510.07044}{{\ttfamily
  1510.07044}}].

\bibitem{Fardelli:2025eun}
G.~Fardelli, A.L.~Fitzpatrick and W.~Li, \emph{{Towards Large-Spin Effective
  Theory I: Three-Particle States in AdS $\phi ^4$ Theory}},
  \href{https://doi.org/10.1007/JHEP06(2026)004}{\emph{JHEP} {\bfseries 06}
  (2026) 004} [\href{https://arxiv.org/abs/2508.20158}{{\ttfamily
  2508.20158}}].

\bibitem{Fardelli:2025fkn}
G.~Fardelli, A.L.~Fitzpatrick and W.~Li, \emph{{Towards Large-Spin Effective
  Theory II: $O(2)$ model in $d=4-\epsilon$}},
  \href{https://arxiv.org/abs/2508.20160}{{\ttfamily 2508.20160}}.

\bibitem{Fitzpatrick:2011hh}
A.L.~Fitzpatrick and D.~Shih, \emph{{Anomalous Dimensions of Non-Chiral
  Operators from AdS/CFT}},
  \href{https://doi.org/10.1007/JHEP10(2011)113}{\emph{JHEP} {\bfseries 10}
  (2011) 113} [\href{https://arxiv.org/abs/1104.5013}{{\ttfamily 1104.5013}}].

\bibitem{Andriolo:2022hax}
S.~Andriolo, M.~Michel and E.~Palti, \emph{{Self-binding energies in AdS}},
  \href{https://doi.org/10.1007/JHEP02(2023)078}{\emph{JHEP} {\bfseries 02}
  (2023) 078} [\href{https://arxiv.org/abs/2211.04477}{{\ttfamily
  2211.04477}}].

\bibitem{Maxfield:2022hkd}
H.~Maxfield and Z.~Zahraee, \emph{{Holographic solar systems and hydrogen
  atoms: non-relativistic physics in AdS and its CFT dual}},
  \href{https://doi.org/10.1007/JHEP11(2022)093}{\emph{JHEP} {\bfseries 11}
  (2022) 093} [\href{https://arxiv.org/abs/2207.00606}{{\ttfamily
  2207.00606}}].

\bibitem{LW}
R.~Loganayagam and A.~Wadhwa, \emph{{Post-Newtonian theory in de Sitter and
  anti-de Sitter spacetimes}},
  \href{https://arxiv.org/abs/2610.20589}{{\ttfamily 2610.20589}}.

\bibitem{Heemskerk:2009pn}
I.~Heemskerk, J.~Penedones, J.~Polchinski and J.~Sully, \emph{{Holography from
  Conformal Field Theory}},
  \href{https://doi.org/10.1088/1126-6708/2009/10/079}{\emph{JHEP} {\bfseries
  10} (2009) 079} [\href{https://arxiv.org/abs/0907.0151}{{\ttfamily
  0907.0151}}].

\bibitem{Fitzpatrick:2010zm}
A.L.~Fitzpatrick, E.~Katz, D.~Poland and D.~Simmons-Duffin, \emph{{Effective
  Conformal Theory and the Flat-Space Limit of AdS}},
  \href{https://doi.org/10.1007/JHEP07(2011)023}{\emph{JHEP} {\bfseries 07}
  (2011) 023} [\href{https://arxiv.org/abs/1007.2412}{{\ttfamily 1007.2412}}].

\bibitem{Alday:2015ewa}
L.F.~Alday and A.~Zhiboedov, \emph{{An Algebraic Approach to the Analytic
  Bootstrap}}, \href{https://doi.org/10.1007/JHEP04(2017)157}{\emph{JHEP}
  {\bfseries 04} (2017) 157}
  [\href{https://arxiv.org/abs/1510.08091}{{\ttfamily 1510.08091}}].

\bibitem{Alday2016}
L.F.~Alday, \emph{{Large Spin Perturbation Theory for Conformal Field
  Theories}}, \href{https://doi.org/10.1103/PhysRevLett.119.111601}{\emph{Phys.
  Rev. Lett.} {\bfseries 119} (2017) 111601}
  [\href{https://arxiv.org/abs/1611.01500}{{\ttfamily 1611.01500}}].

\bibitem{Caron-Huot:2017vep}
S.~Caron-Huot, \emph{{Analyticity in Spin in Conformal Theories}},
  \href{https://doi.org/10.1007/JHEP09(2017)078}{\emph{JHEP} {\bfseries 09}
  (2017) 078} [\href{https://arxiv.org/abs/1703.00278}{{\ttfamily
  1703.00278}}].

\bibitem{Simmons-Duffin:2017nub}
D.~Simmons-Duffin, D.~Stanford and E.~Witten, \emph{{A spacetime derivation of
  the Lorentzian OPE inversion formula}},
  \href{https://doi.org/10.1007/JHEP07(2018)085}{\emph{JHEP} {\bfseries 07}
  (2018) 085} [\href{https://arxiv.org/abs/1711.03816}{{\ttfamily
  1711.03816}}].

\bibitem{CardonaSen2018}
C.~Cardona and K.~Sen, \emph{Anomalous dimensions at finite conformal spin from
  {OPE} inversion}, \href{https://doi.org/10.1007/JHEP11(2018)052}{\emph{JHEP}
  {\bfseries 11} (2018) 052}
  [\href{https://arxiv.org/abs/1806.10919}{{\ttfamily 1806.10919}}].

\bibitem{Albayrak:2019gnz}
S.~Albayrak, D.~Meltzer and D.~Poland, \emph{{More Analytic Bootstrap:
  Nonperturbative Effects and Fermions}},
  \href{https://doi.org/10.1007/JHEP08(2019)040}{\emph{JHEP} {\bfseries 08}
  (2019) 040} [\href{https://arxiv.org/abs/1904.00032}{{\ttfamily
  1904.00032}}].

\bibitem{Cardona:2018qrt}
C.~Cardona, S.~Guha, S.K.~Kanumilli and K.~Sen, \emph{{Resummation at finite
  conformal spin}}, \href{https://doi.org/10.1007/JHEP01(2019)077}{\emph{JHEP}
  {\bfseries 01} (2019) 077}
  [\href{https://arxiv.org/abs/1811.00213}{{\ttfamily 1811.00213}}].

\bibitem{Maxfield:2022nat}
H.~Maxfield and Z.~Zahraee, \emph{{Lorentzian inversion in non-relativistic and
  classical limits}},  \href{https://arxiv.org/abs/2210.12147}{{\ttfamily
  2210.12147}}.

\bibitem{Dodelson:2022eiz}
M.~Dodelson and A.~Zhiboedov, \emph{{Gravitational orbits, double-twist mirage,
  and many-body scars}},
  \href{https://doi.org/10.1007/JHEP12(2022)163}{\emph{JHEP} {\bfseries 12}
  (2022) 163} [\href{https://arxiv.org/abs/2204.09749}{{\ttfamily
  2204.09749}}].

\bibitem{KavirajSenSinha:2015ep}
A.~Kaviraj, K.~Sen and A.~Sinha, \emph{Analytic bootstrap at large spin},
  \href{https://doi.org/10.1007/JHEP11(2015)083}{\emph{JHEP} {\bfseries 11}
  (2015) 083} [\href{https://arxiv.org/abs/1502.01437}{{\ttfamily
  1502.01437}}].

\bibitem{KavirajSenSinha:2015pk}
A.~Kaviraj, K.~Sen and A.~Sinha, \emph{Universal anomalous dimensions at large
  spin and large twist},
  \href{https://doi.org/10.1007/JHEP07(2015)026}{\emph{JHEP} {\bfseries 07}
  (2015) 026} [\href{https://arxiv.org/abs/1504.00772}{{\ttfamily
  1504.00772}}].

\bibitem{Sleight:2018ryu}
C.~Sleight and M.~Taronna, \emph{{Anomalous Dimensions from Crossing Kernels}},
  \href{https://doi.org/10.1007/JHEP11(2018)089}{\emph{JHEP} {\bfseries 11}
  (2018) 089} [\href{https://arxiv.org/abs/1807.05941}{{\ttfamily
  1807.05941}}].

\bibitem{Sleight:2018smb}
C.~Sleight and M.~Taronna, \emph{{Spinning Mellin Bootstrap: Conformal Partial
  Waves, Crossing Kernels and Applications}},
  \href{https://doi.org/10.1002/prop.201800038}{\emph{Fortsch. Phys.}
  {\bfseries 66} (2018) 1800038}
  [\href{https://arxiv.org/abs/1804.09334}{{\ttfamily 1804.09334}}].

\bibitem{Zhou:2018rec}
X.~Zhou, \emph{Recursion relations in {Witten} diagrams and conformal partial
  waves}, \href{https://doi.org/10.1007/JHEP05(2019)006}{\emph{JHEP} {\bfseries
  05} (2019) 006} [\href{https://arxiv.org/abs/1812.01006}{{\ttfamily
  1812.01006}}].

\bibitem{AldayBissiPerlmutter}
L.F.~Alday, A.~Bissi and E.~Perlmutter, \emph{Holographic reconstruction of
  {AdS} exchanges from crossing symmetry},
  \href{https://doi.org/10.1007/JHEP08(2017)147}{\emph{JHEP} {\bfseries 08}
  (2017) 147} [\href{https://arxiv.org/abs/1705.02318}{{\ttfamily
  1705.02318}}].

\bibitem{Cornalba:2007zb}
L.~Cornalba, M.S.~Costa and J.~Penedones, \emph{{Eikonal approximation in
  AdS/CFT: Resumming the gravitational loop expansion}},
  \href{https://doi.org/10.1088/1126-6708/2007/09/037}{\emph{JHEP} {\bfseries
  09} (2007) 037} [\href{https://arxiv.org/abs/0707.0120}{{\ttfamily
  0707.0120}}].

\bibitem{AharonyAldayBissiPerlmutter:2017}
O.~Aharony, L.F.~Alday, A.~Bissi and E.~Perlmutter, \emph{Loops in ads from
  conformal field theory},
  \href{https://doi.org/10.1007/JHEP07(2017)036}{\emph{JHEP} {\bfseries 07}
  (2017) 036} [\href{https://arxiv.org/abs/1612.03891}{{\ttfamily
  1612.03891}}].

\bibitem{AldayCaronHuot2017}
L.F.~Alday and S.~Caron-Huot, \emph{Gravitational {S}-matrix from {CFT}
  dispersion relations},
  \href{https://doi.org/10.1007/JHEP12(2018)017}{\emph{JHEP} {\bfseries 12}
  (2018) 017} [\href{https://arxiv.org/abs/1711.02031}{{\ttfamily
  1711.02031}}].

\bibitem{Ghosh2019}
K.~Ghosh, \emph{Polyakov--mellin bootstrap for {AdS} loops}, {\emph{JHEP}
  {\bfseries 02} (2020) 006}
  [\href{https://arxiv.org/abs/1811.00504}{{\ttfamily 1811.00504}}].

\bibitem{BakamjianThomas1953}
B.~Bakamjian and L.H.~Thomas, \emph{Relativistic particle dynamics. {II}},
  \href{https://doi.org/10.1103/PhysRev.92.1300}{\emph{Phys. Rev.} {\bfseries
  92} (1953) 1300}.

\bibitem{RotheSchaefer}
T.J.~Rothe and G.~Sch{\"a}fer, \emph{Binary spinning black hole hamiltonian in
  canonical center-of-mass and rest-frame coordinates through higher
  post-newtonian order}, \href{https://doi.org/10.1063/1.3448924}{\emph{J.
  Math. Phys.} {\bfseries 51} (2010) 082501}
  [\href{https://arxiv.org/abs/1003.0390}{{\ttfamily 1003.0390}}].

\bibitem{Georg:2015afa}
I.~Georg and G.~Sch{\"a}fer, \emph{{Canonical center and relative coordinates
  for compact binary systems through second post-Newtonian order}},
  \href{https://doi.org/10.1088/0264-9381/32/14/145001}{\emph{Class. Quant.
  Grav.} {\bfseries 32} (2015) 145001}
  [\href{https://arxiv.org/abs/1503.04618}{{\ttfamily 1503.04618}}].

\bibitem{SchaeferJaranowskiReview}
G.~Sch{\"a}fer and P.~Jaranowski, \emph{Hamiltonian formulation of general
  relativity and post-newtonian dynamics of compact binaries},
  \href{https://doi.org/10.1007/s41114-024-00048-7}{\emph{Living Rev. Relativ.}
  {\bfseries 27} (2024) 2}.

\bibitem{DornJorjadze2005}
H.~Dorn and G.~Jorjadze, \emph{Oscillator quantization of the massive scalar
  particle dynamics on {AdS} spacetime},
  \href{https://doi.org/10.1016/j.physletb.2005.08.059}{\emph{Phys. Lett. B}
  {\bfseries 625} (2005) 117}
  [\href{https://arxiv.org/abs/hep-th/0507031}{{\ttfamily hep-th/0507031}}].

\bibitem{GoldsteinClassical}
H.~Goldstein, C.P.~Poole and J.L.~Safko, \emph{Classical Mechanics}, Addison
  Wesley, 3~ed. (2001).

\bibitem{ArnoldMechanics}
V.I.~Arnold, \emph{Mathematical Methods of Classical Mechanics}, Springer,
  2~ed. (1989).

\bibitem{Hori1966}
G.-i.~Hori, \emph{Theory of general perturbations with unspecified canonical
  variables}, {\emph{Publ. Astron. Soc. Japan} {\bfseries 18} (1966) 287}.

\bibitem{Deprit1969}
A.~Deprit, \emph{Canonical transformations depending on a small parameter},
  \href{https://doi.org/10.1007/BF01230629}{\emph{Celestial Mechanics}
  {\bfseries 1} (1969) 12}.

\bibitem{KalinPorto1}
G.~K{\"a}lin and R.A.~Porto, \emph{From boundary data to bound states},
  {\emph{JHEP} {\bfseries 01} (2020) 072}
  [\href{https://arxiv.org/abs/1910.03008}{{\ttfamily 1910.03008}}].

\bibitem{KalinPorto2}
G.~K{\"a}lin and R.A.~Porto, \emph{From boundary data to bound states. part ii:
  scattering angle to dynamical invariants (with twist)}, {\emph{JHEP}
  {\bfseries 02} (2020) 120}
  [\href{https://arxiv.org/abs/1911.09130}{{\ttfamily 1911.09130}}].

\bibitem{Bissi:2022mrs}
A.~Bissi, A.~Sinha and X.~Zhou, \emph{{Selected topics in analytic conformal
  bootstrap: A guided journey}},
  \href{https://doi.org/10.1016/j.physrep.2022.09.004}{\emph{Phys. Rept.}
  {\bfseries 991} (2022) 1} [\href{https://arxiv.org/abs/2202.08475}{{\ttfamily
  2202.08475}}].

\bibitem{Simmons-Duffin:2016gjk}
D.~Simmons-Duffin, \emph{{The Conformal Bootstrap}},  in \emph{{Theoretical
  Advanced Study Institute in Elementary Particle Physics}: {New Frontiers in
  Fields and Strings}}, pp.~1--74, 2017,
  \href{https://doi.org/10.1142/9789813149441_0001}{DOI}
  [\href{https://arxiv.org/abs/1602.07982}{{\ttfamily 1602.07982}}].

\bibitem{DolanOsborn2011}
F.A.~Dolan and H.~Osborn, \emph{Conformal partial waves: Further mathematical
  results},  \href{https://arxiv.org/abs/1108.6194}{{\ttfamily 1108.6194}}.

\bibitem{LiLightcone2019}
W.~Li, \emph{Lightcone expansions of conformal blocks in closed form},
  \href{https://doi.org/10.1007/JHEP06(2020)105}{\emph{JHEP} {\bfseries 06}
  (2020) 105} [\href{https://arxiv.org/abs/1912.01168}{{\ttfamily
  1912.01168}}].

\bibitem{Fitzpatrick:2011dm}
A.L.~Fitzpatrick and J.~Kaplan, \emph{{Unitarity and the Holographic
  S-Matrix}}, \href{https://doi.org/10.1007/JHEP10(2012)032}{\emph{JHEP}
  {\bfseries 10} (2012) 032} [\href{https://arxiv.org/abs/1112.4845}{{\ttfamily
  1112.4845}}].

\bibitem{Karateev:2018oml}
D.~Karateev, P.~Kravchuk and D.~Simmons-Duffin, \emph{{Harmonic Analysis and
  Mean Field Theory}},
  \href{https://doi.org/10.1007/JHEP10(2019)217}{\emph{JHEP} {\bfseries 10}
  (2019) 217} [\href{https://arxiv.org/abs/1809.05111}{{\ttfamily
  1809.05111}}].

\bibitem{Li:2019lightcone}
W.~Li, \emph{Closed-form expression for cross-channel conformal blocks near the
  lightcone}, \href{https://doi.org/10.1007/JHEP01(2020)055}{\emph{JHEP}
  {\bfseries 01} (2020) 055}
  [\href{https://arxiv.org/abs/1906.00707}{{\ttfamily 1906.00707}}].

\end{thebibliography}\endgroup
\endgroup
\end{document}


\begin{center}
{\Large\bfseries Supplementary Note 1: Scalar canonical transformation to oscillator gauge}\\[1ex]
{\large A bulk Hamiltonian approach to the analytic conformal bootstrap}\\[1ex]
R. Loganayagam and Avi Wadhwa
\end{center}

Throughout, $D$ is the boundary spacetime dimension and also the number of bulk spatial dimensions. We use $\DeltaZero=(D-2)/2$ for the engineering dimension of a free scalar in $D$ dimensions. We retain the speed of light $c$ and reduced Planck constant $\hbar$ explicitly. PN denotes post-Newtonian order; N denotes Newtonian order.

\vspace{1em}
\section{Scalar canonical transformation to oscillator gauge}\label{supp:01_scalar_canonical_transformation}

The spectrum of two interacting particles in AdS is most naturally described by their invariant mass. The oscillator gauge realizes this separation canonically: the total AdS motion becomes harmonic, while the interacting internal dynamics is governed by a Hamiltonian independent of the centroid. This note supplies the generator and constituent charges for the canonical construction in Secs.~2.1 and 2.3 of the main paper. The centroid oscillator Hamiltonian in terms of the invariant mass and the relative Hamiltonian are given in Eqs.~(2.6) and (1.4) of the main paper, respectively, with the scalar interaction coefficients in Eqs.~(2.29)--(2.31). This is the interaction-specific bulk calculation against which the inverse spectral reconstruction of all five single-exchange coefficients can be tested.

The formulas in this note refer to the local integer-PN interaction at generic dimension. At $D=2,4,6$ the coefficients and radial operators must be continued together; at $D=3,5$ the regular response can give half-integer PN terms. Sections~2.2 and 3.2 of the main paper explain the prescription, with the explicit regular-response calculation restricted to single scalar exchange. 

The invariant-mass condition and the oscillator evolution of the charges are distinct requirements: the latter follows from the AdS algebra, while the former must be checked in the new canonical variables. The construction imposes three linked requirements: canonical Darboux brackets for the new variables, harmonic motion for the centroid, and an invariant mass built only from the internal pair. The Lie transformation is constructed through 2PN. The normal-form cancellations are obtained through 2PN; a separate componentwise check has been carried out through 1PN. The formulas below provide the generator and invariant-mass coefficients needed to reproduce the higher-order check, using the constituent charges of our first paper (\href{https://arxiv.org/abs/2610.20589}{arXiv:2610.20589}). The complex charge $\vec{\mathbb A}$ has been evaluated through 2PN using this generator and is given in Eq.~(2.10) of the main paper; together with its conjugate, the energy and the rotation generator it realises the conformal algebra in Eq.~(2.5). This check of the charge representation and the inverse Lie calculation for the vector charges are distinct from a separate componentwise check of the transformed scalar energy at 2PN.

Let $(\vec r_i,\vec p_i)$ be the original canonical pair for constituent $i=1,2$ of mass $m_i$, and $M=m_1+m_2$ the total mass. The starting variables are the Newtonian canonical centroid and relative pairs
\begin{equation}\label{supp:eq:original-chart}
\begin{gathered}
\vec r_0=\frac{m_1\vec r_1+m_2\vec r_2}{M},\quad
\vec p_0=\vec p_1+\vec p_2,\qquad
\vec r_{\rm rel}=\vec r_1-\vec r_2,\quad
\vec p_{\rm rel}=\frac{m_2\vec p_1-m_1\vec p_2}{M}.
\end{gathered}
\end{equation}
Here $\mu_m=m_1m_2/M$ and $\nu_m=\mu_m/M$ are the reduced mass and symmetric mass ratio. The magnitude of the relative position is $r_{\rm rel}=|\vec r_{\rm rel}|$ and its unit direction is $\hat n_{\rm rel}=\vec r_{\rm rel}/r_{\rm rel}$. We work in $\mathrm{AdS}_{D+1}$ with $\omA=c/L$ and the Newtonian potential $-g/r^{2 \DeltaZero}$, with $L$ the AdS radius and $r$ the separation in the Newtonian limit. The constant $g$ is the interaction strength in this normalization. The dimensionless scalar mass parameter is $\mu_\phi$, defined by $m_\phi^2=(\omA^2/c^2)(\mu_\phi^2-(\DeltaZero+1)^2)$, where $m_\phi$ is the inverse-length scalar mass parameter. The mass-asymmetric generator monomials contain the factor $(m_1-m_2)/M$ explicitly.\par

Expand the total AdS energy as $\mathbb H=Mc^2+\mathbb H_0+c^{-2}\mathbb H_1+c^{-4}\mathbb H_2+\cdots$, and the complex charge as $\vec{\mathbb A}=\vec A_0+c^{-2}\vec A_1+c^{-4}\vec A_2+\cdots$, with $\vec{\widetilde A}_a=\vec A_a^{\,*}$. The charge-invariant internal energy has the PN expansion $\mathbb M c^2=Mc^2+\mathfrak m_1+c^{-2}\mathfrak m_2+c^{-4}\mathfrak m_3+\cdots$. The total rotation charge is $\mathbb J^{ij}$ (the spatial indices $i,j$ here are not particle labels or the CFT spin); repeated spatial indices are contracted. Spatial contractions of complex vectors are bilinear, with complex conjugation indicated explicitly. \par

The Newtonian invariant-mass coefficient is $\mathfrak m_1=\mathbb H_0-\omA^2\vec A_0\cdot\vec{\widetilde A}_0/(2M)$. We use $[A,B]_{\rm PB}$ for the canonical Poisson bracket. The canonical Lie generator is $\mathcal G=\mathcal G_1/c^2+\mathcal G_2/c^4+O(c^{-6})$. It acts on both canonical pairs by $\vec x_{\mathrm{cen}}=\exp([\cdot,\mathcal G]_{\mathrm{PB}})\vec r_0$, $\vec p_{\mathrm{cen}}=\exp([\cdot,\mathcal G]_{\mathrm{PB}})\vec p_0$, and analogously on $\vec r_{\rm rel},\vec p_{\rm rel}$ to produce $\vec x_{\mathrm{osc}},\vec p_{\mathrm{osc}}$. These last two variables are the internal pair denoted by $\vec r,\vec p$ in the main paper.\par
The same Lie generator acts on both canonical pairs. To express the invariant mass as a function of the new variables, one substitutes the inverse coordinate transformation; this accounts for the minus signs in the invariant-mass Lie recursion below. Preservation of the collective--relative brackets ensures that the transformation defines a Darboux chart; the normal form of the charge-invariant mass then identifies the autonomous internal oscillator. We display the invariant-mass coefficients and the generator through 2PN in the notation of the main paper, retaining the original constituent variables only where they enter the explicit Lie series.

\begin{equation}\begin{split}
2M\mathfrak m_2={}&2M\mathbb H_1+\mathbb H_0^2-\mathfrak m_1^2
-\omA^2(\vec A_0\cdot\vec{\widetilde A}_1+\vec A_1\cdot\vec{\widetilde A}_0)\\
&+\frac{\compi\omA^3}{M}A_{0i}\mathbb J^{ij}\widetilde A_{0j}\\
&-\frac{\omA^4}{4M^2}\big[(\vec A_0\cdot\vec{\widetilde A}_0)^2
-(\vec A_0\cdot\vec A_0)(\vec{\widetilde A}_0\cdot\vec{\widetilde A}_0)\big].
\end{split}\label{supp:eq-scalarMass1PN}\end{equation}

\begin{equation}\begin{split}
2M\mathfrak m_3={}&2M\mathbb H_2+2\mathbb H_0\mathbb H_1-2\mathfrak m_1\mathfrak m_2\\
&-\omA^2(\vec A_1\cdot\vec{\widetilde A}_1+\vec A_0\cdot\vec{\widetilde A}_2+\vec A_2\cdot\vec{\widetilde A}_0)\\
&+\frac{\compi\omA^3}{M}(A_{1i}\mathbb J^{ij}\widetilde A_{0j}+A_{0i}\mathbb J^{ij}\widetilde A_{1j})
+\frac{\compi\omA^3\mathbb H_0}{M^2}A_{0i}\mathbb J^{ij}\widetilde A_{0j}\\
&-\frac{\omA^4}{2M^2}\big[(\vec A_0\cdot\vec{\widetilde A}_0)(\vec A_1\cdot\vec{\widetilde A}_0+\vec A_0\cdot\vec{\widetilde A}_1)\\
&\hspace{18mm}-(\vec A_0\cdot\vec A_1)(\vec{\widetilde A}_0\cdot\vec{\widetilde A}_0)
-(\vec A_0\cdot\vec A_0)(\vec{\widetilde A}_0\cdot\vec{\widetilde A}_1)\big]\\
&+\frac{\omA^4}{M^2} A_{0i}\mathbb J^{ij}\mathbb J^{jk}\widetilde A_{0k}\\
&-\frac{2\mathfrak m_1}{M^3}\bigg[\compi M\omA^3 A_{0i}\mathbb J^{ij}\widetilde A_{0j}\\
&\hspace{18mm}-\frac{\omA^4}{4}\big[(\vec A_0\cdot\vec{\widetilde A}_0)^2
-(\vec A_0\cdot\vec A_0)(\vec{\widetilde A}_0\cdot\vec{\widetilde A}_0)\big]\bigg].
\end{split}\label{supp:eq-scalarMass2PN}\end{equation}

\begin{equation}\begin{split}
\mathcal G_1={}&\frac1{M^2}\Bigg[
\frac{p_0^2}{8}(\vec r_0\cdot\vec p_0)
-\frac{\frac{m_1-m_2}{M} p_{\rm rel}^2}{2\nu_m}
(\vec r_{\rm rel}\cdot\vec p_0)\\
&\quad+\frac12(\vec p_0\cdot\vec p_{\rm rel})
(\vec r_{\rm rel}\cdot\vec p_0)
+\frac{1-3\nu_m}{8\nu_m^2}p_{\rm rel}^2
(\vec r_{\rm rel}\cdot\vec p_{\rm rel})\Bigg]\\
&+\omA^2\Bigg[-\frac{r_0^2}{8}(\vec r_0\cdot\vec p_0)
-\frac{\nu_m r_{\rm rel}^2}{2}(\vec r_0\cdot\vec p_0)\\
&\quad+\frac{\frac{m_1-m_2}{M} r_{\rm rel}^2}{2}(\vec r_0\cdot\vec p_{\rm rel})
-\frac12(\vec r_0\cdot\vec r_{\rm rel})
(\vec r_0\cdot\vec p_{\rm rel}) +\frac{3\nu_m-1}{8}r_{\rm rel}^2
(\vec r_{\rm rel}\cdot\vec p_{\rm rel})\Bigg]\\
&+\frac{g}{Mr_{\rm rel}^{2 \DeltaZero}}
\Bigg[\frac{\frac{m_1-m_2}{M}}{2}(\vec r_{\rm rel}\cdot\vec p_0)
+\frac{\nu_m-1}{4\nu_m}
(\vec r_{\rm rel}\cdot\vec p_{\rm rel})\Bigg].
\end{split}\label{supp:eq-scalarG1}\end{equation}

The terms containing only relative variables fix the internal oscillator gauge; the mixed terms are necessary for the separation of the two motions. One of the mixed terms in the full generator is $(\vec p_0\cdot\vec p_{\rm rel})(\vec r_{\rm rel}\cdot\vec p_0)/(2M^2)$. For the free relative oscillator, its contribution to $[\mathfrak m_1,\mathcal G_1]_{\rm PB}$ is
\begin{equation}
 \frac{\mu_m\omA^2(\vec r_{\rm rel}\cdot\vec p_0)^2-(\vec p_{\rm rel}\cdot\vec p_0)^2/\mu_m}{2M^2}.
\end{equation}
This illustrates explicitly how the mixed terms of the invariant mass can be cancelled without altering the definition of the internal actions. The full cancellation requires the other mixed terms in the generator; these are important for constructing the canonical variables for the two motions before restricting to the sector with the centroid at rest. At 2PN the corresponding transformation involves both a new generator $\mathcal G_2$ and iterations of $\mathcal G_1$.

\begin{equation}\begin{split}
\mathfrak m_{2,\rm osc}
&=\mathfrak m_2-[\mathfrak m_1,\mathcal G_1]_{\mathrm{PB}},\\
\mathfrak m_{3,\rm osc}
&=\mathfrak m_3-[\mathfrak m_2,\mathcal G_1]_{\mathrm{PB}}
-[\mathfrak m_1,\mathcal G_2]_{\mathrm{PB}}
+\frac12[[\mathfrak m_1,\mathcal G_1]_{\mathrm{PB}},\mathcal G_1]_{\mathrm{PB}}.
\end{split}\label{supp:eq-scalarLieRecursion}\end{equation}

\begin{equation}\begin{split}
\mathcal G_2={}&\frac{1}{M^4}\sum_a\Gamma_{200a}\mathcal M_{200a}
+\frac{\omA^2}{M^2}\sum_a\Gamma_{201a}\mathcal M_{201a}
+\omA^4\sum_a\Gamma_{202a}\mathcal M_{202a}\\
&+\frac{g}{M^3r_{\rm rel}^{2 \DeltaZero}}\sum_a\Gamma_{210a}\mathcal M_{210a}
+\frac{g\omA^2}{Mr_{\rm rel}^{2 \DeltaZero}}\sum_a\Gamma_{211a}\mathcal M_{211a} +\frac{g^2}{M^2r_{\rm rel}^{4\DeltaZero}}\sum_a\Gamma_{220a}\mathcal M_{220a}.\end{split}\label{supp:eq-scalarFullG2}\end{equation}
In a label such as $\Gamma_{200a}$, the first three digits specify the PN, interaction and curvature grades, while the final letter identifies the phase-space monomial displayed in the tables. Each tabulated $\Gamma$ multiplies that monomial in the expression for $\mathcal G_2$, including the prefactor shown for its grade. All omitted generator terms vanish.

\Needspace{6\baselineskip}
\paragraph{Grade $(2,0,0)$}
\begingroup
\renewcommand{\arraystretch}{1.43}
\setlength{\extrarowheight}{1.5pt}
\begin{longtable}{@{}p{0.13\linewidth}p{0.48\linewidth}p{0.30\linewidth}@{}}
\toprule Coefficient & Original-coordinate monomial $\mathcal M$ & Value of $\Gamma$ \\ \midrule\endhead
 $\Gamma_{200a}$ & $\displaystyle p_0^4\,(\vec r_0\cdot\vec p_0)$ & $\displaystyle - \frac{1}{32}$ \\
 $\Gamma_{200b}$ & $\displaystyle p_0^2\,p_{\rm rel}^2\,(\vec r_0\cdot\vec p_0)$ & $\displaystyle - \frac{1}{8 \nu_m}$ \\
 $\Gamma_{200f}$ & $\displaystyle \frac{m_1-m_2}{M}\,p_0^2\,p_{\rm rel}^2\,(\vec r_{\rm rel}\cdot\vec p_0)$ & $\displaystyle \frac{3}{32 \nu_m}$ \\
 $\Gamma_{200g}$ & $\displaystyle p_0^2\,(\vec p_0\cdot\vec p_{\rm rel})\,(\vec r_{\rm rel}\cdot\vec p_0)$ & $\displaystyle - \frac{3}{16}$ \\
 $\Gamma_{200h}$ & $\displaystyle \frac{m_1-m_2}{M}\,p_{\rm rel}^4\,(\vec r_{\rm rel}\cdot\vec p_0)$ & $\displaystyle \frac{3 \nu_m + 3}{32 \nu_m^{3}}$ \\
 $\Gamma_{200i}$ & $\displaystyle p_{\rm rel}^2\,(\vec p_0\cdot\vec p_{\rm rel})\,(\vec r_{\rm rel}\cdot\vec p_0)$ & $\displaystyle \frac{2 \nu_m - 1}{4 \nu_m^{2}}$ \\
 $\Gamma_{200j}$ & $\displaystyle \frac{m_1-m_2}{M}\,(\vec p_0\cdot\vec p_{\rm rel})^{2}\,(\vec r_{\rm rel}\cdot\vec p_0)$ & $\displaystyle \frac{1}{4 \nu_m}$ \\
 $\Gamma_{200k}$ & $\displaystyle p_{\rm rel}^4\,(\vec r_{\rm rel}\cdot\vec p_{\rm rel})$ & $\displaystyle \frac{- \nu_m^{2} + 4 \nu_m - 1}{32 \nu_m^{4}}$ \\
 $\Gamma_{200l}$ & $\displaystyle \frac{m_1-m_2}{M}\,p_{\rm rel}^2\,(\vec p_0\cdot\vec p_{\rm rel})\,(\vec r_{\rm rel}\cdot\vec p_{\rm rel})$ & $\displaystyle \frac{1 - 3 \nu_m}{16 \nu_m^{3}}$ \\
 $\Gamma_{200m}$ & $\displaystyle (\vec p_0\cdot\vec p_{\rm rel})^{2}\,(\vec r_{\rm rel}\cdot\vec p_{\rm rel})$ & $\displaystyle \frac{3 \nu_m - 1}{16 \nu_m^{2}}$ \\
\bottomrule\end{longtable}
\endgroup

\Needspace{6\baselineskip}
\paragraph{Grade $(2,0,1)$}
\begingroup
\renewcommand{\arraystretch}{1.43}
\setlength{\extrarowheight}{1.5pt}
\begin{longtable}{@{}p{0.13\linewidth}p{0.48\linewidth}p{0.30\linewidth}@{}}
\toprule Coefficient & Original-coordinate monomial $\mathcal M$ & Value of $\Gamma$ \\ \midrule\endhead
 $\Gamma_{201b}$ & $\displaystyle (\vec r_0\cdot\vec p_0)^{3}$ & $\displaystyle \frac{1}{12}$ \\
 $\Gamma_{201c}$ & $\displaystyle (\vec r_0\cdot\vec p_0)\,(\vec r_0\cdot\vec p_{\rm rel})\,(\vec r_{\rm rel}\cdot\vec p_0)$ & $\displaystyle \frac{1}{2}$ \\
 $\Gamma_{201d}$ & $\displaystyle (\vec r_0\cdot\vec p_0)\,(\vec r_{\rm rel}\cdot\vec p_{\rm rel})^{2}$ & $\displaystyle \frac{1 - 3 \nu_m}{8 \nu_m}$ \\
 $\Gamma_{201e}$ & $\displaystyle (\vec r_0\cdot\vec p_{\rm rel})\,(\vec r_{\rm rel}\cdot\vec p_0)\,(\vec r_{\rm rel}\cdot\vec p_{\rm rel})$ & $\displaystyle \frac{1 - 3 \nu_m}{2 \nu_m}$ \\
 $\Gamma_{201g}$ & $\displaystyle r_{\rm rel}^2\,p_0^2\,(\vec r_0\cdot\vec p_0)$ & $\displaystyle - \frac{\nu_m}{16}$ \\
 $\Gamma_{201h}$ & $\displaystyle r_{\rm rel}^2\,p_{\rm rel}^2\,(\vec r_0\cdot\vec p_0)$ & $\displaystyle \frac{5 \nu_m - 1}{16 \nu_m}$ \\
 $\Gamma_{201i}$ & $\displaystyle \frac{m_1-m_2}{M}\,r_{\rm rel}^2\,(\vec p_0\cdot\vec p_{\rm rel})\,(\vec r_0\cdot\vec p_0)$ & $\displaystyle \frac{1}{16}$ \\
 $\Gamma_{201j}$ & $\displaystyle \frac{m_1-m_2}{M}\,(\vec r_0\cdot\vec r_{\rm rel})\,p_{\rm rel}^2\,(\vec r_0\cdot\vec p_0)$ & $\displaystyle - \frac{1}{16 \nu_m}$ \\
 $\Gamma_{201l}$ & $\displaystyle \frac{m_1-m_2}{M}\,r_{\rm rel}^2\,p_0^2\,(\vec r_0\cdot\vec p_{\rm rel})$ & $\displaystyle - \frac{1}{32}$ \\
 $\Gamma_{201m}$ & $\displaystyle \frac{m_1-m_2}{M}\,r_{\rm rel}^2\,p_{\rm rel}^2\,(\vec r_0\cdot\vec p_{\rm rel})$ & $\displaystyle \frac{- 9 \nu_m - 1}{32 \nu_m^{2}}$ \\
 $\Gamma_{201n}$ & $\displaystyle r_{\rm rel}^2\,(\vec p_0\cdot\vec p_{\rm rel})\,(\vec r_0\cdot\vec p_{\rm rel})$ & $\displaystyle \frac{1}{4}$ \\
 $\Gamma_{201o}$ & $\displaystyle (\vec r_0\cdot\vec r_{\rm rel})\,p_0^2\,(\vec r_0\cdot\vec p_{\rm rel})$ & $\displaystyle \frac{1}{16}$ \\
 $\Gamma_{201q}$ & $\displaystyle \frac{m_1-m_2}{M}\,r_0^2\,p_{\rm rel}^2\,(\vec r_{\rm rel}\cdot\vec p_0)$ & $\displaystyle \frac{1}{32 \nu_m}$ \\
 $\Gamma_{201r}$ & $\displaystyle r_0^2\,(\vec p_0\cdot\vec p_{\rm rel})\,(\vec r_{\rm rel}\cdot\vec p_0)$ & $\displaystyle - \frac{1}{16}$ \\
 $\Gamma_{201s}$ & $\displaystyle \frac{m_1-m_2}{M}\,r_{\rm rel}^2\,p_{\rm rel}^2\,(\vec r_{\rm rel}\cdot\vec p_0)$ & $\displaystyle \frac{13 \nu_m + 1}{32 \nu_m}$ \\
 $\Gamma_{201t}$ & $\displaystyle r_{\rm rel}^2\,(\vec p_0\cdot\vec p_{\rm rel})\,(\vec r_{\rm rel}\cdot\vec p_0)$ & $\displaystyle - \frac{\nu_m}{4}$ \\
 $\Gamma_{201u}$ & $\displaystyle (\vec r_0\cdot\vec r_{\rm rel})\,p_{\rm rel}^2\,(\vec r_{\rm rel}\cdot\vec p_0)$ & $\displaystyle - \frac{1}{4}$ \\
 $\Gamma_{201v}$ & $\displaystyle \frac{m_1-m_2}{M}\,r_{\rm rel}^2\,(\vec p_0\cdot\vec p_{\rm rel})\,(\vec r_{\rm rel}\cdot\vec p_{\rm rel})$ & $\displaystyle - \frac{1}{8}$ \\
 $\Gamma_{201w}$ & $\displaystyle \frac{m_1-m_2}{M}\,(\vec r_0\cdot\vec r_{\rm rel})\,p_{\rm rel}^2\,(\vec r_{\rm rel}\cdot\vec p_{\rm rel})$ & $\displaystyle \frac{1}{8 \nu_m}$ \\
 $\Gamma_{201ab}$ & $\displaystyle (\vec r_0\cdot\vec p_0)\,(\vec r_{\rm rel}\cdot\vec p_0)^{2}$ & $\displaystyle \frac{\nu_m}{4}$ \\
 $\Gamma_{201ac}$ & $\displaystyle \frac{m_1-m_2}{M}\,(\vec r_0\cdot\vec p_0)\,(\vec r_{\rm rel}\cdot\vec p_0)\,(\vec r_{\rm rel}\cdot\vec p_{\rm rel})$ & $\displaystyle - \frac{1}{2}$ \\
 $\Gamma_{201ad}$ & $\displaystyle \frac{m_1-m_2}{M}\,(\vec r_0\cdot\vec p_{\rm rel})^{2}\,(\vec r_{\rm rel}\cdot\vec p_0)$ & $\displaystyle - \frac{1}{4 \nu_m}$ \\
 $\Gamma_{201ae}$ & $\displaystyle (\vec r_0\cdot\vec p_{\rm rel})^{2}\,(\vec r_{\rm rel}\cdot\vec p_{\rm rel})$ & $\displaystyle \frac{1 - 3 \nu_m}{16 \nu_m^{2}}$ \\
 $\Gamma_{201af}$ & $\displaystyle \frac{m_1-m_2}{M}\,(\vec r_0\cdot\vec p_{\rm rel})\,(\vec r_{\rm rel}\cdot\vec p_0)^{2}$ & $\displaystyle - \frac{1}{4}$ \\
 $\Gamma_{201ag}$ & $\displaystyle \frac{m_1-m_2}{M}\,(\vec r_0\cdot\vec p_{\rm rel})\,(\vec r_{\rm rel}\cdot\vec p_{\rm rel})^{2}$ & $\displaystyle \frac{3 \nu_m - 1}{8 \nu_m^{2}}$ \\
 $\Gamma_{201ah}$ & $\displaystyle \frac{m_1-m_2}{M}\,(\vec r_{\rm rel}\cdot\vec p_0)^{3}$ & $\displaystyle - \frac{\nu_m}{6}$ \\
 $\Gamma_{201ai}$ & $\displaystyle (\vec r_{\rm rel}\cdot\vec p_0)^{2}\,(\vec r_{\rm rel}\cdot\vec p_{\rm rel})$ & $\displaystyle \frac{7}{16} - \frac{21 \nu_m}{16}$ \\
 $\Gamma_{201aj}$ & $\displaystyle \frac{m_1-m_2}{M}\,(\vec r_{\rm rel}\cdot\vec p_0)\,(\vec r_{\rm rel}\cdot\vec p_{\rm rel})^{2}$ & $\displaystyle \frac{5 \nu_m - 3}{8 \nu_m}$ \\
 $\Gamma_{201ak}$ & $\displaystyle (\vec r_{\rm rel}\cdot\vec p_{\rm rel})^{3}$ & $\displaystyle \frac{5 \nu_m^{2} - 5 \nu_m + 1}{12 \nu_m^{2}}$ \\
\bottomrule\end{longtable}
\endgroup

\Needspace{6\baselineskip}
\paragraph{Grade $(2,0,2)$}
\begingroup
\renewcommand{\arraystretch}{1.43}
\setlength{\extrarowheight}{1.5pt}
\begin{longtable}{@{}p{0.13\linewidth}p{0.48\linewidth}p{0.30\linewidth}@{}}
\toprule Coefficient & Original-coordinate monomial $\mathcal M$ & Value of $\Gamma$ \\ \midrule\endhead
 $\Gamma_{202a}$ & $\displaystyle r_0^4\,(\vec r_0\cdot\vec p_0)$ & $\displaystyle \frac{1}{32}$ \\
 $\Gamma_{202b}$ & $\displaystyle r_0^2\,r_{\rm rel}^2\,(\vec r_0\cdot\vec p_0)$ & $\displaystyle \frac{\nu_m}{16}$ \\
 $\Gamma_{202c}$ & $\displaystyle r_{\rm rel}^4\,(\vec r_0\cdot\vec p_0)$ & $\displaystyle - \frac{\nu_m \left(\nu_m - 1\right)}{16}$ \\
 $\Gamma_{202d}$ & $\displaystyle \frac{m_1-m_2}{M}\,r_{\rm rel}^2\,(\vec r_0\cdot\vec r_{\rm rel})\,(\vec r_0\cdot\vec p_0)$ & $\displaystyle - \frac{\nu_m}{4}$ \\
 $\Gamma_{202e}$ & $\displaystyle (\vec r_0\cdot\vec r_{\rm rel})^{2}\,(\vec r_0\cdot\vec p_0)$ & $\displaystyle \frac{\nu_m}{4}$ \\
 $\Gamma_{202f}$ & $\displaystyle \frac{m_1-m_2}{M}\,r_0^2\,r_{\rm rel}^2\,(\vec r_0\cdot\vec p_{\rm rel})$ & $\displaystyle - \frac{3}{32}$ \\
 $\Gamma_{202g}$ & $\displaystyle r_0^2\,(\vec r_0\cdot\vec r_{\rm rel})\,(\vec r_0\cdot\vec p_{\rm rel})$ & $\displaystyle \frac{3}{16}$ \\
 $\Gamma_{202h}$ & $\displaystyle \frac{m_1-m_2}{M}\,r_{\rm rel}^4\,(\vec r_0\cdot\vec p_{\rm rel})$ & $\displaystyle \frac{\nu_m}{32} - \frac{3}{32}$ \\
 $\Gamma_{202i}$ & $\displaystyle r_{\rm rel}^2\,(\vec r_0\cdot\vec r_{\rm rel})\,(\vec r_0\cdot\vec p_{\rm rel})$ & $\displaystyle \frac{1}{4} - \frac{3 \nu_m}{4}$ \\
 $\Gamma_{202j}$ & $\displaystyle \frac{m_1-m_2}{M}\,(\vec r_0\cdot\vec r_{\rm rel})^{2}\,(\vec r_0\cdot\vec p_{\rm rel})$ & $\displaystyle - \frac{1}{4}$ \\
 $\Gamma_{202k}$ & $\displaystyle r_{\rm rel}^4\,(\vec r_{\rm rel}\cdot\vec p_{\rm rel})$ & $\displaystyle \frac{\nu_m^{2}}{32} - \frac{\nu_m}{8} + \frac{1}{32}$ \\
 $\Gamma_{202l}$ & $\displaystyle \frac{m_1-m_2}{M}\,r_{\rm rel}^2\,(\vec r_0\cdot\vec r_{\rm rel})\,(\vec r_{\rm rel}\cdot\vec p_{\rm rel})$ & $\displaystyle \frac{3 \nu_m}{16} - \frac{1}{16}$ \\
 $\Gamma_{202m}$ & $\displaystyle (\vec r_0\cdot\vec r_{\rm rel})^{2}\,(\vec r_{\rm rel}\cdot\vec p_{\rm rel})$ & $\displaystyle \frac{1}{16} - \frac{3 \nu_m}{16}$ \\
\bottomrule\end{longtable}
\endgroup

\Needspace{6\baselineskip}
\paragraph{Grade $(2,1,0)$}
\begingroup
\renewcommand{\arraystretch}{1.43}
\setlength{\extrarowheight}{1.5pt}
\begin{longtable}{@{}p{0.13\linewidth}p{0.48\linewidth}p{0.30\linewidth}@{}}
\toprule Coefficient & Original-coordinate monomial $\mathcal M$ & Value of $\Gamma$ \\ \midrule\endhead
 $\Gamma_{210a}$ & $\displaystyle p_0^2\,(\vec r_0\cdot\vec p_0)$ & $\displaystyle \frac{1}{4}$ \\
 $\Gamma_{210b}$ & $\displaystyle \frac{m_1-m_2}{M}\,r_{\rm rel}\,p_0^2\,(\hat n_{\rm rel}\cdot\vec p_0)$ & $\displaystyle - \frac{3}{32}$ \\
 $\Gamma_{210d}$ & $\displaystyle \frac{m_1-m_2}{M}\,r_{\rm rel}\,p_{\rm rel}^2\,(\hat n_{\rm rel}\cdot\vec p_0)$ & \adjustbox{max width=\linewidth}{$\displaystyle \frac{(2\DeltaZero+2)(1-3\nu_m)-9(1+\nu_m)}{32\nu_m^2}$} \\
 $\Gamma_{210e}$ & $\displaystyle r_{\rm rel}\,p_0^2\,(\hat n_{\rm rel}\cdot\vec p_{\rm rel})$ & $\displaystyle \frac{1}{8 \nu_m}$ \\
 $\Gamma_{210f}$ & $\displaystyle \frac{m_1-m_2}{M}\,r_{\rm rel}\,(\vec p_0\cdot\vec p_{\rm rel})\,(\hat n_{\rm rel}\cdot\vec p_{\rm rel})$ & $\displaystyle \frac{3 \nu_m - 1}{16 \nu_m^{2}}$ \\
 $\Gamma_{210g}$ & $\displaystyle r_{\rm rel}\,p_{\rm rel}^2\,(\hat n_{\rm rel}\cdot\vec p_{\rm rel})$ & $\displaystyle \begin{gathered}-\frac{2 \left(3 \DeltaZero + 1\right)}{64\nu_m}+\frac{2\DeltaZero-4}{16\nu_m^2}\\+\frac{- 2 \left(\DeltaZero - 5\right)}{64\nu_m^3}\end{gathered}$ \\
 $\Gamma_{210h}$ & $\displaystyle \frac{m_1-m_2}{M}\,r_{\rm rel}\,(\hat n_{\rm rel}\cdot\vec p_0)^{3}$ & $\displaystyle \frac{1}{4} - \frac{\DeltaZero + 1}{4}$ \\
 $\Gamma_{210i}$ & $\displaystyle r_{\rm rel}\,(\hat n_{\rm rel}\cdot\vec p_0)^{2}\,(\hat n_{\rm rel}\cdot\vec p_{\rm rel})$ & $\displaystyle \frac{\left(- 6 \DeltaZero\right) \left(3 \nu_m - 1\right)}{16 \nu_m}$ \\
 $\Gamma_{210j}$ & $\displaystyle \frac{m_1-m_2}{M}\,r_{\rm rel}\,(\hat n_{\rm rel}\cdot\vec p_0)\,(\hat n_{\rm rel}\cdot\vec p_{\rm rel})^{2}$ & $\displaystyle \frac{\left(2 \DeltaZero\right) \left(3 \nu_m - 1\right)}{16 \nu_m^{2}}$ \\
 $\Gamma_{210k}$ & $\displaystyle r_{\rm rel}\,(\hat n_{\rm rel}\cdot\vec p_{\rm rel})^{3}$ & $\displaystyle \frac{\left(2 \DeltaZero\right) \left(\nu_m - 1\right)}{16 \nu_m^{2}}$ \\
\bottomrule\end{longtable}
\endgroup

\Needspace{6\baselineskip}
\paragraph{Grade $(2,1,1)$}
\begingroup
\renewcommand{\arraystretch}{1.43}
\setlength{\extrarowheight}{1.5pt}
\begin{longtable}{@{}p{0.13\linewidth}p{0.48\linewidth}p{0.30\linewidth}@{}}
\toprule Coefficient & Original-coordinate monomial $\mathcal M$ & Value of $\Gamma$ \\ \midrule\endhead
 $\Gamma_{211b}$ & $\displaystyle \frac{m_1-m_2}{M}\,r_{\rm rel}^{3}\,(\hat n_{\rm rel}\cdot\vec p_0)$ & \adjustbox{max width=\linewidth}{$\displaystyle \begin{gathered}-\frac{(10\DeltaZero+7)\nu_m-2\DeltaZero-1}{32}\\-\frac{\mu_\phi^2}{8 \left(\DeltaZero - 1\right)}\end{gathered}$} \\
 $\Gamma_{211c}$ & $\displaystyle r_{\rm rel}^{3}\,(\hat n_{\rm rel}\cdot\vec p_{\rm rel})$ & \adjustbox{max width=\linewidth}{$\displaystyle \begin{gathered}\frac{6(2\DeltaZero+2)\nu_m-(2\DeltaZero+2)}{64\nu_m}-\frac{(2 \left(5 \DeltaZero - 7\right))\nu_m}{64}\\+\frac{\mu_\phi^2(1-\nu_m)}{8\nu_m(2 \left(\DeltaZero - 1\right))}\end{gathered}$} \\
 $\Gamma_{211d}$ & $\displaystyle r_{\rm rel}^{2}\,(\vec r_0\cdot\hat n_{\rm rel})\,(\hat n_{\rm rel}\cdot\vec p_0)$ & $\displaystyle \frac{\left(2 \DeltaZero\right) \left(4 \nu_m - 1\right)}{8}$ \\
 $\Gamma_{211e}$ & $\displaystyle \frac{m_1-m_2}{M}\,r_{\rm rel}^{2}\,(\vec r_0\cdot\hat n_{\rm rel})\,(\hat n_{\rm rel}\cdot\vec p_{\rm rel})$ & $\displaystyle \frac{- (2\DeltaZero+2) \nu_m +2\DeltaZero}{16 \nu_m}$ \\
 $\Gamma_{211f}$ & $\displaystyle r_{\rm rel}^{2}\,(\vec r_0\cdot\vec p_0)$ & $\displaystyle - \frac{3 \nu_m}{8}$ \\
 $\Gamma_{211g}$ & $\displaystyle \frac{m_1-m_2}{M}\,r_{\rm rel}^{2}\,(\vec r_0\cdot\vec p_{\rm rel})$ & $\displaystyle \frac{5 \nu_m + 1}{16 \nu_m}$ \\
 $\Gamma_{211h}$ & $\displaystyle \frac{m_1-m_2}{M}\,r_{\rm rel}\,r_0^2\,(\hat n_{\rm rel}\cdot\vec p_0)$ & $\displaystyle - \frac{1}{32}$ \\
 $\Gamma_{211i}$ & $\displaystyle \frac{m_1-m_2}{M}\,r_{\rm rel}\,(\vec r_0\cdot\hat n_{\rm rel})^{2}\,(\hat n_{\rm rel}\cdot\vec p_0)$ & $\displaystyle \frac{\DeltaZero + 1}{4} - \frac{1}{4}$ \\
 $\Gamma_{211j}$ & $\displaystyle r_{\rm rel}\,(\vec r_0\cdot\hat n_{\rm rel})^{2}\,(\hat n_{\rm rel}\cdot\vec p_{\rm rel})$ & $\displaystyle \frac{\left(2 \DeltaZero\right) \left(\nu_m - 1\right)}{16 \nu_m}$ \\
 $\Gamma_{211k}$ & $\displaystyle \frac{m_1-m_2}{M}\,r_{\rm rel}\,(\vec r_0\cdot\hat n_{\rm rel})\,(\vec r_0\cdot\vec p_0)$ & $\displaystyle \frac{1}{16}$ \\
\bottomrule\end{longtable}
\endgroup

\Needspace{6\baselineskip}
\paragraph{Grade $(2,2,0)$}
\begingroup
\renewcommand{\arraystretch}{1.43}
\setlength{\extrarowheight}{1.5pt}
\begin{longtable}{@{}p{0.13\linewidth}p{0.48\linewidth}p{0.30\linewidth}@{}}
\toprule Coefficient & Original-coordinate monomial $\mathcal M$ & Value of $\Gamma$ \\ \midrule\endhead
 $\Gamma_{220b}$ & $\displaystyle \frac{m_1-m_2}{M}\,r_{\rm rel}\,(\hat n_{\rm rel}\cdot\vec p_0)$ & $\displaystyle \begin{gathered}\frac{2 \DeltaZero + 7}{16}\\+\frac{2 \left(2 \DeltaZero^{2} - 3 \DeltaZero - 1\right)}{16\nu_m(2 \left(\DeltaZero - 1\right))}\end{gathered}$ \\
 $\Gamma_{220c}$ & $\displaystyle r_{\rm rel}\,(\hat n_{\rm rel}\cdot\vec p_{\rm rel})$ & $\displaystyle \begin{gathered}\frac{\DeltaZero + 1}{16}+\frac{2 \left(3 \DeltaZero - 1\right)}{16\nu_m}\\-\frac1{2\nu_m(2 \left(\DeltaZero - 1\right))}+\frac{2\DeltaZero-2}{32\nu_m^2}\end{gathered}$ \\
\bottomrule\end{longtable}
\endgroup

The homogeneous solutions of the canonical equations are fixed by the requirement that the free internal Hamiltonian $H_0=p^2/(2\mu_m)+\mu_m\omA^2r^2/2$ in the transformed relative variables be an isotropic oscillator and by vanishing of the mixed centroid--relative brackets. The complete scalar coefficients appearing after this transformation are given in Sec.~2.3 of the main paper (scalar exchange). The generator is not required in deriving the spectral coefficients once the oscillator frame is fixed.

\begingroup
\setstretch{1.15}
\setlength{\jot}{1pt}
\setlength{\abovedisplayskip}{7pt plus 2pt minus 2pt}
\setlength{\belowdisplayskip}{7pt plus 2pt minus 2pt}
\setlength{\abovedisplayshortskip}{3pt plus 2pt}
\setlength{\belowdisplayshortskip}{5pt plus 2pt minus 1pt}
\subsection{Constituent energy and node of inertia entering the canonical transformation}

The invariant-mass formulas above and the Lie generator require the charges in the original constituent given in the paper, \emph{Post-Newtonian theory in de Sitter and anti-de Sitter spacetimes} (\href{https://arxiv.org/abs/2610.20589}{arXiv:2610.20589}, Eq.~(2.23) and Appendix~G). For convenience we collect the energy and node of inertia in the same notation as the invariant-mass recursion. Write $\vec r_{12}=\vec r_1-\vec r_2$, $r_{12}=|\vec r_{12}|$, $\vec r_{\rm av}=(\vec r_1+\vec r_2)/2$ and $\hat n_{12}=\vec r_{12}/r_{12}$. All expressions in this subsection are in the original constituent coordinates.
\begin{equation}\begin{split}
\vec r_{12}&=\vec r_1-\vec r_2,\qquad r_{12}=|\vec r_{12}|,
\qquad \hat n_{12}=\vec r_{12}/r_{12},\\
\vec r_{\rm av}&=\tfrac12(\vec r_1+\vec r_2),
\qquad [r_a^i,p_b^j]_{\rm PB}=\delta_{ab}\delta^{ij}.
\end{split}\label{eq:LWscalar:constituentChart}\end{equation}
The rotation charge is independent of the scalar interaction:
\begin{equation}\label{eq:LWscalar:kinematicCharges}
\mathbb J^{ij}=\sum_{a=1}^2(r_a^ip_a^j-r_a^jp_a^i).
\end{equation}
The energy starts with
\begin{equation}\begin{split}
\mathbb H&=Mc^2+\mathbb H_0+\frac{\mathbb H_1}{c^2}+\frac{\mathbb H_2}{c^4}+O(c^{-6}),\\
\mathbb H_0&=\sum_{a=1}^2\left(\frac{p_a^2}{2m_a}
+\frac{m_a\omA^2r_a^2}{2}\right)
-\frac{g}{r_{12}^{2 \DeltaZero}}.
\end{split}\label{eq:LWscalar:energy0}\end{equation}
The first correction may be written without introducing any
intermediate interaction-parameter basis:
\begin{equation}\begin{split}
\mathbb H_1={}&-\sum_{a=1}^2\frac{p_a^4}{8m_a^3}
+\omA^2\sum_{a=1}^2
\left[\frac{p_a^2r_a^2}{4m_a}
+\frac{(\vec p_a\cdot\vec r_a)^2}{2m_a}\right]
-\frac{\omA^4}{8}\sum_{a=1}^2m_ar_a^4\\
&+\frac{g}{2r_{12}^{2 \DeltaZero}}\Bigg[
\left(\frac{\vec p_1}{m_1}-\frac{\vec p_2}{m_2}\right)^2
+\frac{\vec p_1\cdot\vec p_2}{m_1m_2}
+(2 \DeltaZero)\frac{(\hat n_{12}\cdot\vec p_1)
(\hat n_{12}\cdot\vec p_2)}{m_1m_2}\Bigg]\\
&-\frac{g\omA^2}{2r_{12}^{2 \DeltaZero}}
\Bigg[ r_{\rm av}^2+(2 \DeltaZero)(\hat n_{12}\cdot\vec r_{\rm av})^2
+\left(\frac14-\frac{\mu_\phi^2}{2\DeltaZero-2}\right)r_{12}^2\Bigg].
\end{split}\label{eq:LWscalar:energy1}\end{equation}
At second PN order we separate the powers of the coupling and curvature explicitly. In $\mathbb H^{(2,\alpha_2,\alpha_3)}$, the first entry denotes the PN order, the second the power of $g$ and the third the power of $\omA^2$. The coefficient of $c^{-4}$ in the energy is therefore
\begin{equation}\begin{split}
\mathbb H_2={}&\sum_{\alpha_3=0}^{3}\omA^{2\alpha_3}\mathbb H^{(2,0,\alpha_3)}
+g\sum_{\alpha_3=0}^{2}\omA^{2\alpha_3}\mathbb H^{(2,1,\alpha_3)}\\
&+g^2\sum_{\alpha_3=0}^{1}\omA^{2\alpha_3}\mathbb H^{(2,2,\alpha_3)}+g^3\mathbb H^{(2,3,0)}.
\end{split}\end{equation}
The explicit source terms are
\begin{subequations}\label{eq:LWsource:legacy:2PN-H}
\begin{equation}\begin{split}
\label{eq:LWsource:H-base:source-06}
\mathbb{H}^{(2,0,0)}
=&\frac{1}{16}\left(\frac{p_1^6}{m_1^5}+\frac{p_2^6}{m_2^5}\right),
\\
\mathbb{H}^{(2,0,1)}
=&-\left[
\frac{p_1^4}{16m_1^3}r_1^2
+\frac{p_1^2}{4m_1^3}(\vec{p}_1\cdot\vec{r}_1)^2
+\frac{p_2^4}{16m_2^3}r_2^2
+\frac{p_2^2}{4m_2^3}(\vec{p}_2\cdot\vec{r}_2)^2
\right],
\\
\mathbb{H}^{(2,0,2)}
=&-\frac{p_1^2}{16m_1}r_1^4
+\frac{r_1^2}{4m_1}(\vec{p}_1\cdot\vec{r}_1)^2
-\frac{p_2^2}{16m_2}r_2^4
+\frac{r_2^2}{4m_2}(\vec{p}_2\cdot\vec{r}_2)^2,
\\
\mathbb{H}^{(2,0,3)}
=&\frac{1}{16}\left(m_1r_1^6+m_2r_2^6\right).
\end{split}\end{equation}

\begin{equation}\begin{split}
\label{eq:LWsource:H:210-full}
\mathbb H^{(2,1,0)}=\frac{1}{8r_{12}^{2 \DeltaZero}}\Bigg[\,
&-3\left(\frac{p_1^4}{m_1^4}+\frac{p_2^4}{m_2^4}
        +\frac{p_1^2p_2^2}{m_1^2m_2^2}\right)
-2\frac{(\vec p_1\cdot\vec p_2)^2}{m_1^2m_2^2}\\
&+4\left(\frac{p_1^2}{m_1^2}+\frac{p_2^2}{m_2^2}\right)
       \frac{\vec p_1\cdot\vec p_2}{m_1m_2}
-(2\DeltaZero+2)(2 \DeltaZero)\frac{(\hat n_{12}\cdot\vec p_1)^2(\hat n_{12}\cdot\vec p_2)^2}{m_1^2m_2^2}\\
&+(2 \DeltaZero)\left[\frac{p_1^2(\hat n_{12}\cdot\vec p_2)^2
                 +p_2^2(\hat n_{12}\cdot\vec p_1)^2}{m_1^2m_2^2}\right]\\
&-8\DeltaZero\left(\frac{p_1^2}{m_1^2}+\frac{p_2^2}{m_2^2}\right)
       \frac{(\hat n_{12}\cdot\vec p_1)(\hat n_{12}\cdot\vec p_2)}{m_1m_2}\\
&+8\DeltaZero\frac{(\vec p_1\cdot\vec p_2)
              (\hat n_{12}\cdot\vec p_1)(\hat n_{12}\cdot\vec p_2)}{m_1^2m_2^2}\Bigg].
\end{split}\end{equation}

\begingroup\small\begin{equation}\begin{split}
\label{eq:LWsource:H:211-full}
\mathbb H^{(2,1,1)}=\frac{1}{4r_{12}^{2 \DeltaZero}}\Bigg\{&
r_{\rm av}^2\left[
\frac{p_1^2}{m_1^2}+\frac{p_2^2}{m_2^2}
-\frac{\vec p_1\cdot\vec p_2}{m_1m_2}
+(2 \DeltaZero)\frac{(\hat n_{12}\cdot\vec p_1)(\hat n_{12}\cdot\vec p_2)}{m_1m_2}
\right]\\
&+(2 \DeltaZero)(\hat n_{12}\cdot\vec r_{\rm av})^2\left[
\frac{p_1^2}{m_1^2}+\frac{p_2^2}{m_2^2}
-\frac{\vec p_1\cdot\vec p_2}{m_1m_2}
+(2\DeltaZero+2)\frac{(\hat n_{12}\cdot\vec p_1)(\hat n_{12}\cdot\vec p_2)}{m_1m_2}
\right]\\
&+2\left[\frac{(\vec p_1\cdot\vec r_{\rm av})^2}{m_1^2}
       +\frac{(\vec p_2\cdot\vec r_{\rm av})^2}{m_2^2}
       -\frac{(\vec p_1\cdot\vec r_{\rm av})(\vec p_2\cdot\vec r_{\rm av})}{m_1m_2}\right]
\Bigg\}\\
&+\frac{1}{4r_{12}^{2 \DeltaZero}}\Bigg[
2\left(\frac{(\vec p_1\cdot\vec r_{\rm av})(\vec p_1\cdot\vec r_{12})}{m_1^2}
       -\frac{(\vec p_2\cdot\vec r_{\rm av})(\vec p_2\cdot\vec r_{12})}{m_2^2}\right)\\
&\qquad +(2 \left(\DeltaZero - 1\right))\frac{(\vec p_1\cdot\vec r_{\rm av})(\vec p_2\cdot\vec r_{12})
                    -(\vec p_2\cdot\vec r_{\rm av})(\vec p_1\cdot\vec r_{12})}{m_1m_2}
\Bigg]\\
&-\frac{1}{32r_{12}^{2 \DeltaZero}}\Bigg[\left(-\frac{3}{2}+\frac{2\mu_\phi^2}{2(\DeltaZero-1)}\right)
r_{12}^2\left(\frac{\vec p_1}{m_1}+\frac{\vec p_2}{m_2}\right)^2\\
&\qquad+\left(4-3(\DeltaZero+1)+2\mu_\phi^2\right)
\left[\vec r_{12}\cdot\left(\frac{\vec p_1}{m_1}+\frac{\vec p_2}{m_2}\right)\right]^2\\
&\qquad+\left(-\frac{1}{2}+\frac{6\mu_\phi^2}{2(\DeltaZero-1)}\right)
r_{12}^2\left(\frac{\vec p_1}{m_1}-\frac{\vec p_2}{m_2}\right)^2\\
&\qquad+\left(3(\DeltaZero+1)-8-2\mu_\phi^2\right)
\left[\vec r_{12}\cdot\left(\frac{\vec p_1}{m_1}-\frac{\vec p_2}{m_2}\right)\right]^2\Bigg].
\end{split}\end{equation}\endgroup

\begin{equation}\begin{split}
\label{eq:LWsource:H:212-full}
\mathbb H^{(2,1,2)}=\frac{1}{8r_{12}^{2 \DeltaZero}}\Bigg[&
r_{\rm av}^4-(2\DeltaZero+2)(2 \DeltaZero)(\hat n_{12}\cdot\vec r_{\rm av})^4
+4\DeltaZero r_{\rm av}^2(\hat n_{12}\cdot\vec r_{\rm av})^2\\
&+\left((\DeltaZero+1)+2\mu_\phi^2\right)
     r_{12}^2(\hat n_{12}\cdot\vec r_{\rm av})^2
+\left(\frac{1}{2}+\frac{2\mu_\phi^2}{2(\DeltaZero-1)}\right)r_{\rm av}^2r_{12}^2\\
&+\left(\frac{5}{16}+\frac{\mu_\phi^2-1}{2(2 \left(\DeltaZero - 2\right))}
-\frac{\mu_\phi^2(\mu_\phi^2-1)}{(2 \left(\DeltaZero - 1\right))(2 \left(\DeltaZero - 2\right))}\right)r_{12}^4\Bigg].
\end{split}\end{equation}

\end{subequations}

The $g^2p^2$ sector is particularly simple after the LW scalar
specialization. Terms symmetric and antisymmetric in the constituent
masses can be grouped without introducing auxiliary coefficients.

\begin{subequations}\label{eq:LWsource:legacy:2PN-H-higherG}
\begin{equation}\begin{split}
\label{eq:LWsource:H-base:source-11}
\mathbb H^{(2,2,0)}=\frac{1}{8r_{12}^{4\DeltaZero}}\Bigg\{&
\left(\frac{1}{m_1}+\frac{1}{m_2}\right)\Bigg[
\frac{6\DeltaZero-5}{2(\DeltaZero-1)}\left(\frac{\vec p_1}{m_1}-\frac{\vec p_2}{m_2}\right)^2\\
&+\frac{(2 \DeltaZero)^2(2 \DeltaZero - 3)}{2(\DeltaZero-1)}
\left[\hat n_{12}\cdot\left(\frac{\vec p_1}{m_1}-\frac{\vec p_2}{m_2}\right)\right]^2
+(2 \DeltaZero + 1)\frac{\vec p_1\cdot\vec p_2}{m_1m_2}\Bigg]\\
&+\left(\frac{1}{m_1}-\frac{1}{m_2}\right)\Bigg[
\frac{(2\DeltaZero-3)}{2(\DeltaZero-1)}\left(\frac{p_1^2}{m_1^2}-\frac{p_2^2}{m_2^2}\right)\\
&\qquad-\frac{(2 \DeltaZero)^2(2 \DeltaZero - 3)}{2(\DeltaZero-1)}
\left(\frac{(\hat n_{12}\cdot\vec p_1)^2}{m_1^2}
     -\frac{(\hat n_{12}\cdot\vec p_2)^2}{m_2^2}\right)\Bigg]\Bigg\}.
\end{split}\end{equation}
\begin{equation}\begin{split}
\label{eq:LWsource:H-base:source-12}
\mathbb H^{(2,2,1)}=\frac{(2 \DeltaZero)(2 \DeltaZero - 3)}{16(2 \left(\DeltaZero - 1\right))r_{12}^{4\DeltaZero}}\Bigg[&
r_{12}^2\left(\frac{1}{m_1}+\frac{1}{m_2}\right)\\
&-2(\vec r_{12}\cdot\vec r_{\rm av})
\left(\frac{1}{m_1}-\frac{1}{m_2}\right)\Bigg].
\end{split}\end{equation}
\begin{equation}
\label{eq:LWsource:H-base:source-13}
\mathbb H^{(2,3,0)}=\frac{(2 \DeltaZero)^2(2 \DeltaZero - 3)}{8(2 \left(\DeltaZero - 1\right))m_1m_2r_{12}^{6\DeltaZero}}.
\end{equation}
\end{subequations}

The other symmetry charge needed in the invariant-mass recursion is the node of inertia $\vec{\mathbb G}$. In the original  coordinates, the complex charge is obtained from the node of inertia and the AdS momentum by
\begin{equation}\begin{split}
\vec{\mathbb A}&=\vec{\mathbb G}+\frac{\compi}{\omA}\vec{\mathbb P},\qquad
\vec{\widetilde{\mathbb A}}=\vec{\mathbb G}-\frac{\compi}{\omA}\vec{\mathbb P},\\
\vec{\mathbb P}&=\sum_{a=1}^2\sqrt{1+\frac{\omA^2r_a^2}{c^2}}\,\vec p_a.
\end{split}\label{eq:LWscalar:constituentComplexCharge}\end{equation}
The momentum requires no interaction-dependent corrections through 2PN. We collect the PN expansion of the node of inertia from Appendix~G of the above mentioned paper, using the same grading in PN order, coupling and curvature as for the energy above:
\begin{equation}\begin{split}
\vec{\mathbb G}={}&\vec{\mathbb G}^{(0,0,0)}
+\frac{1}{c^2}\left[\vec{\mathbb G}^{(1,0,0)}+g\vec{\mathbb G}^{(1,1,0)}\right]\\
&+\frac{1}{c^4}\Big[\vec{\mathbb G}^{(2,0,0)}+\omA^2\vec{\mathbb G}^{(2,0,1)}
+g\vec{\mathbb G}^{(2,1,0)}\\
&\qquad+g\omA^2\vec{\mathbb G}^{(2,1,1)}+g^2\vec{\mathbb G}^{(2,2,0)}\Big]+O(c^{-6}).
\end{split}\label{eq:LWscalar:nodeExpansion}\end{equation}
At Newtonian order the node of inertia is the mass-weighted sum of the constituent positions. The 1PN correction has the same functional form as in flat space, with no explicit curvature dependence:
\begin{equation}\begin{split}
\vec{\mathbb G}^{(0,0,0)}&=m_1\vec r_1+m_2\vec r_2,\\
\vec{\mathbb G}^{(1,0,0)}&=\frac{p_1^2}{2m_1}\vec r_1+\frac{p_2^2}{2m_2}\vec r_2,\\
\vec{\mathbb G}^{(1,1,0)}&=-\frac{\vec r_{\rm av}}{r_{12}^{2\DeltaZero}}.
\end{split}\label{eq:LWscalar:node01}\end{equation}
Explicit curvature dependence first enters at 2PN. The free-particle contributions are
\begin{equation}\begin{split}
\vec{\mathbb G}^{(2,0,0)}&=-\frac{1}{8}\left(\frac{p_1^4}{m_1^3}\vec r_1
+\frac{p_2^4}{m_2^3}\vec r_2\right),\\
\vec{\mathbb G}^{(2,0,1)}&=\frac{1}{2}\left[
\frac{(\vec p_1\cdot\vec r_1)^2}{m_1}\vec r_1
+\frac{(\vec p_2\cdot\vec r_2)^2}{m_2}\vec r_2\right].
\end{split}\label{eq:LWscalar:node2free}\end{equation}
The single-exchange contributions are
\begin{equation}\begin{split}
\vec{\mathbb G}^{(2,1,0)}={}&\frac{1}{4r_{12}^{2\DeltaZero}}\left[
\frac{\vec r_{12}\cdot\vec p_1}{m_1m_2}\vec p_2
-\frac{\vec r_{12}\cdot\vec p_2}{m_1m_2}\vec p_1\right]\\
&+\frac{\vec r_{\rm av}}{2r_{12}^{2\DeltaZero}}\Bigg[
\left(\frac{\vec p_1}{m_1}-\frac{\vec p_2}{m_2}\right)^2
+\frac{\vec p_1\cdot\vec p_2}{m_1m_2}\\
&\qquad+(2\DeltaZero)\frac{(\hat n_{12}\cdot\vec p_1)(\hat n_{12}\cdot\vec p_2)}{m_1m_2}\Bigg],\\[3pt]
\vec{\mathbb G}^{(2,1,1)}={}&-\frac{1}{2r_{12}^{2\DeltaZero}}\left[
(2\DeltaZero)(\hat n_{12}\cdot\vec r_{\rm av})^2
-\frac{\mu_\phi^2}{2(\DeltaZero-1)}r_{12}^2\right]\vec r_{\rm av}.
\end{split}\label{eq:LWscalar:node2single}\end{equation}
Finally, the double-exchange contribution is
\begin{equation}
\vec{\mathbb G}^{(2,2,0)}=-\frac{(2\DeltaZero-3)(2\DeltaZero)}{16(\DeltaZero-1)}
\left(\frac{1}{m_1}-\frac{1}{m_2}\right)
\frac{\vec r_{12}}{r_{12}^{4\DeltaZero}}.
\label{eq:LWscalar:node2double}\end{equation}
All other coefficients up to 2PN are zero.
\par
\endgroup


\begin{center}
{\Large\bfseries Supplementary Note 2: Radial action and Delaunay Hamiltonian through triple exchange}\\[1ex]
{\large A bulk Hamiltonian approach to the analytic conformal bootstrap}\\[1ex]
R. Loganayagam and Avi Wadhwa
\end{center}

Throughout, $D$ is the boundary spacetime dimension and also the number of bulk spatial dimensions. We use $\DeltaZero=(D-2)/2$ for the engineering dimension of a free scalar in $D$ dimensions. We retain the speed of light $c$ and reduced Planck constant $\hbar$ explicitly. PN denotes post-Newtonian order; N denotes Newtonian order.

\vspace{1em}
\section{Radial action and Delaunay Hamiltonian through triple exchange}\label{supp:02_nonlinear_eccentric_energies}\label{app:actions}

An effective Hamiltonian specifies a family of bound orbits. The radial action keeps this family together as the eccentricity varies, and its perturbative inversion turns the interaction coefficients into an energy $E(I_r,J)$. Beyond single exchange, this energy receives both direct contributions from higher powers of the potential and the accumulated response to lower-order forces. The formulas below retain these effects through 2PN and cubic interaction order at finite eccentricity. In the quantum oscillator calculation the same iteration appears as sums over intermediate radial states. The energies below refer to the local oscillator Hamiltonian; the regular response must be included separately where it contributes.

\subsection{Radial action}

The Wilson coefficients $\mathscr C_{\alpha_1\alpha_2\alpha_3}$ are those of the relative Hamiltonian in Eq.~(1.4) of the main paper; their indices label PN order, exchange order and curvature grade. We use the reduced mass $\mu_m=m_1m_2/(m_1+m_2)$ of the constituent masses $m_1,m_2$, AdS frequency $\omA=c/L$ ($L$ is the AdS radius) and Newtonian potential $-g/r^{2 \DeltaZero}$ in $D$ spatial dimensions. The radial shell depends on the internal excitation energy $E$ (excluding the rest energy) and the conserved angular action $J$; its allowed cycle defines the radial action $I_r=(2\pi)^{-1}\oint p_r\,dr$, where $p_r$ is the radial momentum. We write $\delta I_{r,g^b}$ for the term of order $g^b$ in this action, including its power of $g$. The parameter $e$ is the eccentricity of the corresponding free oscillator ellipse: at fixed $E,J$ it satisfies $e^2=1-(\omA J/E)^2$. In the action calculation $E$ is held fixed; only after reversion at fixed $I_r,J$ does the free energy become $E_0=\omA(2I_r+J)$. Throughout this section, $C_{q}^{(\lambda)}$ denotes the Gegenbauer function $C_{q}^{(\lambda)}((1-e^2)^{-1/2})$: we suppress this common argument in the long expressions below. 

The eccentric Gegenbauer tables are to be used with the dimension-dependent prescription in Sec.~2.2 of the main paper: in $D=2,4,6$ the full expressions must be continued and renormalized before taking the dimensional limit, and in $D=3,5$ the additional radiative corrections must be accounted for. The tables give the generic-dimensional local oscillator contribution; a complete nonlinear radiative calculation has not been carried out here. On the free orbit the average of $r^{2q}$ is $(J/(\mu_m\omA))^q P_q(E/(\omA J))$, where $P_q$ is the Legendre function. The higher inverse powers of radial momentum in the contour expansion are obtained by differentiating with respect to $E$ at fixed $J$, before substituting the numerator on the free shell. The identities $P_q=P_{-q-1}$, $P_q'=C_{q-1}^{(3/2)}$ and $P_q''=3C_{q-2}^{(5/2)}$, where primes differentiate the common function argument, extend to general degree at argument greater than one. These identities allow the radial-action expressions to be evaluated at noninteger dimension as well. If individual terms become singular at an exceptional dimension, it is useful to revert the combined action before taking the dimensional limit. The action integral is an expansion at fixed energy and angular action. Its higher-order terms are interpreted with the radial contour prescription of Sec.~3.2 of the main paper (radial action perturbation theory).

The radial shell is first expanded at fixed $(E,J)$, and the resulting action is reverted to obtain the spectrum at fixed $(I_r,J)$ using the action--energy reversion in Eqs.~\eqref{eq:classical:reversion} and~\eqref{supp:eq-reversion3} below. Its coefficients are universal polynomials in the oscillator interactions $\mathscr C_{\alpha_1\alpha_2\alpha_3}$. Thus the lengthy eccentricity dependence is generated by the same small set of constants that controls the circular energy. 

Because the interaction basis contains only powers of $p^2$, the first step is algebraic. The free energy shell reads $p^2(E,r)=2\mu_mE-\mu_m^2\omA^2r^2$; the PN interaction modifies this expression order by order in $g$ and $1/c^2$, without requiring an explicit perturbed trajectory. Subtracting the centrifugal term $J^2/r^2$ then gives the radial shell. With $p^2(E,r)$ understood as the free-shell value inside perturbative coefficients, the result through 2PN and triple exchange is given below. The functions $\mathscr V_{n\,\mathrm{PM},\rm osc}$ are the dimensionless coefficients of the radial shell at exchange order $n$ (the post-Minkowskian or PM grade here counts powers of $g$).

\begin{equation}\begin{split}
p_{r,\rm osc}^2&={}p^2-\frac{J^2}{r^2}
 +\frac{\mu_mg}{r^{2 \DeltaZero}}\mathscr V_{1\,\mathrm{PM},\rm osc}\\
&+\frac{g^2}{c^2r^{4\DeltaZero}}\mathscr V_{2\,\mathrm{PM},\rm osc}
 +\frac{g^3}{\mu_mc^4r^{6\DeltaZero}}\mathscr V_{3\,\mathrm{PM},\rm osc}
 +O(c^{-6}),\\
\mathscr V_{n\,\mathrm{PM},\rm osc}
&=\mathscr V_{n\,\mathrm{PM},\rm osc}
 \!\left(\frac{p}{\mu_mc},\frac{\omA r}{c}\right).
\end{split}\label{app:act:oscPMshell}\end{equation}

\begin{equation}\begin{split}
\mathscr V_{1\,\mathrm{PM},\rm osc}={}&2
 -2\mathscr C_{110}\frac{p^2}{\mu_m^2c^2}
 -2\mathscr C_{111}\frac{\omA^2r^2}{c^2}\\
&-2\mathscr C_{210}\frac{p^4}{\mu_m^4c^4}
 -2\mathscr C_{211}\frac{p^2\omA^2r^2}{\mu_m^2c^4}
 -2\mathscr C_{212}\frac{\omA^4r^4}{c^4}.
\end{split}\label{app:act:oscPMV1}\end{equation}

\begin{equation}\begin{split}
\mathscr V_{2\,\mathrm{PM},\rm osc}={}&-4\mathscr C_{110}-2\mathscr C_{120}\\
&+\bigl[4{\mathscr C_{110}}^2
 -8\mathscr C_{210}-2\mathscr C_{220}\bigr]
 \frac{p^2}{\mu_m^2c^2}\\
&+\bigl[4\mathscr C_{110}\mathscr C_{111}
 -4\mathscr C_{211}-2\mathscr C_{221}\bigr]
 \frac{\omA^2r^2}{c^2}.
\end{split}\label{app:act:oscPMV2}\end{equation}

\begin{equation}\label{app:act:oscPMV3}
\mathscr V_{3\,\mathrm{PM},\rm osc}=8{\mathscr C_{110}}^2+4\mathscr C_{110}\mathscr C_{120}-8\mathscr C_{210}-4\mathscr C_{220}-2\mathscr C_{230}.
\end{equation}

The first expression is linear in the single-exchange coefficients $\mathscr C_{11\alpha_3},\mathscr C_{21\alpha_3}$. The second and third also contain products of lower-order coefficients. These products arise solely from solving the energy shell, before the radial action is integrated. They provide a simple way to see why a nonlinear spectral response is present even when no new higher-exchange potential has been added by hand.

Using the radial-action method of \S\S~3.2 and~3.3 of the main paper, the radial contour converts the perturbed energy shell into an invariant action. Writing $p_r=\sqrt{p_{r,0}^2+\delta p_r^2}$, with $p_{r,0}$ the free radial momentum, the square root is expanded at fixed $E$ and $J$ while the contour surrounds the two free turning points. The resulting integrands are powers of $r$ divided by powers of the free square root. 

The free action and the eccentricity are
\begin{equation}\label{app:act:ecc}
I_r^{(0)}=\frac{E}{2\omA}-\frac J2,\qquad
E_0=\omA(2I_r+J),\qquad e^2=1-\frac{J^2}{(2I_r+J)^2}.
\end{equation}
The combination $2I_r+J$ fixes the free energy, while $e^2$ measures the departure from circular motion at fixed angular action. These two relations make the radial action a natural bridge to the CFT spectrum. In the semiclassical CFT limit, $I_r$ is quantized in units of $\hbar$ and its dependence becomes the dependence on radial primary number $n$.

At first order in exchange, write the $g$-linear part of the radial shell as $\delta p_r^2$. Differentiating the square root gives a single inverse factor of the free radial momentum, and the result is
\begin{equation}\label{app:act:first}
\delta I_r^{(1)}(E,J)=\frac1{4\pi}\oint\frac{\delta p_r^2}{p_{r,0}}\,dr,
\qquad\delta E^{(1)}=-2\omA\delta I_r^{(1)}(E_0,J).
\end{equation}

The factor $-2\omA$ follows directly from the derivative of the free action, $\partial_E I_r^{(0)}=1/(2\omA)$. Since the unperturbed action and angular momentum are fixed in the spectral problem, an increase of the action at fixed energy must be compensated by the displayed energy shift. This simple relation is the starting point for all single-exchange orbital corrections.

For eccentric orbits the interaction changes the entire radial trajectory. The radial action allows us to compute the corresponding energy shifts without finding the change in the trajectory explicitly. There are iterations at several stages of the calculation. First, the solution of the energy shell for $p_r^2$ itself involves products of coefficients of the lower-order Hamiltonian. Secondly, expanding the square root of the radial shell at order $g^2$ gives a contribution involving the square of the $g$-linear radial shell, in addition to the term involving the $g^2$ radial shell. At order $g^3$ there are also terms involving the product of the first- and second-order radial shells and the cube of the first-order shell. To exhibit these contributions, let $p_r^2=p_{r,0}^2+\delta(p_r^2)^{(1)}+\delta(p_r^2)^{(2)}+\delta(p_r^2)^{(3)}+O(g^4)$, where the superscript counts powers of $g$ at fixed $E,J$. Expanding the square root gives
\begin{equation}
\begin{split}
p_r={}&p_{r,0}+\frac{\delta(p_r^2)^{(1)}}{2p_{r,0}}
+\left(\frac{\delta(p_r^2)^{(2)}}{2p_{r,0}}-\frac{[\delta(p_r^2)^{(1)}]^2}{8p_{r,0}^3}\right)\\
&+\left(\frac{\delta(p_r^2)^{(3)}}{2p_{r,0}}-\frac{\delta(p_r^2)^{(1)}\delta(p_r^2)^{(2)}}{4p_{r,0}^3}
+\frac{[\delta(p_r^2)^{(1)}]^3}{16p_{r,0}^5}\right)+O(g^4).
\end{split}
\end{equation}
Each group of terms is integrated over the free radial contour with the factor $1/(2\pi)$ in Eq.~(3.1) of the main paper.

\begingroup
\setlength{\jot}{2pt}
\setlength{\abovedisplayskip}{8pt plus 2pt minus 2pt}
\setlength{\belowdisplayskip}{8pt plus 2pt minus 2pt}
\setlength{\abovedisplayshortskip}{5pt plus 2pt minus 2pt}
\setlength{\belowdisplayshortskip}{5pt plus 2pt minus 2pt}
\begin{equation}\begin{split}
\delta I_{r,g}={}&\frac{g}{2\omA}
\left(\frac{J}{\mu_m\omA}\right)^{-\DeltaZero}
\biggl\{C_{\DeltaZero-1}^{(1/2)}\\
&-\frac{\omA J}{\mu_mc^2}\biggl[
2\tfrac{E}{\omA J}\mathscr C_{110}C_{\DeltaZero-1}^{(1/2)}
+(\mathscr C_{111}-\mathscr C_{110})C_{\DeltaZero-2}^{(1/2)}\biggr]\\
&-\left(\frac{\omA J}{\mu_mc^2}\right)^2\biggl[
4\bigl(\tfrac{E}{\omA J}\bigr)^2\mathscr C_{210}C_{\DeltaZero-1}^{(1/2)}
+2\tfrac{E}{\omA J}(\mathscr C_{211}-2\mathscr C_{210})C_{\DeltaZero-2}^{(1/2)}\\
&\qquad+(\mathscr C_{210}-\mathscr C_{211}+\mathscr C_{212})C_{\DeltaZero-3}^{(1/2)}\biggr]\biggr\}
+O(gc^{-6}).
\end{split}\label{supp:eq-oscActionG1Gegenbauer}\end{equation}
\begin{equation}\begin{split}
\delta I_{r,g^2}={}&\frac{g^2}{4\omA^2J}
\left(\frac{J}{\mu_m\omA}\right)^{-2\DeltaZero}
\biggl\{C_{2\DeltaZero-2}^{(3/2)}\\
&-2\frac{\omA J}{\mu_mc^2}\biggl[
2\tfrac{E}{\omA J}\mathscr C_{110}C_{2\DeltaZero-2}^{(3/2)}
+(2\mathscr C_{110}+\mathscr C_{120})C_{2\DeltaZero-1}^{(1/2)}\\
&\qquad+(\mathscr C_{111}-\mathscr C_{110})C_{2\DeltaZero-3}^{(3/2)}\biggr]\\
&+\left(\frac{\omA J}{\mu_mc^2}\right)^2\biggl[
4\bigl(\tfrac{E}{\omA J}\bigr)^2(\mathscr C_{110}^2-2\mathscr C_{210})C_{2\DeltaZero-2}^{(3/2)}\\
&\quad+4\tfrac{E}{\omA J}\biggl[
(2\mathscr C_{110}^2-4\mathscr C_{210}-\mathscr C_{220})C_{2\DeltaZero-1}^{(1/2)}\\
&\qquad+(\mathscr C_{110}(\mathscr C_{111}-\mathscr C_{110})
+2\mathscr C_{210}-\mathscr C_{211})C_{2\DeltaZero-3}^{(3/2)}\biggr]\\
&\quad+2\bigl[2\mathscr C_{110}(\mathscr C_{111}-\mathscr C_{110})
+4\mathscr C_{210}-2\mathscr C_{211}
+\mathscr C_{220}-\mathscr C_{221}\bigr]C_{2\DeltaZero-2}^{(1/2)}\\
&\quad+\bigl[(\mathscr C_{111}-\mathscr C_{110})^2
-2(\mathscr C_{210}-\mathscr C_{211}+\mathscr C_{212})\bigr]C_{2\DeltaZero-4}^{(3/2)}\biggr]\biggr\}
+O(g^2c^{-6}).
\end{split}\label{supp:eq-oscActionG2Gegenbauer}\end{equation}
\begin{equation}\begin{split}
\left.\delta I_{r,g^3}\right|_{\mathrm{N}}
={}&\frac{g^3}{4\omA^3J^2}
\left(\frac{J}{\mu_m\omA}\right)^{-3\DeltaZero}
C_{3\DeltaZero-3}^{(5/2)}.
\end{split}\label{supp:eq-oscActionG3Gegenbauer0PN}\end{equation}
\begin{equation}\begin{split}
\left.\delta I_{r,g^3}\right|_{1\mathrm{PN}}
={}&-\frac{g^3}{4\mu_mc^2\omA^2J}
\left(\frac{J}{\mu_m\omA}\right)^{-3\DeltaZero}\biggl[
6\tfrac{E}{\omA J}\mathscr C_{110}C_{3\DeltaZero-3}^{(5/2)}\\
&\quad+2(2\mathscr C_{110}+\mathscr C_{120})C_{3\DeltaZero-2}^{(3/2)}
+3(\mathscr C_{111}-\mathscr C_{110})C_{3\DeltaZero-4}^{(5/2)}\biggr].
\end{split}\label{supp:eq-oscActionG3Gegenbauer1PN}\end{equation}
\begin{equation}\begin{split}
\left.\delta I_{r,g^3}\right|_{2\mathrm{PN}}
={}&\frac{g^3}{4\mu_m^2c^4\omA}
\left(\frac{J}{\mu_m\omA}\right)^{-3\DeltaZero}\biggl[
12\bigl(\tfrac{E}{\omA J}\bigr)^2(\mathscr C_{110}^2-\mathscr C_{210})C_{3\DeltaZero-3}^{(5/2)}\\
&\quad+2\tfrac{E}{\omA J}\biggl[
2\bigl(\mathscr C_{110}(4\mathscr C_{110}+\mathscr C_{120})-4\mathscr C_{210}-\mathscr C_{220}\bigr)C_{3\DeltaZero-2}^{(3/2)}\\
&\qquad+3\bigl(2\mathscr C_{110}(\mathscr C_{111}-\mathscr C_{110})
+2\mathscr C_{210}-\mathscr C_{211}\bigr)C_{3\DeltaZero-4}^{(5/2)}\biggr]\\
&\quad+2\bigl[2\mathscr C_{110}(2\mathscr C_{110}+\mathscr C_{120})
-4\mathscr C_{210}-2\mathscr C_{220}-\mathscr C_{230}\bigr]C_{3\DeltaZero-1}^{(1/2)}\\
&\quad+2\bigl[(\mathscr C_{111}-\mathscr C_{110})(4\mathscr C_{110}+\mathscr C_{120})
+4\mathscr C_{210}-2\mathscr C_{211}
+\mathscr C_{220}-\mathscr C_{221}\bigr]C_{3\DeltaZero-3}^{(3/2)}\\
&\quad+3\bigl[(\mathscr C_{111}-\mathscr C_{110})^2
-\mathscr C_{210}+\mathscr C_{211}-\mathscr C_{212}\bigr]C_{3\DeltaZero-5}^{(5/2)}\biggr].
\end{split}\label{supp:eq-oscActionG3Gegenbauer2PN}\end{equation}
\endgroup

\subsection{Delaunay Hamiltonian}

It remains to invert the relation between energy and action. To see how further nonlinear terms arise in this step, let us write the radial action as the sum of its free value and its successive corrections $\delta I_r^{(1)}(E,J)+\delta I_r^{(2)}(E,J)+\delta I_r^{(3)}(E,J)$, with the superscript denoting the power of $g$. The energy is to be expanded about the free energy $E_0=\omA(2I_r+J)$ at fixed actions. Since the derivative of the free action with respect to energy is $1/(2\omA)$, the condition that the radial action remain fixed determines the first-order correction directly in terms of $\delta I_r^{(1)}(E_0,J)$. At the next order we must also take into account the change in the argument of $\delta I_r^{(1)}$ due to this first-order correction to the energy. Expanding in this manner gives

\begin{equation}\label{eq:classical:reversion}
\begin{split}
\delta E^{(1)}&=-2\omA\,\delta I_r^{(1)}(E_0,J),\\
\delta E^{(2)}&=-2\omA\left[\delta I_r^{(2)}-2\omA\delta I_r^{(1)}\partial_E\delta I_r^{(1)}\right]_{E_0,J}.
\end{split}
\end{equation}

At cubic order one similarly encounters the variation of the second-order action by the first-order energy shift, the variation of the first-order action by the second-order energy shift and its second derivative with respect to energy. In particular, the third-order result can be written in terms of the lower-order energy shifts as
\begin{equation}\label{supp:eq-reversion3}
\begin{split}
\delta E^{(3)}=-2\omA\bigg[&\delta I_r^{(3)}
+\delta E^{(1)}\partial_E\delta I_r^{(2)}
+\delta E^{(2)}\partial_E\delta I_r^{(1)}\\
&+\frac12(\delta E^{(1)})^2\partial_E^2\delta I_r^{(1)}\bigg]_{E_0,J}.
\end{split}
\end{equation}
The free action is linear in $E$, so that no higher derivatives of the free action are needed in this reversion. We use these relations to obtain the energies through cubic order in the interaction.

The local single-exchange eccentric spectrum is most simply expressed using the free radial averages in Eq.~(3.21) of the main paper. Substituting the free momentum shell into the Hamiltonian gives
\begin{equation}\label{app:act:eccentricDelaunay}
\begin{split}
H_{\rm Del}(I_r,J)={}&Mc^2+E_0-g\langle r^{- 2 \DeltaZero}\rangle_0\\
&+\frac{g}{\mu_mc^2}\biggl[2E_0\mathscr C_{110}\langle r^{- 2 \DeltaZero}\rangle_0\\
&\qquad+\mu_m\omA^2(\mathscr C_{111}-\mathscr C_{110})\langle r^{- 2 \left(\DeltaZero - 1\right)}\rangle_0\biggr]\\
&+\frac{g}{\mu_m^2c^4}\biggl[4E_0^2\mathscr C_{210}\langle r^{- 2 \DeltaZero}\rangle_0\\
&\qquad+2E_0\mu_m\omA^2(\mathscr C_{211}-2\mathscr C_{210})\langle r^{- 2 \left(\DeltaZero - 1\right)}\rangle_0\\
&\qquad+\mu_m^2\omA^4(\mathscr C_{210}-\mathscr C_{211}+\mathscr C_{212})\langle r^{- 2 \left(\DeltaZero - 2\right)}\rangle_0\biggr]\\
&+O(gc^{-6},g^2),\qquad E_0=\omA(2I_r+J).
\end{split}
\end{equation}
This is the local single-exchange result at arbitrary eccentricity; the radiative scalar energy is added as in \S~3.2 of the main paper. Here $H_{\rm Del}$ includes the rest energy, whereas $E$ in the radial shell excludes it. Setting $I_r=0$ gives the circular energy, and differentiating at fixed $J$ gives the near-circular coefficients used in the matching.

For the energy at fixed actions we use $E_0=\omA(2I_r+J)$ and $e^2=1-J^2/(2I_r+J)^2$. The mean squared free orbital radius is $(2I_r+J)/(\mu_m\omA)$. Let $\delta E^{(b)}$ be the interaction energy shift at order $g^b$, including that power of $g$. Tables~\ref{supp:tab-DelaunayG2PN0}--\ref{supp:tab-DelaunayG3PN2} give the Newtonian, 1PN and 2PN double- and triple-exchange energy shifts directly: multiply the three entries in each row, sum over the rows, and multiply by the common prefactor in the caption. At Newtonian order the Hamiltonian factor is unity, since the Newtonian coupling has been fixed. A blank first-column cell carries down the preceding Gegenbauer factor. The explicit circular limits are in Supplementary Note~3.

Apparent singularities in a single basis term at the circular endpoint cancel in the full expression.

\begin{longtable}{@{}p{.38\linewidth}p{.17\linewidth}p{.38\linewidth}@{}}
\caption{The Newtonian double-exchange energy $\left.\delta E^{(2)}\right|_{\mathrm{N}}$ is given by $-\frac{g^2}{2\omA J}\left(\frac{\mu_m\omA}{J}\right)^{2\DeltaZero}$ times the sum of the products of the three entries in each row.}\label{supp:tab-DelaunayG2PN0}\\
\toprule Eccentricity and Gegenbauer factor & \shortstack[l]{Hamiltonian\\factor} & Coefficient\\\midrule\endfirsthead
\toprule Eccentricity and Gegenbauer factor & \shortstack[l]{Hamiltonian\\factor} & Coefficient (continued)\\\midrule\endhead
$C_{2\DeltaZero-2}^{(3/2)}$ & $1$ & $1$\\[2pt]
$C_{\DeltaZero - 1}^{(1/2)}\,C_{\DeltaZero - 2}^{(3/2)}$ & $1$ & $-2$\\[2pt]
\bottomrule\end{longtable}

\begin{longtable}{@{}p{.38\linewidth}p{.17\linewidth}p{.38\linewidth}@{}}
\caption{The 1PN double-exchange energy $\left.\delta E^{(2)}\right|_{1\mathrm{PN}}$ is given by $-\frac{g^2}{2\mu_mc^2(1-e^2)}\left(\frac{\mu_m\omA}{J}\right)^{2\DeltaZero}$ times the sum of the products of the three entries in each row.}\label{supp:tab-DelaunayG2PN1}\\
\toprule Eccentricity and Gegenbauer factor & \shortstack[l]{Hamiltonian\\factor} & Coefficient\\\midrule\endfirsthead
\toprule Eccentricity and Gegenbauer factor & \shortstack[l]{Hamiltonian\\factor} & Coefficient (continued)\\\midrule\endhead
$(1-e^2)\,C_{2 \DeltaZero - 1}^{(1/2)}$ & $\mathscr C_{110}$ & $-4$\\*[2pt]
 & $\mathscr C_{120}$ & $-2$\\[2pt]
\addlinespace[3pt]
$(1-e^2)^{\frac{1}{2}}\,C_{2\DeltaZero-2}^{(3/2)}$ & $\mathscr C_{110}$ & $-4$\\[2pt]
\addlinespace[3pt]
$(1-e^2)\,C_{2 \DeltaZero - 3}^{(3/2)}$ & $\mathscr C_{110}$ & $2$\\*[2pt]
 & $\mathscr C_{111}$ & $-2$\\[2pt]
\addlinespace[3pt]
$(1-e^2)\,\bigl(C_{\DeltaZero - 1}^{(1/2)}\bigr)^2$ & $\mathscr C_{110}$ & $2 \DeltaZero + 2$\\*[2pt]
 & $\mathscr C_{111}$ & $- 2 \DeltaZero + 2$\\[2pt]
\addlinespace[3pt]
$(1-e^2)^{\frac{1}{2}}\,C_{\DeltaZero - 1}^{(1/2)}\,C_{\DeltaZero - 2}^{(3/2)}$ & $\mathscr C_{110}$ & $4$\\*[2pt]
 & $\mathscr C_{111}$ & $4$\\[2pt]
\addlinespace[3pt]
$\bigl(C_{\DeltaZero - 2}^{(3/2)}\bigr)^2$ & $\mathscr C_{110}$ & $\frac{2 e^{2}}{\DeltaZero - 1}$\\*[2pt]
 & $\mathscr C_{111}$ & $- \frac{2 e^{2}}{\DeltaZero - 1}$\\[2pt]
\bottomrule\end{longtable}

\begin{longtable}{@{}p{.38\linewidth}p{.17\linewidth}p{.38\linewidth}@{}}
\caption{The 2PN double-exchange energy $\left.\delta E^{(2)}\right|_{2\mathrm{PN}}$ is given by $-\frac{g^2\omA J}{2\mu_m^2c^4(1-e^2)^{3/2}}\left(\frac{\mu_m\omA}{J}\right)^{2\DeltaZero}$ times the sum of the products of the three entries in each row.}\label{supp:tab-DelaunayG2PN2}\\
\toprule Eccentricity and Gegenbauer factor & \shortstack[l]{Hamiltonian\\factor} & Coefficient\\\midrule\endfirsthead
\toprule Eccentricity and Gegenbauer factor & \shortstack[l]{Hamiltonian\\factor} & Coefficient (continued)\\\midrule\endhead
$(1-e^2)\,C_{2 \DeltaZero - 1}^{(1/2)}$ & ${\mathscr C_{110}}^{2}$ & $8$\\*[2pt]
 & $\mathscr C_{210}$ & $-16$\\*[2pt]
 & $\mathscr C_{220}$ & $-4$\\[2pt]
\addlinespace[3pt]
$(1-e^2)^{\frac{1}{2}}\,C_{2\DeltaZero-2}^{(3/2)}$ & ${\mathscr C_{110}}^{2}$ & $4$\\*[2pt]
 & $\mathscr C_{210}$ & $-8$\\[2pt]
\addlinespace[3pt]
$(1-e^2)^{\frac{3}{2}}\,C_{2\DeltaZero-2}^{(1/2)}$ & ${\mathscr C_{110}}^{2}$ & $-4$\\*[2pt]
 & $\mathscr C_{110} \mathscr C_{111}$ & $4$\\*[2pt]
 & $\mathscr C_{210}$ & $8$\\
\bottomrule\end{longtable}

\begin{longtable}{@{}p{.38\linewidth}p{.17\linewidth}p{.38\linewidth}@{}}
\caption{The Newtonian triple-exchange energy $\left.\delta E^{(3)}\right|_{\mathrm{N}}$ is given by $-\frac{g^3}{2\omA^2J^2}\left(\frac{\mu_m\omA}{J}\right)^{3\DeltaZero}$ times the sum of the products of the three entries in each row.}\label{supp:tab-DelaunayG3PN0}\\
\toprule Eccentricity and Gegenbauer factor & \shortstack[l]{Hamiltonian\\factor} & Coefficient\\\midrule\endfirsthead
\toprule Eccentricity and Gegenbauer factor & \shortstack[l]{Hamiltonian\\factor} & Coefficient (continued)\\\midrule\endhead
$C_{3\DeltaZero-3}^{(5/2)}$ & $1$ & $1$\\[2pt]
$C_{\DeltaZero - 1}^{(1/2)}\,C_{2\DeltaZero - 3}^{(5/2)}$ & $1$ & $-3$\\[2pt]
$C_{2\DeltaZero-2}^{(3/2)}\,C_{\DeltaZero - 2}^{(3/2)}$ & $1$ & $-1$\\[2pt]
$C_{\DeltaZero - 1}^{(1/2)}\,\bigl(C_{\DeltaZero - 2}^{(3/2)}\bigr)^2$ & $1$ & $2$\\[2pt]
$\bigl(C_{\DeltaZero - 1}^{(1/2)}\bigr)^2\,C_{\DeltaZero - 3}^{(5/2)}$ & $1$ & $3$\\[2pt]
\bottomrule\end{longtable}

\begin{longtable}{@{}p{.38\linewidth}p{.17\linewidth}p{.38\linewidth}@{}}
\caption{The 1PN triple-exchange energy $\left.\delta E^{(3)}\right|_{1\mathrm{PN}}$ is given by $-\frac{g^3}{2\mu_mc^2\omA J(1-e^2)}\left(\frac{\mu_m\omA}{J}\right)^{3\DeltaZero}$ times the sum of the products of the three entries in each row.}\label{supp:tab-DelaunayG3PN1}\\
\toprule Eccentricity and Gegenbauer factor & \shortstack[l]{Hamiltonian\\factor} & Coefficient\\\midrule\endfirsthead
\toprule Eccentricity and Gegenbauer factor & \shortstack[l]{Hamiltonian\\factor} & Coefficient (continued)\\\midrule\endhead
$(1-e^2)^{\frac{3}{2}}\,C_{3 \DeltaZero - 1}^{(1/2)}$ & $\mathscr C_{110}$ & $- \frac{3 \DeltaZero \left(3 \DeltaZero - 1\right)}{e^{2}}$\\*[2pt]
 & $\mathscr C_{111}$ & $- \frac{3 \DeltaZero \left(3 \DeltaZero - 1\right)}{e^{2}}$\\[2pt]
\addlinespace[3pt]
$(1-e^2)\,C_{3 \DeltaZero - 2}^{(3/2)}$ & $\mathscr C_{110}$ & $\frac{e^{2} \left(- 3 \DeltaZero - 2\right) + 2}{e^{2}}$\\*[2pt]
 & $\mathscr C_{111}$ & $\frac{e^{2} \left(3 \DeltaZero - 2\right) + 2}{e^{2}}$\\*[2pt]
 & $\mathscr C_{120}$ & $-2$\\[2pt]
\addlinespace[3pt]
$(1-e^2)\,C_{\DeltaZero - 1}^{(1/2)}\,C_{2\DeltaZero-2}^{(3/2)}$ & $\mathscr C_{110}$ & $\DeltaZero + 9$\\*[2pt]
 & $\mathscr C_{111}$ & $- \DeltaZero + 1$\\*[2pt]
 & $\mathscr C_{120}$ & $2$\\
\bottomrule\end{longtable}

\begin{longtable}{@{}p{.38\linewidth}p{.17\linewidth}p{.38\linewidth}@{}}
\caption{The 2PN triple-exchange energy $\left.\delta E^{(3)}\right|_{2\mathrm{PN}}$ is given by $-\frac{g^3}{2\mu_m^2c^4(1-e^2)^{3/2}}\left(\frac{\mu_m\omA}{J}\right)^{3\DeltaZero}$ times the sum of the products of the three entries in each row.}\label{supp:tab-DelaunayG3PN2}\\
\toprule Eccentricity and Gegenbauer factor & \shortstack[l]{Hamiltonian\\factor} & Coefficient\\\midrule\endfirsthead
\toprule Eccentricity and Gegenbauer factor & \shortstack[l]{Hamiltonian\\factor} & Coefficient (continued)\\\midrule\endhead
$(1-e^2)^{\frac{3}{2}}\,C_{3 \DeltaZero - 1}^{(1/2)}$ & ${\mathscr C_{110}}^{2}$ & $\frac{9 \DeltaZero^{2} - 3 \DeltaZero + e^{2} \left(9 \DeltaZero^{2} + 12 \DeltaZero + 3\right)}{e^{2}}$\\*[2pt]
 & $\mathscr C_{110} \mathscr C_{111}$ & $- \frac{2 \left(3 \DeltaZero - 1\right) \left(3 \DeltaZero e^{2} - 3 \DeltaZero + e^{2}\right)}{e^{2}}$\\*[2pt]
 & $\mathscr C_{110} \mathscr C_{120}$ & $6 \DeltaZero + 2$\\*[2pt]
 & ${\mathscr C_{111}}^{2}$ & $\frac{3 \left(3 \DeltaZero - 1\right) \left(\DeltaZero e^{2} + \DeltaZero - e^{2}\right)}{e^{2}}$\\*[2pt]
 & $\mathscr C_{111} \mathscr C_{120}$ & $- 6 \DeltaZero + 2$\\*[2pt]
 & $\mathscr C_{210}$ & $\frac{- 9 \DeltaZero^{2} + 3 \DeltaZero + e^{2} \left(- 9 \DeltaZero^{2} - 12 \DeltaZero - 3\right)}{e^{2}}$\\*[2pt]
 & $\mathscr C_{211}$ & $\frac{\left(3 \DeltaZero - 1\right) \left(3 \DeltaZero e^{2} - 3 \DeltaZero + e^{2}\right)}{e^{2}}$\\*[2pt]
 & $\mathscr C_{212}$ & $- \frac{3 \left(3 \DeltaZero - 1\right) \left(\DeltaZero e^{2} + \DeltaZero - e^{2}\right)}{e^{2}}$\\
\bottomrule\end{longtable}

\begingroup
\setstretch{1.10}
\setlength{\abovedisplayskip}{7pt plus 2pt minus 2pt}
\setlength{\belowdisplayskip}{7pt plus 2pt minus 2pt}
\setlength{\abovedisplayshortskip}{3pt plus 2pt}
\setlength{\belowdisplayshortskip}{5pt plus 2pt minus 1pt}
\par
\endgroup


\begin{center}
{\Large\bfseries Supplementary Note 3: Quantum oscillator spectrum through 2PN and triple exchange}\\[1ex]
{\large A bulk Hamiltonian approach to the analytic conformal bootstrap}\\[1ex]
R. Loganayagam and Avi Wadhwa
\end{center}

Throughout, $D$ is the boundary spacetime dimension and also the number of bulk spatial dimensions. We use $\DeltaZero=(D-2)/2$ for the engineering dimension of a free scalar in $D$ dimensions. We retain the speed of light $c$ and reduced Planck constant $\hbar$ explicitly. PN denotes post-Newtonian order; N denotes Newtonian order.

\vspace{1em}
\section{Quantum oscillator spectrum through 2PN and triple exchange}\label{supp:03_nonlinear_near_circular_spectrum}\label{app:quantum}

The interaction shifts of the near-circular quantum levels depend both on the radial action of the classical orbit and on the quantum corrections at fixed radial level. We give the radial matrix elements, the finite-spin spectrum in Mellin--Barnes representation and the full inverse-spin polynomials for single, double and triple exchange, through 2PN, for the anticommutator ordering of the relative oscillator Hamiltonian used in the main paper. The highest power of $n$ at each inverse-spin order reproduces the corresponding derivative of the Delaunay Hamiltonian in Supplementary Note~2. The remaining powers follow from the oscillator perturbation calculation. The new coefficients beyond single exchange are $\mathscr C_{120}$ at 1PN double exchange, $\mathscr C_{220},\mathscr C_{221}$ at 2PN double exchange, and $\mathscr C_{230}$ at 2PN triple exchange. The remaining terms at double and triple exchange are iterations of lower-exchange interactions.

The formulas refer to the local integer-PN Hamiltonian at generic dimension. At $D=2,4,6$ the coefficients and radial operators must be continued together; at $D=3,5$ the regular response can give half-integer PN terms. Sections~2.2 and 3.2 of the main paper explain the prescription. No nonlinear regular-response Hamiltonian is included here.

We write $J=\hbar(j+\DeltaZero)$, $r_c^2=J/(\mu_m\omA)$ and $x=\omA J/(\mu_m c^2)$, where $j$ is the spin, $n$ is the radial excitation, $\mu_m=m_1m_2/(m_1+m_2)$ and $\omA=c/L$ is the AdS frequency. The coupling $g$ is fixed by the Newtonian potential $-g/r^{2\DeltaZero}$. With $\delta E^{(b)}_{n,j}$ denoting the energy shift including the power $g^b$, the dimensionless coefficients are defined by
\begin{equation}\label{supp:eq-full-f-definition}
\frac{r_c^{2b\DeltaZero}(\omA J)^{b-1}}{g^b}\delta E^{(b)}_{n,j}
=\sum_{a=0}^2 x^a\sum_{k=0}^3\frac{f_k^{(a,b)}(n)}{(j+\DeltaZero)^k}
+O(x^3,(j+\DeltaZero)^{-4}),\qquad b=1,2,3.
\end{equation}
This is the signed normalization of the spectral expansion in the introduction of the main paper: the anomalous-dimension contribution is $\gamma_{n,j}^{(b)}=\delta E^{(b)}_{n,j}/(\hbar\omA)$. At fixed $J$ the classical radial action is $I_r$, and the coefficient of $n^k$ is
\begin{equation}\label{supp:eq-largeSpinClassicalPrediction}
[n^k]f_k^{(a,b)}(n)= [x^a]\left[\frac{r_c^{2b\DeltaZero}(\omA J)^{b-1}}{g^b}\frac{J^k}{k!}\left.\frac{\partial^k\delta E^{(b)}(I_r,J)}{\partial I_r^k}\right|_{I_r=0}\right].
\end{equation}

\subsection{Oscillator matrix elements and perturbation theory}

The quantum calculation uses the same Hamiltonian coefficients as the radial action, but evaluates them between individual normalized oscillator states. This section gives the radial matrix elements, from which the $g$, $g^2$ and $g^3$ energy corrections follow by standard perturbation theory. These expressions are the quantum counterpart of the classical Delaunay expansion and provide the state-dependent functions against which the CFT anomalous dimensions are matched. We use the endpoint anticommutator prescription of Eq.~(4.8) of the main paper throughout.

The oscillator wavefunctions introduced in \S~4 of the main paper follow from the $D$-dimensional radial equation. Regularity at the origin and square integrability at infinity uniquely determine the confluent hypergeometric solution. Using the dimensionless coordinate $\xi=\mu_m\omA r^2/\hbar$ introduced in \S~4.1 of the main paper, its radial polynomial is (with the rising factorial $(a)_k=\Gamma(a+k)/\Gamma(a)$)

\begin{equation}\label{app:quant:poly}
{}_1F_1(-n;j+\DeltaZero+1;\xi)=\sum_{k=0}^{n}\frac{(-n)_k}{(j+\DeltaZero+1)_k\,k!}\,\xi^k.
\end{equation}
Because $n$ is a nonnegative integer, the Pochhammer coefficient $(-n)_k$ vanishes for $k>n$, and the series truncates. For a product of two radial wavefunctions the integral contains only finitely many powers of $\xi$ multiplying the Gaussian weight $e^{-\xi}$.  Inserting the wavefunction normalizations yields the exact matrix element
\begin{equation}\label{app:quant:moment}
\begin{split}
\langle m,j|r^{2q}|n,j\rangle={}&\left(\frac{\hbar}{\mu_m\omA}\right)^q
\frac{\sqrt{\Gamma(n+j+\DeltaZero+1)\Gamma(m+j+\DeltaZero+1)}}{\sqrt{n!m!}\,\Gamma(j+\DeltaZero+1)^2}\\
&\times\sum_{k=0}^{n}\sum_{h=0}^{m}
\frac{(-n)_k(-m)_h\Gamma(j+\DeltaZero+1+q+k+h)}{(j+\DeltaZero+1)_k(j+\DeltaZero+1)_h\,k!h!}.
\end{split}
\end{equation}
Here $m,n$ are radial quantum numbers.  For $m=n=0$ it reduces immediately to a ratio $\Gamma(j+\DeltaZero+1+q)/\Gamma(j+\DeltaZero+1)$. For the first excited state the polynomial $1-\xi/(j+\DeltaZero+1)$ produces three terms and gives the moment discussed in \S~4.1 of the main paper. 

The oscillator Hamiltonian also contains momentum-dependent interactions assembled within the anticommutators as defined in Eq.~(4.8) of the main paper. For  a normalized free oscillator energy eigenstate with energy $E^{(0)}=E^{(0)}_{n,j}$, the first two momentum moments are
\begin{equation}\label{app:quant:momentp}
\begin{split}
\left\langle\tfrac12\{\widehat p^2,r^\beta\}\right\rangle
={}&2\mu_m E^{(0)}\langle r^\beta\rangle
  -\mu_m^2\omA^2\langle r^{\beta+2}\rangle,\\
\left\langle\tfrac12\{(\widehat p^2)^2,r^\beta\}\right\rangle
={}&4\mu_m^2(E^{(0)})^2\langle r^\beta\rangle
 -4\mu_m^3\omA^2E^{(0)}\langle r^{\beta+2}\rangle\\
&+\mu_m^4\omA^4\langle r^{\beta+4}\rangle
 -2\mu_m^2\omA^2\hbar^2\beta\langle r^\beta\rangle.
\end{split}
\end{equation}
These identities follow from $\widehat p^2=2\mu_m\widehat H_0-\mu_m^2\omA^2r^2$ and the canonical commutators. For an off-diagonal matrix element, the analogous reduction uses $[r^2,[\widehat H_0,r^\beta]]=2\hbar^2\beta r^\beta/\mu_m$. In particular,
\begin{equation}\label{app:quant:offdiagp4}
\begin{split}
\langle m,j|\tfrac12\{(\widehat p^2)^2,r^\beta\}|n,j\rangle
={}&2\mu_m^2\big[(E^{(0)}_{m,j})^2+(E^{(0)}_{n,j})^2\big]
\langle m,j|r^\beta|n,j\rangle\\
&-2\mu_m^3\omA^2(E^{(0)}_{m,j}+E^{(0)}_{n,j})\langle m,j|r^{\beta+2}|n,j\rangle\\
&+\mu_m^4\omA^4\langle m,j|r^{\beta+4}|n,j\rangle\\
&-2\mu_m^2\omA^2\hbar^2\beta\langle m,j|r^\beta|n,j\rangle.
\end{split}
\end{equation}
The last term reduces to the derivative contribution of Eq.~\eqref{app:quant:momentp} on the diagonal. Together with the single momentum insertion in \S~4.2 of the main paper, this evaluates all the interaction matrix elements $V^{(b)}_{mn}=\langle m,j|\widehat V_b|n,j\rangle$ in Eqs.~(4.16)--(4.18) of the main paper. Substituting the Wilson coefficients in Eq.~(4.9) of the main paper, including the fixed Newtonian coefficient, gives
\begin{equation}\label{app:quant:V1}
\begin{split}
V^{(1)}_{mn}={}&-\langle m,j|r^{-2\DeltaZero}|n,j\rangle\\
&+\frac{1}{c^2}\bigg[\frac{E^{(0)}_{m,j}+E^{(0)}_{n,j}}{\mu_m}\mathscr C_{110}\langle m,j|r^{-2\DeltaZero}|n,j\rangle\\
&\qquad+\omA^2(\mathscr C_{111}-\mathscr C_{110})\langle m,j|r^{2-2\DeltaZero}|n,j\rangle\bigg]\\
&+\frac{1}{c^4}\bigg[\frac{2\big[(E^{(0)}_{m,j})^2+(E^{(0)}_{n,j})^2+2\DeltaZero\hbar^2\omA^2\big]}{\mu_m^2}
\mathscr C_{210}\langle m,j|r^{-2\DeltaZero}|n,j\rangle\\
&\qquad+\frac{\omA^2(E^{(0)}_{m,j}+E^{(0)}_{n,j})}{\mu_m}(\mathscr C_{211}-2\mathscr C_{210})\langle m,j|r^{2-2\DeltaZero}|n,j\rangle\\
&\qquad+\omA^4(\mathscr C_{210}-\mathscr C_{211}+\mathscr C_{212})\langle m,j|r^{4-2\DeltaZero}|n,j\rangle\bigg]\\
&+O(c^{-6}).
\end{split}
\end{equation}
\begin{equation}\label{app:quant:V23}
\begin{split}
V^{(2)}_{mn}={}&\frac{\mathscr C_{120}}{\mu_m c^2}\langle m,j|r^{-4\DeltaZero}|n,j\rangle\\
&+\frac{1}{\mu_m c^4}\bigg[\frac{E^{(0)}_{m,j}+E^{(0)}_{n,j}}{\mu_m}\mathscr C_{220}\langle m,j|r^{-4\DeltaZero}|n,j\rangle\\
&\qquad+\omA^2(\mathscr C_{221}-\mathscr C_{220})\langle m,j|r^{2-4\DeltaZero}|n,j\rangle\bigg]+O(c^{-6}),\\[2pt]
V^{(3)}_{mn}={}&\frac{\mathscr C_{230}}{\mu_m^2c^4}\langle m,j|r^{-6\DeltaZero}|n,j\rangle+O(c^{-6}).
\end{split}
\end{equation}
The radial moments in these expressions are evaluated by Eq.~\eqref{app:quant:moment}, including for the intermediate radial states. For instance, to obtain the $g^2/c^4$ term one retains the 2PN part of the direct quadratic matrix element, the product of the two 1PN linear matrix elements, and the two cross products of the Newtonian and 2PN linear matrix elements. No cubic matrix element enters this step. Inserting Eqs.~\eqref{app:quant:V1} and~\eqref{app:quant:V23} into Eqs.~(4.16)--(4.18) of the main paper, expanding the products and discarding all terms of order $c^{-6}$ and higher, gives the quantum spectrum through 2PN and $g^3$. The perturbative result is initially expressed in terms of sums over oscillator levels with the free denominators $E_{n,j}^{(0)}-E_{m,j}^{(0)}=2\hbar\omA(n-m)$. 

To extract the coefficients that are compared with the CFT, we expand at fixed radial level $n$ and fixed physical angular action $J=\hbar(j+\DeltaZero)$, so the combination $\omA J/(\mu_mc^2)$ is kept in the desired PN regime. The Gamma ratios have a systematic asymptotic expansion for large $j$. Their coefficients are polynomials in $n$, with the highest power determined by the classical radial action. The remaining terms provide the quantum corrections.

\subsection{Quantum spectrum in Mellin--Barnes representation}\label{app:quant:exactfinite}
For the local oscillator Hamiltonian, the excitation energy and the anomalous dimension are
\begin{equation}\label{app:quant:exact:energy}
\begin{split}
 E_{n,j}&=\hbar\omA(2n+j+\DeltaZero+1)+\delta E_{n,j},\\
 \delta E_{n,j}&=\delta E^{(1)}_{n,j}+\delta E^{(2)}_{n,j}+\delta E^{(3)}_{n,j},\qquad
 \gamma_{n,j}=\frac{\delta E_{n,j}}{\hbar\omA}.
\end{split}
\end{equation}
Each exchange contribution below includes its N, 1PN and 2PN parts; terms beyond $c^{-4}$ and $g^3$ are omitted. Inserting Eqs.~\eqref{app:quant:V1} and~\eqref{app:quant:V23} into Eqs.~(4.16)--(4.18) of the main paper gives the following expressions for arbitrary non-negative integer $n$ and allowed spin $j$, without an expansion in $j+\DeltaZero$. The Mellin--Barnes integrals resum the infinite sums over intermediate radial levels. The remaining sums arise from the external Laguerre polynomials and run from zero to $n$. We collect the contributions at different PN orders under common contour integrals. Products over the two listed indices or tuples contain exactly two factors, even when the polynomial indices coincide.

For any radial level $n$, the finite sums and the finite-part prescription are specified by the expressions in the column headings below. For illustration, we give their explicit values for the first four radial families. In the last two columns the coefficients are listed in order of increasing polynomial index.
\begin{equation}\label{app:quant:MBfamilyweights}
\begin{array}{c|c|c|c|c}
 n & \epsilon,\eta\text{ at FP} & \frac{(j+\DeltaZero+1)_n}{n!}
 & \big((-1)^h\binom{n}{h}\big)_{h=0}^{n}
 & \big(\dfrac{(-n)_i}{(i!)^2}\big)_{i=0}^{n}\\[6pt]\hline
0&0&1&(1)&(1)\\[4pt]
1&-1&j+\DeltaZero+1&(1,-1)&(1,-1)\\[4pt]
2&-2&\dfrac{(j+\DeltaZero+1)_2}{2}&(1,-2,1)&(1,-2,\tfrac12)\\[5pt]
3&-3&\dfrac{(j+\DeltaZero+1)_3}{6}&(1,-3,3,-1)&(1,-3,\tfrac32,-\tfrac16)
\end{array}
\end{equation}
The oscillator-energy factor $j+\DeltaZero+2n+1$ is retained throughout.

\paragraph{Contour prescription.} The contours and finite parts are part of the formulas. In a single Barnes integral the contour initially runs upward with the poles of $\Gamma(-s)$ on its right and those of the Gamma functions with argument $s$ plus a positive shift, and of $(s+\epsilon)^{-1}$, on its left. The phase $e^{i\pi s}$ is the boundary value of $(-z)^s$ from $z<1$ as $z\to1^-$ in the convergence domain. For each fixed $n$, the initial parameters can be chosen with sufficiently large $\DeltaZero$ and $j$ and positive $\epsilon,\eta$. For a double Barnes integral with the shifted exterior powers combined as below, the contours can be chosen with $-\DeltaZero<\Re s,\Re t<1-\DeltaZero$, and with $\Re s,\Re t<-n-2$, $\Re(\epsilon+s),\Re(\eta+t)>0$ and $\Re(j+1+s+t)>0$. These conditions allow the finitely shifted Barnes integrals to be translated to a common pair of contours before combining them. The parameters are then analytically continued together, including all contour deformations and crossed residues. All integer parameters are understood as limits of the full expressions, not isolated reciprocal Gamma functions.

The operation $\operatorname{FP}_{\epsilon=-n}$ denotes the coefficient of $(\epsilon+n)^0$ after continuing the complete integral from its initial domain. The double finite part denotes the coefficient of $(\epsilon+n)^0(\eta+n)^0$ in the independent Laurent expansions. These prescriptions implement the reduced inverses of $\widehat H_0-E^{(0)}_{n,j}$, removing precisely the intermediate states with radial level $n$. They do not remove ultraviolet divergences of the local Hamiltonian. The squared-denominator terms in the cubic energy implement the normalization subtraction. The product of the finite sums with each contour integral is understood to act on the entire following integrand; dummy polynomial indices in different sums are independent. We assume convergence of the local perturbation theory and the anticommutator ordering stated above; additional regular-field or short-distance matching terms are not included.

\needspace{4\baselineskip}
\paragraph{Single exchange.}

\begin{equation}\label{app:quant:MBcompact:n:1}
\begin{split}
&\frac{1}{g}\left(\frac{\hbar}{\mu_m\omA}\right)^{\DeltaZero}\delta E^{(1)}_{n,j}\\
&=\frac{\Gamma(j+1)}{\Gamma(j+\DeltaZero+1)}\sum_{i=0}^{n}\frac{(-n)_i}{(i!)^2(j+\DeltaZero+1)_i}\Bigg\{
(\DeltaZero)_i(1-\DeltaZero)_i\Big[-1+\frac{2\hbar\omA}{\mu_mc^2}\mathscr C_{110}(j+\DeltaZero+2n+1)\\
&\quad +4\left(\frac{\hbar\omA}{\mu_mc^2}\right)^2\mathscr C_{210}\big((j+\DeltaZero+2n+1)^2+\DeltaZero\big)\Big]\\
&\quad -\frac{\hbar\omA}{\mu_mc^2}(j+1)(\DeltaZero-1)_i(2-\DeltaZero)_i\Big[\mathscr C_{110}-\mathscr C_{111} +\frac{2\hbar\omA}{\mu_mc^2}(j+\DeltaZero+2n+1)(2\mathscr C_{210}-\mathscr C_{211})\Big]\\
&\quad +\left(\frac{\hbar\omA}{\mu_mc^2}\right)^2(\mathscr C_{210}-\mathscr C_{211}+\mathscr C_{212})(j+1)_2(\DeltaZero-2)_i(3-\DeltaZero)_i\Bigg\}
\end{split}
\end{equation}

\paragraph{Double exchange.}

\begin{align}
&\frac{\hbar\omA}{g^2} \left(\frac{\hbar}{\mu_m\omA}\right)^{2\DeltaZero}\delta E^{(2)}_{n,j}\notag\\
&=\frac{\hbar\omA}{\mu_mc^2} \frac{\Gamma(j-\DeltaZero)}{\Gamma(j+\DeltaZero+1)} \sum_{i=0}^{n}\frac{(-n)_i}{(i!)^2(j+\DeltaZero+1)_i} \Big\{ \big(2 \mathscr C_{110} + \mathscr C_{120}\big) (j-\DeltaZero) (2\DeltaZero)_{i}(1-2\DeltaZero)_{i}\notag\\
&\quad +\frac{\hbar\omA}{\mu_mc^2}\Big[ - 2 \DeltaZero^{2} (\mathscr C_{110}^{2} - 4 \mathscr C_{210}) (2\DeltaZero+1)_{i}(-2\DeltaZero)_{i}\notag\\
&\quad - 2 (j+\DeltaZero+2n+1) (2 \mathscr C_{110}^{2} - 4 \mathscr C_{210} - \mathscr C_{220}) (j-\DeltaZero) \times (2\DeltaZero)_{i}(1-2\DeltaZero)_{i}\notag\\
&\quad + \big(2 \mathscr C_{110} (\mathscr C_{110} - \mathscr C_{111}) - 4 \mathscr C_{210} + 2 \mathscr C_{211} - \mathscr C_{220} + \mathscr C_{221}\big) \times (j-\DeltaZero)_{2} (2\DeltaZero-1)_{i}(2-2\DeltaZero)_{i}\Big]\Big\}\notag\\
&+ \frac{\hbar\omA}{\mu_mc^2} \frac{\Gamma(j+1)^2}{\Gamma(j+\DeltaZero+1)^2}\left[\sum_{i=0}^{n}\frac{(-n)_i(\DeltaZero)_{i}(1-\DeltaZero)_{i}}{(i!)^2(j+\DeltaZero+1)_i}\right] \sum_{i=0}^{n}\frac{(-n)_i}{(i!)^2(j+\DeltaZero+1)_i} \Big\{\notag\\
&\quad - 2 \mathscr C_{110} (\DeltaZero)_{i}(1-\DeltaZero)_{i} +\frac{\hbar\omA}{\mu_mc^2}\Big[ 4 (j+\DeltaZero+2n+1) (\mathscr C_{110}^{2} - 2 \mathscr C_{210}) (\DeltaZero)_{i}(1-\DeltaZero)_{i}\notag\\
&\quad - 2 (\mathscr C_{110}(\mathscr C_{110}-\mathscr C_{111})-2\mathscr C_{210}+\mathscr C_{211}) (j+1) \times (\DeltaZero-1)_{i}(2-\DeltaZero)_{i}\Big]\Big\}\notag\\
&+\frac{\Gamma(j+\DeltaZero+n+1)}{2n!}\sum_{h,k=0}^{n}(-1)^{h+k}\binom{n}{h}\binom{n}{k}\underset{\epsilon=-n}{\operatorname{FP}}\int_{\mathcal C}\frac{\dd s}{2\pi i}\,\frac{e^{i\pi s}\Gamma(-s)}{\Gamma(j+\DeltaZero+1+s)(s+\epsilon)}\notag\\
&\quad \times\prod_{\ell=h,k}\frac{\Gamma(j+1+\ell)\Gamma(\DeltaZero+s-\ell)}{\Gamma(j+\DeltaZero+1+\ell)\Gamma(\DeltaZero-\ell)}\Bigg\{-1 + 2 \frac{\hbar\omA}{\mu_mc^2} \Big[ 2 \mathscr C_{110} (j+\DeltaZero+2n+1)\notag\\
&\quad - \big(\mathscr C_{110} - \mathscr C_{111}\big) \frac{(j+1+k)(1-\DeltaZero+k)}{(1-\DeltaZero+k-s)}\Big] + \left(\frac{\hbar\omA}{\mu_mc^2}\right)^{2} \Big[ \frac{(j+1+k)(1-\DeltaZero+k)}{(1-\DeltaZero+k-s)} \Big[\notag\\
&\quad   4 (j+\DeltaZero+2n+1) (\mathscr C_{110}(\mathscr C_{110}-\mathscr C_{111})-2\mathscr C_{210}+\mathscr C_{211})\notag\\
&\quad - (\mathscr C_{110} - \mathscr C_{111})^{2} \frac{(j+1+h)(1-\DeltaZero+h)}{(1-\DeltaZero+h-s)}\Big] -4\big[(\mathscr C_{110}^2-2\mathscr C_{210})(j+\DeltaZero+2n+1)^2-2\mathscr C_{210}\DeltaZero\big]\notag\\
&\quad + 2 (\mathscr C_{210} - \mathscr C_{211} + \mathscr C_{212}) \times \frac{(j+1+k)_{2}(1-\DeltaZero+k)_{2}}{(1-\DeltaZero+k-s)_{2}}\Big]\Bigg\}\label{app:quant:MBcompact:n:2}
\end{align}

\paragraph{Triple exchange.}

\begin{align}
&\frac{(\hbar\omA)^{2}}{g^3} \left(\frac{\hbar}{\mu_m\omA}\right)^{3\DeltaZero}\delta E^{(3)}_{n,j}\notag\\
&=\left(\frac{\hbar\omA}{\mu_mc^2}\right)^2\Bigg\{\big[\mathscr C_{230}+2\mathscr C_{220}+4\mathscr C_{210}-2\mathscr C_{110}(2\mathscr C_{110}+\mathscr C_{120})\big]\notag\\
&\quad \times\frac{\Gamma(j-2\DeltaZero+1)}{\Gamma(j+\DeltaZero+1)}\sum_{i=0}^{n}\frac{(-n)_i(3\DeltaZero)_i(1-3\DeltaZero)_i}{(i!)^2(j+\DeltaZero+1)_i}\notag\\
&\quad +2\frac{\Gamma(j+1)}{\Gamma(j+\DeltaZero+1)}\sum_{i=0}^n\frac{(-n)_i(\DeltaZero)_i(1-\DeltaZero)_i}{(i!)^2(j+\DeltaZero+1)_i}\Bigg[\big(4\mathscr C_{110}^2+\mathscr C_{110}\mathscr C_{120}-4\mathscr C_{210}-\mathscr C_{220}\big)\notag\\
&\quad \times\frac{\Gamma(j-\DeltaZero+1)}{\Gamma(j+\DeltaZero+1)}\sum_{i=0}^n\frac{(-n)_i(2\DeltaZero)_i(1-2\DeltaZero)_i}{(i!)^2(j+\DeltaZero+1)_i}\notag\\
&\quad -2(\mathscr C_{110}^2-\mathscr C_{210})\left(\frac{\Gamma(j+1)}{\Gamma(j+\DeltaZero+1)}\sum_{i=0}^n\frac{(-n)_i(\DeltaZero)_i(1-\DeltaZero)_i}{(i!)^2(j+\DeltaZero+1)_i}\right)^2\Bigg]\Bigg\}\notag\\
&+\frac{\Gamma(j+\DeltaZero+n+1)}{4n!}\sum_{h,k=0}^n(-1)^{h+k}\binom{n}{h}\binom{n}{k}\underset{\epsilon=-n}{\operatorname{FP}}\int_{\mathcal C}\frac{\dd s}{2\pi i}\,\frac{e^{i\pi s}\Gamma(-s)}{\Gamma(j+\DeltaZero+1+s)(s+\epsilon)^2}\notag\\
&\quad \times\prod_{\ell=h,k}\frac{\Gamma(j+1+\ell)\Gamma(\DeltaZero+s-\ell)}{\Gamma(j+\DeltaZero+1+\ell)\Gamma(\DeltaZero-\ell)}\sum_{i=0}^n\frac{(-n)_i\Gamma(j+1)}{(i!)^2\Gamma(j+\DeltaZero+1+i)}\Bigg\{(\DeltaZero)_i(1-\DeltaZero)_i\notag\\
&\quad \times\Bigg[1+\frac{2\hbar\omA}{\mu_mc^2}\bigg[(\mathscr C_{110}-\mathscr C_{111})\frac{(j+1+k)(1-\DeltaZero+k)}{1-\DeltaZero+k-s} -3\mathscr C_{110}\big(j+\DeltaZero+2n+1+2(s+\epsilon)\big)\bigg]\notag\\
&\quad +\left(\frac{\hbar\omA}{\mu_mc^2}\right)^2\bigg[\frac{(j+1+k)(1-\DeltaZero+k)}{1-\DeltaZero+k-s} \times\bigg[(\mathscr C_{110}-\mathscr C_{111})^2\frac{(j+1+h)(1-\DeltaZero+h)}{1-\DeltaZero+h-s}\notag\\
&\quad -4\big(j+\DeltaZero+2n+1+2(s+\epsilon)\big) \times\big(2\mathscr C_{110}(\mathscr C_{110}-\mathscr C_{111})-2\mathscr C_{210}+\mathscr C_{211}\big)\bigg]\notag\\
&\quad +12(\mathscr C_{110}^2-\mathscr C_{210})(j+\DeltaZero+2n+1)\big(j+\DeltaZero+2n+1+4(s+\epsilon)\big)\notag\\
&\quad -12\mathscr C_{210}\DeltaZero-2(\mathscr C_{210}-\mathscr C_{211}+\mathscr C_{212})\frac{(j+1+k)_2(1-\DeltaZero+k)_2}{(1-\DeltaZero+k-s)_2}\bigg]\Bigg]\notag\\
&\quad +\frac{\hbar\omA}{\mu_mc^2}(j+1)(\DeltaZero-1)_i(2-\DeltaZero)_i\notag\\
&\quad \times\Bigg[\mathscr C_{110}-\mathscr C_{111}+\frac{2\hbar\omA}{\mu_mc^2}\bigg[(\mathscr C_{110}-\mathscr C_{111})^2\frac{(j+1+k)(1-\DeltaZero+k)}{1-\DeltaZero+k-s}\notag\\
&\quad -\big(j+\DeltaZero+2n+1+2(s+\epsilon)\big) \times\big(2\mathscr C_{110}(\mathscr C_{110}-\mathscr C_{111})-2\mathscr C_{210}+\mathscr C_{211}\big)\bigg]\Bigg]\notag\\
&\quad -\left(\frac{\hbar\omA}{\mu_mc^2}\right)^2(\mathscr C_{210}-\mathscr C_{211}+\mathscr C_{212})(j+1)_2(\DeltaZero-2)_i(3-\DeltaZero)_i\Bigg\}\notag\\
&+\frac{\hbar\omA}{\mu_mc^2}\frac{\Gamma(j+\DeltaZero+n+1)}{n!}\sum_{h,k=0}^{n}(-1)^{h+k}\binom{n}{h}\binom{n}{k}\underset{\epsilon=-n}{\operatorname{FP}}\int_{\mathcal C}\frac{\dd s}{2\pi i}\,\frac{e^{i\pi s}\Gamma(-s)}{\Gamma(j+\DeltaZero+1+s)(s+\epsilon)}\notag\\
&\quad \times\frac{\Gamma(j+1+h)\Gamma(\DeltaZero+s-h)}{\Gamma(j+\DeltaZero+1+h)\Gamma(\DeltaZero-h)}\frac{\Gamma(j-\DeltaZero+k)\Gamma(2\DeltaZero+1+s-k)}{\Gamma(j+\DeltaZero+1+k)\Gamma(2\DeltaZero+1-k)}\Bigg\{\notag\\
&\quad   (2 \mathscr C_{110} + \mathscr C_{120}) \frac{(j-\DeltaZero+k)(-2\DeltaZero+k)}{(-2\DeltaZero+k-s)} + \frac{\hbar\omA}{\mu_mc^2} \Big[ - \frac{(j-\DeltaZero+k)(-2\DeltaZero+k)}{(-2\DeltaZero+k-s)} \Big[\notag\\
&\quad   2 (j+\DeltaZero+2n+1) (4 \mathscr C_{110}^{2} + \mathscr C_{110} \mathscr C_{120} - 4 \mathscr C_{210} - \mathscr C_{220})\notag\\
&\quad - (\mathscr C_{110} - \mathscr C_{111}) (2 \mathscr C_{110} + \mathscr C_{120}) \,\times \frac{(j+1+h)(1-\DeltaZero+h)}{(1-\DeltaZero+h-s)}\Big] - 2 \DeltaZero^{2} (\mathscr C_{110}^{2} - 4 \mathscr C_{210})\notag\\
&\quad + \big(2 \mathscr C_{110} (\mathscr C_{110} - \mathscr C_{111}) - 4 \mathscr C_{210} + 2 \mathscr C_{211} - \mathscr C_{220} + \mathscr C_{221}\big) \times \frac{(j-\DeltaZero+k)_{2}(-2\DeltaZero+k)_{2}}{(-2\DeltaZero+k-s)_{2}}\Big]\Bigg\}\notag\\
&+\frac{\Gamma(j+\DeltaZero+n+1)}{4n!}\sum_{h,k=0}^{n}(-1)^{h+k}\binom{n}{h}\binom{n}{k}\underset{\epsilon=\eta=-n}{\operatorname{FP}}\int_{\mathcal C_s}\frac{\dd s}{2\pi i}\int_{\mathcal C_t}\frac{\dd t}{2\pi i}\,\Gamma(j+1+s+t+h+k)\notag\\
&\quad \times\prod_{\ell=h,k}\frac{\Gamma(j+1+\ell)}{\Gamma(j+\DeltaZero+1+\ell)\Gamma(\DeltaZero-\ell)}\notag\\
&\quad \times\prod_{(x,\lambda,\ell)=(s,\epsilon,h),(t,\eta,k)}\frac{\pi\Gamma(-x-\ell)\Gamma(\lambda+x+\ell)}{\sin[\pi(\DeltaZero+x)]\Gamma(1-\DeltaZero+\lambda+\ell)\Gamma(j+\DeltaZero+1+x+\ell)}\Bigg\{\notag\\
&\quad - 1 + \frac{\hbar\omA}{\mu_mc^2} \Big[-(\mathscr C_{110}-\mathscr C_{111})(j+1+s+t+h+k)\notag\\
&\quad \times\bigg[1+2\frac{(j+1+k)(1-\DeltaZero+k)(\eta+t+k)}{(1-\DeltaZero+\eta+k)(1+t+k)(j+\DeltaZero+1+t+k)}\bigg] + 6 \mathscr C_{110} (j+\DeltaZero+2n+1)\Big]\notag\\
&\quad + \left(\frac{\hbar\omA}{\mu_mc^2}\right)^{2} \Big[ \frac{(j+1+k)(1-\DeltaZero+k)(\eta+t+k)}{(1-\DeltaZero+\eta+k)(1+t+k)(j+\DeltaZero+1+t+k)} \Big[\notag\\
&\quad -(\mathscr C_{110}-\mathscr C_{111})^2(j+1+s+t+h+k)_2\notag\\
&\quad \times\bigg[2+\frac{(j+1+h)(1-\DeltaZero+h)(\epsilon+s+h)}{(1-\DeltaZero+\epsilon+h)(1+s+h)(j+\DeltaZero+1+s+h)}\bigg]\notag\\
&\quad + 4 (j+\DeltaZero+2n+1) (2\mathscr C_{110}(\mathscr C_{110}-\mathscr C_{111})-2\mathscr C_{210}+\mathscr C_{211})\notag\\
&\quad \,\times (j+1+s+t+h+k)\Big] +(\mathscr C_{210}-\mathscr C_{211}+\mathscr C_{212})(j+1+s+t+h+k)_2\notag\\
&\quad \times\bigg[1+2\frac{(j+1+k)_2(1-\DeltaZero+k)_2(\eta+t+k)_2}{(1-\DeltaZero+\eta+k)_2(1+t+k)_2(j+\DeltaZero+1+t+k)_2}\bigg]\notag\\
&\quad -12\big[(\mathscr C_{110}^2-\mathscr C_{210})(j+\DeltaZero+2n+1)^2-\mathscr C_{210}\DeltaZero\big]\notag\\
&\quad + 2 (j+\DeltaZero+2n+1) (2\mathscr C_{110}(\mathscr C_{110}-\mathscr C_{111})-2\mathscr C_{210}+\mathscr C_{211}) \times (j+1+s+t+h+k)\Big]\Bigg\}\label{app:quant:MBcompact:n:3}
\end{align}

For $\DeltaZero=1$, the Newtonian oscillator reduces to the inverse-square problem. Its regular branch has
\begin{equation}
\left.\delta E_{n,j}\right|_{\rm N}=\hbar\omA\left[\sqrt{(j+1)^2-\frac{2\mu_m g}{\hbar^2}}-(j+1)\right].
\end{equation}
The expansion through $g^3$ provides a check of the Newtonian sector. No expansion in $j+\DeltaZero$ has been made.

\subsection{Finite-matrix extraction of the inverse-spin series}\label{app:quant:matrixexpansion}

The matrix-element formulas above give the finite-spin perturbative spectrum. To extract its fixed-$n$ inverse-spin expansion one can instead use the Laguerre recurrence for the free radial oscillator. In the orthonormal Laguerre basis (with the conventional positive polynomial at the origin),
\begin{equation}\label{app:quant:LaguerreMatrix}
\begin{split}
\frac{\langle m,j|r^2|n,j\rangle}{r_c^2}
={}&\left(1+\frac{2n+1}{j+\DeltaZero}\right)\delta_{mn}\\
&-\frac{\sqrt{n(n+j+\DeltaZero)}}{j+\DeltaZero}\delta_{m,n-1}
-\frac{\sqrt{(n+1)(n+j+\DeltaZero+1)}}{j+\DeltaZero}\delta_{m,n+1}.
\end{split}
\end{equation}
The matrix of $\widehat p^2/(\mu_m\omA J)$ is twice the diagonal free energy in units of $\omA J$ minus this radial matrix. For any radial exponent $q$, the matrix of $(r^2/r_c^2)^q$ is obtained asymptotically by expanding about the identity:
\begin{equation}
 (r^2/r_c^2)^q\ \sim\ \sum_{h=0}^{10}\binom qh(r^2/r_c^2-1)^h.
\end{equation}
We use this asymptotic expansion in closed matrix products through order $(j+\DeltaZero)^{-5}$. At fixed radial level each off-diagonal step costs a factor $(j+\DeltaZero)^{-1/2}$, and a diagonal insertion of the difference costs $(j+\DeltaZero)^{-1}$. A closed path reaching a level $m$ and returning to $n$ consequently costs at least $(j+\DeltaZero)^{-|m-n|}$. The two inverse energy denominators at triple exchange can supply at most two positive powers of $j+\DeltaZero$ in units of $\omA J$. Thus the coefficients through $(j+\DeltaZero)^{-3}$ receive contributions only from intermediate levels $0\le m,h\le n+5$. Matrix multiplication must still allow the intermediate paths within the individual radial powers, or equivalently use a sufficiently enlarged matrix before restricting the external indices. 

For a diagonal radial moment at single exchange, only powers through six are needed in the binomial expansion: each closed path with $h$ insertions costs at least $\lceil h/2\rceil$ inverse-spin powers. In particular, using $q=-\DeltaZero,1-\DeltaZero,2-\DeltaZero$ and the anticommutator matrix elements of Eq.~\eqref{app:quant:V1} gives the single-exchange spectrum through 2PN. The explicitly quantum term in Eq.~\eqref{app:quant:momentp} is required for the comparison of the lower radial powers in Section~6.4 of the main paper.

At double and triple exchange the momentum matrix is multiplied at the two ends according to Eq.~(4.8) of the main paper. The finite matrices and ordinary perturbation sums then supply the coefficients $f_k^{(\alpha_1,\alpha_2)}(n)$ through 2PN and triple exchange. The full single-, double- and triple-exchange polynomials are collected in the tables below.

\subsection{Full radial polynomials through 2PN}

We evaluate the perturbation sums given above at fixed $n$ and $J$, including the direct double- and triple-exchange interactions as well as the iterations of lower-order interactions. We keep the full momentum anticommutators, including their explicitly quantum terms. These quantum terms arise from the evaluation of the oscillator matrix elements and are distinct from quantum corrections to the interaction coefficients themselves. At single exchange, the comparison in \S~\ref{sec:match:finite} shows that the classical values of these coefficients suffice through 2PN. The energy corrections then give the polynomials in the following tables.

For each $k$, multiply the parameter factor in the second column by the polynomial in the third column and sum all rows belonging to that $k$. For odd $k$ the common factor $(2n+1)$ is displayed separately in the table header to keep the expressions compact: the sum of those entries must be multiplied by $(2n+1)$. These bulk oscillator predictions can be compared with future double- and triple-exchange CFT data. Their highest-degree terms agree with the radial-action calculation at every PN and exchange order.

At double and triple exchange, the entire Newtonian contribution comes from iteration of $-g/r^{2 \DeltaZero}$ in the oscillator states. In Tables~\ref{supp:classicalFamiliesgeneralG2PN0} and~\ref{supp:classicalFamiliesgeneralG3PN0}, at $D=4$ ($\DeltaZero=1$) the coefficients with positive inverse-spin order vanish, giving the exact inverse-square oscillator result of \S~4.3 of the main paper after the angular action is shifted to $\hbar(j+1)$. The boundary-sensitive contribution at exceptional dimensions is treated separately.

\begingroup\small\setlength{\tabcolsep}{3pt}
\begin{longtable}{@{}p{.055\linewidth}p{.22\linewidth}p{.698\linewidth}@{}}
\caption{Full $f_k^{(0,1)}(n)$: N, single exchange. For $k=1,3$, multiply the last column by $(2n+1)$.}\label{supp:classicalFamiliesgeneralG1PN0}\\
\toprule $k$ & Parameter factor & $f_k$ contribution ($k=0,2$); divided by $2n+1$ ($k=1,3$)\\\midrule\endfirsthead
\toprule $k$ & Parameter factor & $f_k$ contribution ($k=0,2$); divided by $2n+1$ ($k=1,3$)\\\midrule\endhead
$0$ & $1$ & $-1$\\[4pt]
\addlinespace[4pt]
$1$ & $1$ & $- \frac{\DeltaZero \left(\DeltaZero - 1\right)}{2}$\\[4pt]
\addlinespace[4pt]
$2$ & $1$ & $\begin{aligned}[t]&- \frac{\DeltaZero \left(\DeltaZero - 2\right) \left(\DeltaZero - 1\right) \left(\DeltaZero + 1\right)}{4}n(n+1)\\[-1pt]&- \frac{\DeltaZero \left(\DeltaZero - 1\right) \left(\DeltaZero + 1\right) \left(3 \DeltaZero - 2\right)}{24}\end{aligned}$\\[4pt]
\addlinespace[4pt]
$3$ & $1$ & $\begin{aligned}[t]&- \frac{\DeltaZero \left(\DeltaZero - 3\right) \left(\DeltaZero - 2\right) \left(\DeltaZero - 1\right) \left(\DeltaZero + 1\right) \left(\DeltaZero + 2\right)}{72}n(n+1)\\[-1pt]&- \frac{\DeltaZero^{2} \left(\DeltaZero - 1\right)^{2} \left(\DeltaZero + 1\right) \left(\DeltaZero + 2\right)}{48}\end{aligned}$\\[4pt]
\bottomrule\end{longtable}\endgroup

\begingroup\small\setlength{\tabcolsep}{3pt}
\begin{longtable}{@{}p{.055\linewidth}p{.22\linewidth}p{.698\linewidth}@{}}
\caption{Full $f_k^{(1,1)}(n)$: 1PN, single exchange. For $k=1,3$, multiply the last column by $(2n+1)$.}\label{supp:classicalFamiliesgeneralG1PN1}\\
\toprule $k$ & Parameter factor & $f_k$ contribution ($k=0,2$); divided by $2n+1$ ($k=1,3$)\\\midrule\endfirsthead
\toprule $k$ & Parameter factor & $f_k$ contribution ($k=0,2$); divided by $2n+1$ ($k=1,3$)\\\midrule\endhead
$0$ & $\mathscr C_{110}$ & $1$\\[4pt]
$0$ & $\mathscr C_{111}$ & $1$\\[4pt]
\addlinespace[4pt]
$1$ & $\mathscr C_{110}$ & $\frac{\DeltaZero^{2} + \DeltaZero + 2}{2}$\\[4pt]
$1$ & $\mathscr C_{111}$ & $\frac{\left(\DeltaZero - 2\right) \left(\DeltaZero - 1\right)}{2}$\\[4pt]
\addlinespace[4pt]
$2$ & $\mathscr C_{110}$ & $\begin{aligned}[t]&\frac{\DeltaZero \left(\DeltaZero - 1\right) \left(\DeltaZero^{2} + 3 \DeltaZero + 6\right)}{4}n(n+1)\\[-1pt]&+\frac{\DeltaZero \left(\DeltaZero - 1\right) \left(\DeltaZero + 1\right) \left(3 \DeltaZero + 10\right)}{24}\end{aligned}$\\[4pt]
$2$ & $\mathscr C_{111}$ & $\begin{aligned}[t]&\frac{\DeltaZero \left(\DeltaZero - 3\right) \left(\DeltaZero - 2\right) \left(\DeltaZero - 1\right)}{4}n(n+1)\\[-1pt]&+\frac{\DeltaZero \left(\DeltaZero - 2\right) \left(\DeltaZero - 1\right) \left(3 \DeltaZero - 5\right)}{24}\end{aligned}$\\[4pt]
\addlinespace[4pt]
$3$ & $\mathscr C_{110}$ & $\begin{aligned}[t]&\frac{\DeltaZero \left(\DeltaZero - 2\right) \left(\DeltaZero - 1\right) \left(\DeltaZero + 1\right) \left(\DeltaZero^{2} + 5 \DeltaZero + 12\right)}{72}n(n+1)\\[-1pt]&+\frac{\DeltaZero \left(\DeltaZero - 1\right) \left(\DeltaZero + 1\right) \left(\DeltaZero^{3} + 7 \DeltaZero^{2} - 4\right)}{48}\end{aligned}$\\[4pt]
$3$ & $\mathscr C_{111}$ & $\begin{aligned}[t]&\frac{\DeltaZero \left(\DeltaZero - 4\right) \left(\DeltaZero - 3\right) \left(\DeltaZero - 2\right) \left(\DeltaZero - 1\right) \left(\DeltaZero + 1\right)}{72}n(n+1)\\[-1pt]&+\frac{\DeltaZero \left(\DeltaZero - 2\right)^{2} \left(\DeltaZero - 1\right)^{2} \left(\DeltaZero + 1\right)}{48}\end{aligned}$\\
\bottomrule\end{longtable}\endgroup

\begingroup\small\setlength{\tabcolsep}{3pt}
\begin{longtable}{@{}p{.055\linewidth}p{.22\linewidth}p{.698\linewidth}@{}}
\caption{Full $f_k^{(2,1)}(n)$: 2PN, single exchange. For $k=1,3$, multiply the last column by $(2n+1)$.}\label{supp:classicalFamiliesgeneralG1PN2}\\
\toprule $k$ & Parameter factor & $f_k$ contribution ($k=0,2$); divided by $2n+1$ ($k=1,3$)\\\midrule\endfirsthead
\toprule $k$ & Parameter factor & $f_k$ contribution ($k=0,2$); divided by $2n+1$ ($k=1,3$)\\\midrule\endhead
$0$ & $\mathscr C_{210}$ & $1$\\[4pt]
$0$ & $\mathscr C_{211}$ & $1$\\[4pt]
$0$ & $\mathscr C_{212}$ & $1$\\[4pt]
\addlinespace[4pt]
$1$ & $\mathscr C_{210}$ & $\frac{\DeltaZero^{2} + 3 \DeltaZero + 6}{2}$\\[4pt]
$1$ & $\mathscr C_{211}$ & $\frac{\DeltaZero^{2} - \DeltaZero + 2}{2}$\\[4pt]
$1$ & $\mathscr C_{212}$ & $\frac{\left(\DeltaZero - 3\right) \left(\DeltaZero - 2\right)}{2}$\\[4pt]
\addlinespace[4pt]
$2$ & $\mathscr C_{210}$ & $\begin{aligned}[t]&\frac{\DeltaZero^{4} + 6 \DeltaZero^{3} + 19 \DeltaZero^{2} + 14 \DeltaZero + 24}{4}n(n+1)\\[-1pt]&+\frac{3 \DeltaZero^{4} + 22 \DeltaZero^{3} + 33 \DeltaZero^{2} + 86 \DeltaZero + 48}{24}\end{aligned}$\\[4pt]
$2$ & $\mathscr C_{211}$ & $\begin{aligned}[t]&\frac{\left(\DeltaZero - 2\right) \left(\DeltaZero - 1\right) \left(\DeltaZero^{2} + \DeltaZero + 4\right)}{4}n(n+1)\\[-1pt]&+\frac{\DeltaZero \left(\DeltaZero - 2\right) \left(\DeltaZero - 1\right) \left(3 \DeltaZero + 7\right)}{24}\end{aligned}$\\
\bottomrule\end{longtable}\endgroup

\begingroup\small\setlength{\tabcolsep}{3pt}
\begin{longtable}{@{}p{.055\linewidth}p{.22\linewidth}p{.698\linewidth}@{}}
\caption{Full $f_k^{(0,2)}(n)$: N, double exchange. For $k=1,3$, multiply the last column by $(2n+1)$.}\label{supp:classicalFamiliesgeneralG2PN0}\\
\toprule $k$ & Parameter factor & $f_k$ contribution ($k=0,2$); divided by $2n+1$ ($k=1,3$)\\\midrule\endfirsthead
\toprule $k$ & Parameter factor & $f_k$ contribution ($k=0,2$); divided by $2n+1$ ($k=1,3$)\\\midrule\endhead
$0$ & $1$ & $-\frac{\DeltaZero^{2}}{2}$\\[4pt]
\addlinespace[4pt]
$1$ & $1$ & $-\frac{\DeltaZero^{2} \left(\DeltaZero - 1\right) \left(5 \DeltaZero + 3\right)}{8}$\\[4pt]
\addlinespace[4pt]
$2$ & $1$ & $\begin{aligned}[t]&-\frac{\DeltaZero^{2} \left(\DeltaZero - 1\right) \left(\DeltaZero + 1\right) \left(11 \DeltaZero^{2} - 9 \DeltaZero - 11\right)}{12}n(n+1)\\[-1pt]&-\frac{\DeltaZero^{2} \left(\DeltaZero - 1\right) \left(\DeltaZero + 1\right) \left(29 \DeltaZero^{2} - 3 \DeltaZero - 17\right)}{72}\end{aligned}$\\[4pt]
\addlinespace[4pt]
$3$ & $1$ & $\begin{aligned}[t]&-\frac{\DeltaZero^{2} \left(\DeltaZero - 2\right) \left(\DeltaZero - 1\right) \left(\DeltaZero + 1\right)}{576}n(n+1)\\[-1pt]&\quad\times\bigl(93 \DeltaZero^{3}+70 \DeltaZero^{2}-205 \DeltaZero-150\bigr)\\[-1pt]&-\frac{\DeltaZero^{2} \left(\DeltaZero - 1\right)^{2} \left(\DeltaZero + 1\right)}{576}\\[-1pt]&\quad\times\bigl(103 \DeltaZero^{3}+195 \DeltaZero^{2}+20 \DeltaZero-60\bigr)\end{aligned}$\\[4pt]
\bottomrule\end{longtable}\endgroup

\begingroup\small\setlength{\tabcolsep}{3pt}
\begin{longtable}{@{}p{.055\linewidth}p{.22\linewidth}p{.698\linewidth}@{}}
\caption{Full $f_k^{(1,2)}(n)$: 1PN, double exchange. For $k=1,3$, multiply the last column by $(2n+1)$.}\label{supp:classicalFamiliesgeneralG2PN1}\\
\toprule $k$ & Parameter factor & $f_k$ contribution ($k=0,2$); divided by $2n+1$ ($k=1,3$)\\\midrule\endfirsthead
\toprule $k$ & Parameter factor & $f_k$ contribution ($k=0,2$); divided by $2n+1$ ($k=1,3$)\\\midrule\endhead
$0$ & $\mathscr C_{110}$ & $\DeltaZero \left(\DeltaZero + 1\right)$\\[4pt]
$0$ & $\mathscr C_{111}$ & $\DeltaZero \left(\DeltaZero - 1\right)$\\[4pt]
$0$ & $\mathscr C_{120}$ & $1$\\[4pt]
\addlinespace[4pt]
$1$ & $\mathscr C_{110}$ & $\frac{\DeltaZero^{2} \left(\DeltaZero + 1\right) \left(5 \DeltaZero + 3\right)}{4}$\\[4pt]
$1$ & $\mathscr C_{111}$ & $\frac{\DeltaZero^{2} \left(\DeltaZero - 1\right) \left(5 \DeltaZero - 7\right)}{4}$\\[4pt]
$1$ & $\mathscr C_{120}$ & $\DeltaZero \left(2 \DeltaZero - 1\right)$\\[4pt]
\addlinespace[4pt]
$2$ & $\mathscr C_{110}$ & $\begin{aligned}[t]&\frac{\DeltaZero^{2} \left(\DeltaZero - 1\right) \left(\DeltaZero + 1\right) \left(11 \DeltaZero^{2} + 24 \DeltaZero + 16\right)}{6}n(n+1)\\[-1pt]&+\frac{\DeltaZero^{2} \left(\DeltaZero + 1\right) \left(\DeltaZero + 2\right) \left(29 \DeltaZero^{2} - 3 \DeltaZero - 14\right)}{36}\end{aligned}$\\[4pt]
$2$ & $\mathscr C_{111}$ & $\begin{aligned}[t]&\frac{\DeltaZero^{2} \left(\DeltaZero - 2\right) \left(\DeltaZero - 1\right) \left(11 \DeltaZero^{2} - 9 \DeltaZero - 8\right)}{6}n(n+1)\\[-1pt]&+\frac{\DeltaZero^{2} \left(\DeltaZero - 1\right)}{36}\\[-1pt]&\quad\times\bigl(29 \DeltaZero^{3}-61 \DeltaZero^{2}+10 \DeltaZero+28\bigr)\end{aligned}$\\
\bottomrule\end{longtable}\endgroup

\begingroup\small\setlength{\tabcolsep}{3pt}
\begin{longtable}{@{}p{.055\linewidth}p{.22\linewidth}p{.698\linewidth}@{}}
\caption{Full $f_k^{(2,2)}(n)$: 2PN, double exchange. For $k=1,3$, multiply the last column by $(2n+1)$.}\label{supp:classicalFamiliesgeneralG2PN2}\\
\toprule $k$ & Parameter factor & $f_k$ contribution ($k=0,2$); divided by $2n+1$ ($k=1,3$)\\\midrule\endfirsthead
\toprule $k$ & Parameter factor & $f_k$ contribution ($k=0,2$); divided by $2n+1$ ($k=1,3$)\\\midrule\endhead
$0$ & $\mathscr C_{110}^{2}$ & $-\frac{\left(\DeltaZero + 1\right)^{2}}{2}$\\[4pt]
$0$ & $\mathscr C_{110} \mathscr C_{111}$ & $-\left(\DeltaZero - 1\right) \left(\DeltaZero + 1\right)$\\[4pt]
$0$ & $\mathscr C_{111}^{2}$ & $-\frac{\left(\DeltaZero - 1\right)^{2}}{2}$\\[4pt]
$0$ & $\mathscr C_{210}$ & $\DeltaZero \left(\DeltaZero + 2\right)$\\[4pt]
$0$ & $\mathscr C_{211}$ & $\DeltaZero^{2}$\\[4pt]
$0$ & $\mathscr C_{212}$ & $\DeltaZero \left(\DeltaZero - 2\right)$\\[4pt]
$0$ & $\mathscr C_{220}$ & $1$\\[4pt]
$0$ & $\mathscr C_{221}$ & $1$\\
\bottomrule\end{longtable}\endgroup

\begingroup\small\setlength{\tabcolsep}{3pt}
\begin{longtable}{@{}p{.055\linewidth}p{.22\linewidth}p{.698\linewidth}@{}}
\caption{Full $f_k^{(0,3)}(n)$: N, triple exchange. For $k=1,3$, multiply the last column by $(2n+1)$.}\label{supp:classicalFamiliesgeneralG3PN0}\\
\toprule $k$ & Parameter factor & $f_k$ contribution ($k=0,2$); divided by $2n+1$ ($k=1,3$)\\\midrule\endfirsthead
\toprule $k$ & Parameter factor & $f_k$ contribution ($k=0,2$); divided by $2n+1$ ($k=1,3$)\\\midrule\endhead
$0$ & $1$ & $-\frac{\DeltaZero^{4}}{2}$\\[4pt]
\addlinespace[4pt]
$1$ & $1$ & $-\frac{\DeltaZero^{3} \left(\DeltaZero - 1\right) \left(17 \DeltaZero^{2} + 14 \DeltaZero + 1\right)}{16}$\\[4pt]
\addlinespace[4pt]
$2$ & $1$ & $\begin{aligned}[t]&-\frac{\DeltaZero^{3} \left(\DeltaZero - 1\right) \left(\DeltaZero + 1\right)}{24}n(n+1)\\[-1pt]&\quad\times\bigl(67 \DeltaZero^{3}-26 \DeltaZero^{2}-76 \DeltaZero-10\bigr)\\[-1pt]&-\frac{\DeltaZero^{3} \left(\DeltaZero - 1\right) \left(\DeltaZero + 1\right)}{144}\\[-1pt]&\quad\times\bigl(169 \DeltaZero^{3}+22 \DeltaZero^{2}-124 \DeltaZero-22\bigr)\end{aligned}$\\[4pt]
\addlinespace[4pt]
$3$ & $1$ & $\begin{aligned}[t]&-\frac{\DeltaZero^{3} \left(\DeltaZero - 1\right) \left(\DeltaZero + 1\right)}{1152}n(n+1)\\[-1pt]&\quad\times\bigl(1059 \DeltaZero^{5}-655 \DeltaZero^{4}-3519 \DeltaZero^{3}+875 \DeltaZero^{2}+2892 \DeltaZero\\[-1pt]&\qquad +500\bigr)\\[-1pt]&-\frac{\DeltaZero^{3} \left(\DeltaZero - 1\right)^{2} \left(\DeltaZero + 1\right)}{576}\\[-1pt]&\quad\times\bigl(519 \DeltaZero^{4}+998 \DeltaZero^{3}+152 \DeltaZero^{2}-431 \DeltaZero-122\bigr)\end{aligned}$\\[4pt]
\bottomrule\end{longtable}\endgroup

\begingroup\small\setlength{\tabcolsep}{3pt}
\begin{longtable}{@{}p{.055\linewidth}p{.22\linewidth}p{.698\linewidth}@{}}
\caption{Full $f_k^{(1,3)}(n)$: 1PN, triple exchange. For $k=1,3$, multiply the last column by $(2n+1)$.}\label{supp:classicalFamiliesgeneralG3PN1}\\
\toprule $k$ & Parameter factor & $f_k$ contribution ($k=0,2$); divided by $2n+1$ ($k=1,3$)\\\midrule\endfirsthead
\toprule $k$ & Parameter factor & $f_k$ contribution ($k=0,2$); divided by $2n+1$ ($k=1,3$)\\\midrule\endhead
$0$ & $\mathscr C_{110}$ & $\frac{\DeltaZero^{2} \left(\DeltaZero + 1\right) \left(3 \DeltaZero + 1\right)}{2}$\\[4pt]
$0$ & $\mathscr C_{111}$ & $\frac{\DeltaZero^{2} \left(\DeltaZero - 1\right) \left(3 \DeltaZero - 1\right)}{2}$\\[4pt]
$0$ & $\mathscr C_{120}$ & $2 \DeltaZero^{2}$\\[4pt]
\addlinespace[4pt]
$1$ & $\mathscr C_{110}$ & $\frac{3 \DeltaZero^{2} \left(\DeltaZero + 1\right)^{2} \left(17 \DeltaZero^{2} - 3 \DeltaZero - 2\right)}{16}$\\[4pt]
$1$ & $\mathscr C_{111}$ & $\begin{aligned}[t]&\frac{\DeltaZero^{2} \left(3 \DeltaZero - 3\right)}{16}\\[-1pt]&\quad\times\bigl(17 \DeltaZero^{3}-20 \DeltaZero^{2}-3 \DeltaZero+2\bigr)\end{aligned}$\\[4pt]
$1$ & $\mathscr C_{120}$ & $\frac{3 \DeltaZero^{2} \left(4 \DeltaZero^{2} - \DeltaZero - 1\right)}{2}$\\[4pt]
\addlinespace[4pt]
$2$ & $\mathscr C_{110}$ & $\begin{aligned}[t]&\frac{\DeltaZero^{2} \left(\DeltaZero - 1\right) \left(\DeltaZero + 1\right)^{2}}{24}n(n+1)\\[-1pt]&\quad\times\bigl(201 \DeltaZero^{3}+257 \DeltaZero^{2}-16 \DeltaZero-22\bigr)\\[-1pt]&+\frac{\DeltaZero^{2} \left(\DeltaZero + 1\right)}{144}\\[-1pt]&\quad\times\bigl(507 \DeltaZero^{5}+911 \DeltaZero^{4}-283 \DeltaZero^{3}-585 \DeltaZero^{2}-8 \DeltaZero+34\bigr)\end{aligned}$\\[4pt]
$2$ & $\mathscr C_{111}$ & $\begin{aligned}[t]&\frac{\DeltaZero^{2} \left(\DeltaZero - 1\right) \left(3 \DeltaZero + 1\right)}{24}n(n+1)\\[-1pt]&\quad\times\bigl(67 \DeltaZero^{4}-160 \DeltaZero^{3}+33 \DeltaZero^{2}+94 \DeltaZero-22\bigr)\\[-1pt]&+\frac{\DeltaZero^{2} \left(\DeltaZero - 1\right) \left(3 \DeltaZero + 1\right)}{144}\\[-1pt]&\quad\times\bigl(169 \DeltaZero^{4}-316 \DeltaZero^{3}+15 \DeltaZero^{2}+178 \DeltaZero-34\bigr)\end{aligned}$\\
\bottomrule\end{longtable}\endgroup

\begingroup\small\setlength{\tabcolsep}{3pt}
\begin{longtable}{@{}p{.055\linewidth}p{.22\linewidth}p{.698\linewidth}@{}}
\caption{Full $f_k^{(2,3)}(n)$: 2PN, triple exchange. For $k=1,3$, multiply the last column by $(2n+1)$.}\label{supp:classicalFamiliesgeneralG3PN2}\\
\toprule $k$ & Parameter factor & $f_k$ contribution ($k=0,2$); divided by $2n+1$ ($k=1,3$)\\\midrule\endfirsthead
\toprule $k$ & Parameter factor & $f_k$ contribution ($k=0,2$); divided by $2n+1$ ($k=1,3$)\\\midrule\endhead
$0$ & $\mathscr C_{110}^{2}$ & $-\frac{\DeltaZero \left(\DeltaZero + 1\right)^{2} \left(3 \DeltaZero + 2\right)}{2}$\\[4pt]
$0$ & $\mathscr C_{110} \mathscr C_{111}$ & $-\DeltaZero^{2} \left(\DeltaZero + 1\right) \left(3 \DeltaZero - 3\right)$\\[4pt]
$0$ & $\mathscr C_{110} \mathscr C_{120}$ & $-2 \DeltaZero \left(\DeltaZero + 1\right)$\\[4pt]
$0$ & $\mathscr C_{111}^{2}$ & $-\frac{\DeltaZero \left(\DeltaZero - 1\right)^{2} \left(3 \DeltaZero - 2\right)}{2}$\\[4pt]
$0$ & $\mathscr C_{111} \mathscr C_{120}$ & $-\DeltaZero \left(2 \DeltaZero - 2\right)$\\[4pt]
$0$ & $\mathscr C_{210}$ & $\frac{\DeltaZero^{2} \left(\DeltaZero + 2\right) \left(3 \DeltaZero + 2\right)}{2}$\\[4pt]
$0$ & $\mathscr C_{211}$ & $\frac{3 \DeltaZero^{4}}{2}$\\[4pt]
$0$ & $\mathscr C_{212}$ & $\frac{\DeltaZero^{2} \left(\DeltaZero - 2\right) \left(3 \DeltaZero - 2\right)}{2}$\\
\bottomrule\end{longtable}\endgroup


\begin{center}
{\Large\bfseries Supplementary Note 4: Unexpanded single-exchange anomalous dimensions}\\[1ex]
{\large A bulk Hamiltonian approach to the analytic conformal bootstrap}\\[1ex]
R. Loganayagam and Avi Wadhwa
\end{center}
We give the leading-family inversion of the full crossed-block logarithmic profile and its first three excited radial families, obtained using the projected recurrence of Section~5.5 of the main paper. These expressions are exact in the external dimensions and spin for this projected single-exchange contribution. The spin domain, projection qualifications and exceptional-dimensional limits are those of Sections~5.3 and 5.5. In particular an independent higher-radial physical inversion at generic exchanged spin and unequal external dimensions is a separate check.

We use $\Delta_0=(D-2)/2$, $\tau_{\rm ex}=\Delta_{\rm ex}-s_{\rm ex}$, $a=(\Delta_{\rm ex}+s_{\rm ex})/2$, $b=\tau_{\rm ex}/2-\Delta_0$. We write $(v)_m=\Gamma(v+m)/\Gamma(v)$. Here $\Delta_1,\Delta_2$ are the constituent dimensions, $\Delta_{\rm ex}$ and $s_{\rm ex}$ are the exchanged dimension and nonnegative integer spin, and $\gamma_{n,j}$ denotes the single-exchange anomalous dimension including the coupling. The anomalous dimensions below include the crossed-channel OPE product $f_{\rm ex}$, in the block convention with unit leading collinear coefficient. Its relation to the bulk coupling $g$, defined by $\mathscr C_{010}=-1$, is given through 2PN in Section~6.9 of the main paper. We use $J=\hbar(j+\Delta_0)$, $r_c^2=J/(\mu_m\omA)$ and $x=\omA J/(\mu_m c^2)$, with $\mu_m=m_1m_2/(m_1+m_2)$, $\nu_m=\mu_m/(m_1+m_2)$ and $\omA=c/L$.

We also use
\begin{equation}\label{eq:note4-st}
\begin{split}
&s=\frac{\Delta_1+\Delta_2}{2},\qquad t=\frac{\Delta_1-\Delta_2}{2},\\[2pt]
&\lambda_{\rm ex}=\frac{\Delta_{\rm ex}(\Delta_{\rm ex}-2\Delta_0-2)+s_{\rm ex}(s_{\rm ex}+2\Delta_0)}{2}.
\end{split}
\end{equation}

\section*{Leading radial family}
The normalized coefficients of the potential branch of the crossed-block logarithmic profile are given by $A_0=1$ and, through 2PN,
\begin{equation}\label{eq:note4-A12}
\begin{split}
A_1&=\frac{(a-1)b}{1-\Delta_0-s_{\rm ex}}\frac{\mathcal F_1}{\mathcal F_0},\qquad
A_2=\frac{(a-2)_2(b)_2}{2(1-\Delta_0-s_{\rm ex})_2}\frac{\mathcal F_2}{\mathcal F_0},\\[2pt]
\mathcal F_k&={}_4F_3\!\left(\begin{matrix}
-s_{\rm ex},\ 1-2\Delta_0-s_{\rm ex},\ b,\ b+k\\
2b,\ 1-\Delta_0-s_{\rm ex},\ 1-\Delta_0-s_{\rm ex}+k
\end{matrix};1\right),\qquad k=0,1,2.
\end{split}
\end{equation}
Inverting the first three powers of the potential profile gives the finite-spin leading-family input through 2PN:
\begin{equation}\label{eq:note4-gamma0pot}
\begin{split}
\left.\gamma_{0,j}\right|_{\rm pot,\,2PN}={}&-2f_{\rm ex}
\frac{\Gamma(2a)\Gamma(a+b)\Gamma(a-b)}{\Gamma(a)^4}\mathcal F_0
\sum_{k=0}^2 A_k\\
&\times\frac{\Gamma(\Delta_1)\Gamma(\Delta_2)}
{\Gamma(\Delta_1-\Delta_0+k)\Gamma(\Delta_2-\Delta_0+k)}\\
&\times\frac{\Gamma(j+1)\Gamma(\Delta_1+\Delta_2+j-\Delta_0+k-1)}
{\Gamma(j+\Delta_0-k+1)\Gamma(\Delta_1+\Delta_2+j-1)}.
\end{split}
\end{equation}
The Gamma-function moments in this expression have not been expanded in the external dimensions or spin. The label 2PN denotes the truncation of the potential profile; the regular branch is not included here. For the full unexpanded inversion, including both branches and all powers of the potential profile, the leading-family input is
\begin{equation}\label{eq:gamma0exact}
\begin{split}
\gamma_{0,j}={}&-\frac{2f_{\rm ex}\Gamma(2a)}{\pi^2\Gamma(a)^2}
\frac{\Gamma(\Delta_1)\Gamma(\Delta_2)\Gamma(j+1)}{\Gamma(\Delta_1+\Delta_2+j-1)}\\
&\times\frac{\Gamma(\Delta_1+j)\Gamma(\Delta_2+j)}{\Gamma(\Delta_1+\Delta_2+2j)}\\
&\times\sin\!\left[\pi\left(\tfrac{\tau_{\rm ex}}2-\Delta_1\right)\right]
\sin\!\left[\pi\left(\tfrac{\tau_{\rm ex}}2-\Delta_2\right)\right]\\
&\times\sum_{q=0}^{s_{\rm ex}}\binom{s_{\rm ex}}q
\frac{(1-2\Delta_0-s_{\rm ex})_q(b)_q^2}{(2b)_q(1-\Delta_0-s_{\rm ex})_q(a+b)_q}\sum_{m=0}^{\infty}\frac{(a)_m^2}{m!(a+b+q)_m}\\
&\times\frac{\Gamma(\tfrac{\tau_{\rm ex}}2+q+m-\Delta_1+1)\Gamma(\Delta_1+\Delta_2+j-1+s_{\rm ex}-q)}
{\Gamma(\Delta_2+j+m+a)}\\
&\times {}_3F_2\!\left(\begin{matrix}
\Delta_2+j,\ \Delta_2+j,\ \Delta_1+\Delta_2+j-1+s_{\rm ex}-q\\
\Delta_1+\Delta_2+2j,\ \Delta_2+j+m+a
\end{matrix};1\right).
\end{split}
\end{equation}

The series is continued from its convergence domain, with the sine and Gamma factors taken together.

\clearpage
\section*{Excited radial families}
The first three excited radial families are given in Tables~\ref{tab:gamma1}--\ref{tab:gamma3}. Each entry is the explicit coefficient of $\gamma_{0,j+r}$, with the external dimensions and OPE product held fixed. Continuation rows marked with the same $r$ belong to one coefficient. For the full projected contribution, evaluate $\gamma_{0,j+r}$ using Eq.~\eqref{eq:gamma0exact}; for the potential contribution through 2PN, use Eq.~\eqref{eq:note4-gamma0pot}.

\begingroup\small
\setlength{\tabcolsep}{3pt}\renewcommand{\arraystretch}{1.1}
\begin{longtable}{@{}>{\centering\arraybackslash}p{.09\linewidth}p{.89\linewidth}@{}}
\caption{The anomalous dimension $\gamma_{1,j}$ is the sum of the listed coefficients multiplied by $\gamma_{0,j+r}$, for $r=0,\ldots,2$.}\label{tab:gamma1}\label{eq:gamma1exact}\\
\toprule $r$ & Coefficient of $\gamma_{0,j+r}$\\\midrule\endfirsthead
\multicolumn{2}{@{}l}{\small Table \thetable\ (continued)}\\
\toprule $r$ & Coefficient of $\gamma_{0,j+r}$\\\midrule\endhead
\bottomrule\endlastfoot
$0$ & $\begin{aligned}[t]
&- \frac{\bigl(- \Delta_0 + s\bigr)\bigl(\Delta_0 + j + 1\bigr)\bigl(j + s + t\bigr)\bigl(j + s - t\bigr)\bigl(- 2\Delta_0 + j + 2s\bigr)}{\bigl(j + s\bigr)\bigl(j + 2s\bigr)\bigl(2j + 2s + 1\bigr)\bigl(- \Delta_0 + s + t\bigr)\bigl(- \Delta_0 + s - t\bigr)}\\[0pt]
&\mkern4mu \times \bigl(- \Delta_0 + j + 2s - 1\bigr)\end{aligned}$\\[5pt]
\midrule
$1$ & $\begin{aligned}[t]
&\frac{\bigl(- \Delta_0 + s\bigr)\bigl(\Delta_0 + j + 1\bigr)\bigl(- \Delta_0 + j + 2s\bigr)}{\bigl(j + 1\bigr)\bigl(j + 2s\bigr)\bigl(- \Delta_0 + s + t\bigr)\bigl(- \Delta_0 + s - t\bigr)}\\[0pt]
&\mkern4mu \times \Biggl[2\lambda_{\rm ex}+s\bigl(- 2\Delta_0 + s - 1\bigr)\\[0pt]
&\mkern8mu +\bigl(j + s\bigr)\bigl(j + s + 1\bigr)-2(s^2+t^2)+4(\Delta_0+1)s\\[0pt]
&\mkern8mu +\frac{t^{2}\left(- \Delta_0 + s - 1\right)}{- \Delta_0 + s}\left(1+\frac{\bigl(s - 1\bigr)\bigl(- 2\Delta_0 + s\bigr)}{\bigl(j + s\bigr)\bigl(j + s + 1\bigr)}\right)\Biggr]\end{aligned}$\\[5pt]
\midrule
$2$ & $\begin{aligned}[t]
&- \frac{\bigl(- \Delta_0 + s\bigr)\bigl(2\Delta_0 + j + 1\bigr)\bigl(\Delta_0 + j + 2\bigr)\bigl(- \Delta_0 + j + 2s\bigr)\bigl(j + s + t + 1\bigr)}{\bigl(j + 1\bigr)\bigl(j + s + 1\bigr)\bigl(2j + 2s + 1\bigr)\bigl(- \Delta_0 + s + t\bigr)\bigl(- \Delta_0 + s - t\bigr)}\\[0pt]
&\mkern4mu \times \bigl(j + s - t + 1\bigr)\end{aligned}$\\[5pt]
\end{longtable}\endgroup

\begingroup\small
\setlength{\tabcolsep}{3pt}\renewcommand{\arraystretch}{1.1}
\begin{longtable}{@{}>{\centering\arraybackslash}p{.09\linewidth}p{.89\linewidth}@{}}
\caption{The anomalous dimension $\gamma_{2,j}$ is the sum of the listed coefficients multiplied by $\gamma_{0,j+r}$, for $r=0,\ldots,4$.}\label{tab:gamma2}\label{eq:gamma2exact}\\
\toprule $r$ & Coefficient of $\gamma_{0,j+r}$\\\midrule\endfirsthead
\multicolumn{2}{@{}l}{\small Table \thetable\ (continued)}\\
\toprule $r$ & Coefficient of $\gamma_{0,j+r}$\\\midrule\endhead
\bottomrule\endlastfoot
$0$ & $\begin{aligned}[t]
&\frac{\bigl(\Delta_0 + j + 1\bigr)\bigl(- \Delta_0 + s + 1\bigr)\bigl(- 2\Delta_0 + 2s + 1\bigr)\bigl(\Delta_0 + j + 2\bigr)\bigl(j + s + t\bigr)}{4\bigl(j + s\bigr)\bigl(j + 2s\bigr)\bigl(j + s + 1\bigr)\bigl(2j + 2s + 1\bigr)\bigl(j + 2s + 2\bigr)}\\[0pt]
&\mkern4mu \times \frac{\bigl(j + s - t\bigr)\bigl(- \Delta_0 + j + 2s\bigr)\bigl(- 2\Delta_0 + j + 2s\bigr)\bigl(j + s + t + 1\bigr)}{\bigl(2j + 2s + 3\bigr)\bigl(- \Delta_0 + s + t\bigr)\bigl(- \Delta_0 + s - t\bigr)\bigl(- \Delta_0 + s + t + 1\bigr)}\\[0pt]
&\mkern4mu \times \frac{\bigl(j + s - t + 1\bigr)\bigl(- \Delta_0 + j + 2s - 1\bigr)\bigl(- 2\Delta_0 + j + 2s + 2\bigr)}{\bigl(- \Delta_0 + s - t + 1\bigr)}\end{aligned}$\\[5pt]
\midrule
$1$ & $\begin{aligned}[t]
&- \frac{\bigl(\Delta_0 + j + 1\bigr)\bigl(- \Delta_0 + s + 1\bigr)\bigl(- 2\Delta_0 + 2s + 1\bigr)\bigl(\Delta_0 + j + 2\bigr)}{4\bigl(j + 1\bigr)\bigl(j + s + 1\bigr)\bigl(j + 2s + 2\bigr)\bigl(2j + 2s + 3\bigr)\bigl(- \Delta_0 + s + t\bigr)}\\[0pt]
&\mkern4mu \times \frac{\bigl(- \Delta_0 + j + 2s\bigr)\bigl(j + s + t + 1\bigr)\bigl(j + s - t + 1\bigr)}{\bigl(- \Delta_0 + s - t\bigr)\bigl(- \Delta_0 + s + t + 1\bigr)\bigl(- \Delta_0 + s - t + 1\bigr)}\\[0pt]
&\mkern4mu \times\Biggl\{\frac{\bigl(- \Delta_0 + j + 2s\bigr)\bigl(- 2\Delta_0 + j + 2s + 2\bigr)}{\bigl(j + 2s\bigr)}\\[0pt]
&\mkern6mu \times \Biggl[2\lambda_{\rm ex}+s\bigl(- 2\Delta_0 + s - 1\bigr)\\[0pt]
&\mkern10mu +\bigl(j + s\bigr)\bigl(j + s + 1\bigr)-2(s^2+t^2)+4(\Delta_0+1)s\end{aligned}$\\
\end{longtable}\endgroup

\begingroup\small
\setlength{\tabcolsep}{3pt}\renewcommand{\arraystretch}{1.1}
\begin{longtable}{@{}>{\centering\arraybackslash}p{.09\linewidth}p{.89\linewidth}@{}}
\caption{The anomalous dimension $\gamma_{3,j}$ is the sum of the listed coefficients multiplied by $\gamma_{0,j+r}$, for $r=0,\ldots,6$.}\label{tab:gamma3}\label{eq:gamma3exact}\\
\toprule $r$ & Coefficient of $\gamma_{0,j+r}$\\\midrule\endfirsthead
\multicolumn{2}{@{}l}{\small Table \thetable\ (continued)}\\
\toprule $r$ & Coefficient of $\gamma_{0,j+r}$\\\midrule\endhead
\bottomrule\endlastfoot
$0$ & $\begin{aligned}[t]
&- \frac{\bigl(\Delta_0 + j + 1\bigr)\bigl(- \Delta_0 + s + 1\bigr)\bigl(\Delta_0 + j + 2\bigr)\bigl(- \Delta_0 + s + 2\bigr)\bigl(\Delta_0 + j + 3\bigr)}{12\bigl(j + s\bigr)\bigl(j + 2s\bigr)\bigl(j + s + 1\bigr)\bigl(2j + 2s + 1\bigr)\bigl(j + s + 2\bigr)\bigl(j + 2s + 2\bigr)}\\[0pt]
&\mkern4mu \times \frac{\bigl(- 2\Delta_0 + 2s + 3\bigr)\bigl(j + s + t\bigr)\bigl(j + s - t\bigr)\bigl(- \Delta_0 + j + 2s\bigr)}{\bigl(2j + 2s + 3\bigr)\bigl(j + 2s + 4\bigr)\bigl(2j + 2s + 5\bigr)\bigl(- \Delta_0 + s + t\bigr)\bigl(- \Delta_0 + s - t\bigr)}\\[0pt]
&\mkern4mu \times \frac{\bigl(- 2\Delta_0 + j + 2s\bigr)\bigl(j + s + t + 1\bigr)\bigl(j + s - t + 1\bigr)\bigl(- \Delta_0 + j + 2s + 1\bigr)}{\bigl(- \Delta_0 + s + t + 1\bigr)\bigl(- \Delta_0 + s - t + 1\bigr)\bigl(- \Delta_0 + s + t + 2\bigr)\bigl(- \Delta_0 + s - t + 2\bigr)}\\[0pt]
&\mkern4mu \times \bigl(- \Delta_0 + j + 2s - 1\bigr)\bigl(j + s + t + 2\bigr)\bigl(j + s - t + 2\bigr)\bigl(- 2\Delta_0 + j + 2s + 2\bigr)\\[0pt]
&\mkern4mu \times \bigl(- 2\Delta_0 + j + 2s + 4\bigr)\end{aligned}$\\
\end{longtable}\endgroup

\section*{Conserved exchange}
For $\Delta_{\rm ex}=s_{\rm ex}+2\Delta_0$, we have $b=0$, $a=s_{\rm ex}+\Delta_0$ and $\mathcal F_0=1$ at generic dimension. Equation~\eqref{eq:gamma0exact} reduces to
\begin{equation}
\begin{split}
\gamma_{0,j}={}&-2f_{\rm ex}\frac{\Gamma(2a)}{\Gamma(a)^2}
\frac{\Gamma(\Delta_1)\Gamma(\Delta_2)}
{\Gamma(\Delta_1-\Delta_0)\Gamma(\Delta_2-\Delta_0)}\\
&\times\frac{\Gamma(j+1)\Gamma(\Delta_1+\Delta_2+j-\Delta_0-1)}{\Gamma(j+\Delta_0+1)\Gamma(\Delta_1+\Delta_2+j-1)}.
\end{split}
\end{equation}

\begin{equation}
\begin{split}
\frac{\gamma_{n,j}}{\gamma_{0,j}}={}&\frac{(\Delta_1+\Delta_2+j-\Delta_0-1)_{2n}}{(\Delta_1+\Delta_2+j-1)_{2n}}\\
&\times\sum_{h=0}^n\sum_{k=0}^{n-h}\frac{\binom{n}{h+k}(\Delta_0-h)_{2h}(s_{\rm ex}+\Delta_0-k)_{2k}}{h!\,k!\,(\Delta_1-\Delta_0)_k(\Delta_2-\Delta_0)_k}\\
&\times\frac{(\Delta_1+\Delta_2-2\Delta_0+n-h-1)_h(\Delta_1+\Delta_2-2\Delta_0+n-1)_k}
{(j+\Delta_0+1)_h(\Delta_1+\Delta_2+j-\Delta_0+2n-h-1)_h},\\
&\hspace{5cm} n=1,2,3.
\end{split}
\end{equation}
For $D=4$ and $\Delta_1=\Delta_2=\Delta$, the equal-dimension comparison with Alday, Bissi and Perlmutter (\href{https://arxiv.org/abs/1705.02318}{arXiv:1705.02318}, Eq.~(41) and Appendix~B) reads
\begin{equation}
\frac{\gamma_{n,j}^{(s_{\rm ex})}}{\gamma_{0,j}^{(s_{\rm ex})}}
=\frac{j+2\Delta-2}{j+2\Delta+2n-2}
\sum_{h=0}^{\min(n,s_{\rm ex})}
\frac{(-n)_h(n+2\Delta-3)_h(-s_{\rm ex})_h(s_{\rm ex}+1)_h}{(\Delta-1)_h^2(h!)^2}.
\end{equation}


\begin{center}
{\Large\bfseries Supplementary Note 5: Unexpanded single-exchange spectral coefficients}\\[1ex]
{\large A bulk Hamiltonian approach to the analytic conformal bootstrap}\\[1ex]
R. Loganayagam and Avi Wadhwa
\end{center}
We expand the projected single-exchange anomalous dimensions of Supplementary Note~4 at fixed radial level and fixed orbital scale, through third inverse-spin order. The functions below retain the full dependence on the orbital scale, including the regular branch of the crossed-block profile. The projection and spin-domain qualifications of Section~5.5 of the main paper apply.

We use $\Delta_0=(D-2)/2$, $\tau_{\rm ex}=\Delta_{\rm ex}-s_{\rm ex}$, $a=(\Delta_{\rm ex}+s_{\rm ex})/2$, $b=\tau_{\rm ex}/2-\Delta_0$. We write $(v)_m=\Gamma(v+m)/\Gamma(v)$. Here $\Delta_{\rm ex}$ and $s_{\rm ex}$ are the exchanged dimension and nonnegative integer spin. We retain the crossed-channel OPE product $f_{\rm ex}$ and the external Gamma-function factors in the anomalous dimensions. The relation of the OPE product to the bulk coupling $g$, defined by $\mathscr C_{010}=-1$, is given through 2PN in Section~6.9 of the main paper. We use $J=\hbar(j+\Delta_0)$, $r_c^2=J/(\mu_m\omA)$ and $x=\omA J/(\mu_m c^2)$, with $\mu_m=m_1m_2/(m_1+m_2)$, $\nu_m=\mu_m/(m_1+m_2)$ and $\omA=c/L$.
Here $\lambda_{\rm ex}=[\Delta_{\rm ex}(\Delta_{\rm ex}-2\Delta_0-2)+s_{\rm ex}(s_{\rm ex}+2\Delta_0)]/2$ and the inverse-spin expansion uses the exact mass-dimension relation $\Delta_i=\Delta_0+1+\sqrt{(\Delta_0+1)^2+m_i^2c^4/(\hbar\omA)^2}$. With $y_*=[x(1+\nu_m x)]^{-1}$ the inverse-spin coefficients are defined by
\begin{equation}\label{supp:exact:fseries}
\begin{split}
\gamma_{n,j}^{(1)}={}&2f_{\rm ex}\frac{\Gamma(2a)\Gamma(a+b)\Gamma(a-b)}{\Gamma(a)^4}\mathcal F_0
\frac{\Gamma(\Delta_1)\Gamma(\Delta_2)}{\Gamma(\Delta_1-\Delta_0)\Gamma(\Delta_2-\Delta_0)}\\
&\times\frac{(\nu_m x)^{\Delta_0}}{(j+\Delta_0)^{2\Delta_0}}
\Bigg[\sum_{k=0}^3\frac{\sum_{r=0}^k n^r f_{kr}^{(1)}(x)}{(j+\Delta_0)^k}
+O((j+\Delta_0)^{-4})\Bigg].
\end{split}
\end{equation}
The coefficient functions are untruncated in $x$; the external Gamma-function ratios have been kept exact outside the inverse-spin expansion. The finite spin sums and connection coefficients are evaluated at generic parameters before taking conserved or exceptional-dimensional limits.

For comparison with the local oscillator spectrum, Eq.~\eqref{supp:exact:fseries} gives
\begin{equation}\label{supp:f-bulk-normalization}
\begin{split}
\frac{\hbar\omA r_c^{2\Delta_0}}{g}\gamma_{n,j}^{(1)}={}&
\frac{2\hbar\omA f_{\rm ex}}{g}\left(\frac{c}{\omA}\right)^{2\Delta_0}
\frac{\Gamma(2a)\Gamma(a+b)\Gamma(a-b)}{\Gamma(a)^4}\mathcal F_0\\
&\times\prod_{i=1}^2\left[\frac{\Gamma(\Delta_i)}{\Gamma(\Delta_i-\Delta_0)}
\left(\frac{\hbar\omA}{m_i c^2}\right)^{\Delta_0}\right]\\
&\times\Bigg[\sum_{k=0}^3\frac{\sum_{r=0}^k n^r f_{kr}^{(1)}(x)}{(j+\Delta_0)^k}
+O((j+\Delta_0)^{-4})\Bigg].
\end{split}
\end{equation}
To obtain the local Wilson coefficients of Section~6.4 of the main paper, use the potential branch of the functions below, substitute the relation between $g$ and $f_{\rm ex}$ from Section~6.9, and expand the entire right-hand side through 2PN. In particular the external Gamma-function ratios and the quantum corrections to the coupling must be expanded together, using $\hbar\omA/(\mu_m c^2)=x/(j+\Delta_0)$. The resulting terms at each inverse-spin order give the coefficients in the bulk normalization, including the lower radial powers. The common factor does not affect the highest radial power at a given inverse-spin order. The relation to $g$ is only determined through 2PN; Eq.~\eqref{supp:exact:fseries} does not require this truncation.

\section*{Spectral coefficient functions}
We use the normalization $\mathcal F_0$ of Supplementary Note~4,
\begin{equation}\label{supp:f-norm}
\mathcal F_0={}_4F_3\!\left(\begin{matrix}
-s_{\rm ex},\ 1-2\Delta_0-s_{\rm ex},\ b,\ b\\
2b,\ 1-\Delta_0-s_{\rm ex},\ 1-\Delta_0-s_{\rm ex}
\end{matrix};1\right).
\end{equation}
The leading coefficient is
\begin{equation}\label{supp:f00}
\begin{split}
f_{00}^{(1)}(x)={}&-\frac{x^{\Delta_0}\Gamma(a)^2}{\Gamma(a+b)\Gamma(a-b)\mathcal F_0}
\sum_{q=0}^{s_{\rm ex}}\binom{s_{\rm ex}}q
\frac{(1-2\Delta_0-s_{\rm ex})_q(b)_q^2}{(2b)_q(1-\Delta_0-s_{\rm ex})_q(a+b)_q}\\
&\times y_*^{\tau_{\rm ex}/2+q}\,{}_2F_1(a,b+q;a+b+q;-y_*).
\end{split}
\end{equation}
The remaining coefficients share the same finite hypergeometric sum. For $1\leq k\leq 3$ and $0\leq r\leq k$,
\begin{equation}\label{supp:f-common}
\begin{split}
f_{kr}^{(1)}(x)={}&-\frac{x^{\Delta_0}\Gamma(a)^2}{\Gamma(a+b)\Gamma(a-b)\mathcal F_0(1+\nu_m x)^k}
\sum_{q=0}^{s_{\rm ex}}\binom{s_{\rm ex}}q
\frac{(1-2\Delta_0-s_{\rm ex})_q(b)_q^2\,y_*^{\tau_{\rm ex}/2+q}}{(2b)_q(1-\Delta_0-s_{\rm ex})_q(a+b)_q}\\
&\times\sum_{m=0}^{2k}\frac{(-y_*)^m(a)_m(b+q)_m}{m!(a+b+q)_m}\,{}_2F_1(a+m,b+q+m;a+b+q+m;-y_*)\\
&\times\sum_{p=\tau_{\rm ex}/2+q}^{\tau_{\rm ex}/2+q+m}(-1)^{m-p+\tau_{\rm ex}/2+q}\binom{m}{p-\tau_{\rm ex}/2-q}
\\[2pt]
&\times\sum_{i,\ell}x^i(1+\nu_m x)^\ell\,
\bigl[\text{table entry for }(r,i,\ell)\bigr]
\times\begin{cases}
\tfrac{\delta_{r0}+2\delta_{r1}}{2}, & k=1,\\[2pt]
\tfrac{\delta_{r0}+6\delta_{r1}+6\delta_{r2}}{24}, & k=2,\\[2pt]
\tfrac{3\delta_{r0}+2\delta_{r1}+6\delta_{r2}+4\delta_{r3}}{144}, & k=3.
\end{cases}
\end{split}
\end{equation}
The sum over $p$ proceeds in unit steps. For each $k,r$, the sum over $i,\ell$ runs over the corresponding rows of Table~\ref{tab:supp:f1}, \ref{tab:supp:f2} or \ref{tab:supp:f3}, respectively. Here $\delta_{rr\prime}$ denotes the Kronecker delta. Rows listing more than one value of $r$ contribute to each of those values. 

\begingroup\small
\setlength{\tabcolsep}{3.5pt}\renewcommand{\arraystretch}{1.12}
\begin{longtable}{@{}>{\centering\arraybackslash}p{.080\linewidth}>{\centering\arraybackslash}p{.036\linewidth}>{\centering\arraybackslash}p{.036\linewidth}p{.797\linewidth}@{}}
\caption{Polynomial weights for $f_{1r}^{(1)}(x)$ in Eq.~\eqref{supp:f-common}.}\label{tab:supp:f1}\label{supp:f10}\label{supp:f11}\\
\toprule $r$ & $i$ & $\ell$ & Polynomial coefficient\\\midrule\endfirsthead
\multicolumn{4}{@{}l}{\small Table \thetable\ (continued)}\\
\toprule $r$ & $i$ & $\ell$ & Polynomial coefficient\\\midrule\endhead
\midrule\multicolumn{4}{r@{}}{\small Continued on next page}\\\endfoot
\bottomrule\endlastfoot
$0,1$ & $0$ & $0$ & $\displaystyle p(2\Delta_0+1-p)$\\[4pt]
$0,1$ & $0$ & $1$ & $\displaystyle - 2 p$\\[4pt]
\addlinespace[5pt]
$0$ & $1$ & $1$ & $\displaystyle - (p-\Delta_0) (p-\Delta_0-1)$\\[4pt]
\addlinespace[5pt]
$1$ & $1$ & $1$ & $\displaystyle p(2\Delta_0+1-p)+\lambda_{\rm ex}$\\[4pt]
\end{longtable}\endgroup

\begingroup\small
\setlength{\tabcolsep}{3.5pt}\renewcommand{\arraystretch}{1.12}
\begin{longtable}{@{}>{\centering\arraybackslash}p{.080\linewidth}>{\centering\arraybackslash}p{.036\linewidth}>{\centering\arraybackslash}p{.036\linewidth}p{.797\linewidth}@{}}
\caption{Polynomial weights for $f_{2r}^{(1)}(x)$ in Eq.~\eqref{supp:f-common}.}\label{tab:supp:f2}\label{supp:f20}\label{supp:f21}\label{supp:f22}\\
\toprule $r$ & $i$ & $\ell$ & Polynomial coefficient\\\midrule\endfirsthead
\multicolumn{4}{@{}l}{\small Table \thetable\ (continued)}\\
\toprule $r$ & $i$ & $\ell$ & Polynomial coefficient\\\midrule\endhead
\midrule\multicolumn{4}{r@{}}{\small Continued on next page}\\\endfoot
\bottomrule\endlastfoot
$1,2$ & $0$ & $0$ & $\displaystyle p \bigl(- 2 \Delta_0 + p - 1\bigr) \bigl(- 2 \Delta_0 p - 4 \Delta_0 + p^{2} - p - 2\bigr)$\\[4pt]
$1,2$ & $0$ & $1$ & $\displaystyle - 4 \bigl[p(2\Delta_0+1-p)\bigr] \bigl(2 p + 3\bigr) + 8 p$\\[4pt]
$1,2$ & $0$ & $2$ & $\displaystyle 4 p \bigl(2 \Delta_0 + p + 1\bigr)$\\[4pt]
$1,2$ & $1$ & $3$ & $\displaystyle 4 \bigl[p(2\Delta_0+1-p)+\lambda_{\rm ex}\bigr]$\\[4pt]
\addlinespace[5pt]
$0$ & $0$ & $0$ & $\displaystyle p \bigl(p + 1\bigr) \bigl(12 \Delta_0^{2} - 12 \Delta_0 p + 12 \Delta_0 + 3 p^{2} - 5 p + 2\bigr)$\\[4pt]
$0$ & $0$ & $1$ & $\displaystyle 4 p \bigl(- 6 \Delta_0^{2} - 6 \Delta_0 + p^{2} - 1\bigr)$\\[4pt]
$0$ & $1$ & $1$ & $\displaystyle - 6 \bigl[p(2\Delta_0+1-p)\bigr] \bigl(\Delta_0^{2} + \Delta_0 - \bigl[p(2\Delta_0+1-p)\bigr]\bigr) + 12 p \bigl(\Delta_0 + 1\bigr)^{2}$\\[4pt]
$0$ & $0$ & $2$ & $\displaystyle 4 p \bigl(6 \Delta_0^{2} - 6 \Delta_0 p + 2 p^{2} + 3 p + 1\bigr)$\\[4pt]
$0$ & $1$ & $2$ & $\displaystyle - 4 \Delta_0 \bigl(\Delta_0 + 1\bigr) \bigl(4 \Delta_0 + 5\bigr) + 4 p^{3} + 4 p \bigl(3 \Delta_0 + 2\bigr)$\\[4pt]
$0$ & $2$ & $2$ & $\displaystyle (p-\Delta_0) \bigl(12 \Delta_0^{2} + 24 \Delta_0 + 3 (p-\Delta_0)^{3} - 10 (p-\Delta_0)^{2} + 9 (p-\Delta_0) + 10\bigr)$\\[4pt]
$0$ & $1$ & $3$ & $\displaystyle 4 (p-\Delta_0) \bigl(- 4 \Delta_0^{2} - 4 \Delta_0 p - 9 \Delta_0 + 2 p^{2} - 3 p - 5\bigr)$\\[4pt]
\addlinespace[5pt]
$1$ & $1$ & $1$ & $\displaystyle 2 \bigl[p(2\Delta_0+1-p)+\lambda_{\rm ex}\bigr] \bigl(\Delta_0 + p\bigr) + 2 p (p-\Delta_0) \bigl(2 \Delta_0^{2} - 3 \Delta_0 p + \Delta_0 + p^{2} - p + 2\bigr)$\\[4pt]
$1$ & $1$ & $2$ & $\displaystyle - 4 \bigl[p(2\Delta_0+1-p)+\lambda_{\rm ex}\bigr] \bigl(p + 1\bigr) + 4 p (p-\Delta_0) (p-\Delta_0-1)$\\[4pt]
$1$ & $2$ & $2$ & $\displaystyle \bigl(- 2 \Delta_0 p - \lambda_{\rm ex} + p^{2} - p\bigr) \bigl(2 \Delta_0^{2} - 2 \Delta_0 p + 2 \Delta_0 + \lambda_{\rm ex} + p^{2} - p + 2\bigr)$\\[4pt]
\addlinespace[5pt]
$2$ & $1$ & $1$ & $\displaystyle - 2 \bigl[p(2\Delta_0+1-p)+\lambda_{\rm ex}\bigr] \bigl(- 2 \Delta_0 p - \Delta_0 + p^{2} - 2 p\bigr) + 2 p (p-\Delta_0) \bigl(- 2 \Delta_0 + p + 1\bigr)$\\[4pt]
$2$ & $1$ & $2$ & $\displaystyle - 4 \bigl[p(2\Delta_0+1-p)+\lambda_{\rm ex}\bigr] \bigl(2 p + 1\bigr)$\\[4pt]
$2$ & $2$ & $2$ & $\displaystyle \bigl[p(2\Delta_0+1-p)+\lambda_{\rm ex}\bigr] \bigl(\bigl[p(2\Delta_0+1-p)+\lambda_{\rm ex}\bigr] - 2\bigr)$\\[4pt]
\end{longtable}\endgroup

\begingroup\small
\setlength{\tabcolsep}{3.5pt}\renewcommand{\arraystretch}{1.06}
\begin{longtable}{@{}>{\centering\arraybackslash}p{.080\linewidth}>{\centering\arraybackslash}p{.036\linewidth}>{\centering\arraybackslash}p{.036\linewidth}p{.797\linewidth}@{}}
\caption{Polynomial weights for $f_{3r}^{(1)}(x)$ in Eq.~\eqref{supp:f-common}.}\label{tab:supp:f3}\label{supp:f30}\label{supp:f31}\label{supp:f32}\label{supp:f33}\\
\toprule $r$ & $i$ & $\ell$ & Polynomial coefficient\\\midrule\endfirsthead
\multicolumn{4}{@{}l}{\small Table \thetable\ (continued)}\\
\toprule $r$ & $i$ & $\ell$ & Polynomial coefficient\\\midrule\endhead
\midrule\multicolumn{4}{r@{}}{\small Continued on next page}\\\endfoot
\bottomrule\endlastfoot
$2,3$ & $0$ & $0$ & $\displaystyle - p \bigl(p + 2\bigr) \bigl(- 2 \Delta_0 + p - 3\bigr) \bigl(- 2 \Delta_0 + p - 1\bigr) \bigl(- 2 \Delta_0 p - 8 \Delta_0 + p^{2} - p - 2\bigr)$\\[2pt]
$2,3$ & $0$ & $1$ & $\displaystyle - 18 p \bigl(p + 2\bigr) \bigl(- 2 \Delta_0 + p - 1\bigr) \bigl(- 2 \Delta_0 p - 6 \Delta_0 + p^{2} - 1\bigr)$\\[2pt]
$2,3$ & $0$ & $2$ & $\displaystyle 72 \Delta_0^{2} p \bigl(p + 2\bigr) + 72 \Delta_0 p \bigl(p^{2} + 6 p + 6\bigr) - 18 p \bigl(p + 1\bigr) \bigl(3 p^{2} + 7 p - 2\bigr)$\\[2pt]
$2,3$ & $0$ & $3$ & $\displaystyle 24 p \bigl(p + 1\bigr) \bigl(- 6 \Delta_0 + p - 1\bigr)$\\[2pt]
$2,3$ & $1$ & $4$ & $\displaystyle - 72 \bigl[p(2\Delta_0+1-p)+\lambda_{\rm ex}\bigr] p$\\[2pt]
\addlinespace[5pt]
$0$ & $0$ & $0$ & $\displaystyle - p \bigl(p + 1\bigr) \bigl(p + 2\bigr) \bigl(- 2 \Delta_0 + p - 1\bigr) \bigl(4 \Delta_0^{2} - 4 \Delta_0 p + 4 \Delta_0 + p^{2} - p\bigr)$\\[2pt]
$0$ & $0$ & $1$ & $\displaystyle 2 p \bigl(p + 1\bigr) \bigl(- 2 \Delta_0 + p - 2\bigr) \bigl(12 \Delta_0^{2} - 6 \Delta_0 p + 6 \Delta_0 + p^{2} - p\bigr)$\\[2pt]
$0$ & $1$ & $1$ & $\begin{aligned}[t]&- 4 \Delta_0^{2} p \bigl(\Delta_0 + 1\bigr)^{2} + 3 \bigl[p(2\Delta_0+1-p)\bigr]^{3} + \bigl[p(2\Delta_0+1-p)\bigr]^{2} \bigl(- 3 \Delta_0^{2} + \Delta_0 - 4 p + 2\bigr)\\[1pt]&\;+ 2 \bigl[p(2\Delta_0+1-p)\bigr] \bigl(\Delta_0 + 1\bigr) \bigl(- 2 \Delta_0^{2} + 10 \Delta_0 p + 5 \Delta_0 + 6 p + 6\bigr)\end{aligned}$\\[2pt]
$0$ & $0$ & $2$ & $\displaystyle - 8 p \bigl(p + 1\bigr) \bigl(- 6 \Delta_0^{3} + 9 \Delta_0^{2} p - 9 \Delta_0^{2} - 5 \Delta_0 p^{2} + 5 \Delta_0 p - 3 \Delta_0 + p^{3} - p^{2}\bigr)$\\[2pt]
$0$ & $1$ & $2$ & $\begin{aligned}[t]&4 \bigl[p(2\Delta_0+1-p)\bigr]^{2} \bigl(- 4 \Delta_0 + p - 2\bigr)\\[1pt]&\;+ 4 \bigl[p(2\Delta_0+1-p)\bigr] \bigl(\Delta_0 + 1\bigr) \bigl(- 2 \Delta_0^{2} - 4 \Delta_0 + 3 p\bigr) + 8 p \bigl(\Delta_0 + 1\bigr)^{2} \bigl(\Delta_0^{2} - 6 \Delta_0 - 3\bigr)\end{aligned}$\\[2pt]
$0$ & $2$ & $2$ & $\begin{aligned}[t]&- 12 \Delta_0 p \bigl(\Delta_0 + 1\bigr)^{3} + 3 \bigl[p(2\Delta_0+1-p)\bigr]^{3} + 2 \bigl[p(2\Delta_0+1-p)\bigr]^{2} \bigl(- 3 \Delta_0^{2} - 5 \Delta_0\\[1pt]&\;+ 2 p - 1\bigr) + \bigl[p(2\Delta_0+1-p)\bigr] \bigl(\Delta_0 + 1\bigr) \bigl(3 \Delta_0^{3} - 5 \Delta_0^{2} + 20 \Delta_0 p - 10 \Delta_0 + 24 p\bigr)\end{aligned}$\\[2pt]
$0$ & $0$ & $3$ & $\displaystyle - 8 p \bigl(p + 1\bigr) \bigl(6 \Delta_0^{2} - 6 \Delta_0 p + 2 p^{2} + p\bigr)$\\[2pt]
$0$ & $1$ & $3$ & $\begin{aligned}[t]&- 16 \bigl[p(2\Delta_0+1-p)\bigr]^{2} (p-\Delta_0) - 4 \bigl[p(2\Delta_0+1-p)\bigr] \bigl(- 2 \Delta_0^{3} - 17 \Delta_0^{2}\\[1pt]&\;+ 4 \Delta_0 p - 24 \Delta_0 + 2 p - 9\bigr) - 8 p \bigl(\Delta_0 + 1\bigr) \bigl(\Delta_0^{3} + 2 \Delta_0^{2} + 5 \Delta_0 + 3\bigr)\end{aligned}$\\[2pt]
$0$ & $2$ & $3$ & $\begin{aligned}[t]&2 (p-\Delta_0) \bigl(- 8 \Delta_0^{4} + 5 \Delta_0^{3} p - 38 \Delta_0^{3} + 9 \Delta_0^{2} p^{2} + 10 \Delta_0^{2} p - 70 \Delta_0^{2}\\[1pt]&\;- 7 \Delta_0 p^{3} + 16 \Delta_0 p^{2} + 11 \Delta_0 p - 58 \Delta_0 + p^{4} - 6 p^{3} + 5 p^{2} + 6 p - 18\bigr)\end{aligned}$\\[2pt]
$0$ & $3$ & $3$ & $\begin{aligned}[t]&- (p-\Delta_0) \bigl((p-\Delta_0) - 1\bigr)^{2} \bigl(12 \Delta_0^{2} + 24 \Delta_0\\[1pt]&\;+ (p-\Delta_0)^{3} - 5 (p-\Delta_0)^{2} + 6 (p-\Delta_0) + 12\bigr)\end{aligned}$\\[2pt]
$0$ & $1$ & $4$ & $\displaystyle - 8 p (p-\Delta_0) \bigl(- 4 \Delta_0^{2} - 4 \Delta_0 p - 9 \Delta_0 + 2 p^{2} - 3 p - 5\bigr)$\\[2pt]
$0$ & $2$ & $4$ & $\displaystyle - 4 (p-\Delta_0) (p-\Delta_0-1) \bigl(4 \Delta_0^{3} + 15 \Delta_0^{2} - 6 \Delta_0 p^{2} + 20 \Delta_0 + 2 p^{3} - 6 p^{2} - 2 p + 9\bigr)$\\[2pt]
\addlinespace[5pt]
$1$ & $0$ & $0$ & $\displaystyle - 2 p \bigl(p + 2\bigr) \bigl(- 2 \Delta_0 + p - 1\bigr) \bigl(8 \Delta_0^{2} p + 14 \Delta_0^{2} - 8 \Delta_0 p^{2} + 20 \Delta_0 + 2 p^{3} - 2 p^{2} - p + 3\bigr)$\\[2pt]
$1$ & $0$ & $1$ & $\begin{aligned}[t]&- 6 p \bigl(p + 2\bigr) \bigl(24 \Delta_0^{3} - 12 \Delta_0^{2} p + 36 \Delta_0^{2} - 4 \Delta_0 p^{2}\\[1pt]&\;+ 8 \Delta_0 p + 36 \Delta_0 + 2 p^{3} - 11 p^{2} - 10 p + 3\bigr)\end{aligned}$\\[2pt]
$1$ & $1$ & $1$ & $\begin{aligned}[t]&12 \bigl[p(2\Delta_0+1-p)\bigr]^{3} + \bigl[p(2\Delta_0+1-p)\bigr]^{2} \bigl(- 9 \Delta_0^{2} + 27 \Delta_0 + 3 \lambda_{\rm ex} - 12 p + 20\bigr)\\[1pt]&\;+ 2 \bigl[p(2\Delta_0+1-p)\bigr] \bigl(- 18 \Delta_0^{3} + 24 \Delta_0^{2} p - \Delta_0^{2} - 3 \Delta_0 \lambda_{\rm ex}\\[1pt]&\;+ 48 \Delta_0 p + 31 \Delta_0 - 3 \lambda_{\rm ex} p - 3 \lambda_{\rm ex} - 16 p - 34\bigr)\\[1pt]&\;+ 4 \bigl(3 \Delta_0^{2} \lambda_{\rm ex} p + 3 \Delta_0^{2} \lambda_{\rm ex} + 22 \Delta_0^{2} p + 9 \Delta_0 \lambda_{\rm ex} p + 6 \Delta_0 \lambda_{\rm ex} + 48 \Delta_0 p + 3 \lambda_{\rm ex} p + 26 p\bigr)\end{aligned}$\\[2pt]
$1$ & $0$ & $2$ & $\begin{aligned}[t]&144 \Delta_0^{3} p \bigl(p + 2\bigr) - 72 \Delta_0^{2} p \bigl(3 p^{2} + 4 p - 2\bigr)\\[1pt]&\;+ 24 \Delta_0 p \bigl(5 p^{3} + 15 p^{2} + 31 p + 24\bigr) - 6 p \bigl(p + 1\bigr) \bigl(4 p^{3} + 17 p^{2} + 33 p - 6\bigr)\end{aligned}$\\[2pt]
$1$ & $1$ & $2$ & $\begin{aligned}[t]&- 24 \bigl[p(2\Delta_0+1-p)\bigr]^{2} \bigl(2 \Delta_0 + p - 2\bigr) + 12 \bigl[p(2\Delta_0+1-p)\bigr] \bigl(- 4 \Delta_0^{3} + 5 \Delta_0^{2} p\\[1pt]&\;- 12 \Delta_0^{2} - 2 \Delta_0 \lambda_{\rm ex} + 2 \Delta_0 p - 2 \Delta_0 + 2 \lambda_{\rm ex} p + 11 \lambda_{\rm ex} - 9 p + 6\bigr) - 12 \bigl(12 \Delta_0^{3} p\\[1pt]&\;+ 2 \Delta_0^{2} \lambda_{\rm ex} p + 6 \Delta_0^{2} \lambda_{\rm ex} + 36 \Delta_0^{2} p + 11 \Delta_0 \lambda_{\rm ex} p + 6 \Delta_0 \lambda_{\rm ex} + 36 \Delta_0 p + 15 \lambda_{\rm ex} p + 12 p\bigr)\end{aligned}$\\[2pt]
$1$ & $2$ & $2$ & $\begin{aligned}[t]&12 \bigl[p(2\Delta_0+1-p)\bigr]^{3} + 2 \bigl[p(2\Delta_0+1-p)\bigr]^{2} \bigl(- 9 \Delta_0^{2} - 9 \Delta_0 + 3 \lambda_{\rm ex} + 6 p + 8\bigr)\\[1pt]&\;+ \bigl[p(2\Delta_0+1-p)\bigr] \bigl(9 \Delta_0^{4} - 42 \Delta_0^{3} + 60 \Delta_0^{2} p - 85 \Delta_0^{2} - 18 \Delta_0 \lambda_{\rm ex} + 144 \Delta_0 p - 18 \Delta_0\\[1pt]&\;+ 3 \lambda_{\rm ex}^{2} + 6 \lambda_{\rm ex} p + 38 \lambda_{\rm ex} + 4 p - 16\bigr) - 2 \bigl(9 \Delta_0^{3} \lambda_{\rm ex} + 18 \Delta_0^{3} p - 9 \Delta_0^{2} \lambda_{\rm ex} p + 19 \Delta_0^{2} \lambda_{\rm ex}\\[1pt]&\;+ 16 \Delta_0^{2} p + 6 \Delta_0 \lambda_{\rm ex}^{2} - 15 \Delta_0 \lambda_{\rm ex} p + 6 \Delta_0 \lambda_{\rm ex} - 10 \Delta_0 p + 6 \lambda_{\rm ex}^{2} p + 10 \lambda_{\rm ex} p - 8 p\bigr)\end{aligned}$\\[2pt]
$1$ & $0$ & $3$ & $\displaystyle - 24 p \bigl(p + 1\bigr) \bigl(6 \Delta_0^{2} - 6 \Delta_0 p + 6 \Delta_0 + 2 p^{2} + 1\bigr)$\\[2pt]
$1$ & $1$ & $3$ & $\begin{aligned}[t]&- 12 \bigl[p(2\Delta_0+1-p)\bigr]^{2} \bigl(- 4 \Delta_0 + 4 p + 15\bigr) - 12 \bigl[p(2\Delta_0+1-p)\bigr] \bigl(- 4 \Delta_0^{3} + 2 \Delta_0^{2} p\\[1pt]&\;- 29 \Delta_0^{2} - 2 \Delta_0 \lambda_{\rm ex} - 6 \Delta_0 p - 28 \Delta_0 + 2 \lambda_{\rm ex} p + 11 \lambda_{\rm ex} - 34 p - 15\bigr) - 12 \bigl(8 \Delta_0^{3} p\\[1pt]&\;- 2 \Delta_0^{2} \lambda_{\rm ex} p - 6 \Delta_0^{2} \lambda_{\rm ex} + 30 \Delta_0^{2} p - 8 \Delta_0 \lambda_{\rm ex} p - 3 \Delta_0 \lambda_{\rm ex} + 34 \Delta_0 p - 21 \lambda_{\rm ex} p + 12 p\bigr)\end{aligned}$\\[2pt]
$1$ & $2$ & $3$ & $\begin{aligned}[t]&18 \bigl[p(2\Delta_0+1-p)+\lambda_{\rm ex}\bigr]^{2} \bigl(p + 3\bigr) + 12 \bigl[p(2\Delta_0+1-p)+\lambda_{\rm ex}\bigr] \bigl(- 4 \Delta_0^{3}\\[1pt]&\;- 15 \Delta_0^{2} - 3 \Delta_0 p - 20 \Delta_0 + p^{3} + 3 p^{2} + 2 p - 6\bigr) - 6 p (p-\Delta_0) \bigl(- 3 \Delta_0^{3}\\[1pt]&\;+ 9 \Delta_0^{2} p + 2 \Delta_0^{2} - 9 \Delta_0 p^{2} + 20 \Delta_0 p + 15 \Delta_0 + 3 p^{3} - 10 p^{2} + 9 p + 10\bigr)\end{aligned}$\\[2pt]
$1$ & $3$ & $3$ & $\begin{aligned}[t]&4 \bigl[p(2\Delta_0+1-p)+\lambda_{\rm ex}\bigr]^{3} + \bigl[p(2\Delta_0+1-p)+\lambda_{\rm ex}\bigr]^{2} \bigl(9 (p-\Delta_0)^{2} - 9 (p-\Delta_0) + 22\bigr)\\[1pt]&\;+ 3 \bigl[p(2\Delta_0+1-p)+\lambda_{\rm ex}\bigr] \bigl(12 \Delta_0^{2} (p-\Delta_0) - 12 \Delta_0^{2} + 24 \Delta_0 (p-\Delta_0)\\[1pt]&\;- 24 \Delta_0 + 3 (p-\Delta_0)^{4} - 10 (p-\Delta_0)^{3} + 15 (p-\Delta_0)^{2} + 4 (p-\Delta_0) - 8\bigr)\end{aligned}$\\[2pt]
$1$ & $1$ & $4$ & $\displaystyle - 24 p \bigl(4 \Delta_0^{3} + 9 \Delta_0^{2} - 6 \Delta_0 p^{2} + 5 \Delta_0 + 3 \lambda_{\rm ex} + 2 p^{3} - 6 p^{2} - 2 p\bigr)$\\[2pt]
$1$ & $2$ & $4$ & $\begin{aligned}[t]&- 6 \bigl(- 2 \Delta_0 p - \lambda_{\rm ex} + p^{2} - p\bigr) \bigl(8 \Delta_0^{3} + 30 \Delta_0^{2} - 12 \Delta_0 p^{2}\\[1pt]&\;- 18 \Delta_0 p + 40 \Delta_0 - 9 \lambda_{\rm ex} + 4 p^{3} - 3 p^{2} - 13 p + 12\bigr)\end{aligned}$\\[2pt]
\addlinespace[5pt]
$2$ & $1$ & $1$ & $\begin{aligned}[t]&3 \bigl[p(2\Delta_0+1-p)\bigr]^{3} + \bigl[p(2\Delta_0+1-p)\bigr]^{2} \bigl(- 3 \Delta_0^{2} + 21 \Delta_0 - 10\bigr)\\[1pt]&\;+ 2 \bigl[p(2\Delta_0+1-p)\bigr] \bigl(- 6 \Delta_0^{3} + 11 \Delta_0^{2} + 3 \Delta_0 \lambda_{\rm ex} + 6 \Delta_0 p - 11 \Delta_0 + 3 \lambda_{\rm ex} p + 14 p - 4\bigr)\\[1pt]&\;+ 4 \bigl(3 \Delta_0^{2} \lambda_{\rm ex} + 10 \Delta_0^{2} p + 6 \Delta_0 \lambda_{\rm ex} p + 6 \Delta_0 \lambda_{\rm ex} + 12 \Delta_0 p + 3 \lambda_{\rm ex} p + 2 p\bigr)\end{aligned}$\\[2pt]
$2$ & $1$ & $2$ & $\begin{aligned}[t]&12 \bigl[p(2\Delta_0+1-p)+\lambda_{\rm ex}\bigr] \bigl(- 2 \Delta_0 p^{2} - 9 \Delta_0 p - 6 \Delta_0 + p^{3} - p^{2} - 5 p\bigr)\\[1pt]&\;- 12 p (p-\Delta_0) \bigl(4 \Delta_0^{2} p + 6 \Delta_0^{2} - 6 \Delta_0 p^{2} - 9 \Delta_0 p - 5 \Delta_0 + 2 p^{3} + 2 p^{2} + 7 p + 7\bigr)\end{aligned}$\\[2pt]
$2$ & $2$ & $2$ & $\begin{aligned}[t]&3 \bigl[p(2\Delta_0+1-p)+\lambda_{\rm ex}\bigr]^{2} p \bigl(- 2 \Delta_0 + p - 1\bigr) + 2 \bigl[p(2\Delta_0+1-p)+\lambda_{\rm ex}\bigr] \bigl(- 6 \Delta_0^{3} p\\[1pt]&\;- 3 \Delta_0^{3} + 15 \Delta_0^{2} p^{2} - 6 \Delta_0^{2} p - \Delta_0^{2} - 12 \Delta_0 p^{3} + 18 \Delta_0 p^{2} - 13 \Delta_0 p - 6 \Delta_0 + 3 p^{4} - 9 p^{3}\\[1pt]&\;+ 11 p^{2} - 9 p\bigr) - 2 p (p-\Delta_0) \bigl(- 2 \Delta_0 + p + 1\bigr) \bigl(3 \Delta_0^{2} - 6 \Delta_0 p + \Delta_0 + 3 p^{2} - p + 6\bigr)\end{aligned}$\\[2pt]
$2$ & $1$ & $3$ & $\begin{aligned}[t]&12 \bigl[p(2\Delta_0+1-p)+\lambda_{\rm ex}\bigr] \bigl(4 \Delta_0 p + 3 \Delta_0 + 2 p^{2} + 11 p\bigr)\\[1pt]&\;- 12 p (p-\Delta_0) \bigl(- 2 \Delta_0^{2} + \Delta_0 p + 3 \Delta_0 + p^{2} - 3 p - 4\bigr)\end{aligned}$\\[2pt]
$2$ & $2$ & $3$ & $\begin{aligned}[t]&- 6 \bigl(- 2 \Delta_0 p - \lambda_{\rm ex} + p^{2} - p\bigr) \bigl(4 \Delta_0^{2} p + 2 \Delta_0^{2} - 6 \Delta_0 p^{2}\\[1pt]&\;- 2 \Delta_0 p + 2 \Delta_0 + \lambda_{\rm ex} p - \lambda_{\rm ex} + 3 p^{3} + 3 p + 6\bigr)\end{aligned}$\\[2pt]
$2$ & $3$ & $3$ & $\begin{aligned}[t]&- \bigl(\lambda_{\rm ex} + \bigl[p(2\Delta_0+1-p)\bigr]\bigr) \bigl(\lambda_{\rm ex} + \bigl[p(2\Delta_0+1-p)\bigr]\\[1pt]&\;- 2\bigr) \bigl(3 \Delta_0^{2} + 3 \Delta_0 + 2 \lambda_{\rm ex} - \bigl[p(2\Delta_0+1-p)\bigr] + 6\bigr)\end{aligned}$\\[2pt]
$2$ & $2$ & $4$ & $\displaystyle - 6 \bigl(\lambda_{\rm ex} + \bigl[p(2\Delta_0+1-p)\bigr]\bigr) \bigl(2 \Delta_0^{2} + 2 \Delta_0 - \lambda_{\rm ex} - 3 \bigl[p(2\Delta_0+1-p)\bigr] + 6\bigr)$\\[2pt]
\addlinespace[5pt]
$3$ & $1$ & $1$ & $\begin{aligned}[t]&3 \bigl[p(2\Delta_0+1-p)+\lambda_{\rm ex}\bigr] \bigl(4 \Delta_0^{2} p^{2} + 12 \Delta_0^{2} p + 4 \Delta_0^{2}\\[1pt]&\;- 4 \Delta_0 p^{3} + 2 \Delta_0 p^{2} + 18 \Delta_0 p + 8 \Delta_0 + p^{4} - 4 p^{3} + p^{2} + 6 p\bigr)\\[1pt]&\;- 2 p (p-\Delta_0) \bigl(- 2 \Delta_0 + p + 1\bigr) \bigl(- 6 \Delta_0 p - 14 \Delta_0 + 3 p^{2} - p - 4\bigr)\end{aligned}$\\[2pt]
$3$ & $1$ & $2$ & $\begin{aligned}[t]&36 \bigl[p(2\Delta_0+1-p)+\lambda_{\rm ex}\bigr] \bigl(- 2 \Delta_0 p^{2} - 5 \Delta_0 p - 2 \Delta_0 + p^{3} - 2 p\bigr)\\[1pt]&\;- 36 p (p-\Delta_0) \bigl(p + 2\bigr) \bigl(- 2 \Delta_0 + p + 1\bigr)\end{aligned}$\\[2pt]
$3$ & $2$ & $2$ & $\begin{aligned}[t]&- 3 \bigl[p(2\Delta_0+1-p)+\lambda_{\rm ex}\bigr]^{2} \bigl(- 2 \Delta_0 p - 2 \Delta_0 + p^{2} - 3 p\bigr)\\[1pt]&\;+ 2 \bigl[p(2\Delta_0+1-p)+\lambda_{\rm ex}\bigr] \bigl(6 \Delta_0^{2} p + 2 \Delta_0^{2} - 9 \Delta_0 p^{2} - 13 \Delta_0 p - 6 \Delta_0\\[1pt]&\;+ 3 p^{3} + 8 p^{2} - 9 p\bigr) - 4 p (p-\Delta_0) \bigl(- 2 \Delta_0 + p + 1\bigr) \bigl(- \Delta_0 + p + 3\bigr)\end{aligned}$\\[2pt]
$3$ & $1$ & $3$ & $\displaystyle 36 \bigl[p(2\Delta_0+1-p)+\lambda_{\rm ex}\bigr] \bigl(2 \Delta_0 p + \Delta_0 + p^{2} + 4 p\bigr) + 36 p (p-\Delta_0) \bigl(- 2 \Delta_0 + p + 1\bigr)$\\[2pt]
$3$ & $2$ & $3$ & $\displaystyle - 18 \bigl[p(2\Delta_0+1-p)+\lambda_{\rm ex}\bigr] \bigl(\bigl[p(2\Delta_0+1-p)+\lambda_{\rm ex}\bigr] - 2\bigr) \bigl(p + 1\bigr)$\\[2pt]
$3$ & $3$ & $3$ & $\displaystyle \bigl[p(2\Delta_0+1-p)+\lambda_{\rm ex}\bigr] \bigl(\bigl[p(2\Delta_0+1-p)+\lambda_{\rm ex}\bigr] - 6\bigr) \bigl(\bigl[p(2\Delta_0+1-p)+\lambda_{\rm ex}\bigr] - 2\bigr)$\\[2pt]
$3$ & $2$ & $4$ & $\displaystyle 18 \bigl[p(2\Delta_0+1-p)+\lambda_{\rm ex}\bigr] \bigl(\bigl[p(2\Delta_0+1-p)+\lambda_{\rm ex}\bigr] - 2\bigr)$\\[2pt]
\end{longtable}\endgroup